\documentclass[a4paper,onecolumn,10pt,unpublished]{quantumarticle}
\pdfoutput=1
\usepackage{iftex}
\ifPDFTeX
  \DeclareUnicodeCharacter{0142}{\l}
  \DeclareUnicodeCharacter{015B}{\'s}
\fi
\usepackage{amsmath,amssymb,amsthm,mathtools}
\usepackage{booktabs,array,tabularx,float,caption,graphicx,xcolor}
\definecolor{Ink}{HTML}{163247}
\definecolor{RefBlue}{HTML}{174F82}
\usepackage{tikz}
\usetikzlibrary{arrows.meta}
\usepackage{url}
\usepackage[unicode,colorlinks=true,linkcolor=RefBlue,citecolor=RefBlue,urlcolor=RefBlue,filecolor=RefBlue,
  pdfauthor={Zhiyi Wang, Xiaorui Xue, Xiaoxing Liu},pdftitle={Pure-state estimation and histogram simulation with delayed disclosure of the grouping rule},
  pdfdisplaydoctitle=true,bookmarksnumbered=true]{hyperref}
\DeclareRobustCommand{\reftextblue}[1]{\textcolor{RefBlue}{#1}}
\newcommand{\reserveblock}[1]{\par\ifdim\pagegoal<\maxdimen
  \ifdim\dimexpr\pagegoal-\pagetotal\relax<#1\relax\newpage\fi\fi}
\newcommand{\E}{\mathbb E}
\newcommand{\TV}{\operatorname{TV}}
\newcommand{\tr}{\operatorname{tr}}

\newcommand{\Mult}{\operatorname{Mult}}
\newcommand{\Poi}{\operatorname{Pois}}
\newcommand{\sym}{\operatorname{Sym}}
\newcommand{\dd}{\mathbb C^d}
\newcommand{\eps}{\varepsilon}
\newcommand{\arxiv}[1]{\href{https://arxiv.org/abs/#1}{arXiv:#1}}
\newtheorem{theorem}{Theorem}
\newtheorem{lemma}[theorem]{Lemma}
\newtheorem{corollary}[theorem]{Corollary}
\newtheorem{proposition}[theorem]{Proposition}
\newcommand{\printtitle}{Pure-state estimation and histogram simulation with delayed disclosure of the grouping rule}
\renewcommand{\thesection}{\Roman{section}}
\hypersetup{bookmarksdepth=2}

\newif\ifshowpaper
\newif\ifshowsupp
\showpapertrue\showsupptrue
\ifdefined\OnlyPaper\showsuppfalse\fi
\ifdefined\OnlySupplement
  \showpaperfalse
  \hypersetup{pdftitle={Pure-state estimation and histogram simulation with delayed disclosure of the grouping rule (Supplementary material)}}
\fi
\newcommand{\MSref}[2]{\ifshowpaper\ref{#1}\else #2\fi}

\newcommand{\SIref}[2]{\ifshowsupp\ref{#1}\else #2\fi}

\begin{document}
\ifXeTeX\fi
\lefthyphenmin=2\relax
\righthyphenmin=3\relax
\ifshowpaper
\pdfbookmark[1]{Title and abstract}{titlepage}
\title{Pure-state estimation and histogram simulation with delayed disclosure of the grouping rule}
\author{Zhiyi Wang}
\email[Corresponding author: ]{wangzhiyi924@gmail.com}
\affiliation{School of Cyber Science and Engineering, Southeast University, 2 Southeast University Road, Jiangning District, Nanjing 211189, China}
\affiliation{Laboratory of Philosophy and Social Sciences at Universities in Jiangsu Province-Fintech and Big Data Laboratory of Southeast University, 2 Southeast University Road, Jiangning District, Nanjing 211189, China}
\author{Xiaorui Xue}
\affiliation{School of Cyber Science and Engineering, Southeast University, 2 Southeast University Road, Jiangning District, Nanjing 211189, China}
\affiliation{Laboratory of Philosophy and Social Sciences at Universities in Jiangsu Province-Fintech and Big Data Laboratory of Southeast University, 2 Southeast University Road, Jiangning District, Nanjing 211189, China}
\author{Xiaoxing Liu}
\affiliation{School of Cyber Science and Engineering, Southeast University, 2 Southeast University Road, Jiangning District, Nanjing 211189, China}
\affiliation{Laboratory of Philosophy and Social Sciences at Universities in Jiangsu Province-Fintech and Big Data Laboratory of Southeast University, 2 Southeast University Road, Jiangning District, Nanjing 211189, China}
\affiliation{School of Economics and Management, Southeast University, 2 Southeast University Road, Jiangning District, Nanjing 211189, China}
\maketitle
\begin{abstract}
Fixed-basis measurement counts determine every grouped histogram, but reading them out exactly erases the relative phase information needed for pure-state estimation.
We study how delayed disclosure of the grouping rule affects the copy complexity of estimating an unknown $d$-dimensional pure state and simulating the joint distribution of group counts for the same batch.
After the parties share a classical preprocessing record at no cost, a grouping rule is drawn uniformly from a public set of at most $\Lambda$ maps $[d]\to[r]$ and revealed to both parties.
We fix the total variation tolerance $0<\tau<1$ and let the expected infidelity tolerance $\eps$ tend to zero as $d\ge r\to\infty$.
With quantum memory and one classical reply after disclosure, the worst-case copy complexity is $\Theta((d+r^{3/2})/\eps)$, matching the order under early disclosure.
If either resource is unavailable, it is $\Theta((d+\sqrt r\min\{d,\Lambda r\})/\eps)$.
For uniform, four-wise independent labels and sufficiently many copies, we determine the optimal peak memory cost and peak reply length to within $O(d)$ qubits and $O(r)$ bits, respectively.
For $d=k^3$ and $r=k^2$, $\Theta(k)$ Walsh queries achieve the largest asymptotic separation in copy complexity, a factor of $\Theta(k)$.
Set $\eps=1/k$ and $N=\lceil k^4\log_2 k\rceil$.
We prove that a single sequence of query sets of size at most $\Lambda_k$ can enforce the following bound for every protocol sequence with coverage bounded away from zero if and only if $\Lambda_k/k\to\infty$.
For each fixed $0<\gamma<1$, conditional on the input--query pair meeting both error tolerances, both costs reach at least a fraction $1-\gamma$ of their respective leading terms in the same run with probability at least $1-\tau-o(1)$.
\end{abstract}
\begin{center}
\small\textbf{Keywords}\\[3pt]
\mbox{Pure-state estimation, histogram simulation, delayed disclosure, quantum memory, copy complexity.}
\end{center}

\section{Introduction}\label{sec:intro}

Given finitely many copies of an unknown pure state, pure-state estimation seeks a classical description of a state close to the input. Measurement simulation requires a full batch of samples with the correct statistical fluctuations. Even when the grouping rule is revealed only after the copies have been processed, classical storage suffices for either task alone. The state can be estimated in advance, and all grouped histograms can be obtained by aggregating the same fixed-basis counts. The grouped measurements are therefore jointly measurable~\cite{memIoannou}.

\newpage
When the two tasks share a batch of copies, reading out the basis counts exactly destroys coherence between distinct occupation-number components and hence the information needed to estimate relative phases~\cite{lps}. Histogram simulation, however, constrains only the marginal distribution of the reported histogram. A protocol can generate the estimate and the histogram jointly, with arbitrary correlations between them. We optimize over all such joint measurements to determine how the timing of disclosure affects the minimum number of copies. We show that removing either quantum memory or the classical reply after disclosure increases the worst-case copy complexity by a factor of $\Theta(d^{1/3})$ in the regime of maximal separation.

\subsection{The joint task and a baseline protocol}

A laboratory holds $N$ copies of an unknown $d$-dimensional pure state. The laboratory and a receiver know the public query set in advance. Each query assigns one of $r$ group labels to each of the $d$ possible outcomes of a fixed-basis measurement. Some groups may be empty. The parties may share an arbitrary classical preprocessing record at no cost. After preprocessing, a query is drawn uniformly from the set, independently of the input state and the preprocessing, and revealed to both parties. The laboratory outputs a pure-state estimate. The receiver generates a random histogram whose distribution must approximate that obtained by measuring all $N$ copies in the fixed basis and aggregating the counts according to the query.

With the basis fixed, the query determines only how to aggregate the counts. Sharing the preprocessing record at no cost removes the need to transmit those data after disclosure. The cost of delayed disclosure thus depends on how much information preprocessing can preserve for both subsequent estimation and sampling.

\paragraph{Sensitivity of the full count distribution to probability errors.}
Even when the infidelity of a pure-state estimate is small, sampling independently from the estimated state can substantially distort the count distribution for the full batch. Consider the true state and the estimate
\[
 |v\rangle=\sqrt{1-1/N}\,|0\rangle+N^{-1/2}|1\rangle,\qquad |u\rangle=|0\rangle.
\]
Their infidelity is only $1/N$. If the two measurement outcomes belong to different groups, the histogram reveals whether outcome $1$ occurs at least once. This event has probability zero under the estimate and $1-(1-1/N)^N$ under the true state. Since the estimated state yields a single histogram with probability one, the total variation distance between the two histogram distributions is exactly $1-(1-1/N)^N$, which tends to $1-e^{-1}$ as $N\to\infty$.

\paragraph{Copy splitting.}
The minimum number of copies needed to estimate an unknown $d$-dimensional pure state with expected infidelity at most $\eps$ is $\Theta(d/\eps)$~\cite{opt,chir}. A natural protocol reserves $m_0=\Theta(d/\eps)$ copies for pure-state estimation and measures the remaining $N-m_0$ copies in the fixed basis. Once the query is revealed, the receiver aggregates the counts and uses sample amplification~\cite{amp} to increase the sample size from $N-m_0$ to $N$. For a fixed total variation tolerance $\tau$, the protocol attains the required accuracy whenever $N\ge C_\tau m_0\sqrt r$ for a sufficiently large constant $C_\tau$. Thus $O_\tau(d\sqrt r/\eps)$ copies suffice, with neither quantum memory nor communication after disclosure (\reftextblue{Section~\ref{sec:baseline}}).

\subsection{Main results}

\paragraph{A tight separation in copy complexity.}
Let $k$ be a power of $2$ and set $d=k^3$ and $r=k^2$. We explicitly construct a set of $k$ Walsh queries. For each coordinate, the group labels assigned by the queries share a binary prefix. Only the last bit can vary, and each query determines it through a different parity function. With quantum memory and one classical reply, the optimal copy complexity for this set is $\Theta(k^3/\eps)$, of the same order as for pure-state estimation alone. If either resource is unavailable, the optimal copy complexity rises to $\Theta(k^4/\eps)$, and copy splitting is asymptotically optimal up to a constant factor.

More generally, \reftextblue{Theorem~\ref{th:menus}} gives tight bounds on the worst-case copy complexity for query sets of size at most $\Lambda$. In the restricted models, measuring all candidate groupings in advance and splitting the copies have costs of the same order when $\Lambda r\asymp d$. For $\Lambda r\ge d$, the worst-case copy complexity is $\Theta(d\sqrt r/\eps)$.

The protocols attaining these upper bounds meet both error tolerances for every input state and every query. The lower bounds hold under weaker requirements. We allow arbitrary correlations between the pure-state estimate and the histogram and require only that both error bounds hold simultaneously on a fixed positive fraction of input--query pairs. We call this fraction the \emph{coverage} and compute it for a Haar-random pure state and an independent, uniformly distributed query.

\paragraph{Peak quantum memory and classical communication.}
For uniform, four-wise independent labels, \reftextblue{Theorem~\ref{th:main}} characterizes the optimal peak quantum memory and peak classical reply length for a given number of copies. The leading logarithmic terms have coefficients $(d-1)/2$ and $(r-1)/2$, respectively, corresponding to the degrees of freedom in the relative phases and the group counts. Each lower bound holds even when the other resource is unrestricted. With sufficiently many copies, a single protocol attains both bounds simultaneously to within $O(d)$ qubits and $O(r)$ classical bits, respectively.

\paragraph{A joint resource lower bound for a single run.}
The two costs may attain their respective peaks in different runs. We determine how many queries are needed to force both costs to reach prescribed thresholds in the same run.

Set $d=k^3$, $r=k^2$, $\eps=1/k$, and $N=\lceil k^4\log_2 k\rceil$. In this regime, $\Theta(k)$ queries suffice to attain the largest asymptotic separation in copy complexity. For each fixed $0<\gamma<1$, consider the event that both costs reach at least a fraction $1-\gamma$ of their respective leading terms in the same run. Conditional on the input--query pair meeting both error tolerances, we require this event to have probability at least $1-\tau-o(1)$. By \reftextblue{Theorem~\ref{th:threshold}}, a single sequence of public query sets of size at most $\Lambda_k$ can enforce this bound for all such fractions and all protocol sequences with coverage bounded away from zero if and only if
\[
 \frac{\Lambda_k}{k}\longrightarrow\infty.
\]
For every query set of size $O(k)$, we construct a selective storage protocol that meets the error tolerances uniformly and uses less than half the leading memory term with a fixed probability strictly greater than $\tau$.

\paragraph{Key ideas in the lower bounds.}
We first average over the input phases to extract constraints on the occupation numbers from the marginal distribution of the histogram. We then fix the preprocessing record and draw an independent virtual query to select the occupation vectors compatible with the count constraints. In the original joint measurement, these vectors are precisely the Fourier frequencies in the phase variables. Bounding the total Fourier mass at these frequencies for functions supported on a region of high fidelity yields lower bounds that apply even to query-dependent estimators.

\subsection{Relation to prior work}\label{sec:context}

\paragraph{Pure-state estimation and classical shadows.}
Classical shadows of pure states allow us to estimate the expectation values of observables chosen after measurement~\cite{shadows}. In our setting, each group corresponds to a projector whose expectation is the probability that a single measurement yields an outcome in that group. As the binary example above shows, even an additive error of just $1/N$ in each group probability can lead to a constant total variation error under independent sampling from the estimated probabilities. We constrain the joint distribution of the counts for the full batch directly and allow the protocol to generate the estimate and histogram with arbitrary correlations.

\paragraph{Post-measurement information and measurement simulation.}
Quantum state discrimination with post-measurement information~\cite{memBallester} and programmable quantum instruments~\cite{ji} both involve delayed disclosure of part of the task specification. Here the measurement basis is fixed in advance, and the information disclosed later determines only how to group the outcomes. For a prescribed family of measurements, measurement simulation~\cite{memIoannou,sek} and quantum compression~\cite{compression} address the quantum dimension needed to preserve specified measurement statistics. Our family of grouped measurements is jointly measurable, so a classical record alone suffices to simulate the histogram distribution exactly. With the additional requirement of pure-state estimation, the protocol is free to choose the joint measurement that produces both outputs. The measurement used for estimation may depend on the actual query. The quantum memory lower bound must therefore hold uniformly over all implementations of joint measurements satisfying both error constraints (\reftextblue{Appendix~\ref{app:simulate}}).

\paragraph{Quantum compression and source reconstruction.}
Both compression for quantum population coding~\cite[Thm.~1]{yang} and blind source compression~\cite{kuro} aim to reconstruct the entire source block. The resource requirements for reconstruction can differ substantially from those for pure-state estimation and grouped histogram simulation. For $N\ge C_\tau d\sqrt r/\eps$ with $C_\tau$ sufficiently large, copy splitting accomplishes our joint task using only a shared classical record. In the same regime, an upper bound on classical reconstruction fidelity~\cite{benchmark} implies that the Haar-averaged overlap of every reconstruction scheme based solely on a classical record decays exponentially with dimension (\reftextblue{Appendix~\ref{app:reconstruct}}).

\section{Model and main results}\label{sec:results}

We first compare the minimum number of copies needed in each resource model at a given accuracy. We then fix the copy budget and study the peak costs of the two resources and their joint distribution within a single run.

\subsection{Protocols, losses, and coverage}\label{sec:model}

Let $|v\rangle\in\dd$ be an unknown pure state with $\|v\|_2=1$, and write $p_i=|v_i|^2$. For integers $2\le r\le d$, a query $g:[d]\to[r]$ assigns a group label to each outcome of the fixed-basis measurement. Groups may be empty. Define the grouping matrix $G\in\{0,1\}^{r\times d}$ by
\[
 G_{ji}=\mathbf1_{\{g(i)=j\}},\qquad
 (Gp)_j=\sum_{i:g(i)=j}p_i .
\]
Measuring all $N$ copies individually in the fixed basis and aggregating the counts yields a histogram with multinomial distribution $\Mult(N,Gp)$. The protocol must simulate this distribution while also producing a pure-state estimate.

\paragraph{Protocols with delayed disclosure.}
\reftextblue{Figure~\ref{fig:model}} shows the information flow before and after disclosure. During preprocessing, the laboratory applies a joint quantum instrument to $|v\rangle^{\otimes N}$, obtaining a classical record $T$ and a quantum register $Q$. The parties share $T$, including all shared randomness, at no cost. The register $Q$ comprises all quantum systems that the laboratory retains from the end of preprocessing until the query is revealed. A quantum memory budget of $q$ qubits imposes the constraint $\dim Q\le 2^q$.

The actual query $g$ is drawn from a prescribed distribution independently of the input state and the preprocessing. Once both parties learn $g$, the laboratory selects and performs a measurement on $Q$ based on $(T,g)$, outputs a unit vector $u$ as its estimate, and sends a single classical reply $M$ to the receiver. Under a communication budget of $b_{\rm msg}$ bits, the total codeword length, including framing overhead, is at most $b_{\rm msg}$. The receiver has no quantum side information and uses a probability kernel depending only on $(T,g,M)$ to generate a random histogram $H\in\mathbb Z_{\ge0}^r$ with $\sum_j H_j=N$. The classical record may have arbitrary precision. We assume that all outcome spaces are standard Borel spaces.

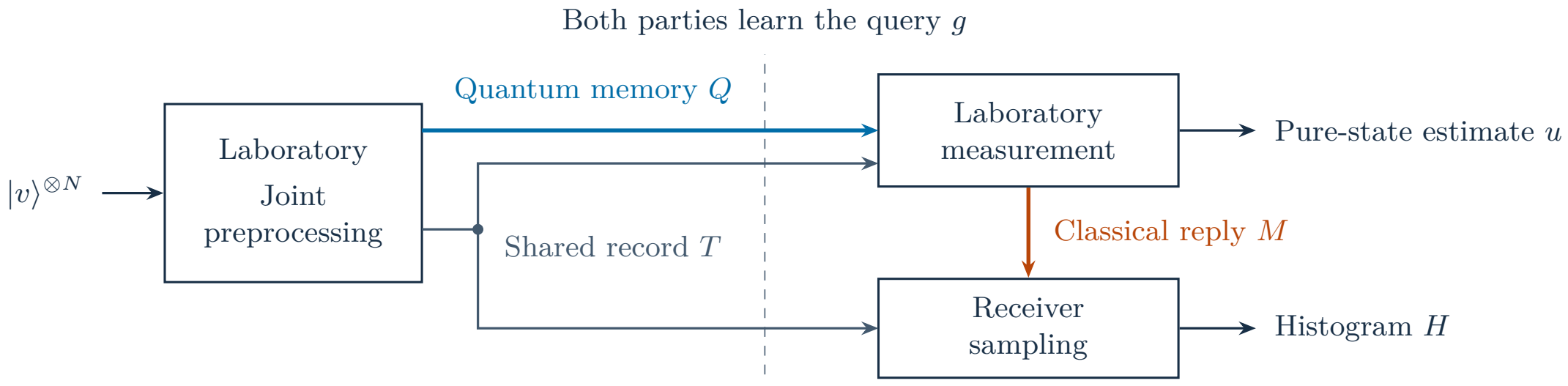
\begin{figure}[htbp]
\centering
\resizebox{.97\linewidth}{!}{%
\begingroup
\definecolor{FlowInk}{HTML}{182F46}
\definecolor{FlowQ}{HTML}{006DA8}
\definecolor{FlowM}{HTML}{B94609}
\definecolor{FlowT}{HTML}{43596E}
\begin{tikzpicture}[x=1pt,y=1pt,>={Stealth[length=5.2pt,width=4.1pt]},text=FlowInk,draw=FlowInk,font=\small,box/.style={draw=FlowInk,line width=.68pt,align=center,inner sep=0pt},line width=.72pt]
\draw[FlowT!65,dash pattern=on 3pt off 2.7pt,line width=.55pt] (240,-10)--(240,87);
\node at (240,97) {Both parties learn the query $g$};
\node[box,minimum width=78pt,minimum height=54pt] (pre) at (97,45) {Laboratory\\[3pt]Joint\\preprocessing};
\node[box,minimum width=91pt,minimum height=34pt] (lab) at (320,64) {Laboratory\\measurement};
\node[box,minimum width=91pt,minimum height=30pt] (recv) at (320,4) {Receiver\\sampling};
\node[anchor=east,inner sep=0pt] at (34,45) {$|v\rangle^{\otimes N}$};
\draw[->] (39,45)--(pre.west);
\draw[->,FlowQ,line width=1.2pt] (136,64)--(274.5,64);
\node[text=FlowQ] at (188,76) {Quantum memory $Q$};
\draw[->,FlowT] (136,34)--(153,34)--(153,54)--(274.5,54);
\draw[->,FlowT] (153,34)--(153,4)--(274.5,4);
\fill[FlowT] (153,34) circle (1.65pt);
\node[text=FlowT] at (194,29) {Shared record $T$};
\draw[->,FlowM,line width=1.2pt] (lab.south)--(recv.north);
\node[text=FlowM,anchor=west] at (324,33) {Classical reply $M$};
\draw[->] (lab.east)--(389,64);
\draw[->] (recv.east)--(389,4);
\node[anchor=west] at (391,64) {Pure-state estimate $u$};
\node[anchor=west] at (391,4) {Histogram $H$};
\end{tikzpicture}%
\endgroup
}
\caption{Protocol with delayed disclosure. The dashed line marks the time at which both parties learn the query $g$. The parties share the classical record $T$ at no cost. The blue arrow represents the quantum register $Q$ retained by the laboratory across disclosure, and the orange arrow represents the classical reply $M$ sent after disclosure.}\label{fig:model}
\end{figure}

\paragraph{Errors and coverage.}
For a fixed input state $v$ and query $g$, we define the expected infidelity and the total variation error of the histogram distribution by
\[
 e(v,g)=1-\E\!\left[|\langle u,v\rangle|^2\mid v,g\right],\qquad
 t(v,g)=\TV\bigl(\mathcal L(H\mid v,g),\Mult(N,Gp)\bigr).
\]
Here $\TV(P,P')=\tfrac12\|P-P'\|_1$. Both errors account for the internal randomness of the protocol. The histogram error constrains only the marginal distribution of $H$, so $u$ and $H$ may be arbitrarily correlated. By expanding the counts into a sequence of labels and shuffling them uniformly, the receiver can generate a full batch of ordered samples with the same total variation error and no additional communication (\reftextblue{Appendix~\ref{app:ordered}}).

Fix $0<\eps,\tau<1$. We say that a pair $(v,g)$ \emph{qualifies} if both errors are within their respective tolerances. The set of qualifying pairs and its coverage are
\[
 \mathcal D=\{(v,g):e(v,g)\le\eps,\ t(v,g)\le\tau\},
 \qquad \rho=\Pr_{v,g}\{(v,g)\in\mathcal D\}.
\]
We compute coverage under the product of Haar measure on the complex unit sphere and the prescribed query distribution. For a fixed $0<\zeta\le1$, the coverage guarantee requires $\rho\ge\zeta$. The uniform guarantee requires both error bounds to hold for every input state and every allowed query. We call a protocol with this property a \emph{uniform protocol}. For each fixed query, both errors are continuous in the input state. Since Haar measure has full support, $\rho=1$ implies that every input paired with a query of positive probability qualifies. Resource use also depends on the internal randomness of the protocol, so costs can vary across runs for the same qualifying pair.

\subsection{Copy complexity and query set size}\label{sec:menuresult}

The public query set $\mathcal M$ consists of distinct maps $g:[d]\to[r]$. Distinct maps count as separate queries even if they differ only by a permutation of the group labels. The actual query is drawn uniformly from this set. In each model the protocol may depend on the entire set. Table~\ref{tab:models} lists the resource constraints. Let $\mathcal R$ denote the set of restricted models listed in the last three rows.

\begin{table}[htbp]
\centering\small
\caption{Timing of disclosure and resource constraints. Under early disclosure, preprocessing can depend directly on $g$ and can produce both outputs.}\label{tab:models}
\renewcommand{\arraystretch}{1.08}
\begin{tabular*}{\linewidth}{@{\extracolsep{\fill}}llll@{}}
\toprule
Model & Query revealed & Quantum memory & Reply after disclosure\\
\midrule
Early disclosure & Before preprocessing & None needed & None needed\\
Both resources & After preprocessing & Unrestricted & Unrestricted\\
No quantum memory & After preprocessing & $q=0$ & Unrestricted\\
No classical reply & After preprocessing & Unrestricted & $b_{\rm msg}=0$\\
Neither resource & After preprocessing & $q=0$ & $b_{\rm msg}=0$\\
\bottomrule
\end{tabular*}
\end{table}

Fix $d,r,\eps,\tau$ and $\mathcal M$. In model $a$, let $N_a^{(\zeta)}(\mathcal M)$ and $N_a^{\rm unif}(\mathcal M)$ denote the minimum numbers of copies required for coverage at least $\zeta$ and for the uniform guarantee, respectively. For each candidate batch size $N$, both the number of input copies and the total count in the target histogram equal $N$. When the guarantee is clear, we abbreviate the minimum number of copies as $N_a(\mathcal M)$. For an integer $\Lambda\ge1$, define
\[
 W_a(\Lambda)=\max_{\mathcal M:\,1\le|\mathcal M|\le\Lambda}N_a(\mathcal M).
\]

A protocol with both resources can retain all copies, apply the measurement prescribed by an early disclosure protocol once the query is known, and send the histogram. Conversely, an early disclosure protocol can perform all operations of a delayed disclosure protocol during preprocessing and include the resulting histogram in the shared record. Thus, for every $\mathcal M$ and either guarantee, $N_{\rm early}(\mathcal M)=N_{\rm both}(\mathcal M)$.

\begin{theorem}[Worst-case copy complexity under a constraint on query set size]\label{th:menus}
Fix $0<\tau<1$ and $0<\zeta\le1$. As $d\ge r\to\infty$ and $\eps\to0$, the bounds below hold for every integer $\Lambda\ge1$, both for coverage at least $\zeta$ and for the uniform guarantee.
\begin{align*}
 W_{\rm early}(\Lambda)=W_{\rm both}(\Lambda)
   &=\Theta_{\tau,\zeta}\!\left((d+r^{3/2})/\eps\right),\\
 W_a(\Lambda)
   &=\Theta_{\tau,\zeta}\!\left((d+\sqrt r\min\{d,\Lambda r\})/\eps\right)
   \quad(a\in\mathcal R).
\end{align*}
The upper bounds hold uniformly over all input states and queries, with implicit constants depending only on $\tau$. The explicit Walsh query set in \reftextblue{Section~\ref{sec:walsh}} depends only on $d,r,\Lambda$ and attains the worst-case asymptotic order in all models simultaneously.
\end{theorem}

\paragraph{Optimal separation in copy complexity.}
The cost for a particular query set also depends on its structure. For example, one measurement suffices for all permutations of the labels of a single partition. For $a\in\mathcal R$ and $\Lambda r\ge d$, the ratio of the worst-case copy complexities satisfies
\[
 \frac{W_a(\Lambda)}{W_{\rm both}(\Lambda)}
 \asymp\frac{d\sqrt r}{d+r^{3/2}}
 =\frac{\sqrt r}{1+r^{3/2}/d}
 \le\min\{\sqrt r,d/r\}\le d^{1/3}.
\]
For $\Lambda r<d$, the upper bound in the restricted models can only decrease. The largest ratio is therefore of order $d^{1/3}$, attained when $r\asymp d^{2/3}$ and $\Lambda r\ge d$. For $d=k^3,r=k^2$, the Walsh construction gives a ratio of $\Theta(1+\min\{\Lambda,k\})$. Combining the $\Omega(d/\eps)$ lower bound for pure-state estimation with the upper bound in the restricted models shows that a separation by a factor of $\Theta(k)$ requires $\Omega(k)$ queries.

\paragraph{Estimation accuracy for a fixed number of copies.}
Let $k\to\infty$ and take the Walsh query set for $d=k^3,r=k^2$ and $\Lambda=k$, of size $m=2^{\lfloor\log_2 k\rfloor}\asymp k$. Fix both the number of input copies and the number of output samples at $N=\lceil k^4\log_2 k\rceil$. Given $\tau,\zeta$, let $e_a^*$ be the infimum of the infidelity tolerances achievable in model $a$ with coverage at least $\zeta$. Then
\begin{equation}\label{eq:fixedbatch}
 e_{\rm early}^*\asymp e_{\rm both}^*\asymp \frac1{k\log k},
 \qquad e_a^*\asymp \frac1{\log k}\quad(a\in\mathcal R).
\end{equation}
Thus, even at a fixed batch size, the optimal infidelities in the two classes of models differ by a factor of $\Theta(k)$ (\reftextblue{Section~\ref{sec:combine}}).

\subsection{Peak quantum memory and classical reply length}\label{sec:rates}

We now fix the number of copies $N$ and the error tolerances $\eps,\tau$ and allow more general query distributions. We call a random query a \emph{product query} if the coordinate labels are independent and uniform. The labels are \emph{uniform and $j$-wise independent} if their joint distribution on any set of at most $j$ distinct coordinates agrees with that of a product query.

We compare the scale $d\sqrt r/\eps$ for copy splitting with the available number of copies $N$. Define their ratio $D_*$ and the reference values $Q_*,B_*$ for quantum memory and classical reply length by
\begin{equation}\label{eq:rates}
 D_*=\frac{d\sqrt r}{N\eps},\qquad
 Q_*=\frac{d-1}{2}\log_2^+\min\{D_*,1/\eps\},\qquad
 B_*=\frac{r-1}{2}\log_2^+D_*,
\end{equation}
where $\log_2^+ x=\max\{0,\log_2 x\}$. The ratio $D_*$ measures the shortfall in the available copies relative to copy splitting. For $D_*>1$, the leading term for the reply length grows linearly with $\log_2 D_*$, whereas the logarithmic factor in the leading memory term saturates at $D_*=1/\eps$.

\begin{theorem}[Peak bounds on quantum memory and classical reply length]\label{th:main}
Fix $0<\tau<1$ and $0<\zeta\le1$, and let $d\ge r\to\infty$ and $\eps\to0$.

\noindent\textbf{(i) Lower bounds.} If the labels are uniform and four-wise independent, every protocol with $\rho\ge\zeta$ satisfies
\[
 N\ge c_{\tau,\zeta}\frac{d+r^{3/2}}{\eps},\qquad
 q\ge Q_*-O_{\tau,\zeta}(d),\qquad
 b_{\rm msg}\ge B_*-O_{\tau,\zeta}(r).
\]
The bounds on the number of copies and the reply length require only uniform, pairwise independent labels. Each resource lower bound holds even when the other resource is unrestricted.

\noindent\textbf{(ii) Achievability.} There is a constant $C_\tau>0$ depending only on $\tau$ such that, whenever $N\ge C_\tau(d+r^{3/2})/\eps$, a single protocol meets both accuracy requirements for every input state and every grouping and simultaneously achieves
\[
 q\le Q_*+O_\tau(d),\qquad b_{\rm msg}\le B_*+O_\tau(r).
\]
\end{theorem}

The coefficients in $Q_*$ and $B_*$ correspond to the $d-1$ relative phases and the $r-1$ degrees of freedom in the counts, respectively. For bounded $D_*$, the additive errors can be of the same order as the leading terms. A similar logarithmic rate with a factor of one half arises for approximately sufficient statistics in regular classical parametric families~\cite{tan}. Here the dimension may grow with the number of copies, and the parties share the record $T$ at no cost.

A finite public query set can realize four-wise independent labels. For instance, when $d=2^{3s}$ and $r=2^{2s}$, cubic polynomials over a finite field yield a set of exactly $d^3r$ distinct queries. Exact uniform sampling requires only $3\log_2 d+\log_2 r$ independent fair bits (\reftextblue{Appendix~\ref{sec:menu}}).

As an example, take $d=r^2$, $\eps=1/r$, and $N=\lceil Cr^3\rceil$ with $C$ sufficiently large. For uniform, four-wise independent labels, the leading terms of the optimal peak costs are $1/4$ of the cost of storing the symmetric subspace directly and $1/8$ of the cost of sending the full histogram index, respectively (\reftextblue{Appendix~\ref{app:direct}}).

\subsection{A joint resource lower bound for a single run}\label{sec:jointresult}

The two resource costs may attain their peaks in different runs. To describe their joint distribution, let $D_T$ be the dimension of the quantum register allocated to the current run after preprocessing, and include this dimension in the classical record $T$. We compute the quantum memory cost from the full allocated dimension, including any unused dimensions. Set $q(T)=\lceil\log_2 D_T\rceil$ and let $\ell(M)$ be the total length in bits of the reply codeword $M$. Under prescribed peak budgets, $q(T)\le q$ and $\ell(M)\le b_{\rm msg}$ hold in every run. In this section we require both costs to be finite in each run and allow them to be unbounded across runs.

Fix $0<\tau<1$. We say that a sequence of query distributions satisfies the \emph{joint resource lower bound} if, for every fixed $0<\zeta\le1$ and $0<\gamma<1$ and every sequence of protocols with $\rho\ge\zeta$,
\begin{equation*}\tag{J}\label{eq:bothpay}
 \Pr\!\left\{(v,g)\in\mathcal D,\ q(T)\ge(1-\gamma)Q_*,\
 \ell(M)\ge(1-\gamma)B_*\right\}\ge\rho(1-\tau)-o(1).
\end{equation*}
The probability is over the input state, the query, and the internal randomness of the protocol. Since $\rho\ge\zeta>0$, \reftextblue{Eq.~\eqref{eq:bothpay}} is equivalent to requiring that, conditional on $(v,g)\in\mathcal D$, both costs reach their respective thresholds simultaneously with probability at least $1-\tau-o(1)$. For uniform, four-wise independent labels and $D_*\to\infty$, this bound follows from \reftextblue{Corollary~\ref{cor:pay}}.

\begin{theorem}[Threshold on query set size for the joint resource lower bound]\label{th:threshold}
Let $k\to\infty$ and set
\[
 d=k^3,\qquad r=k^2,\qquad \eps=1/k,\qquad N=\lceil k^4\log_2 k\rceil .
\]
Given a sequence $(\Lambda_k)$ of positive integers, there exists a sequence of public query sets $(\mathcal M_k)$ with $|\mathcal M_k|\le\Lambda_k$ whose uniform distributions satisfy the joint resource lower bound in \reftextblue{Eq.~\eqref{eq:bothpay}} if and only if
\[
 \Lambda_k/k\longrightarrow\infty .
\]
Protocols may depend on the entire public query set. The query sets constructed in the proof of sufficiency also attain the largest asymptotic separation in copy complexity given by \reftextblue{Theorem~\ref{th:menus}}. For every sequence of query sets of size $O(k)$, there exists a sequence of uniform protocols for which \reftextblue{Eq.~\eqref{eq:bothpay}} fails.
\end{theorem}

In this regime, $D_*\sim k/\log_2 k$, $Q_*\sim(k^3/2)\log_2 k$, and $B_*\sim(k^2/2)\log_2 k$. The tolerance $1/k$ lies between the optimal infidelities in \reftextblue{Eq.~\eqref{eq:fixedbatch}} for the model with both resources and the restricted models. In \reftextblue{Section~\ref{sec:pay}} we also prove that the coefficient $1-\tau$ is optimal.

More generally, let $h=d/r\to\infty$. Under the conditions on the number of copies, dimension, and accuracy in \reftextblue{Proposition~\ref{prop:broader}} of \reftextblue{Appendix~\ref{app:extension}}, there exists a sequence of query sets of size at most $\Lambda$ for which \reftextblue{Eq.~\eqref{eq:bothpay}} holds for all admissible protocol sequences if and only if $\Lambda/h\to\infty$. Thus the ratio of the dimension to the number of groups determines the threshold in this regime.

\reftextblue{Table~\ref{tab:laws}} in \reftextblue{Appendix~\ref{app:comparison}} summarizes the guarantees for different query distributions.

\section{Technical overview}\label{sec:overview}

Occupation vectors determine the group counts and serve as Fourier frequencies of the pure-state amplitudes in the phase variables. For the upper bounds, we tune the measurement width to preserve coherence between neighboring frequencies. For the lower bounds, an independent virtual query converts count constraints into bounds on Fourier mass over a region of high fidelity.

\subsection{Occupation-number representation and finite-resolution measurements}\label{sec:overview-upper}

Write the unknown pure state as $|v\rangle=\sum_{i=1}^d\sqrt{p_i}\,e^{\mathrm i\theta_i}|i\rangle$. For a computational basis string of length $N$, let $x_i$ count the occurrences of symbol $i$ and call $x=(x_1,\ldots,x_d)$ the \emph{occupation vector}. The occupation state $|x\rangle$ is the normalized equal superposition of the computational basis states with this occupation vector. Decomposing the tensor product state by occupation vector gives
\[
 |v\rangle^{\otimes N}
 =\sum_{\substack{x\in\mathbb Z_{\ge0}^{d}\\\sum_i x_i=N}}
 \left(\frac{N!}{\prod_i x_i!}\prod_i p_i^{x_i}\right)^{1/2}
 e^{\mathrm i\langle x,\theta\rangle}|x\rangle .
\]

The group counts for occupation vector $x$ are $Gx$. Two terms in the expansion whose occupation vectors differ by $e_i-e_j$ have relative phase factor $e^{\mathrm i(\theta_i-\theta_j)}$. Reading out $x$ exactly eliminates these cross terms.

\paragraph{Measurement resolution and estimation error.}
The basic operation of a finite-resolution measurement is $|x\rangle|0\rangle\mapsto |x\rangle|\phi_{Gx}\rangle$, where the pointer state is centered at $Gx$. A narrower pointer resolves the counts more finely and reduces the overlap between neighboring pointer states. For our estimator, it suffices to control the first moments of the relative phases without bounding the disturbance to the entire quantum state~\cite{ar}. Consider groups of equal probability. After Poissonization, their counts are independent with means of order $N/r$. For a symmetric pointer of half-width $\sigma$, the first-order perturbations cancel, and the sum of the squared Hellinger distances over the groups is
\[
 r\cdot O\!\left(\frac{\sigma^4}{(N/r)^2}\right)
 =O\!\left(\frac{r^3\sigma^4}{N^2}\right).
\]
Choosing $\sigma\asymp\sqrt N/r^{3/4}$ keeps the distributional error within a fixed tolerance. Moving one count affects at most two groups, so a one-step shift of the sine window incurs an overlap loss of $O(1/\sigma^2)=O_\tau(r^{3/2}/N)$. Adding the $O(d/N)$ term for pure-state estimation gives the error scale for the model with both resources. For general inputs, the protocol uses pilot counts to select the widths and buffer counts to smooth the perturbation (\reftextblue{Appendix~\ref{app:estimates}}).

\paragraph{Delayed disclosure and measurements for multiple queries.}
A protocol with both resources need only read out the counts for the actual query. If we measure $m$ candidate groupings simultaneously before disclosure, the marginal count distribution for each query still depends only on its own pointers, whereas all $m$ sets of pointers affect the phase overlap. Thus $O_\tau((d+mr^{3/2})/\eps)$ copies suffice. Taking the smaller of this bound and the copy-splitting bound gives the upper bound for the restricted models in \reftextblue{Theorem~\ref{th:menus}}. When $mr\le d$ and $m$ is a power of $2$, the Walsh construction yields a lower bound for the restricted models that matches the upper bound achieved by simultaneous measurement.

\subsection{The count test and an independent virtual query}\label{sec:overview-virtual}

\paragraph{From distributional error to count constraints.}
Averaging over phases relates the marginal distribution of the histogram to the occupation numbers. For a Haar-random input, integrating over the phases at fixed $p$ gives
\[
 \E_\theta\!\left[
 (|v\rangle\langle v|)^{\otimes N}
 \right]
 =
 \sum_x P_{N,p}(x)|x\rangle\langle x|,
\]
where $P_{N,p}$ is the probability mass function of the multinomial distribution with parameters $(N,p)$. We can therefore reproduce the phase-averaged measurement statistics in a \emph{diagonal experiment}. First draw a random occupation vector $C\sim\Mult(N,p)$ and then supply the protocol with the occupation state $|C\rangle$. Conditional on $C$ and the query, the distribution of the protocol outputs is independent of $p$.

Let $P=Gp$ and $L=N+d$. Given $C,G$, the Dirichlet posterior of $P$ has mean $\mu=G(C+\mathbf1)/L$. Write $a_H=(H+G\mathbf1)/L$ for the estimate associated with the output $H$. Conditional independence gives
\[
 \E[\|P-a_H\|^2\mid C,G,H]
 =\E[\|P-\mu\|^2\mid C,G]+\frac{\|GC-H\|^2}{L^2}.
\]
Thus the squared discrepancy between the output and the group counts is exactly $L^2$ times the increase in the conditional mean of the test statistic. Set $b=AL/\sqrt r$ and let $V$ denote the event $\|P-a_H\|^2\le 1/(L+1)+b/(2L^2)$. Under the condition $\E_G\|G\mathbf1\|^2=O(d^2/r)$, the second and fourth moments of the Dirichlet distribution give the bounds of \reftextblue{Lemma~\ref{lem:test}},
\[
 \Pr_{\rm tar}(V^c)=O(A^{-2}),\qquad
 \Pr_{\rm diag}(V,\|GC-H\|^2>b)=O(A^{-1}).
\]
Both probabilities average over the input and the query, under the target distribution and in the diagonal experiment, respectively.

Let $U=\{|\langle u,v\rangle|^2\ge1-K\eps\}$. We call $U\cap V$ the event of \emph{joint acceptance}. For qualifying pairs, Markov's inequality and the total variation constraint bound the failure probabilities of $U$ and $V$, respectively. Integrating over the input and query gives $\Pr(\mathcal D,U,V)\ge\rho(1-\tau-1/K)-O(A^{-2})$.

\paragraph{An independent virtual query.}
In the absence of a classical reply, the receiver generates the histogram using only the shared record $T$ and the actual query $g$. In the absence of quantum memory, we can include all classical information retained by the laboratory in $T$. Averaging over the conditional distribution of the reply given $(T,g)$ again yields a histogram decoding kernel depending only on $(T,g)$. This reduction preserves the marginal distribution of the histogram and allows arbitrary correlations between the estimate and the reply in the original joint measurement.

In both models, preprocessing produces the record before disclosure, so in the diagonal experiment $(C,T)$ is independent of the actual query $g$. Fix the record $T=t$ and independently draw a virtual query $g'$ with the same distribution as the actual query. Write $G'$ for its grouping matrix and generate $H'$ from the decoding kernel for $(t,g')$. For fixed $0<\eta<1$, define the set of candidate occupation vectors
\[
 S_t=
 \left\{
 x:\Pr_{g',H'}\!\left(
 \|G'x-H'\|^2\le b\mid T=t
 \right)\ge\eta
 \right\}.
\]
Each occupation vector outside $S_t$ has an average hit probability less than $\eta$. The record and decoding kernel determine $S_t$ independently of the actual query. Thus, even for an estimator that depends on the actual query, we can fix the estimate and use an independent $g'$ to analyze the candidate frequencies.

\paragraph{Decomposing amplitudes inside and outside the list.}
Split the joint measurement amplitude according to whether the occupation vector belongs to $S_T$. Let $R_W(S)$ denote the integral over the event $W$ of the squared modulus of the amplitude associated with the list $S$. The integral ranges over the original input, the query, and the refined measurement outcome. The triangle inequality in $L^2$ and the count test give
\[
 \sqrt{\Pr(U,V)}\le\sqrt{R_U(S_T)}+\sqrt{R_V(S_T^c)},\qquad
 R_V(S_T^c)\le\eta+O(A^{-1}).
\]
For a fixed input probability vector, query, and refined outcome, both $V$ and the list are independent of the input phases. Integrating the squared modulus of the amplitude outside the list over the phases gives a probability in the diagonal experiment. There, the average hit probability outside the list is at most $\eta$, and the probability of passing the test without a hit is $O(A^{-1})$.

\subsection{Walsh queries and bounds on Fourier mass}\label{sec:overview-walsh}

\paragraph{A shared Walsh row and the probability of detecting a difference vector.}
Take $B=\lfloor r/2\rfloor$ blocks, each with its own pair of labels. Set $s=\lfloor\log_2\min\{\Lambda,d/r\}\rfloor$ and $m=2^s$. In each block choose $P_0=m\ell$ disjoint pairs of coordinates indexed by $(z,j)\in\mathbb F_2^s\times[\ell]$, where $\ell=\lfloor d/(2Bm)\rfloor$. All blocks share a row index $y\in\mathbb F_2^s$. The sign $\chi_y(z)=(-1)^{y\cdot z}$ determines whether to interchange the positive and negative labels of each pair. The grouping of the remaining coordinates is fixed.

Fix $y_0\in\mathbb F_2^s$. In one block choose one pair of coordinates for each $z$ and assign the differences $(\chi_{y_0}(z),-\chi_{y_0}(z))$ to that pair. Set all other differences to zero. For query $y$, the differences in the positive group of this block sum to
\[
 \sum_{z\in\mathbb F_2^s}\chi_y(z)\chi_{y_0}(z)
 =m\,\mathbf1_{\{y=y_0\}},
\]
and the sum in the negative group is the negative of this quantity. Thus the probability of detecting this nonzero difference vector is only $1/m$.

\paragraph{Fourier mass on a region of high fidelity.}
Fix the input probability vector, the actual query, and a refined outcome of the joint measurement. Write the amplitude on the list as $F(\theta)=\sum_{x\in S_t}a_xe^{\mathrm i\langle x,\theta\rangle}$. For a fixed estimate $u$, the event $U$ defines a subset of the phase torus. By $L^2$ duality, Parseval's identity, and the Cauchy--Schwarz inequality,
\[
 \|\mathbf1_UF\|_2^2
 \le
 \|F\|_2^2
 \sup_{\substack{\|\varphi\|_2=1\\
                 \operatorname{supp}(\varphi)\subseteq U}}
 \sum_{x\in S_t}|\widehat \varphi(x)|^2 .
\]
For each such $\varphi$, summing with weights $|\widehat \varphi(x)|^2$ and using the definition of $S_t$ gives
\[
 \eta\sum_{x\in S_t}|\widehat \varphi(x)|^2
 \le
 \E_{g',H'\mid t}\!
 \left[
 \sum_{\|G'x-H'\|^2\le b}
 |\widehat \varphi(x)|^2
 \right].
\]
This inequality reduces the problem of bounding Fourier mass on a protocol-dependent list of candidate occupation vectors to that of bounding the mass in a count ball determined by the virtual query. Since we fix $\varphi$ before drawing the virtual query, we can exploit orthogonality across Walsh rows for a single function of the phases.

\paragraph{Walsh orthogonality and phase contrasts within blocks.}
Set $w_i=e^{\mathrm i\theta_i}\overline{\operatorname{phase}(u_i)}$, where $\operatorname{phase}(u_i)=u_i/|u_i|$ with an arbitrary unit phase at $u_i=0$. Let $I=\{i:p_i\ge a/d\}$ for a sufficiently small constant $a>0$. Retain precisely those pairs whose two coordinates belong to $I$. Outside an exceptional set of Dirichlet measure at most $128a$, we have $|I^c|\le d/128$, and at least $15B/16$ blocks retain at least half their pairs. In the high-fidelity region $U$, there is a common phase $\beta$ such that
\[
 \sum_{i\in I}|w_i-e^{\mathrm i\beta}|^2
 \le C d\eps .
\]

For each retained block $\iota$, let $\mu_\iota^+$ and $\mu_\iota^-$ denote the means of $w_i$ over the retained coordinates in the positive and negative groups determined by the virtual Walsh row, respectively. Let $P_\iota$ be the number of retained pairs. Write $D_{\iota z}$ for the sum of the differences of the complex phase factors over all retained pairs indexed by $z$ in this block, taking each difference in the original coordinate order. Walsh orthogonality gives
\[
 \E_y|\mu_\iota^+-\mu_\iota^-|^2
 =
 \frac{1}{P_\iota^2}
 \E_y\left|\sum_z\chi_y(z)D_{\iota z}\right|^2
 =
 \frac{1}{P_\iota^2}\sum_z|D_{\iota z}|^2.
\]
Each $z$ indexes at most $\ell=P_0/m$ pairs. Applying Cauchy--Schwarz to the differences within each column and using $P_\iota\ge P_0/2$ and the phase constraint from high fidelity, we obtain
\[
 \E_y\sum_\iota|\mu_\iota^+-\mu_\iota^-|^2
 \le
 \frac{C\ell}{P_0^2}\sum_{i\in I}|w_i-e^{\mathrm i\beta}|^2
 \le \frac{CB\eps}{m}.
\]
The factor $1/m$ comes from averaging the squared phase contrasts within blocks by Walsh orthogonality. This estimate allows all blocks to use the same Walsh row.

\paragraph{From the average contrast to a copy lower bound.}
For a virtual row $y$, restrict $\varphi$ to the region where the sum of squared contrasts is at most $C_3B\eps/m$, and denote the resulting function by $\varphi_y$. Markov's inequality gives $\E_y\|\varphi-\varphi_y\|_2^2=O(1/C_3)$. Set $\overline w_\iota=(\mu_\iota^++\mu_\iota^-)/2$. The phase deviation bound above and Jensen's inequality give $\sum_\iota|\overline w_\iota-e^{\mathrm i\beta}|^2=O(B\eps)$. At each point in this region, select the first $s'=\lfloor B/2\rfloor$ blocks in a fixed order satisfying $|\overline w_\iota|\ge3/4$. Partition the region according to the selected set of blocks. Fix one part and let $P_{\rm sel}$ consist of the rows of the grouping matrix for the positive groups of the selected blocks. Rotate these groups separately, using the negative groups as phase references. If the points before and after rotation both lie in this part, then $\sum_\iota|\alpha_\iota|^2=O(B\eps/m)$, where $\alpha_\iota\in[-\pi,\pi]$.

Let $f$ be the normalized restriction of the function to this part. Its autocorrelation satisfies
\[
 \langle f,f(\cdot+P_{\rm sel}^{\top}\alpha)\rangle
 =\sum_x|\widehat f(x)|^2e^{\mathrm i\langle\alpha,P_{\rm sel}x\rangle}.
\]
The autocorrelation has modulus at most $1$ and vanishes unless the support and its translate intersect in a set of positive measure. By Fourier inversion, the mass at each projected frequency is at most the normalized volume of the region of admissible angles, bounded by $(C\sqrt{\eps/m})^{s'}$. Counting the lattice points in the projected count ball and the parts of the partition gives
\[
 \sup_H\sum_{\|G'x-H\|^2\le b}|\widehat \varphi_y(x)|^2
 \le 2^B\left[C\sqrt{\eps/m}\left(1+\sqrt{b/r}\right)\right]^{s'}.
\]
The pure-state estimation lower bound implies $N+d\sim N$. If $N\eps/(mr^{3/2})$ is sufficiently small, the bound decays exponentially in $B$, contradicting the positive lower bound on the joint acceptance probability.

\subsection{Lower bounds on peak quantum memory and peak reply length}\label{sec:overview-resources}

\paragraph{Finite codeword sets and the classical reply lower bound.}
For a fixed record and query, each reply codeword determines a histogram decoding kernel. Let $Z_{g'}$ bound the Fourier mass in the projected count ball after truncation, uniformly over its center. Summing over a finite set $\mathcal J$ of codewords bounds their total contribution by $|\mathcal J|Z_{g'}$. Pairwise independence of the labels yields a second-moment bound on the centered sums of phase factors. If $s$ groups each retain at least $d/(4r)$ coordinates, removing the common phase leaves $s-1$ relative rotation directions, which give
\[
 Z_{g'}\le (C/\sqrt{D_*})^{s-1}.
\]
For sufficiently large $D_*$, we have $r-s=O(r^2/d)$ outside a set of virtual queries of arbitrarily small fixed probability. Since $D_*=O(d/r)$, the loss of $(r-s)\log_2D_*/2$ bits is $O(r)$. This gives the reply length lower bound $B_*-O_{\tau,\zeta}(r)$.

\paragraph{Comparison with the square-root measurement and the quantum memory lower bound.}
Fix the record and truncate the posterior distribution of the occupation vector to obtain subprobability weights $\nu(x)$. Write $\rho_x$ for the conditional memory state, set $\Sigma_x=\nu(x)\rho_x$ and $\Sigma=\sum_x\Sigma_x$, and let $E_y$ denote the square-root measurement for this ensemble. For the Gaussian kernel $k_b(v,w)=\exp(-\|v-w\|^2/b)$, the weighted score of the actual histogram measurement $M_H^G$ satisfies
\[
 \left(\sum_{x,H}k_b(Gx,H)\tr(\Sigma_xM_H^G)\right)^2
 \le (\tr\Sigma)\sum_{x,y}k_b(Gx,Gy)\tr(\Sigma_xE_y).
\]
The weights on the right are fixed before disclosure. The query enters the bound only through the kernel. Four-wise independence controls the average kernel value for distant pairs of occupation vectors, and the register dimension limits the total weight of nearby pairs. Applying a concentration bound in the $d-1$ relative phase directions to a list of occupation vectors with high posterior probability then yields the memory lower bound $Q_*-O_{\tau,\zeta}(d)$.

\subsection{The joint resource lower bound and the threshold for query set size}\label{sec:overview-joint}

Let $E_q$ and $E_b$ be the events that the memory cost and reply length, respectively, fall below the thresholds in \reftextblue{Eq.~\eqref{eq:bothpay}}. For the same query distribution and joint measurement, we use posterior sets to bound $\Pr(U,V,E_q)$ and virtual queries to bound $\Pr(U,V,E_b)$. Subtracting these two upper bounds from the lower bound on $\Pr(\mathcal D,U,V)$ gives a lower bound on the probability that the pair qualifies and both costs reach their thresholds in the same run. We use the parameters of \reftextblue{Theorem~\ref{th:threshold}} below.

When $m=O(k)$, with probability $\alpha$ the protocol selects $s=\min\{m,\lfloor k/32\rfloor\}$ queries uniformly and stores their group counts coherently. The memory cost of this branch is less than $Q_*/2$. Since the hit probability $s/m$ is bounded away from zero, we can choose a fixed $\alpha$ such that
\[
 \alpha>\tau,\qquad \alpha(1-s/m)<\tau.
\]
The first inequality ensures that the probability of low memory use exceeds $\tau$. The second keeps the contribution of a miss to the total variation error strictly below $\tau$. When $\Lambda_k/k\to\infty$, we construct a single block query set for both bounds. A lower-tail bound on the norm after grouping controls the event of low memory use, and a second-moment bound for vectors centered within each block controls the event of a short reply. Both estimates hold for any protocol chosen after the query set is fixed.

\section{Protocols and upper bounds on copy complexity}\label{sec:channel}

\subsection{A baseline protocol based on copy splitting and sample amplification}\label{sec:baseline}

Reserve $m_0=\lceil d/\eps\rceil<N$ copies for a covariant measurement. The density of this positive operator-valued measure (POVM) with respect to Haar measure is $\dim(\sym^{m_0}\dd)(uu^\dagger)^{\otimes m_0}$. By the Haar moment formula, the expected fidelity is $(m_0+1)/(m_0+d)$ for every input state~\cite{opt,chir}, so the expected infidelity is at most $\eps$. The parties share the fine-grained basis counts of the remaining $n=N-m_0$ copies.

The histogram thus falls short by $\Delta=m_0$ observations. After disclosure, the receiver aggregates the counts and performs the following operation $\Delta$ times. Draw a label with probability proportional to its current count and increment that count by one. If ordered samples are required, shuffle the resulting sequence uniformly~\cite[Examples A.9 and A.16]{amp}. For $r$ labels, amplifying $n\ge1$ independent observations to $N=n+\Delta$ observations incurs a total variation error of at most
\begin{equation}\label{eq:amplify}
 \sum_{j=n}^{N-1}\sqrt{\frac{r-1}{2j(j+1)}}\le \frac{\Delta\sqrt{r-1}}{\sqrt2\,n}.
\end{equation}
By \reftextblue{Eq.~\eqref{eq:amplify}}, proved in \reftextblue{Appendix~\ref{app:repair}}, it suffices to take $n\ge m_0\sqrt r/\tau$. For any query set, copy splitting requires only $O_\tau(d\sqrt r/\eps)$ copies and uses neither quantum memory nor a reply. We use the same rule to adjust the total count in subsequent protocols with random batch sizes. If the total is zero, return a fixed histogram of size $N$. If it exceeds $N$, draw $N$ observations uniformly without replacement, which preserves the product distribution.

\subsection{Three upper bounds and measurement resolution}\label{sec:transform}

Suppose the query set contains $m$ groupings. With early disclosure or with both resources, we measure only the selected grouping, using $O_\tau((d+r^{3/2})/\eps)$ copies. Measuring all $m$ groupings simultaneously before disclosure requires neither quantum memory nor a reply and uses $O_\tau((d+mr^{3/2})/\eps)$ copies. The latter bound and the copy-splitting bound in \reftextblue{Section~\ref{sec:baseline}} have the same order when $mr\asymp d$. Taking the minimum gives
\[
 \min(d+mr^{3/2},d\sqrt r)\asymp d+\sqrt r\min(d,mr).
\]

We estimate the first moments of the relative phases directly, reducing the estimation loss to the loss of overlap between neighboring occupation-number components. In the equal-probability case of \reftextblue{Section~\ref{sec:overview-upper}}, a pointer of half-width $\sigma\asymp\sqrt N/r^{3/4}$ incurs an overlap loss of $O(r^{3/2}/N)$. For comparison, at this width the bound of Aaronson and Rothblum~\cite[Cor.~6]{ar} on the overall conditional disturbance of a product input under a Laplace count measurement is $O(\sqrt N/\sigma)=O(r^{3/4})$.

\paragraph{A finite-rank transform of occupation numbers.}
The transform must satisfy three constraints. The product of the ranks of the local matrices bounds the memory dimension, the overlap under simultaneous shifts of neighboring components controls the phase loss, and the fourth moment of the difference between the two indices controls the count perturbation. Choosing the window width $K$ and the bandwidth $M_{\rm w}$ separately allows us to reduce the rank while maintaining the overlap between neighboring components.
For $J$ copies, $|x\rangle$ is the normalized equal superposition of computational basis strings with counts $x\in\mathbb Z_{\ge0}^d$ satisfying $\sum_i x_i=J$. Before the grouping is revealed, we act on individual coordinates to preserve coherence between occupation states whose vectors differ by $e_i-e_j$.

Let $K=2k+1$. The normalized sine window $w(j)$ is proportional to $\sin(\pi(j+k+1)/(K+1))$ for integers $|j|\le k$ and zero elsewhere~\cite[\mbox{Eq.~(10)}]{memBW}. For a positive integer bandwidth $M_{\rm w}$, take the nonnegative even function $h$ of \reftextblue{Appendix~\ref{app:kernel}}. Set $A(j,l)=w(j)w(l)h(l-j)/Z$, choosing $Z>0$ so that $\|A\|_{\rm F}=1$. In that appendix we prove
\begin{align}
 \operatorname{rank}(A)&\le\min(K,4M_{\rm w}-3), \nonumber\\
 1-\sum_{j,l} A(j,l)A(j+1,l+1)&\le C/K^2,\label{eq:smooth}\\
 \E (l-j)^4&\le C(K/M_{\rm w})^4\mathbf1_{K>M_{\rm w}},
 \qquad \Pr(j,l)=A(j,l)^2.\label{eq:four}
\end{align}
By central symmetry, $j,l,l-j$ all have mean zero. The rank bound controls the memory cost, \reftextblue{Eq.~\eqref{eq:smooth}} controls the loss of phase overlap under a simultaneous shift, and \reftextblue{Eq.~\eqref{eq:four}} controls the count perturbation.

\subsection{The protocol with both resources and its quantum memory cost}\label{sec:protocol}

The protocol with both resources divides the copies into three batches. The pilot batch provides estimates of the magnitudes and sets the measurement resolution. The buffer batch supplies independent counts to smooth the pointer noise. Only the measurement of the signal batch spans the time of disclosure. Before disclosure, we apply a finite-rank transform to each coordinate and compress the resulting state for storage. After disclosure, we read out the count pointer for the selected grouping. We measure the phases once at each stage.

Assume $N\eps\ge C_\tau(d+r^{3/2})$ and set $D_0=\max(1,D_*)$. For positive constants $\ell,A_0,A_1,A_2$ depending only on $\tau$, let
\[
 a=N/\ell,\qquad c=N/3,\qquad
 s_0=\lceil A_0\sqrt{N/\eps}\rceil,\qquad b_0=N-s_0-a-c .
\]

\medskip
\noindent
\begin{minipage}{\linewidth}
\hrule
\vspace{5pt}
\noindent\textbf{Algorithm 1\quad Protocol with both resources under delayed disclosure}
\vspace{4pt}
\hrule
\vspace{5pt}
\small

\noindent\textbf{Input}\quad $N$ copies of an unknown pure state $v$ and error tolerances $\eps,\tau$.

\smallskip
\noindent\textbf{Before disclosure}

\begin{enumerate}
\setlength{\itemsep}{2pt}
\setlength{\parskip}{0pt}
\setlength{\topsep}{3pt}
\item Draw independent Poisson batch sizes with means $a,b_0,c$. If the total exceeds $N$, measure all copies in the fixed basis, share the counts, and skip the remaining steps. In this case, after disclosure the receiver aggregates the counts exactly and the laboratory returns an arbitrary pure-state estimate.
\item Measure the pilot and buffer batches to obtain basis counts $X,Z'$. Determine the window width for each coordinate from $X$ and $D_0$ and the common bandwidth from $D_0$.
\item Apply the quantum instrument in \reftextblue{Eq.~\eqref{eq:instrument}} to the signal batch to obtain a shift vector $\mathbf t$ and a phase reading $\phi$. Compress the residual quantum state isometrically into register $Q$.
\item Share the classical record $T$, including the batch sizes, the branch taken, $X,Z',\mathbf t,\phi$, and independent rounding seeds.
\end{enumerate}

\noindent\textbf{After disclosure}

\begin{enumerate}
\setcounter{enumi}{4}
\setlength{\itemsep}{2pt}
\setlength{\parskip}{0pt}
\setlength{\topsep}{3pt}
\item Decompress $Q$, measure the group count pointer $z$, and perform a Fourier measurement to obtain a phase reading $\psi$. Construct the pure-state estimate $u$ from $X,\phi,\psi$.
\item Quantize and encode $z-G\mathbf t$. Send the encoding if the index is within range. Otherwise, send only the overflow flag.
\item On overflow, the receiver returns a fixed histogram. Otherwise, the receiver reconstructs the pointer $\widehat z$, adds the buffer counts, sets negative entries to zero, adds the pilot counts, and adjusts the total to $N$.
\end{enumerate}

\noindent\textbf{Output}\quad The laboratory retains the pure-state estimate $u$, and the receiver outputs the histogram $H$.
\vspace{5pt}
\hrule
\end{minipage}
\medskip

Fix $\ell>3$. Since $N\eps\to\infty$, we have $s_0=o(N)$ and hence $b_0>0$ eventually. When the supply of copies is sufficient, discard any unused copies. Denote the signal batch size by $J$.

\paragraph{Coherent transform before disclosure.}
The pilot count $X_i$ indicates the scale of the probability of coordinate $i$, so we choose a separate window width for each coordinate. The cutoff $1/\eps$ limits the maximum width, and the resource parameter $D_0$ sets the common bandwidth.
For coordinate $i$, use the matrix $A_i$ of \reftextblue{Section~\ref{sec:transform}} with
\[
 k_i=\left\lfloor A_1\sqrt{\min(1/\eps,D_0 X_i/\sqrt r)}\right\rfloor,\qquad
 K_i=2k_i+1,\qquad M_{\rm w}=2\lceil A_1\sqrt{D_0}\rceil .
\]

The first measurement yields $\mathbf t\in\mathbb Z^d$ and $\phi\in[0,2\pi)^d$. Its Kraus operator density with respect to counting measure and normalized Haar measure is
\begin{equation}\label{eq:instrument}
 |x\rangle\longmapsto e^{-i x\cdot\phi}
 \sum_{y\in\mathbb Z^d}\prod_i A_i(x_i-t_i,y_i-t_i)|y\rangle .
\end{equation}
Here $x$ has nonnegative entries, whereas $y,\mathbf t$ may have signed entries. \reftextblue{Appendix~\ref{app:kernel}} proves completeness of the instrument in \reftextblue{Eq.~\eqref{eq:instrument}}. Include $\mathbf t,\phi$ in $T$. For fixed $\mathbf t$, the image lies in the tensor product of the translated row spaces of the matrices $A_i$. The number of qubits required for isometric compression before disclosure is therefore at most
\[
 \left\lceil\sum_i\log_2\min(K_i,4M_{\rm w}-3)\right\rceil
 \le \tfrac d2\log_2\min(1/\eps,D_0)+O_{A_1}(d)=Q_*+O_\tau(d).
\]
The condition on the number of copies implies $\log D_0=O_\tau(\log r)$.

\paragraph{Group readout after disclosure.}
Let $X'_j=(GX)_j$ and $b_j=\lfloor\sqrt{X'_j/\sqrt r}\rfloor$, and take the normalized sine window $w'_j$ on $[-b_j,b_j]$. After decompression, measure a signed pointer $z$ using a diagonal quantum instrument with amplitude $W_z(y)=\prod_j w'_j(z_j-(Gy)_j)$. Then apply the Fourier POVM on the finite support of $y$, with amplitude $e^{-iy\cdot\psi}$ relative to normalized measure on the torus. Set $\widehat p=X/\sum_i X_i$, using a fixed probability vector if the denominator is zero. Combining the magnitudes estimated from the pilot batch with the two phase readings gives
\[
 u_i=\sqrt{\widehat p_i}\,e^{i(\phi_i+\psi_i)}.
\]

\subsection{Quantization, encoding, and decoding of the classical reply}\label{sec:delivery}

Let $R_1,\ldots,R_r$ be independent random variables in the record, uniform on $[0,1)$ and independent of the batches and measurements.

Both parties can compute $G\mathbf t$ from $T,g$, so the laboratory need only quantize and encode the difference $z-G\mathbf t$. Set $L_j=2b_j+1$ and $o_j=\lfloor L_j R_j\rfloor$. The index computed by the laboratory and the value reconstructed by the decoder are, respectively,
\[
 k'_j=\left\lfloor\frac{z_j-(G\mathbf t)_j-o_j+b_j}{L_j}\right\rfloor,\qquad
 \widehat z_j=(G\mathbf t)_j+o_j+L_j k'_j .
\]
Conditional on $X,z,\mathbf t$, the rounding errors are independent across groups. Since $o_j\mapsto\widehat z_j-z_j$ maps $\{0,\ldots,L_j-1\}$ bijectively onto $\{-b_j,\ldots,b_j\}$, the rounding error for group $j$ is uniform on the integers in the latter interval.

If $\sum_j|k'_j|\le L_{\rm cap}=\lceil A_2r\sqrt{D_0}\rceil$, the laboratory sends a flag bit and a fixed-length index. Counting the signs and magnitudes separately gives a total length of at most
\[
 1+\left\lceil\log_2\left(2^r\binom{L_{\rm cap}+r}{r}\right)\right\rceil
 \le B_*+O_\tau(r),
\]
where $\log D_0=O_\tau(\log r)$. The decoder sets the negative entries of $\widehat z+GZ'$ to zero, adds $GX$, and adjusts the total to $N$ as in \reftextblue{Section~\ref{sec:baseline}}. On index overflow, the laboratory sends only the flag bit and the receiver returns a fixed histogram of size $N$. The laboratory retains the pure-state estimate $u$ in both cases.

\subsection{Error analysis for the protocol with both resources}\label{sec:upper-analysis}

\paragraph{Phase information.}
We first remove the limits on the supply of copies and the reply length while retaining the independent Poisson batch sizes. We call this the \emph{uncapped experiment}. For $h=e_i-e_j$, phase integration retains only pairs of amplitudes with $x-x'=y-y'=h$. The resulting moment factors into overlaps for the signal occupation numbers, simultaneous shifts of the two local matrices, and the group count pointer. The pointer factor equals $1$ if $g(i)=g(j)$. The phase moment bounds and the coupling to a finite supply of copies in \reftextblue{Appendix~\ref{sec:phases}} give
\begin{equation}\label{eq:upper-infidelity}
 e(v,g)\le C\left[d/c+(d+r^{3/2})/a+(1+\ell)\eps/A_1^2\right]+N/s_0^2 .
\end{equation}
The last term bounds the probability of a shortfall in copies and is at most $\eps/A_0^2$. For each $(v,g)$, the bound averages over the random batch sizes and measurement outcomes.

\paragraph{Histogram distribution.}
Integrate over the two phase readings in the uncapped experiment. Conditional on $X,x$, the pairs $(x_i-t_i,y_i-t_i)$ are independent, and pair $i$ takes the value $(j,l)$ with probability $A_i(j,l)^2$. Write $\Xi$ for the combined error from the coordinate transform, pointer readout, and rounding, so that $\widehat z=Gx+\Xi$. Conditional on $X$ and after averaging over the rounding seeds, the $\Xi_j$ are mutually independent, symmetric about zero, and independent of $x,Z'$. By \reftextblue{Appendix~\ref{app:hist}},
\begin{equation}\label{eq:pointer-fourth}
 \E[\Xi_j^4\mid X]\le C(X'_j)^2\,\mathbf1_{X'_j\ge\sqrt r}/r .
\end{equation}

The following lemma converts the fourth moment of the perturbation into a distributional error bound. Symmetry cancels the linear term in the expansion of the shifted Poisson distribution.

\begin{lemma}[Symmetric noise in Poisson counts]\label{lem:dither}
Let $Z\sim\Poi(\lambda)$ with $\lambda>0$, and let $\Xi$ be an integer-valued random variable independent of $Z$ and symmetric about zero. Define the squared Hellinger distance by
\[
 H^2(P,Q)=1-\sum_x\sqrt{P(x)Q(x)}.
\]
Then
\[
 H^2\bigl(\mathcal L(Z),\mathcal L(Z+\Xi)\bigr)
 \le C\frac{\E\Xi^4}{\lambda^2}.
\]
In particular, if $\Xi$ is uniform on the integers in $[-w,w]$, the squared distance is at most $Cw^4/\lambda^2$.
\end{lemma}

The proof appears in \reftextblue{Appendix~\ref{app:dither}}. Given $X$, the reference counts are independent with respective distributions $\Poi((b_0+c)(Gp)_j)$. Let $\eta_j(X)$ denote the conditional squared Hellinger distance for group $j$. Subadditivity of the squared Hellinger distance for product distributions and the inequality $\TV\le\sqrt{2H^2}$ bound the average total variation distance by $\sqrt{2\sum_j\E_X\eta_j(X)}$. In \reftextblue{Appendix~\ref{app:hist}} we use the second factorial moment of the pilot count to cancel the squared group probability in the denominator. Accounting for the adjustment of the total and for index overflow then gives
\[
 t(v,g)\le O\!\left(\frac a{b_0+c}\right)+\frac{2N}{s_0^2}
 +O\!\left(\frac{s_0\sqrt r}{N}\right)+\frac{C(1+A_1)}{A_2}.
\]
First choose $\ell$ sufficiently large to control the first term. Next choose $A_0,A_1$ to control the probability of a shortfall and the phase loss, and then increase $A_2$ to control overflow. Finally, take $C_\tau$ sufficiently large. Since $s_0\sqrt r/N=O_{A_0}(\sqrt{r/(N\eps)})=o(1)$, both errors meet the required tolerances uniformly.

\subsection{Simultaneous measurement of all candidate groupings before disclosure}\label{sec:all}
In the model with neither quantum memory nor a classical reply, we jointly measure the count pointers for all candidate groupings $G_1,\ldots,G_m$ before disclosure and use only the reading for the selected grouping afterward. Assume $N\ge C_\tau(d+mr^{3/2})/\eps$. We retain $\ell,s_0$, the independent Poisson batch sizes, and the fallback procedure for a shortfall in copies from \reftextblue{Section~\ref{sec:protocol}}. We omit the buffer batch, keep the pilot mean at $a=N/\ell$, and change the signal mean to $c=N-s_0-a$. For sufficiently large fixed $\ell$, we eventually have $c\ge N/2$. When the supply is sufficient, we discard any unused copies.

After measuring the pilot counts $X$, set $X_{lj}=(G_lX)_j$ and take a normalized sine window $w_{lj}$ of half-width $b_{lj}=\lfloor\sqrt{X_{lj}/\sqrt r}\rfloor$. All pointers are diagonal in the occupation-number basis, so for a signal batch of size $J$ we can apply the joint measurement
\[
 D_z|x\rangle=\prod_{l,j}w_{lj}\big(z_{lj}-(G_lx)_j\big)|x\rangle .
\]
Normalization of the windows gives $\sum_zD_z^\dagger D_z=I$. Without reading out $x$, we apply the Fourier POVM with amplitude $e^{-ix\cdot\phi}$. On each axis, $J+2$ equally spaced nodes suffice for frequencies of absolute value at most $J+1$, including the case $J=0$. A finite classical index records $X,z$ and $u_i=\sqrt{\widehat p_i}\,e^{i\phi_i}$, with the same convention for $\widehat p$ as above. Once $g_l$ is revealed, set the negative entries of $(z_{lj})_j$ to zero, add $G_lX$, and adjust the total to $N$.

Coupling to the uncapped experiment as in \reftextblue{Section~\ref{sec:upper-analysis}}, we obtain from \reftextblue{Appendix~\ref{app:simul}}, for each $g_l$,
\begin{align*}
 e(v,g_l)&\le 2d/c+8d/a+\pi^2 mr^{3/2}/a+N/s_0^2,\\
 t(v,g_l)&\le C'a/c+2N/s_0^2+O(s_0\sqrt r/N).
\end{align*}
For fixed $x$, the squared modulus of each unselected pointer amplitude sums to $1$ over its readings. The selected pointer thus has the same marginal distribution as when measured alone. The pointers for all $m$ groupings affect the phase overlap, so only the first bound contains a factor of $m$.

First choose $\ell$ sufficiently large and then increase $A_0,C_\tau$. Since $N\eps\ge C_\tau r^{3/2}$, the error from adjusting the sample size tends to zero. Under early disclosure, we can immediately perform the two measurement stages of the protocol with both resources. For the restricted models, we take the smaller of the simultaneous measurement and copy-splitting bounds as in \reftextblue{Section~\ref{sec:transform}}. Maximizing over $m\le\Lambda$ completes the upper bounds in \reftextblue{Theorem~\ref{th:menus}}.

\paragraph{Numerical checks.}
\reftextblue{Supplementary Section~\SIref{app:num}{S1}} presents finite-dimensional examples of low-rank compression and two-stage measurement. In a three-dimensional example with fixed pilot counts, signal batch size, and shift vector, the $17$ physical columns span an image of dimension only nine. The conditional readout distributions with and without compression agree to numerical precision. \reftextblue{Supplementary Section~\SIref{app:numsmall}{S1.3}} computes the fidelity conditional on the batch sizes and the pilot and buffer counts. \reftextblue{Supplementary Section~\SIref{app:simcheck}{S2}} compares the pointer marginals for joint measurement of several queries and measurement of a single query.

\section{Lower bounds for joint measurements and the role of virtual queries}\label{sec:framework}

We decompose the joint measurement amplitude using a list of occupation vectors. The probability of a count hit controls the contribution from outside the list, and the number of phase frequencies controls the contribution from inside. We first establish a copy lower bound common to both disclosure times. We then use independence of the query and the preprocessing record to derive a virtual query bound for delayed disclosure.

Fix $0<\tau<1$ and $0<\zeta\le1$, and let $d\ge r\to\infty$ and $\eps\to0$. The pure-state estimation lower bound holds for any query distribution. For the count test and the common lower bound, we require only that the group sizes $k_j=|g^{-1}(j)|$ satisfy
$\E_G\sum_j k_j^2\le C_0'd^2/r$. This condition holds when the largest group has size $O(d/r)$. For uniform, pairwise independent labels, counting the expected number of colliding pairs gives $C_0'=2$. The constant $C$ may depend on $C_0'$ and may vary from line to line.

\subsection{Joint measurements and the count test}\label{sec:testprep}

Write $\mathcal H_N=\sym^N(\mathbb C^d)$ and $D_N=\dim\mathcal H_N=\binom{N+d-1}{d-1}$. Fix sufficiently large $A,K$ and set
\[
 L=N+d,\qquad b=AL/\sqrt r,\qquad \delta=K\eps,\qquad
 U=\{|\langle u,v\rangle|^2\ge1-\delta\}.
\]
Write $v_i=\sqrt{p_i}e^{i\theta_i}$. For a Haar-random input, $p$ has the uniform Dirichlet distribution, and $\theta$ is independent of $p$ and uniform on the torus. In the symmetric occupation-number basis, the amplitude of $x\in\mathbb Z_{\ge0}^d$ with $\sum_i x_i=N$ is $\sqrt{P_{N,p}(x)}e^{ix\cdot\theta}$, where $P_{N,p}$ is the multinomial probability mass function.

For each $G$, incorporate the decoder's randomness into the joint POVM. Take the trace measure as the reference measure and refine the measurement using the outer products of the columns of the positive square root of the operator density. The resulting effects are $zz^\dagger\,d\omega$, with $\int zz^\dagger\,d\omega=I$. The refined outcome determines $T,M,H,u$ and, together with $G$, determines $z$.

Averaging over the phases eliminates cross terms between distinct occupation vectors and yields the following \emph{diagonal experiment}. Draw $C$ from $P_{N,p}$ and supply $|C\rangle$ to the protocol. Conditional on $C,G$, the outputs are independent of $p$.

Write $\mathcal X_N=\{x\in\mathbb Z_{\ge0}^d:\sum_i x_i=N\}$. The subscripts $\rm tar$ and $\rm diag$ refer to the target distribution and the diagonal experiment, respectively.

\begin{lemma}[Count test]\label{lem:test}
Set $P=Gp$ and $a_H=(H+G\mathbf1)/L$, and define the event
\[
 V=
 \left\{
 \|P-a_H\|^2
 \le\frac1{L+1}+\frac{b}{2L^2}
 \right\}.
\]
If $H$ has the target distribution $\Mult(N,P)$, then
\[
 \Pr_{\rm tar}(V^c)=O(A^{-2}).
\]
For every protocol, the diagonal experiment satisfies
\[
 \Pr_{\rm diag}\bigl(V,\|GC-H\|^2>b\bigr)
 =O(A^{-1}).
\]
Both probabilities average over the input, the query, and the randomness of the corresponding experiment.
\end{lemma}

Given $p,G$, the test $V$ depends only on the output $H$, so we can compute its acceptance probability in the phase-averaged diagonal experiment. The event $U$ depends on the true phases, and we analyze it under the actual joint measurement. In the diagonal experiment, given $C,G,H$, the posterior mean of $P$ is $G(C+\mathbf1)/L$. The conditional mean of $\|P-a_H\|^2$ exceeds its value at $H=GC$ by $\|H-GC\|^2/L^2$. We give the full proof in \reftextblue{Appendix~\ref{app:test}}.

\subsection{Decomposition by a list of occupation vectors}\label{sec:listsplit}
We use lists of occupation vectors to bound the contribution of low-cost runs to the joint acceptance probability $\Pr(U,V)$.

Fix $(v,g)\in\mathcal D$. By Markov's inequality, $\Pr(U^c\mid v,g)\le1/K$. The event $V$ now depends only on $H$, so the actual failure probability differs from the target failure probability by at most $\tau$. Applying the union bound, extending the integral of the target failure probability to the full population, and using \reftextblue{Lemma~\ref{lem:test}} gives
\begin{equation}\label{eq:good}
 \Pr(\mathcal D,U,V)\ge \rho(1-\tau-1/K)-O(A^{-2}).
\end{equation}
For a low-cost event $E$, we use $\Pr(\mathcal D,U,V,E)\le\Pr(U,V,E)$ to bound its contribution to joint acceptance on qualifying pairs. Both probabilities are taken under the original Haar measure.

\paragraph{Decomposing amplitudes inside and outside the list.}
Let $E$ be an event determined by the query $G$ and the refined measurement outcome, and let $S\subseteq\mathcal X_N$ be a list of occupation vectors also determined by $G$ and the refined outcome. The choice of event and list may vary across the lower bounds. For example, $E$ denotes the event of low memory use or of a short reply in the analysis of quantum memory or classical reply length, respectively.

For the list $S$, define the restricted amplitude
\[
 F_S(p,\theta,\omega;G)
 =
 \sum_{x\in S}
 \overline z_x\sqrt{P_{N,p}(x)}
 e^{\mathrm i x\cdot\theta}.
\]
The full amplitude satisfies $F_{\mathcal X_N}=F_S+F_{S^c}$, with the complement taken in $\mathcal X_N$. For any event $W$, which may depend on $p,\theta$, write
\[
 R_W(S\mid G)
 =
 \int\mathbf1_W
 |F_S(p,\theta,\omega;G)|^2
 \,d\omega\,d\theta\,d\mu_{\rm Dir}(p),
 \qquad
 R_W(S)=\E_G R_W(S\mid G),
\]
where $\mu_{\rm Dir}$ is the uniform Dirichlet distribution. When $S=\mathcal X_N$, we have $R_W(S)=\Pr(W)$. For a general outcome-dependent list, $R_W(S)$ is the integral of the squared modulus of the restricted amplitude.

Retaining the high-fidelity condition for the amplitude inside the list and the count test condition for the amplitude outside gives
\begin{align}
 \sqrt{\Pr(U,V,E)}&\le \sqrt{R_{U\cap E}(S)}+\sqrt{R_{V\cap E}(S^c)},\label{eq:split}\\
 R_{V\cap E}(S^c)&\le
 \Pr_{\rm diag}(E,C\notin S,\|GC-H\|^2\le b)+O(1/A).\label{eq:diag}
\end{align}
To obtain \reftextblue{Eq.~\eqref{eq:split}}, apply Minkowski's inequality on $U\cap V\cap E$ and drop the conditions $V$ and $U$ from the first and second integrals, respectively.

For fixed input probabilities, query, and refined outcome, the indicators of $V,E$ are constant in the input phases. Phase orthogonality gives $R_{V\cap E}(S^c)=\Pr_{\rm diag}(V,E,C\notin S)$. Bounding the contribution from $\|GC-H\|^2>b$ by \reftextblue{Lemma~\ref{lem:test}} yields \reftextblue{Eq.~\eqref{eq:diag}}. Hence
\begin{equation}\label{eq:list-master}
 \begin{aligned}
 \Pr(\mathcal D,U,V,E)
 &\le\Pr(U,V,E)\\
 &\le2R_{U\cap E}(S)\\
 &\quad+2\Pr_{\rm diag}
 \bigl(E,C\notin S,\|GC-H\|^2\le b\bigr)
 +O(A^{-1}).
 \end{aligned}
\end{equation}

\subsection{Blockwise phase bounds at fixed total occupation}\label{sec:phasevol}

\begin{lemma}[Block frequency counts and phase concentration]\label{lem:phase}
For each fixed $G$, choose disjoint nonempty coordinate blocks $I_1,\ldots,I_m$ depending only on $G$. Suppose their sizes satisfy
\[
 k_j=|I_j|\ge c\frac dm,
 \qquad j\in[m],
\]
for a fixed constant $c>0$. The blocks may cover only a subset of the coordinates. For $x\in\mathcal X_N$, define the block occupation vector and its total by
\[
 n_j(x)=\sum_{i\in I_j}x_i,\qquad
 n(x)=(n_1(x),\ldots,n_m(x)),\qquad
 \sigma(x)=\sum_{j=1}^m n_j(x).
\]
If, for each refined outcome in $E$ and each fixed total occupation $s$,
\[
 \left|
 \{n(x):x\in S,\ \sigma(x)=s\}
 \right|\le H_0,
\]
then
\[
 R_{U\cap E}(S\mid G)
 \le H_0 C_c^m\delta^{(m-1)/2}.
\]
\end{lemma}

Introduce independent rotation angles $\alpha_j$ for the selected blocks. Write $v_{I_j},u_{I_j}$ for the corresponding restrictions of the two vectors. High fidelity after rotation implies
\[
 \inf_\beta\sum_{j=1}^m
 \|e^{\mathrm i\alpha_j}v_{I_j}-e^{\mathrm i\beta}u_{I_j}\|^2
 \le 2\delta .
\]
This necessary condition is invariant under a common shift of all $\alpha_j$, even when the selected blocks cover only some coordinates. Integrating over the common rotation angle eliminates the cross terms between different values of $\sigma(x)$. At fixed $\sigma(x)$, Cauchy--Schwarz gives the factor $H_0$, and a volume bound for the remaining $m-1$ relative phases gives the factor $\delta^{(m-1)/2}$. We integrate over the block probability masses in \reftextblue{Appendix~\ref{app:phase}}.

\subsection{A copy lower bound common to early and delayed disclosure}\label{sec:copies}
Suppose the coverage satisfies $\rho\ge\zeta$. Even when the joint POVM may depend on a query $G$ revealed in advance, pure-state estimation requires $\Omega(d/\eps)$ copies. Applying \reftextblue{Lemma~\ref{lem:phase}} with selected groups as blocks yields the additional $\Omega(r^{3/2}/\eps)$ term for the joint task.

\paragraph{Estimation.}
Fix the estimate and rotate coordinates so that $u=e_1$. By Dirichlet integration, the operator
\[
 \dim(\sym^N\dd)\int\mathbf1_U (vv^\dagger)^{\otimes N}\,dv
\]
is diagonal in the new occupation-number basis. Its eigenvalues are the upper-tail probabilities of $\mathrm{Beta}(x_1+1,L-x_1-1)$ at $1-\delta$. They increase with $x_1$ by likelihood ratio ordering. The largest possible occupation of the first coordinate corresponds to $X\sim\mathrm{Beta}(N+1,d-1)$. For $d>2$, Markov's inequality bounds the largest eigenvalue by $\delta\,\E[(1-X)^{-1}]=\delta(L-1)/(d-2)$. Integrating over the measurement outcomes and using completeness of the POVM gives the same bound on $\Pr(U)$. By $\rho\ge\zeta$ and Markov's inequality, $\Pr(U)\ge\zeta(1-1/K)$. Thus $N=\Omega_{\tau,\zeta}(d/\eps)$ and $L\sim N$.

\paragraph{Joint estimation and sampling.}
Let $E=\{\sum_j k_j^2\le C_0d^2/r\}$. Markov's inequality gives $\Pr(E^c)\le C_0'/C_0$. Take the groups of size at least $d/(2r)$ as blocks. They cover at least $d/2$ coordinates. Let $m$ be the number of blocks. On $E$, Cauchy--Schwarz gives $d^2/4\le m\sum_j k_j^2\le m C_0d^2/r$, so $m\ge r/(4C_0)$ and each block contains at least $d/(8C_0m)$ coordinates. In \reftextblue{Eq.~\eqref{eq:split}} take
\[
 S=\left\{x:\sum_{j\ {\rm selected}}((Gx)_j-H_j)^2\le b\right\}.
\]
Since $\|GC-H\|^2\le b$ implies $C\in S$, the diagonal probability in \reftextblue{Eq.~\eqref{eq:diag}} is zero.

Once we fix the total occupation of the selected blocks, the counts of all but the last group determine the last count. The unit cubes centered at the lattice points representing the other $m-1$ counts lie in a ball of radius $\sqrt b+\sqrt m$. Thus there are at most $[C(1+\sqrt{b/m})]^{m-1}$ lattice points. By \reftextblue{Lemma~\ref{lem:phase}}, for each such $G$ the coherent contribution is at most
\[
 C_{C_0}^m[\sqrt{K\eps}(1+\sqrt{b/m})]^{m-1}.
\]

Choose $K,C_0,A$ sufficiently large in that order so that the lower bound in \reftextblue{Eq.~\eqref{eq:good}}, less $C_0'/C_0$, exceeds the error in \reftextblue{Eq.~\eqref{eq:diag}} by a fixed positive amount. Since $\eps b/m=O_{A,C_0}(N\eps/r^{3/2})$, the preceding bound decays exponentially in $m$ for sufficiently small $N\eps/r^{3/2}$, contradicting \reftextblue{Eq.~\eqref{eq:split}}. Combining this with the pure-state estimation lower bound gives $N=\Omega((d+r^{3/2})/\eps)$.

\subsection{Delayed disclosure and an independent virtual query}\label{sec:virtual}
Under delayed disclosure, preprocessing produces $T$ before the query is drawn, so $(C,T)$ is independent of the query in the diagonal experiment. After fixing the record, we use an independent virtual query $g'$ to select occupation vectors from which the protocol can generate accurate counts.

Fix a finite codeword set $\mathcal J$ and let $E=\{M\in\mathcal J\}$. In the diagonal experiment, write $Q_{t,g,j}(x)=\Pr(M=j\mid T=t,C=x,g)$, allowing the reply to arise from a quantum measurement. Given $t,g,j$, the decoding kernel $K_{t,g,j}$ is independent of $x$. On branches of probability zero, choose any admissible distribution. For feasible $x$ and fixed $0<\eta<1$, let
\[
 f_{t,g}(x)=\sum_{j\in\mathcal J}Q_{t,g,j}(x)
 K_{t,g,j}\{H:\|Gx-H\|^2\le b\},\qquad
 S_t^{\rm msg}=\{x:\E_{g'} f_{t,g'}(x)\ge\eta\},
\]
where $g'$ has the same distribution as $g$ and is independent of the entire experiment. Its grouping matrix is $G'$. Extend $f$ by zero to $\mathbb Z^d$, so that $0\le f\le1$. The list $S_t^{\rm msg}$ depends only on the record and the protocol. The average hit probability outside the list is less than $\eta$. Since $(C,T)$ is independent of $g$, setting $S=S_T^{\rm msg}$ bounds the diagonal probability in \reftextblue{Eq.~\eqref{eq:diag}} by $\eta$.

Without a classical reply, $(t,g)$ determines the histogram decoding kernel. Without quantum memory, we include all retained classical information in $t$ and average the original decoding kernel over the conditional distribution of the reply given $(t,g)$. Both models thus reduce to a single decoding kernel in the diagonal experiment, and we may take $\Pr(E)=1$ and $|\mathcal J|=1$. The joint POVM, including the actual estimate and reply, still determines the amplitudes in \reftextblue{Eq.~\eqref{eq:split}}.

For fixed $p,u$, let $U_{p,u}$ denote the section of $U$ on the phase torus. Write $\widehat \varphi(x)=\int \varphi(\theta)e^{-ix\cdot\theta}\,d\theta$, with Fourier frequencies ranging over $\mathbb Z^d$.

\begin{lemma}[Independent virtual query]\label{lem:virtual}
Take the finite codeword set $\mathcal J$, event $E$, and list of occupation vectors $S_t^{\rm msg}$ defined above. Fix $0<\eta<1$, $\lambda>0$, and $\kappa,\delta_0\ge0$. We may exclude a set of input probability vectors of measure at most $\delta_0$ under the original Dirichlet distribution.

For each remaining $p$, first fix the actual query and an arbitrary refined measurement outcome, including the record $t$ and estimate $u$. Next fix any function $\varphi$ of unit $L^2$ norm supported on $U_{p,u}$. Finally, draw the virtual query $g'$ independently. Suppose the following conditions hold for all these choices.
\begin{enumerate}
\item We may discard virtual queries of total probability at most $\kappa$. For each retained $g'$, let $\varphi_{g'}$ be the restriction of $\varphi$ to a measurable set of phases that may depend on $g'$. For discarded queries, set $\varphi_{g'}=\varphi$.
\item The mean squared truncation error satisfies
 \[
  \E_{g'}\|\varphi-\varphi_{g'}\|_2^2\le\lambda^2.
 \]
\item For every retained virtual query, the Fourier mass in a projected count ball satisfies
 \begin{equation}\label{eq:center}
  \sup_H
  \sum_{\|G'x-H\|^2\le b}
  |\widehat \varphi_{g'}(x)|^2
  \le Z_{g'}.
 \end{equation}
\end{enumerate}
If $Z_{g'}\le Z_*$ holds uniformly over all the above choices and all retained virtual queries, then in the actual experiment
\[
 \Pr(U,V,E)
 \le
 2\eta+2\delta_0
 +\frac{2}{\eta}
 \bigl(|\mathcal J|Z_*+2\lambda+\kappa\bigr)
 +O(A^{-1}).
\]
In particular, suppose there is a fixed $0<\xi<1$ such that $2\lambda+\kappa<\eta\xi$ and that $|\mathcal J|Z_{g'}=o(1)$ holds uniformly over all these choices and all retained queries. Then, in sufficiently large dimensions,
\begin{equation}\label{eq:short}
 \Pr(U,V,E)
 \le2(\xi+\delta_0)+2\eta+O(A^{-1}).
\end{equation}
\end{lemma}

\begin{proof}
The function $\varphi$ may depend on the actual query and is fixed before we draw $g'$. By the definition of the list,
\[
 \eta\sum_{x\in S_t^{\rm msg}}|\widehat \varphi(x)|^2
 \le \E_{g'}\sum_x f_{t,g'}(x)|\widehat \varphi(x)|^2 .
\]
For each retained $g'$, first replace the function by $\varphi_{g'}$, bound the reply probability $Q_{t,g',j}(x)$ by $1$, and integrate against each decoding kernel. By \reftextblue{Eq.~\eqref{eq:center}}, the weighted sum is at most $|\mathcal J|Z_{g'}$. To bound the error in returning to the original function $\varphi$, use $0\le f_{t,g'}\le1$. Parseval's identity and Cauchy--Schwarz give
\[
 \big\||\widehat \varphi|^2-|\widehat \varphi_{g'}|^2\big\|_1\le2\|\varphi-\varphi_{g'}\|_2 .
\]

The discarded queries contribute at most $\kappa$. Averaging over the virtual query and applying Cauchy--Schwarz gives
\begin{equation}\label{eq:dual}
 \sum_{x\in S_t^{\rm msg}}|\widehat \varphi(x)|^2
 \le \chi:=\frac{|\mathcal J|Z_*+2\lambda+\kappa}{\eta}.
\end{equation}
Let $F=F_{S_t^{\rm msg}}$. If $\mathbf1_UF\ne0$, take $\varphi=\mathbf1_UF/\|\mathbf1_UF\|_2$. Expanding $\langle \varphi,F\rangle$ in the Fourier basis and applying \reftextblue{Eq.~\eqref{eq:dual}} gives
\[
 \|\mathbf1_UF\|_2^2\le \chi\sum_x|z_x|^2P_{N,p}(x).
\]
For exceptional $p$, Parseval's identity allows us to replace $\chi$ by $1$. By completeness, the sum on the right integrates to $1$ with respect to $d\omega$. Hence $R_{U\cap E}(S_T^{\rm msg})\le\chi+\delta_0$. Substitution into \reftextblue{Eq.~\eqref{eq:list-master}} gives the first bound. Finally, take $Z_*$ to be a uniform upper bound over the retained queries and admissible choices. Under the uniform convergence assumption, $\chi<\xi$ eventually holds, yielding \reftextblue{Eq.~\eqref{eq:short}}.
\end{proof}

\subsection{Geometric bounds on projected Fourier mass}\label{sec:fouriergeometry}

\paragraph{Phase control from fidelity.}
Let $I=\{i:p_i\ge a/d\}$ for a small constant $a>0$. The beta marginals give $\E|I^c|\le ad$, so for $0<\nu<1$ we have $\Pr(|I^c|>\nu d)\le\delta_0=a/\nu$. Write $w_i=e^{i\theta_i}\overline{\operatorname{phase}(u_i)}$, choosing an arbitrary unit phase at zero. On $U$ choose $\beta$ so that $\|v-e^{i\beta}u\|^2\le 2K\eps$. Radial projection gives
$\sqrt{p_i}|w_i-e^{i\beta}|\le2\bigl|\sqrt{p_i}w_i-e^{i\beta}|u_i|\bigr|$. This also holds when $u_i=0$. Squaring and summing yields
\begin{equation}\label{eq:phaseenergy}
 \sum_{i\in I}|w_i-e^{i\beta}|^2\le 8Kd\eps/a .
\end{equation}
In \reftextblue{Sections~\ref{sec:walshbound}} and \reftextblue{\ref{sec:pair}} we take $\nu=1/128$, so $\delta_0=128a$. In \reftextblue{Appendix~\ref{app:shortreply}} we choose a smaller $\nu$ according to the allowed relative error.

\paragraph{Phase shifts and projected frequencies.}
Fix a virtual query $G'$ and form a matrix $P_{\rm sel}$ from $s'$ distinct rows. For any $\varphi\in L^2(\mathbb T^d)$ with $\|\varphi\|_2\le1$, define the autocorrelation under phase shifts by
\[
 \Gamma_\varphi(\alpha)
 =
 \left\langle
 \varphi,\varphi(\cdot+P_{\rm sel}^\top\alpha)
 \right\rangle,
 \qquad
 \alpha\in\mathbb T^{s'}.
\]
Fourier expansion and Parseval's identity give
\[
 \Gamma_\varphi(\alpha)
 =
 \sum_{x\in\mathbb Z^d}
 |\widehat \varphi(x)|^2
 e^{\mathrm i\alpha\cdot P_{\rm sel}x}.
\]
The series converges absolutely since $\sum_x|\widehat \varphi(x)|^2=\|\varphi\|_2^2\le1$.

Let $\mathcal A$ be a measurable set supporting $\varphi$. By Cauchy--Schwarz, $|\Gamma_\varphi(\alpha)|\le1$. If $\mathcal A$ intersects its translate $\mathcal A-P_{\rm sel}^\top\alpha$ in a set of measure zero, then $\Gamma_\varphi(\alpha)=0$. Define
\[
 \mathcal B_\varphi=
 \left\{
 \alpha\in\mathbb T^{s'}:
 \operatorname{vol}
 \bigl(
 \mathcal A\cap
 (\mathcal A-P_{\rm sel}^\top\alpha)
 \bigr)>0
 \right\},
\]
where volume on each torus is taken with respect to normalized Haar measure.

For any projected frequency $y\in\mathbb Z^{s'}$, Fourier inversion gives
\begin{align*}
 \sum_{P_{\rm sel}x=y}|\widehat \varphi(x)|^2
 &=
 \int_{\mathbb T^{s'}}
 \Gamma_\varphi(\alpha)
 e^{-\mathrm i\alpha\cdot y}\,d\alpha\\
 &\le
 \int_{\mathbb T^{s'}}
 |\Gamma_\varphi(\alpha)|\,d\alpha\\
 &\le\operatorname{vol}(\mathcal B_\varphi).
\end{align*}
Thus the Fourier mass at a single projected frequency is bounded by the measure of the set of shifts for which the phase support overlaps its translate in a set of positive measure.

\paragraph{Fourier mass in a projected count ball.}
If $\|G'x-H\|^2\le b$, then $P_{\rm sel}x$ lies in the $s'$-dimensional Euclidean ball of radius $\sqrt b$ centered at the corresponding projection of $H$. The unit cubes centered at integer lattice points have disjoint interiors, so the ball contains at most
\[
 \left[C\left(1+\sqrt{\frac b{s'}}\right)\right]^{s'}
\]
integer lattice points. Combining this count with the bound on the mass at a single projected frequency gives
\begin{equation}\label{eq:projection-volume}
 \sup_H
 \sum_{\|G'x-H\|^2\le b}
 |\widehat \varphi(x)|^2
 \le
 \left[C\left(1+\sqrt{\frac b{s'}}\right)\right]^{s'}
 \operatorname{vol}(\mathcal B_\varphi).
\end{equation}

In the applications below, $s'\asymp r$, and the common copy lower bound in \reftextblue{Section~\ref{sec:copies}} gives
\[
 \frac br
 =\frac{A(N+d)}{r^{3/2}}
 \ge\frac{c_0}{\eps}.
\]

\section{Additional copy complexity under delayed disclosure}\label{sec:precision}

We construct a family of queries for which every restricted protocol requires $\Omega_{\tau,\zeta}(mr^{3/2}/\eps)$ copies. By the reduction in \reftextblue{Section~\ref{sec:virtual}}, it suffices to consider a single decoding kernel.

\subsection{Walsh queries with a shared row index}\label{sec:walsh}

\paragraph{Coordinate blocks and pairs.}
Let
\[
 B=\lfloor r/2\rfloor,\qquad
 s=\left\lfloor\log_2\min\{\Lambda,d/r\}\right\rfloor,
 \qquad m=2^s.
\]
Then $m\le\Lambda$ and
\[
 \frac12\min\{\Lambda,d/r\}<m
 \le\min\{\Lambda,d/r\}.
\]
We form $B$ disjoint blocks of coordinates and reserve two labels $+_\iota,-_\iota$ for block $\iota$. Let
\[
 \ell=\left\lfloor\frac{d}{2Bm}\right\rfloor,
 \qquad P_0=m\ell.
\]
Since $2Bm\le d$, we have $\ell\ge1$. In each block, we select $P_0$ disjoint pairs of coordinates and index them by $(z,j)\in\mathbb F_2^s\times[\ell]$. Pairs in different blocks share no coordinates.

\paragraph{Label assignment with a shared Walsh row index.}
In block $\iota$, let $(i_{\iota,z,j}^{(1)},i_{\iota,z,j}^{(2)})$ denote the ordered pair indexed by $(z,j)$. For each row index $y\in\mathbb F_2^s$, define the Walsh character
\[
 \chi_y(z)=(-1)^{y\cdot z}.
\]
Query $g_y$ assigns labels to each pair according to
\[
 \left(
 g_y(i_{\iota,z,j}^{(1)}),
 g_y(i_{\iota,z,j}^{(2)})
 \right)
 =
 \begin{cases}
 (+_\iota,-_\iota),&\chi_y(z)=1,\\
 (-_\iota,+_\iota),&\chi_y(z)=-1.
 \end{cases}
\]
All blocks use the same row index $y$. We assign the unpaired coordinates to the $2B$ labels cyclically in a fixed order. If $r$ is odd, the last group remains empty. This gives the public query set
\[
 \mathcal M_{\rm Walsh}
 =
 \{g_y:y\in\mathbb F_2^s\}.
\]
Let $G_y$ be the grouping matrix of $g_y$. Drawing a query uniformly is equivalent to drawing a row index $y$ uniformly. Sharing the row index across blocks reduces the number of candidate queries from $m^B$ for independent row choices to $m$ while preserving Walsh orthogonality within each block.

In each block, the pairs with $z=0$ fix the two labels, and any two distinct rows have opposite signs in half the columns. Thus the $m$ partitions remain distinct even up to relabeling. The rounding rules give $d/4\le BP_0\le d/2$ and a maximum group size of $\lceil d/(2B)\rceil=O(d/r)$, so the common lower bound in \reftextblue{Section~\ref{sec:copies}} applies. The counterexample in \reftextblue{Section~\ref{sec:overview-walsh}} shows that the detection probability for a single difference vector can be as low as $1/m$. We therefore bound the Fourier mass on the high-fidelity region.

\subsection{Walsh orthogonality and phase concentration}\label{sec:walshbound}

In the absence of quantum memory or a classical reply, the reduction in \reftextblue{Section~\ref{sec:virtual}} allows us to take $|\mathcal J|=1$ and $\Pr(E)=1$. For the independent virtual query in \reftextblue{Lemma~\ref{lem:virtual}}, set $g'=g_y$, where $y$ is a uniformly random Walsh row index. We take $\kappa=0$, retaining all virtual queries and truncating only the corresponding phase functions.

Fix the input probability vector $p$, the actual query, and any refined measurement outcome. Fix a function $\varphi$ of unit $L^2$ norm supported on the high-fidelity phase set $U_{p,u}$. In the notation of \reftextblue{Section~\ref{sec:fouriergeometry}}, let
\[
 I=\{i:p_i\ge a/d\},
 \qquad
 w_i=e^{\mathrm i\theta_i}
 \overline{\operatorname{phase}(u_i)}.
\]
Set $\nu=1/128$ and discard input probability vectors with $|I^c|>d/128$. By the estimate in \reftextblue{Section~\ref{sec:fouriergeometry}}, the exceptional set has probability at most $\delta_0=128a$. For each remaining input probability vector and each $\theta\in U_{p,u}$, there is a common phase $\beta$ such that
\[
 \sum_{i\in I}|w_i-e^{\mathrm i\beta}|^2
 \le\frac{8Kd\eps}{a}.
\]
The constants below may depend on the fixed parameters $K,a$ and are independent of the dimension and the size of the query set.

\paragraph{Retained pairs and mean phase factors.}
Retain precisely those pairs whose two coordinates belong to $I$. In block $\iota$, let $\mathcal P_\iota$ be the index set of retained pairs and write $P_\iota=|\mathcal P_\iota|$. The pairs are disjoint, so we discard at most $d/128$ pairs in total. Define
\[
 \mathcal G=
 \{\iota\in[B]:P_\iota\ge P_0/2\}.
\]
Each block outside $\mathcal G$ loses more than $P_0/2$ pairs, so
\[
 |\mathcal G^c|
 \le\frac{d}{64P_0}
 \le\frac B{16},
\]
where the last inequality uses $BP_0\ge d/4$. Thus at least $15B/16$ blocks retain at least half of their original pairs. We restrict attention to the blocks in $\mathcal G$.

For each $\iota\in\mathcal G$ and virtual row index $y$, let $I_\iota^+(y)$ and $I_\iota^-(y)$ be the sets of retained coordinates in the block assigned to the positive and negative groups, respectively. Each retained pair contributes exactly one coordinate to each set, so
\[
 |I_\iota^+(y)|=|I_\iota^-(y)|=P_\iota.
\]
Define the within-group mean phase factors
\[
 \mu_\iota^\pm(y)
 =
 \frac1{P_\iota}
 \sum_{i\in I_\iota^\pm(y)}w_i,
\]
and their midpoint and contrast
\[
 \overline w_\iota
 =
 \frac{\mu_\iota^+(y)+\mu_\iota^-(y)}2,
 \qquad
 \Delta_\iota(y)
 =
 \mu_\iota^+(y)-\mu_\iota^-(y).
\]
Here $\overline w_\iota$ is the mean phase factor over all retained coordinates in the block and is independent of the row index $y$. The contrast $\Delta_\iota(y)$ measures the difference between the mean phase factors of the two groups specified by the query.

\paragraph{Nondegeneracy of the midpoint.}
Jensen's inequality and $P_\iota\ge P_0/2$ give
\begin{align*}
 \sum_{\iota\in\mathcal G}
 |\overline w_\iota-e^{\mathrm i\beta}|^2
 &\le
 \sum_{\iota\in\mathcal G}
 \frac1{2P_\iota}
 \sum_{i\in I_\iota^+(y)\cup I_\iota^-(y)}
 |w_i-e^{\mathrm i\beta}|^2\\
 &\le
 \frac1{P_0}
 \sum_{i\in I}|w_i-e^{\mathrm i\beta}|^2\\
 &\le C\frac{d\eps}{P_0}
 \le C'B\eps.
\end{align*}
If $|\overline w_\iota|<3/4$, then $|\overline w_\iota-e^{\mathrm i\beta}|>1/4$. Thus at each point in the high-fidelity region, at most $16C'B\eps$ retained blocks fail to satisfy $|\overline w_\iota|\ge3/4$. Since $|\mathcal G|\ge15B/16$, for sufficiently small $\eps$ at least $\lfloor B/2\rfloor$ blocks satisfy
\[
 |\overline w_\iota|\ge\frac34.
\]
This lower bound on the modulus ensures that the phase contrast is sufficiently sensitive to a one-sided rotation. When both group means are close to zero, even a large phase rotation may cause only a small change in the contrast.

\paragraph{Average gain from Walsh orthogonality.}
The high-fidelity condition alone bounds the sum of the squared phase contrasts over the blocks by $O(B\eps)$. For Walsh queries, averaging over a uniformly random virtual row gives the sharper bound
\begin{equation}\label{eq:walsh-contrast}
 \E_y\sum_{\iota\in\mathcal G}
 |\Delta_\iota(y)|^2
 \le C\frac{B\eps}{m}.
\end{equation}
This estimate holds at each fixed point in the high-fidelity region.

To prove \reftextblue{Eq.~\eqref{eq:walsh-contrast}}, for each $\iota\in\mathcal G$ and $z\in\mathbb F_2^s$ we sum the differences of phase factors over the corresponding retained pairs, taking each difference in the original coordinate order. Write
\[
 D_{\iota z}
 =
 \sum_{j:(z,j)\in\mathcal P_\iota}
 \left(
 w_{i_{\iota,z,j}^{(1)}}
 -
 w_{i_{\iota,z,j}^{(2)}}
 \right).
\]
The Walsh label assignment gives
\[
 \Delta_\iota(y)
 =
 \frac1{P_\iota}
 \sum_{z\in\mathbb F_2^s}
 \chi_y(z)D_{\iota z}.
\]
By orthogonality of the Walsh characters,
\begin{align*}
 \E_y|\Delta_\iota(y)|^2
 &=
 \frac1{P_\iota^2}
 \sum_{z,z'}
 D_{\iota z}\overline{D_{\iota z'}}
 \E_y[\chi_y(z)\chi_y(z')]\\
 &=
 \frac1{P_\iota^2}
 \sum_z|D_{\iota z}|^2.
\end{align*}
Each $z$ indexes at most $\ell$ retained pairs, so the Cauchy--Schwarz inequality gives
\[
 |D_{\iota z}|^2
 \le
 \ell\sum_{j:(z,j)\in\mathcal P_\iota}
 \left|
 w_{i_{\iota,z,j}^{(1)}}
 -
 w_{i_{\iota,z,j}^{(2)}}
 \right|^2.
\]
Using
\[
 |w_i-w_j|^2
 \le
 2|w_i-e^{\mathrm i\beta}|^2
 +2|w_j-e^{\mathrm i\beta}|^2
\]
and the disjointness of the pairs, we obtain
\begin{align*}
 \E_y\sum_{\iota\in\mathcal G}
 |\Delta_\iota(y)|^2
 &=
 \sum_{\iota\in\mathcal G}
 \frac1{P_\iota^2}\sum_z|D_{\iota z}|^2\\
 &\le
 \frac{8\ell}{P_0^2}
 \sum_{i\in I}|w_i-e^{\mathrm i\beta}|^2\\
 &\le C\frac{\ell d\eps}{P_0^2}.
\end{align*}
Finally, $P_0=m\ell$ and $BP_0\ge d/4$ give
\[
 \frac{\ell d}{P_0^2}
 =
 \frac{d}{mP_0}
 \le\frac{4B}{m},
\]
which proves \reftextblue{Eq.~\eqref{eq:walsh-contrast}}.

This estimate uses orthogonality within each block and linearity of expectation. A shared row index therefore preserves the factor $1/m$ in the average squared phase contrast while limiting the number of candidate queries to $m$.

\paragraph{Truncation of the phase function.}
For each virtual row index $y$, define the phase set
\[
 \mathcal A_y=
 \left\{
 \theta\in U_{p,u}:
 \sum_{\iota\in\mathcal G}
 |\Delta_\iota(y)|^2
 \le C_3\frac{B\eps}{m}
 \right\},
\]
where $C_3$ is a sufficiently large constant. Set $\varphi_y=\varphi\mathbf1_{\mathcal A_y}$. For each fixed $\theta\in U_{p,u}$, \reftextblue{Eq.~\eqref{eq:walsh-contrast}} and Markov's inequality give
\[
 \Pr_y(\theta\notin\mathcal A_y)
 \le\frac{C}{C_3}.
\]
Since we fix the dual function $\varphi$ before drawing the virtual row index, we can integrate against the probability density $|\varphi|^2$ to obtain
\begin{align*}
 \E_y\|\varphi-\varphi_y\|_2^2
 &=
 \int_{U_{p,u}}
 |\varphi(\theta)|^2
 \Pr_y(\theta\notin\mathcal A_y)\,d\theta\\
 &\le\frac{C}{C_3}\|\varphi\|_2^2
 =\frac{C}{C_3}.
\end{align*}
Taking $C_3\ge C/\lambda^2$ gives
\begin{equation}\label{eq:walsh-truncation}
 \E_y\|\varphi-\varphi_y\|_2^2\le\lambda^2.
\end{equation}
This verifies the mean squared truncation error condition in \reftextblue{Lemma~\ref{lem:virtual}}. The function $\varphi$ may depend on the actual query and its measurement outcome, provided the virtual row index is independent of these variables.

\subsection{Phase rotations and projected Fourier mass}\label{sec:walshgeometry}

After truncation, the sum of the squared phase contrasts between groups is $O(B\eps/m)$ throughout the phase region for each virtual query. We use this constraint to restrict the range of phase rotations in each block and then apply the geometric estimate in \reftextblue{Section~\ref{sec:fouriergeometry}} to bound the Fourier mass in the projected count ball.

\paragraph{Partition of the phase region.}
The set of blocks satisfying $|\overline w_\iota|\ge3/4$ can vary with the phase point, whereas each application of \reftextblue{Eq.~\eqref{eq:projection-volume}} requires fixed projection directions. Set
\[
 s'=\lfloor B/2\rfloor.
\]
For each $\theta\in\mathcal A_y$, select the first $s'$ blocks satisfying $|\overline w_\iota|\ge3/4$ in a predetermined order, and denote the selected set by $D(\theta)$. The bound on the modulus of the midpoint in the preceding subsection guarantees that this choice is always possible for sufficiently small $\eps$.

The selected sets partition the phase region into disjoint measurable cells
\[
 \mathcal A_{y,D}
 =
 \{\theta\in\mathcal A_y:D(\theta)=D\},
 \qquad D\subseteq\mathcal G,\quad |D|=s'.
\]
There are at most $\binom{B}{s'}\le2^B$ nonempty cells. Set $\varphi_{y,D}=\varphi_y\mathbf1_{\mathcal A_{y,D}}$. Then
\[
 \varphi_y=\sum_D\varphi_{y,D},
 \qquad
 \sum_D\|\varphi_{y,D}\|_2^2
 =\|\varphi_y\|_2^2\le1.
\]
Within each cell $\mathcal A_{y,D}$, the set $D$ uniquely determines the $s'$ positive groups to be rotated and the corresponding projection directions.

\paragraph{Angular constraints on one-sided rotations.}
Fix a nonempty cell $\mathcal A_{y,D}$ and form $P_{y,D}$ by selecting the rows of the grouping matrix $G_y$ corresponding to labels $+_\iota$ for $\iota\in D$. For a rotation vector $\alpha\in[-\pi,\pi]^{s'}$, consider the phase shift
\[
 \theta'=\theta+P_{y,D}^\top\alpha
 \pmod{2\pi}.
\]
This shift rotates the entire positive group of each selected block by $\alpha_\iota$ and leaves the negative group fixed. We compute the mean phase factors using only retained pairs, but the rotation acts on every coordinate with the corresponding label. The projection directions thus coincide exactly with rows of the grouping matrix.

Suppose $\theta,\theta'\in\mathcal A_{y,D}$. For each $\iota\in D$, denote the phase contrasts before and after rotation, respectively, by
\[
 \Delta_\iota
 =
 \mu_\iota^+(y)-\mu_\iota^-(y),
 \qquad
 \Delta'_\iota
 =
 e^{\mathrm i\alpha_\iota}\mu_\iota^+(y)
 -\mu_\iota^-(y).
\]
From
\[
 \mu_\iota^+(y)
 =\overline w_\iota+\frac{\Delta_\iota}{2},
 \qquad
 \mu_\iota^-(y)
 =\overline w_\iota-\frac{\Delta_\iota}{2},
\]
we obtain
\[
 \Delta'_\iota
 =
 (e^{\mathrm i\alpha_\iota}-1)\overline w_\iota
 +
 \frac{1+e^{\mathrm i\alpha_\iota}}2\Delta_\iota.
\]
Since $|\overline w_\iota|\ge3/4$, we have
\[
 |e^{\mathrm i\alpha_\iota}-1|
 \le
 \frac43\bigl(|\Delta'_\iota|+|\Delta_\iota|\bigr).
\]
Both phase points satisfy the truncation condition, so
\begin{align*}
 \sum_{\iota\in D}
 |e^{\mathrm i\alpha_\iota}-1|^2
 &\le
 \frac{32}{9}
 \sum_{\iota\in D}
 \bigl(|\Delta'_\iota|^2+|\Delta_\iota|^2\bigr)\\
 &\le C_4\frac{B\eps}{m}.
\end{align*}
For $\alpha_\iota\in[-\pi,\pi]$, the chord length satisfies
\[
 |e^{\mathrm i\alpha_\iota}-1|
 \ge\frac2\pi|\alpha_\iota|.
\]
Hence every rotation vector for which both phase points lie in the same cell satisfies
\begin{equation}\label{eq:walsh-rotation}
 \|\alpha\|_2^2
 \le C_5\frac{B\eps}{m}.
\end{equation}

In \reftextblue{Lemma~\ref{lem:phase}}, all selected blocks rotate simultaneously. Here the negative group in each selected block remains fixed and provides a phase reference for the positive group. The phase contrast condition therefore constrains all $s'$ rotation angles.

\paragraph{Mass bound for a projected frequency.}
Define $\mathcal B_{y,D}$ as the set of rotation vectors for which $\mathcal A_{y,D}$ intersects its translate in a set of positive measure,
\[
 \mathcal B_{y,D}
 =
 \left\{
 \alpha\in\mathbb T^{s'}:
 \operatorname{vol}\bigl(
 \mathcal A_{y,D}\cap
 (\mathcal A_{y,D}-P_{y,D}^\top\alpha)
 \bigr)>0
 \right\}.
\]
By \reftextblue{Eq.~\eqref{eq:walsh-rotation}}, taking angular representatives in $[-\pi,\pi]^{s'}$ places $\mathcal B_{y,D}$ inside a Euclidean ball of radius $\sqrt{C_5B\eps/m}$. The volume bound for an $s'$-dimensional Euclidean ball and the relation $s'\asymp B$ give
\begin{align*}
 \operatorname{vol}(\mathcal B_{y,D})
 &\le \frac{\pi^{s'/2}(C_5B\eps/m)^{s'/2}}{(2\pi)^{s'}\Gamma(s'/2+1)}\\
 &\le
 \left(
 C\sqrt{\frac{B\eps}{ms'}}
 \right)^{s'}\\
 &\le
 \left(C'\sqrt{\frac{\eps}{m}}\right)^{s'}.
\end{align*}
Here volume is measured with respect to normalized Haar measure on the torus of angles.

For each cell with $\|\varphi_{y,D}\|_2>0$, apply the projected frequency estimate of \reftextblue{Section~\ref{sec:fouriergeometry}} to the normalized function $\varphi_{y,D}/\|\varphi_{y,D}\|_2$. For any $q\in\mathbb Z^{s'}$, this gives
\[
 \sum_{P_{y,D}x=q}
 |\widehat \varphi_{y,D}(x)|^2
 \le
 \|\varphi_{y,D}\|_2^2
 \left(C\sqrt{\frac{\eps}{m}}\right)^{s'}.
\]
Both sides vanish when $\|\varphi_{y,D}\|_2=0$. The factor $1/m$ in the average squared phase contrast from Walsh orthogonality thus yields a volume factor of $1/\sqrt m$ in each independent rotation direction.

\paragraph{Fourier mass in the projected count ball.}
Fix any histogram $H$ as the center and write
\[
 \mathcal C_{y,H}
 =
 \{x\in\mathbb Z^d:\|G_yx-H\|^2\le b\}.
\]
Since $P_{y,D}$ consists of a subset of the rows of $G_y$, the projection of $\mathcal C_{y,H}$ contains at most
\[
 \left[C\left(1+\sqrt{\frac b{s'}}\right)\right]^{s'}
\]
distinct frequencies. Combining this count with the mass bound for each projected frequency, or applying \reftextblue{Eq.~\eqref{eq:projection-volume}} directly, gives
\begin{align*}
 \sum_{x\in\mathcal C_{y,H}}
 |\widehat \varphi_{y,D}(x)|^2
 \le
 \|\varphi_{y,D}\|_2^2
 \left[
 C\sqrt{\frac{\eps}{m}}
 \left(1+\sqrt{\frac b{s'}}\right)
 \right]^{s'}.
\end{align*}

The projection directions may vary across cells, but the count ball $\mathcal C_{y,H}$ is the same for every cell. Linearity of the Fourier transform and the Cauchy--Schwarz inequality give
\begin{align*}
 \sum_{x\in\mathcal C_{y,H}}
 |\widehat \varphi_y(x)|^2
 &=
 \sum_{x\in\mathcal C_{y,H}}
 \left|\sum_D\widehat \varphi_{y,D}(x)\right|^2\\
 &\le
 2^B\sum_D
 \sum_{x\in\mathcal C_{y,H}}
 |\widehat \varphi_{y,D}(x)|^2.
\end{align*}
Using $\sum_D\|\varphi_{y,D}\|_2^2\le1$ and $s'\asymp r$, we obtain
\begin{equation}\label{eq:walsh-mass}
 \sup_H
 \sum_{\|G_yx-H\|^2\le b}
 |\widehat \varphi_y(x)|^2
 \le
 2^B
 \left[
 C\sqrt{\frac{\eps}{m}}
 \left(1+\sqrt{\frac br}\right)
 \right]^{s'}.
\end{equation}
We may therefore take $Z_{g'}$ in \reftextblue{Lemma~\ref{lem:virtual}} to be the right-hand side of \reftextblue{Eq.~\eqref{eq:walsh-mass}}. This bound is independent of both the virtual row index and the center of the count ball.

Since $s'=\lfloor B/2\rfloor$, we can absorb the factor $2^B$ into the constant in the base. Substituting $b=A(N+d)/\sqrt r$ and using $N+d\sim N$, which follows from the common copy lower bound, gives
\[
 \sqrt{\frac{\eps b}{mr}}=\sqrt{\frac{A(N+d)\eps}{mr^{3/2}}},\qquad
 Z_{g'}\le\left[C\left(\sqrt{\frac{\eps}{m}}+\sqrt{\frac{N\eps}{mr^{3/2}}}\right)\right]^{s'} .
\]
For fixed test and truncation parameters, there is a constant $c>0$ such that the right-hand side decays exponentially in $r$ whenever $N\eps\le c mr^{3/2}$.

Choose $K,A$ large enough that the lower bound in \reftextblue{Eq.~\eqref{eq:good}} exceeds the test error in \reftextblue{Eq.~\eqref{eq:short}}. Then choose $\xi,a,\eta$ so that $2(\xi+128a)+2\eta$ is smaller than the difference, set $2\lambda<\eta\xi$, and finally fix a sufficiently large $C_3$. If $N\eps/(mr^{3/2})$ is sufficiently small, \reftextblue{Eq.~\eqref{eq:short}} contradicts \reftextblue{Eq.~\eqref{eq:good}}. Hence
\begin{equation}\label{eq:walsh-lower}
 N=\Omega_{\tau,\zeta}(mr^{3/2}/\eps).
\end{equation}

\subsection{Copy complexity and estimation accuracy at fixed batch size}\label{sec:combine}
\begin{proof}[Proof of \reftextblue{Theorem~\ref{th:menus}}]
For the same query set constructed in \reftextblue{Section~\ref{sec:walsh}}, the additional copy cost in \reftextblue{Eq.~\eqref{eq:walsh-lower}} and the common lower bound in \reftextblue{Section~\ref{sec:copies}} together yield the lower bound $\Omega((d+mr^{3/2})/\eps)$ for the restricted models. \reftextblue{Section~\ref{sec:channel}} gives a uniform upper bound for all query sets of size at most $\Lambda$. Since $mr\asymp\min(d,\Lambda r)$, the lower bound for this Walsh query set matches that upper bound up to constant factors.

Under early disclosure or with both resources available, the lower bound in \reftextblue{Section~\ref{sec:copies}} and the uniform protocol in \reftextblue{Section~\ref{sec:channel}} establish a copy complexity of $\Theta((d+r^{3/2})/\eps)$.
\end{proof}

\reftextblue{Appendix~\ref{app:vc}} gives an alternative proof of the lower bound for the restricted models using a random list that may depend on $\tau,\zeta$.

\begin{proof}[Proof of \reftextblue{Eq.~\eqref{eq:fixedbatch}} for a fixed batch size]
Since $r^{3/2}=d$, the uniform protocol in \reftextblue{Section~\ref{sec:channel}} achieves $\eps=C_+d/N$. In the copy-splitting protocol of \reftextblue{Section~\ref{sec:baseline}}, we set $\eps=C_-d\sqrt r/N$ and use $m_0=\lceil d/\eps\rceil$ copies for estimation. The total variation distance is at most $m_0\sqrt{r-1}/(\sqrt2(N-m_0))\le 1/(\sqrt2 C_-)+o(1)$. For sufficiently large constants $C_\pm$ depending only on $\tau$, both protocols meet the total variation constraint, and both infidelity tolerances tend to zero.

For each model and each $N$, choose a feasible tolerance $\eps_N$ within $N^{-2}$ of the infimum. The preceding upper bounds ensure that $\eps_N\to0$. We may therefore apply the estimation lower bound in \reftextblue{Section~\ref{sec:copies}} and the Walsh lower bound in \reftextblue{Section~\ref{sec:walshgeometry}} along this sequence. The approximation error $N^{-2}$ leaves both leading orders unchanged.
\end{proof}

\section{Lower bounds on peak quantum memory and classical reply length}\label{sec:resources}

We return to the general assumptions on dimension and accuracy in \reftextblue{Theorem~\ref{th:main}}. Fix the number of copies $N$ and assume that the label of each coordinate is marginally uniform. The posterior list argument for quantum memory uses four-wise independence, while the virtual query argument for reply length requires only pairwise independence.

\subsection{Quantum memory under four-wise independent labels}\label{sec:memory}
In the diagonal experiment, the Dirichlet integral shows that $C$ is uniform over occupation vectors with total occupation $N$. Given the record $T=t$, write $\pi_t(x)$ for the posterior probability mass function of the occupation vector and $\rho_x$ for the normalized output of the instrument on input $|x\rangle$. We stratify the records by the register dimension specified in each record. \reftextblue{Appendix~\ref{app:pg}} treats the case of continuous records.

\paragraph{A query-independent comparison measurement.}
For fixed $t$, truncate the posterior to obtain a subprobability measure $\nu\le\pi_t$. From $\nu$ and the conditional memory states we can construct the square-root measurement, also known as the pretty good measurement (PGM), before disclosure. The actual histogram measurement $M_H^G$ may still depend on $G$. Set $\Sigma_x=\nu(x)\rho_x$ and $\Sigma=\sum_x\Sigma_x$. The PGM has effects $E_y=\Sigma^{-1/2}\Sigma_y\Sigma^{-1/2}$, with negative powers taken on the support of $\Sigma$.

For $\sigma>0$, let $k_\sigma(v,w)=\exp(-\|v-w\|^2/\sigma)$. We use this Gaussian kernel to measure the proximity of the output to the group counts. The score $Z_G=\sum_{x,H}k_\sigma(Gx,H)\tr(\Sigma_xM_H^G)$ of the actual measurement satisfies
\begin{equation}\label{eq:pg}
 Z_G^2\le(\tr\Sigma)\sum_{x,y} k_\sigma(Gx,Gy)\tr(\Sigma_x E_y).
\end{equation}
Since $\sum_y E_y$ is the support projection, the nonnegative weights $w_{xy}=\tr(\Sigma_x E_y)$ sum to $\tr\Sigma\le1$. These weights are fixed before disclosure, so we can compute $\E_G k_\sigma(Gx,Gy)$ directly for each pair of occupation vectors. \reftextblue{Eq.~\eqref{eq:pg}} is a special case of~\cite[Thm.~3.2]{memMLW} (see also~\cite{memBK}). \reftextblue{Appendix~\ref{app:pg}} gives a direct proof.

\paragraph{Posterior list.}
Set $\sigma=b$ and $h_{\rm mem}=C_1 b$. Let $V_{h_{\rm mem}}$ be the number of integer vectors whose coordinates sum to zero and whose squared norm is at most $h_{\rm mem}$. Deleting one coordinate as in \reftextblue{Section~\ref{sec:copies}} gives $V_{h_{\rm mem}}\le[C(1+\sqrt{h_{\rm mem}/d})]^{d-1}$. For a nonnegative integer $q_0$, let $E(q_0)=\{q(T)\le q_0\}$. For records in $E(q_0)$ and $s_{\rm mem}>0$, take
\[
 S_t^{\rm mem}=\{x:\pi_t(x)\ge 2^{-q_0-s_{\rm mem}}/V_{h_{\rm mem}}\},\qquad
 \nu=\pi_t\mathbf1_{(S_t^{\rm mem})^c}.
\]
Normalization of the posterior gives $|S_t^{\rm mem}|\le 2^{q_0+s_{\rm mem}}V_{h_{\rm mem}}$. For each center $y$, the ball of radius $\sqrt{h_{\rm mem}}$ contains at most $V_{h_{\rm mem}}$ feasible occupation vectors. Since $\rho_x\le I$,
\[
 \sum_{\|x-y\|^2\le h_{\rm mem}}\Sigma_x\le 2^{-q_0-s_{\rm mem}}I,\qquad
 \sum_{x,y:\,\|x-y\|^2\le h_{\rm mem}} w_{xy}
 \le 2^{-q_0-s_{\rm mem}}\sum_y\tr E_y\le 2^{-s_{\rm mem}},
\]
where the second sum ranges over all nearby pairs of occupation vectors. The last inequality uses the upper bound $2^{q_0}$ on the dimension of the space on which the comparison measurement acts.

\paragraph{Concentration of distances after grouping.}
For a distant pair of occupation vectors, the difference vector $z=x-y$ has coordinate sum zero and satisfies
\[
 \|Gz\|^2=\|z\|^2+2\sum_{i<j} z_i z_j\mathbf1_{g(i)=g(j)} .
\]
Uniform, pairwise independent labels collide with probability $1/r$, so the expected squared norm of the grouped difference vector is $(1-1/r)\|z\|^2$. Two distinct pairs involve three or four coordinates. Four-wise independence gives a joint collision probability of $1/r^2$ in either case. Thus the indicators are pairwise independent and $\operatorname{Var}_G(\|Gz\|^2)\le 2\|z\|^4/r$. Chebyshev's inequality gives $\Pr_G(\|Gz\|^2<\|z\|^2/2)=O(1/r)$, so for $\|z\|^2>h_{\rm mem}$ the expected kernel value is at most $O(1/r)+\exp(-C_1/2)$.

Fix a record $t$ in $E(q_0)$. On the event $\|GC-H\|^2\le b$, the kernel is at least $e^{-1}$, so the conditional probability of a hit outside the list is at most $e\,\E_G Z_G\le e\sqrt{\E_G Z_G^2}$. Substituting the estimates for both types of pairs into \reftextblue{Eq.~\eqref{eq:pg}} and integrating over the record bounds the diagonal probability in \reftextblue{Eq.~\eqref{eq:diag}} by
\[
 \exp(1)\sqrt{2^{-s_{\rm mem}}+O(1/r)+\exp(-C_1/2)}
\]
for $S=S_T^{\rm mem}$.

\paragraph{Coherent contribution.}
We next consider the amplitudes on the list in the actual measurement. Treating each coordinate as a separate block bounds the number of block frequencies by the list size. This relation reflects the number--phase uncertainty principle~\cite{lps}. For $D_*>1$, \reftextblue{Lemma~\ref{lem:phase}} gives
\[
 R_{U\cap E(q_0)}(S_T^{\rm mem})\le 2^{q_0+s_{\rm mem}} C_{A,K,C_1}^d
 \big[\sqrt{\eps}(1+\sqrt{N/(d\sqrt r)})\big]^{d-1}
 \le 2^{q_0-Q_*+O(d)+s_{\rm mem}}.
\]
The last inequality uses
\[
 \sqrt\eps\left(1+\sqrt{\frac{N}{d\sqrt r}}\right)
 =\sqrt\eps+D_*^{-1/2}
 \asymp \bigl(\min\{D_*,1/\eps\}\bigr)^{-1/2}.
\]
Substituting the estimates for contributions inside and outside the list into \reftextblue{Eq.~\eqref{eq:list-master}} gives the following bound on the low-memory event
\begin{equation}\label{eq:memory-event}
 \begin{aligned}
 \Pr(U,V,E(q_0))
 &\le 2^{q_0-Q_*+s_{\rm mem}+O(d)}\\
 &\quad+2e\sqrt{2^{-s_{\rm mem}}+O(1/r)+e^{-C_1/2}}+O(A^{-1}).
 \end{aligned}
\end{equation}
The first term bounds the coherent contribution from the list, and the second bounds the probability of a count hit outside the list. The bound holds for arbitrary reply lengths.

Let $c_\star=\zeta(1-\tau)/4$. First fix $K,A$ so that the right-hand side of \reftextblue{Eq.~\eqref{eq:good}} is at least $2c_\star$ and the last term in \reftextblue{Eq.~\eqref{eq:memory-event}} is less than $c_\star/2$. Then choose $C_1,s_{\rm mem}$ so that the second term is less than $c_\star$ in sufficiently large dimensions. If $q\le Q_*-C_2d$, taking $q_0=q$ makes $E(q_0)$ certain. For sufficiently large $C_2$, the first term decays exponentially in $d$, contradicting the lower bound on the joint acceptance probability. Hence $q\ge Q_*-O_{\tau,\zeta}(d)$. When $D_*\le1$, the conclusion follows directly from $Q_*=0$.

In the absence of a classical reply, the histogram kernel depends only on $T,G$. The laboratory may still use quantum memory for pure-state estimation, but the histogram decoder in the diagonal experiment has effective dimension $1$. Setting $q_0=0$ yields $Q_*=O_{\tau,\zeta}(d)$.

\subsection{Projected Fourier mass under pairwise independent labels}\label{sec:pair}

We allow arbitrary quantum memory and assume that the coordinate labels are uniform and pairwise independent. Given the preprocessing record and the actual query, each reply codeword specifies a histogram decoding kernel. Following the aggregation method for random access codes~\cite[Thm.~2]{memLin}, we collect the short replies in a finite codebook $\mathcal J$ and set $E_b=\{M\in\mathcal J\}$. We use \reftextblue{Lemma~\ref{lem:virtual}} to bound the probability that the actual protocol sends a short reply and passes both tests.

The lower bound on copy complexity for Walsh queries uses a fixed positive fraction of the phase directions to obtain exponential decay. The reply length lower bound must also offset the number $|\mathcal J|$ of codewords. By controlling the number of effective groups, we retain most of the $r-1$ relative phase directions and limit the loss to $O(r)$ bits.

Let $h=d/r$. The common copy lower bound in \reftextblue{Section~\ref{sec:copies}} gives
\begin{equation}\label{eq:resource-scale}
 \begin{aligned}
 D_*
 &=\frac{d\sqrt r}{N\eps}\\
 &\le
 C_{\tau,\zeta}
 \frac{d\sqrt r}{d+r^{3/2}}\\
 &\le
 C_{\tau,\zeta}\min\{\sqrt r,h\}.
 \end{aligned}
\end{equation}
Fix a constant $D_{\min}>1$. We first consider $D_*\ge D_{\min}$, in which case $h\ge D_{\min}/C_{\tau,\zeta}$.

Fix the input probability vector, the actual query, and any refined outcome. As in \reftextblue{Lemma~\ref{lem:virtual}}, take any function $\varphi$ of unit $L^2$ norm supported on $U_{p,u}$. Use the set $I$ and phase factors $w_i$ from \reftextblue{Section~\ref{sec:fouriergeometry}} and take $\nu=1/128$, so the probability of an exceptional input probability vector is at most $\delta_0=128a$. For the independent virtual query $g'$, take $\kappa=\lambda$ in \reftextblue{Lemma~\ref{lem:virtual}}, where $3\lambda<\eta\xi$.

\paragraph{Second moment of the centered phase sums.}
Define the overall mean phase factor on the retained coordinates by
\[
 \bar w=\frac1{|I|}\sum_{i\in I}w_i.
\]
The least-squares property of the mean and \reftextblue{Eq.~\eqref{eq:phaseenergy}} imply
\[
 \sum_{i\in I}|w_i-\bar w|^2
 \le
 \sum_{i\in I}|w_i-e^{\mathrm i\beta}|^2
 \le\frac{8Kd\eps}{a}.
\]
Since $|w_i|=1$,
\[
 \sum_{i\in I}|w_i-\bar w|^2
 =
 |I|(1-|\bar w|^2).
\]
Combining this identity with $|I|\ge127d/128$ gives
\[
 1-|\bar w|^2=O_{K,a}(\eps).
\]
Thus, for sufficiently small $\eps$, every point in the high-fidelity region satisfies $|\bar w|\ge1/2$.

For the virtual query $g'$, define the number of retained coordinates and the centered phase sum in each group by
\[
 n_j=|\{i\in I:g'(i)=j\}|,
 \qquad
 A_j=\sum_{\substack{i\in I\\g'(i)=j}}
 (w_i-\bar w).
\]
Set $c_i=w_i-\bar w$, so that $\sum_{i\in I}c_i=0$. Since the labels are uniform and pairwise independent, any two distinct coordinates receive the same label with probability $1/r$. Hence
\begin{align*}
 \E_{g'}\sum_{j=1}^r|A_j|^2
 &=
 \sum_{i,i'\in I}
 c_i\overline{c_{i'}}
 \Pr_{g'}(g'(i)=g'(i'))\\
 &=
 \sum_{i\in I}|c_i|^2+
 \frac1r
 \sum_{\substack{i,i'\in I\\i\ne i'}}
 c_i\overline{c_{i'}}\\
 &=
 \left(1-\frac1r\right)
 \sum_{i\in I}|c_i|^2\\
 &\le\frac{8Kd\eps}{a}.
\end{align*}
The second moment is thus determined by the common collision probability $1/r$ for each pair of distinct coordinates under pairwise independence.

\paragraph{Truncation of the phase function.}
For each virtual query $g'$, define the phase set
\[
 \mathcal A_{g'}
 =
 \left\{
 \theta\in U_{p,u}:
 \sum_{j=1}^r|A_j|^2\le C_1d\eps
 \right\}.
\]
At each fixed point in the high-fidelity region, the second moment estimate and Markov's inequality give
\[
 \Pr_{g'}(\theta\notin\mathcal A_{g'})
 \le\frac{8K}{aC_1}.
\]
Set $\widetilde \varphi_{g'}=\varphi\mathbf1_{\mathcal A_{g'}}$. Since we fix $\varphi$ before drawing the independent virtual query, integrating against the probability density $|\varphi|^2$ gives
\begin{align*}
 \E_{g'}\|\varphi-\widetilde \varphi_{g'}\|_2^2
 &=
 \int_{U_{p,u}}
 |\varphi(\theta)|^2
 \Pr_{g'}(\theta\notin\mathcal A_{g'})
 \,d\theta\\
 &\le\frac{8K}{aC_1}.
\end{align*}
Choosing $C_1$ sufficiently large bounds the mean squared truncation error by $\lambda^2$.

\paragraph{Concentration of the number of effective groups.}
For each label $j$, $n_j$ is a sum of pairwise independent Bernoulli random variables. Hence
\[
 \E_{g'}n_j=\frac{|I|}{r}\ge\frac h2,
 \qquad
 \operatorname{Var}_{g'}(n_j)
 =
 \frac{|I|}{r}\left(1-\frac1r\right)
 \le h.
\]
Define the set of effective groups and its size by
\[
 \mathcal G(g')
 =
 \{j\in[r]:n_j\ge h/4\},
 \qquad
 s=|\mathcal G(g')|.
\]
Chebyshev's inequality gives
\[
 \Pr_{g'}(n_j<h/4)
 \le\frac{16}{h}.
\]
Summing over all labels and applying Markov's inequality yields
\[
 \E_{g'}(r-s)\le\frac{16r}{h},
 \qquad
 \Pr_{g'}\!\left(
 r-s>\frac{16r}{\lambda h}
 \right)\le\lambda.
\]
Thus, after excluding exceptional queries of total probability at most $\lambda$, every retained virtual query satisfies
\begin{equation}\label{eq:effective-groups}
 r-s\le\frac{16r}{\lambda h}.
\end{equation}
Taking $D_{\min}\ge32C_{\tau,\zeta}/\lambda$ in \reftextblue{Eq.~\eqref{eq:effective-groups}} yields $s\ge r/2$.

Set $\varphi_{g'}=\widetilde \varphi_{g'}$ for retained virtual queries and $\varphi_{g'}=\varphi$ for discarded queries. The discarded queries contribute zero truncation error, so
\[
 \E_{g'}\|\varphi-\varphi_{g'}\|_2^2\le\lambda^2.
\]

\paragraph{Common phase and relative rotations.}
Fix a retained virtual query and write $\mathcal G$ for its set of effective groups. Choose one as the reference group and apply a separate phase rotation to each of the remaining $s'=s-1$ effective groups. Let $P_{\rm sel}$ consist of the rows of the grouping matrix $G'$ corresponding to these $s'$ groups. Extend the angle vector $\alpha\in\mathbb T^{s'}$ to $\widetilde\alpha\in\mathbb T^r$ by inserting zeros for the reference group and all other unrotated groups.

Consider two phase points
\[
 \theta,\qquad
 \theta'=\theta+P_{\rm sel}^\top\alpha
 \pmod{2\pi},
\]
and suppose that both lie in the truncated region $\mathcal A_{g'}$. Denote the overall mean phase factor and the centered phase sums by $\bar w,A_j$ before rotation and by $\bar w',A_j'$ after rotation. Since all coordinates in each group rotate together,
\[
 n_j\bar w'+A_j'
 =
 e^{\mathrm i\widetilde\alpha_j}
 (n_j\bar w+A_j).
\]
Rearranging gives
\[
 n_j
 \bigl(\bar w'-e^{\mathrm i\widetilde\alpha_j}\bar w\bigr)
 =
 e^{\mathrm i\widetilde\alpha_j}A_j-A_j'.
\]
Both phase points satisfy the truncation condition, so
\begin{align*}
 \sum_{j\in\mathcal G}
 n_j^2
 |\bar w'-e^{\mathrm i\widetilde\alpha_j}\bar w|^2
 &\le
 2\sum_{j\in\mathcal G}
 (|A_j|^2+|A_j'|^2)\\
 &\le4C_1d\eps.
\end{align*}
Every effective group satisfies $n_j\ge h/4$. Thus
\[
 \sum_{j\in\mathcal G}
 |\bar w'-e^{\mathrm i\widetilde\alpha_j}\bar w|^2
 \le
 \frac{64C_1d\eps}{h^2}
 =
 \frac{64C_1r\eps}{h}.
\]

Choose a common phase $\beta$ such that
\[
 e^{\mathrm i\beta}
 =
 \operatorname{phase}(\bar w')
 \overline{\operatorname{phase}(\bar w)}.
\]
For any two nonzero complex numbers $z,z'$, we have
\[
 |z-z'|^2
 =
 (|z|-|z'|)^2+
 |z||z'|
 \left|
 \operatorname{phase}(z)-
 \operatorname{phase}(z')
 \right|^2.
\]
Using $|\bar w||\bar w'|\ge1/4$, we obtain
\begin{equation}\label{eq:relative-rotation}
 \inf_{\beta\in\mathbb T}
 \sum_{j\in\mathcal G}
 |e^{\mathrm i\widetilde\alpha_j}
 -e^{\mathrm i\beta}|^2
 \le C\frac{r\eps}{h}.
\end{equation}

In \reftextblue{Section~\ref{sec:walshgeometry}}, the negative group in each block provides a separate phase reference. Here a single common phase constrains all the group means. Removing one global rotation degree of freedom leaves $s-1$ relative rotation directions.

\paragraph{Volume of the relative rotation region.}
On the $s$-dimensional torus indexed by all effective groups, define
\[
 \mathcal B=
 \left\{
 \gamma\in\mathbb T^s:
 \inf_{\beta\in\mathbb T}
 \sum_{j=1}^s
 |e^{\mathrm i\gamma_j}-e^{\mathrm i\beta}|^2
 \le C\frac{r\eps}{h}
 \right\}.
\]
This set is invariant under a common shift of all angles. If $\gamma_1,\ldots,\gamma_s$ are independent and uniform, then
\[
 (\gamma_1-\gamma_s,\ldots,\gamma_{s-1}-\gamma_s)
\]
is uniform on $\mathbb T^{s-1}$. Thus the normalized measure of the section obtained by fixing the last angle at zero satisfies
\[
 \operatorname{vol}_{s-1}
 \{\alpha:(\alpha,0)\in\mathcal B\}
 =
 \operatorname{vol}_s(\mathcal B).
\]
By \reftextblue{Eq.~\eqref{eq:relative-rotation}}, this section contains every rotation vector for which the truncated region intersects its phase translate.

Set $\Delta=\sqrt{\eps/h}$. Discretize the common phase $\beta$ on a uniform grid of spacing at most $\Delta$ over the full circle, using $O(1/\Delta)$ grid points. Since $s\ge r/2$, replacing any feasible $\beta$ by the nearest grid point $\beta_0$ gives
\[
 \sum_{j=1}^s
 |e^{\mathrm i\gamma_j}-e^{\mathrm i\beta_0}|^2
 \le Cs\Delta^2.
\]
The chord length is at least $2/\pi$ times the length of the corresponding minor arc. The phase region for each grid point therefore lies in an $s$-dimensional ball of radius $C\sqrt s\,\Delta$ in angular coordinates. The Euclidean ball volume bound gives a normalized measure of at most $(C\Delta)^s$ for each region. A union bound over the grid points yields
\[
 \operatorname{vol}_s(\mathcal B)
 \le
 \frac{C}{\Delta}(C\Delta)^s
 \le
 C^s\left(\frac{\eps}{h}\right)^{(s-1)/2}.
\]
Discretizing the common phase reduces the exponent in the volume bound from $s/2$ to $(s-1)/2$, reflecting the number of relative phase degrees of freedom after removing the global rotation.

\paragraph{Fourier mass in the projected count ball.}
Apply \reftextblue{Eq.~\eqref{eq:projection-volume}} to the truncated function $\varphi_{g'}$ and the $s-1$ projection directions above. Combining $\|\varphi_{g'}\|_2\le1$ with the volume bound for relative rotations gives
\begin{align*}
 \sup_H
 \sum_{\|G'x-H\|^2\le b}
 |\widehat \varphi_{g'}(x)|^2
 &\le
 C^s
 \left(\frac{\eps}{h}\right)^{(s-1)/2}
 \left(1+\sqrt{\frac b{s-1}}\right)^{s-1}\\
 &\le
 \left(
 C\sqrt{\frac{\eps b}{hr}}
 \right)^{s-1}.
\end{align*}
The last step uses $s\asymp r$ and the bound $b/r\ge c_0/\eps$ from \reftextblue{Section~\ref{sec:copies}}.

Since $hr=d$ and $b=A(N+d)/\sqrt r$,
\[
 \frac{\eps b}{hr}
 =
 \frac{A\eps(N+d)}{d\sqrt r}
 =
 \frac{A(1+d/N)}{D_*}.
\]
Since $N+d\sim N$, the projected Fourier mass bound in \reftextblue{Lemma~\ref{lem:virtual}} can be taken to be
\begin{equation}\label{eq:reply-fourier}
 Z_{g'}
 =
 \left(\frac{C}{\sqrt{D_*}}\right)^{s-1}.
\end{equation}
This bound holds uniformly over all admissible input probability vectors, actual measurement outcomes, unit-norm dual functions, and retained virtual queries. The number $s$ of effective groups satisfies \reftextblue{Eq.~\eqref{eq:effective-groups}}.

\subsection{Classical reply length and peak resource costs}\label{sec:peakrates}

\paragraph{Size of the set of short codewords.}
Fix a sufficiently large constant $C_2$. Let $\mathcal J$ consist of all complete binary codewords of length at most $B_*-C_2r$, and set
\[
 E_b=\{M\in\mathcal J\}.
\]
The reply length includes all framing overhead. If $B_*-C_2r<0$, the desired peak lower bound follows from nonnegativity of the reply length. We henceforth assume $B_*-C_2r\ge0$.

Counting all binary strings of every admissible length, with no additional prefix condition, gives
\[
 |\mathcal J|
 \le
 \sum_{j=0}^{\lfloor B_*-C_2r\rfloor}2^j
 \le2^{1+B_*-C_2r}.
\]
When $D_*>1$, we have $B_*=(r-1)\log_2D_*/2$. Combining this with \reftextblue{Eq.~\eqref{eq:reply-fourier}} gives
\begin{align*}
 \log_2(|\mathcal J|Z_{g'})
 &\le
 1+B_*-C_2r
 +(s-1)\log_2 C
 -\frac{s-1}{2}\log_2D_*\\
 &\le
 1-C_2r+O(r)
 +\frac{r-s}{2}\log_2D_*.
\end{align*}
The projection loses $r-s$ phase directions because some groups may have fewer than the required number of coordinates. By \reftextblue{Eqs.~\eqref{eq:effective-groups}} and \reftextblue{\eqref{eq:resource-scale}},
\[
 \frac{r-s}{2}\log_2D_*
 \le
 \frac{8r}{\lambda h}
 \log_2(C_{\tau,\zeta}h)
 =
 O_{\lambda,\tau,\zeta}(r).
\]
Thus the coefficient of the leading logarithmic term in the reply length lower bound is $(r-1)/2$, with an additive loss of $O(r)$ bits due to ineffective groups.

For sufficiently large $C_2$, there is a positive constant $c$ such that all retained virtual queries satisfy
\[
 |\mathcal J|Z_{g'}\le2^{-cr}.
\]
In particular, $|\mathcal J|Z_{g'}=o(1)$ uniformly over all choices in \reftextblue{Lemma~\ref{lem:virtual}}.

\paragraph{Lower bound on classical reply length.}
Let $c_\star=\zeta(1-\tau)/4$. First fix $K,A$ large enough that the lower bound in \reftextblue{Eq.~\eqref{eq:good}} on $\Pr(\mathcal D,U,V)$ is at least $2c_\star$ and the test error in \reftextblue{Eq.~\eqref{eq:short}} is less than $c_\star/2$. Then choose positive constants $\xi,a,\eta$ small enough that
\[
 2(\xi+128a)+2\eta<c_\star.
\]
Take $3\lambda<\eta\xi$. Choose, in order, the truncation constant $C_1$, the cutoff $D_{\min}$, and the constant $C_2$ in the short-reply threshold. The preceding estimates bound the mean squared truncation error by $\lambda^2$, the probability of an exceptional virtual query by $\kappa=\lambda$, and the Dirichlet measure of the exceptional input probability vectors by $\delta_0=128a$.

Applying \reftextblue{Lemma~\ref{lem:virtual}} gives
\[
 \Pr(U,V,E_b)
 \le
 2(\xi+128a)+2\eta+O(A^{-1})
 <\frac32c_\star.
\]
If the peak reply length satisfies
\[
 b_{\rm msg}\le B_*-C_2r,
\]
then every reply belongs to $\mathcal J$, so $\Pr(E_b)=1$. Yet the coverage condition and \reftextblue{Eq.~\eqref{eq:good}} give
\[
 \Pr(U,V)
 \ge\Pr(\mathcal D,U,V)
 \ge2c_\star.
\]
These inequalities contradict each other. Hence
\[
 b_{\rm msg}\ge B_*-O_{\tau,\zeta}(r).
\]
When $D_*<D_{\min}$, we have $B_*=O_{\tau,\zeta}(r)$, and the lower bound follows directly from nonnegativity of the code length. This bound allows arbitrary quantum memory and holds for all query distributions with uniform, pairwise independent labels, including the uniform distribution on the finite query set constructed from cubic polynomials in \reftextblue{Appendix~\ref{sec:menu}}.

When either resource is absent, we use a single kernel and the empty codeword as in \reftextblue{Section~\ref{sec:virtual}}. The same argument gives $B_*=O_{\tau,\zeta}(r)$, or equivalently $N=\Omega_{\tau,\zeta}(d\sqrt r/\eps)$.

\begin{proof}[Proof of \reftextblue{Theorem~\ref{th:main}}]
For uniform, pairwise independent labels, the group sizes satisfy the condition of \reftextblue{Section~\ref{sec:framework}}. The argument in \reftextblue{Section~\ref{sec:copies}} and the short-reply estimate in this subsection therefore give the lower bounds on copy complexity and reply length, respectively. The memory lower bound in \reftextblue{Section~\ref{sec:memory}} uses four-wise independence to control the probability of simultaneous collisions for two pairs of coordinates. A single protocol, described in \reftextblue{Sections~\ref{sec:protocol}} through \reftextblue{\ref{sec:upper-analysis}}, attains both upper bounds.
\end{proof}

\section{Resource costs in a single run and the threshold for query set size}\label{sec:pay}

\subsection{Joint probability bound under four-wise independent labels}\label{sec:jointbound}

The distinction between peak and expected costs also arises in quantum measurement compression~\cite[Eqs.~(7)--(8)]{cope}. For our joint task, bounds on the probability of low-cost runs yield lower bounds on expected resource costs. We consider both the conditional expectation over the set $\mathcal D$ of qualifying pairs and the unconditional expectation over all inputs, queries, and protocol randomness. The Haar-averaged input state for the latter is $I_{\mathcal H_N}/D_N$.

\begin{corollary}[Joint resource lower bound under four-wise independent labels]\label{cor:pay}
Fix $0<\tau<1$ and $0<\zeta\le1$. Suppose $d\ge r\to\infty$, $\eps\to0$, and $D_*\to\infty$, and assume that the coordinate labels are uniform and four-wise independent. For every sequence of protocols with $\rho\ge\zeta$ and every fixed $0<\gamma<1$, we have
\[
 \Pr\!\left\{
 \mathcal D,\,
 q(T)\ge(1-\gamma)Q_*,\,
 \ell(M)\ge(1-\gamma)B_*
 \right\}
 \ge\rho(1-\tau)-o(1).
\]
Thus \reftextblue{Eq.~\eqref{eq:bothpay}} holds.

Moreover, for both $X=q(T)/Q_*$ and $X=\ell(M)/B_*$, we have
\[
 \E[X\mid\mathcal D]\ge1-\tau-o(1),
 \qquad
 \E X\ge\rho(1-\tau)-o(1)
 \ge\zeta(1-\tau)-o(1).
\]
The conditional expectation averages over all qualifying input--query pairs and the corresponding protocol randomness.
\end{corollary}

\begin{proof}
For the actual joint measurement, define
\[
 E_q=\{q(T)<(1-\gamma)Q_*\},\quad
 E_b=\{\ell(M)<(1-\gamma)B_*\},\quad J_0=\mathcal D\cap U\cap V .
\]
Remove from $J_0$ all runs in which either cost falls below its threshold. Applying a union bound and dropping the qualification condition in both subtracted terms gives
\begin{equation}\label{eq:jointunion}
 \Pr(J_0\setminus(E_q\cup E_b))\ge
 \Pr(J_0)-\Pr(U,V,E_q)-\Pr(U,V,E_b).
\end{equation}
To bound the last two terms on the right, we apply \reftextblue{Eq.~\eqref{eq:split}} twice to the same measurement, using a different list each time.

Let $q_0=\lceil(1-\gamma)Q_*\rceil-1$, so that $E_q=E(q_0)$. Since $\min\{D_*,1/\eps\}\to\infty$ implies $Q_*/d\to\infty$, the coherent term in \reftextblue{Eq.~\eqref{eq:memory-event}} satisfies
\[
 2^{q_0-Q_*+s_{\rm mem}+O(d)}\le 2^{-\gamma Q_*+s_{\rm mem}+O(d)}=o(1).
\]
For any prescribed error margin, taking $C_1,s_{\rm mem}$ sufficiently large bounds the probability of a hit outside the list by that margin.

For $E_b$, the relation $B_*/r\to\infty$ implies that eventually $\gamma B_*>C_2r$. Hence all codewords on this event belong to the set of short codewords in \reftextblue{Section~\ref{sec:peakrates}}. By \reftextblue{Eq.~\eqref{eq:short}}, the list and truncation errors can be made arbitrarily small. The count test error is $O(1/A)$ for both low-cost events.

Substitute \reftextblue{Eq.~\eqref{eq:good}} into \reftextblue{Eq.~\eqref{eq:jointunion}} and enlarge $J_0$ on the left to $\mathcal D$. Given any $\omega>0$, first choose $K,A$ so that the total error from Markov's inequality and the count test is less than $\omega/3$. Then choose the parameters for the posterior list and the virtual query separately. Across the two bounds, the remaining errors that persist as the dimension increases can thus be made to sum to less than $\omega/3$. With these parameters fixed, the other terms sum to less than $\omega/3$ in sufficiently large dimensions. Since $\omega$ is arbitrary, \reftextblue{Eq.~\eqref{eq:bothpay}} follows.

On the joint event, $X\ge1-\gamma$, so $\E[X\mathbf1_{\mathcal D}]\ge(1-\gamma)[\rho(1-\tau)-o(1)]$. Since $X\ge0$ and $\rho\ge\zeta$,
\[
 \E X-\rho(1-\tau)\ge-\gamma-o(1),\qquad
 \E[X\mid\mathcal D]-(1-\tau)\ge-\gamma-o(1).
\]
Taking the limit inferior of each difference and then letting $\gamma\downarrow0$ gives the stated lower bounds on the expectations.
\end{proof}

When $N\eps/(d+r^{3/2})\to\infty$, \reftextblue{Proposition~\ref{prop:mean-attainability}} in \reftextblue{Appendix~\ref{app:means}} gives a protocol that simultaneously attains both expectation bounds and the coefficient in the joint probability bound.

\subsection{Necessity of the threshold for query set size and selective storage}\label{sec:select}

With the parameters of \reftextblue{Theorem~\ref{th:threshold}}, consider any sequence of query sets $(\mathcal M_k)$. Suppose that $m=|\mathcal M_k|\le Ck$ along a subsequence for some fixed $C\ge1$. We construct uniform protocols for which \reftextblue{Eq.~\eqref{eq:bothpay}} fails along this subsequence at $\gamma=1/2$.

With probability $1-\alpha$, the laboratory runs the protocol with both resources from \reftextblue{Sections~\ref{sec:protocol}} and \reftextblue{\ref{sec:delivery}}. With probability $\alpha$, it chooses a uniformly random subset $S$ of $s$ queries before disclosure and coherently stores the corresponding tuple of counts. In the latter branch, if $g\in S$, it simulates the protocol in \reftextblue{Section~\ref{sec:all}} with $m=1$. If $g\notin S$, it uses a predetermined query in $S$ for pure-state estimation and returns a fixed histogram with total count $N$.

Only a miss requires the total variation bound of $1$. Since the overall probability of a miss is $\alpha(1-s/m)$, the selective storage probability $\alpha$ can exceed $\tau$. This construction draws on a parent measurement that randomly selects a setting and returns a null outcome for the other settings~\cite[App.~E, Eqs.~(E1)--(E2)]{loss}. Here $s$ may grow with the dimension.

\paragraph{Subset size and mixing probability.}
Let
\[
 s=\min\{m,\lfloor k/32\rfloor\},\quad
 \delta=1/(64C),\quad
 \alpha=\tau+\tfrac12\tau(1-\tau)\delta,\quad \tau'=\tau\delta/4 .
\]
For sufficiently large $k$, we have $s\ge1$. Conditional on selective storage, each query has hit probability $s/m\ge\delta$. Since $N\eps/(d+r^{3/2})\sim(\log_2 k)/2$, the available copies suffice for both the uniform protocol and the single-query protocol to meet the total variation tolerance $\tau'$.

Stack the grouping matrices for the queries in $S$ to form $F$. Given the signal batch size $J$, the laboratory applies the operator density $V_\phi|x\rangle=e^{-\mathrm i x\cdot\phi}|Fx\rangle$, records $\phi$, and stores the count tuple. The characters of distinct occupation vectors are orthogonal under integration over $\phi$, so $\int V_\phi^\dagger V_\phi\,d\phi=I$.

When $g\in S$, the laboratory performs a pointer measurement on the corresponding counts, followed by a Fourier measurement on the entire tuple. Let $c_x$ and $W_{g,z}(Gx)$ denote the signal batch and pointer amplitudes, respectively. The joint amplitude for the two phase readings $\phi,\psi$ and the pointer reading $z$ is
\[
 \sum_x c_x W_{g,z}(Gx)e^{-\mathrm i x\cdot(\phi+F^\top\psi)}.
\]
For fixed $\psi$, the translation $\chi=\phi+F^\top\psi$ preserves Haar measure on the torus. Integrating over $\psi$ shows that $(z,\chi)$ has exactly the joint distribution of the single-query protocol. \reftextblue{Appendix~\ref{app:coherent}} gives the full conditional distribution calculation, and \reftextblue{Supplementary Section~\SIref{app:selectcheck}{S3}} reports the numerical verification.

\paragraph{Memory cost.}
If the supply of copies is insufficient, $q_S=0$. Otherwise, the signal batch has size $J\le N$ and only the count tuple occupies quantum memory across disclosure. Hence
\begin{equation}\label{eq:charge}
 q_S\le\left\lceil s\log_2\binom{J+r-1}{r-1}\right\rceil
 \le 1+s(r-1)\log_2\!\frac{e(N+r-1)}{r-1}.
\end{equation}
The laboratory knows $J$ before disclosure. For a predetermined memory budget, we may replace the signal batch size by $N$ in the upper bound. The laboratory samples the corrected histogram and sends its full index. The length $\ell(M)$ includes flags and placeholder codewords.

By \reftextblue{Eq.~\eqref{eq:rates}}, we have $D_*\sim k/\log_2 k$ and $Q_*\sim k^3(\log_2 k)/2$. The logarithm in the last term of \reftextblue{Eq.~\eqref{eq:charge}} is $2\log_2 k+O(\log\log k)$, so $s\le k/32$ yields $q_S/Q_*\le1/8+o(1)$.

\paragraph{Uniform guarantee and joint probability.}
Fix $(v,g)$ and average over all cases, including any shortfall in the supply of copies. The expected infidelity is at most $\eps$ both in the branch with both resources and for every fixed subset $S$ in the selective storage branch. The total variation error is at most $\tau'$ in the branch with both resources and on a hit, and at most $1$ on a miss. Convexity of total variation distance gives
\begin{align*}
 t(v,g)&\le\tau'+\alpha(1-s/m)\le\tau'+\alpha(1-\delta)\\
 &=\tau-\tau\delta\big[3/4-(1-\tau)(1-\delta)/2\big]\le\tau-\tau\delta/4 .
\end{align*}
Thus every pair $(v,g)$ qualifies and $\rho=1$. Under selective storage, $q_S<Q_*/2$, so $\Pr(q(T)<Q_*/2)\ge\alpha$. Taking $\gamma=1/2$, the event in \reftextblue{Eq.~\eqref{eq:bothpay}} has probability at most $1-\alpha$, which falls below $1-\tau$ by a fixed positive amount.

If $\Lambda_k/k$ does not tend to infinity, it is bounded along a subsequence. For any sequence of query sets satisfying the size constraint, we use the preceding construction along this subsequence and a uniform protocol elsewhere. This proves necessity.

\subsection{A block query construction for both resource bounds}\label{sec:threshold}

\paragraph{Block construction.}
Write $h=d/r$, let $\Lambda$ be the upper bound on the number of queries, and suppose $h,r,\Lambda/h\to\infty$. Set
\[
 a=\left\lfloor\min\{(\Lambda/h)^{1/4},h^{1/4},r^{1/4}\}\right\rfloor,\quad
 B=\lfloor r/a\rfloor,\quad p_0=\lceil d/B\rceil,\quad m=\lceil ha^3\rceil .
\]
Then $a\to\infty$ and $p_0\sim ha$, and $ha^4\le\Lambda$ implies that eventually $m\le\Lambda$. Partition the coordinates into $B$ blocks, at least one of length $p_0$ and the rest of the same length or of length $p_0-1$. Each block uses the restriction of the same map $f:[p_0]\to[a]$ to its coordinates. We then map the local labels into disjoint alphabets for the different blocks. This assigns $aB$ labels and leaves $r-aB<a$ unused.

\begin{lemma}[A block query set with bounds on contraction and centered second moments]\label{lem:blocklist}
Under the preceding assumptions, for all sufficiently large dimensions there exist $m$ distinct queries of the specified block form whose choice depends only on $d,r,\Lambda$. Each query uses all $aB$ assigned labels, and each assigned label has a preimage of size between $h/3$ and $3h$.

If $g$ is drawn uniformly from this set, its grouping matrix $G$ satisfies
\begin{align}
 \sup_{z\in\mathbb R^d\setminus\{0\}}
 \Pr_g\{\|Gz\|<\|z\|/2\}
 &=O(a^{-1/2}),\label{eq:oneball}\\
 \E_g\|G\widetilde w\|^2
 &\le C\|\widetilde w\|^2,\label{eq:oneupper}
\end{align}
where \reftextblue{Eq.~\eqref{eq:oneupper}} holds for every complex vector $\widetilde w\in\dd$ whose coordinates sum to zero within each block.
\end{lemma}

Both estimates follow from the same family of random local maps. Let $F_f$ denote the local grouping matrix and $A_f=(I-\mathbf1\mathbf1^\top/a)F_f$ its centered version. \reftextblue{Appendix~\ref{sec:listjoint}} uses a net on the unit sphere to select a list such that
\[
 \sup_{\|v\|=1,\ v\in\mathbb R^{p_0}}
 \E_f(\|A_fv\|-1)^2=O(a^{-1/2}).
\]
Since the blocks use disjoint label sets, the squared norm after grouping is the sum of the squared norms over the blocks. Pad the shorter blocks with zeros, apply the preceding bound to each block, and sum. The reverse triangle inequality and Markov's inequality then give \reftextblue{Eq.~\eqref{eq:oneball}}. On vectors whose coordinates sum to zero in each block, $F_f$ and $A_f$ agree. Applying the bound separately to the real and imaginary parts gives \reftextblue{Eq.~\eqref{eq:oneupper}}.

\begin{proof}[Proof of sufficiency in \reftextblue{Theorem~\ref{th:threshold}}]
Set $h=k$ and $\Lambda=\Lambda_k$. The upper bound on group size gives $\sum_j k_j^2\le 3d^2/r$, so the count test applies. Here $D_*\sim k/\log_2 k\to\infty$. Using the events $E_q,E_b$ from \reftextblue{Corollary~\ref{cor:pay}}, we bound the two exceptional probabilities separately for the same block query set.

\emph{Low-memory event.} The comparison measurement weights are fixed before disclosure, so we can first apply \reftextblue{Eq.~\eqref{eq:oneball}} to each fixed difference vector. For $\|x-y\|^2>C_1b$, the Gaussian kernel is at most $e^{-C_1/4}$ on the event $\|G(x-y)\|\ge\|x-y\|/2$. Combining the weight bound for nearby pairs with \reftextblue{Eq.~\eqref{eq:block-memory-event}} gives
\[
 \Pr(U,V,E_q)\le 2^{-\gamma Q_*+s_{\rm mem}+O(d)}
 +2e\sqrt{2^{-s_{\rm mem}}+O(a^{-1/2})+e^{-C_1/4}}+O(A^{-1}).
\]
With the auxiliary parameters fixed, $Q_*/d\to\infty$ and $a\to\infty$. Both the first term and the contraction probability under the square root tend to zero.

\emph{Short-reply event.} Take $0<\nu<\min\{\gamma/100,1/128\}$ and set $I=\{i:p_i\ge c/d\}$. For inputs with $|I^c|\le\nu d$, form $\widetilde w$ by subtracting the mean $v_L$ from the retained phase factors within each block $L$ and setting all other coordinates to zero. By \reftextblue{Eqs.~\eqref{eq:phaseenergy}} and \reftextblue{\eqref{eq:oneupper}},
\[
 \E_{g'}\|G'\widetilde w\|^2\le C\|\widetilde w\|^2\le 8CKd\eps/c.
\]
Integrating against the squared modulus of the fixed dual function bounds the average truncation loss on $\|G'\widetilde w\|^2>C_2d\eps$ by $8CK/(cC_2)$.

At least $h/3$ coordinates map to each assigned label. At most $6\nu r$ assigned labels have fewer than $h/6$ retained coordinates. We call the remaining assigned labels effective. Discarding blocks with fewer than $a/2$ effective labels removes at most $12\nu r$ additional labels. Each remaining block contains at least $ah/12$ retained coordinates. By the bound on squared phase deviations, at most $O(B\eps)$ of these blocks satisfy $|v_L|<3/4$.

Partition the phase region according to the set of surviving blocks. In a cell with $t_0$ blocks and $s$ effective groups, fix one reference group per block and rotate the other effective groups separately. After excluding the unassigned labels and the reference groups, the number of independent rotation directions satisfies
\begin{equation}\label{eq:joint-directions}
 s'=s-t_0\ge r-a-18\nu r-O(r\eps)-B\ge(1-\gamma/2)r.
\end{equation}
The last step uses $a=o(r)$ and $B=o(r)$. By the blockwise phase volume estimate in \reftextblue{Appendix~\ref{app:shortreply}}, the normalized projected mass in each cell is at most $C^rD_*^{-s'/2}$. Accounting for at most $2^B$ cells and all short codewords gives
\[
 2^{(1-\gamma)B_*+O(r)}D_*^{-(1-\gamma/2)r/2}
 \le 2^{O(r)-(\gamma r/4)\log_2 D_*}=o(1).
\]
The implicit constant in $O(r)$ is independent of the number $a$ of local labels and the number $B$ of blocks. Both probability bounds hold uniformly over protocols that may depend on the entire public query set. For any prescribed error margin, first choose $K,A$ sufficiently large, then choose the respective auxiliary constants as in \reftextblue{Appendices~\ref{app:shortalloc}} and \reftextblue{\ref{app:shortreply}}. Applying \reftextblue{Eqs.~\eqref{eq:good}} and \reftextblue{\eqref{eq:jointunion}}, letting $k\to\infty$, and then sending the margin to zero gives \reftextblue{Eq.~\eqref{eq:bothpay}}.

Finally, fix the same query set and vary the number of copies. For every feasible $N$, \reftextblue{Appendix~\ref{app:shortalloc}} gives the lower bound $\Omega(d\sqrt r/\eps)$ for the restricted models. Copy splitting matches this bound up to a constant factor. For the model with both resources, the common lower bound and the uniform protocol give $\Theta((d+r^{3/2})/\eps)$. Substituting $d=k^3,r=k^2$ yields a ratio of $\Theta(k)$.
\end{proof}

\section{Conclusions and open problems}\label{sec:discussion}

We have shown that, for a jointly measurable family of grouped measurements, quantum memory and a single classical reply together can reduce the number of copies required for pure-state estimation and histogram simulation by a factor of $\Theta(d^{1/3})$. For uniform, four-wise independent labels, we have also determined the leading terms of the peak memory cost and peak reply length and given a protocol that attains both upper bounds simultaneously. Under the parameters of \reftextblue{Theorem~\ref{th:threshold}}, $\Theta(k)$ queries suffice for the largest asymptotic separation in copy complexity. Forcing both costs to approach their respective leading terms in the same run requires $\omega(k)$ queries.

\paragraph{Structure of the query set.}
A single measurement suffices for all relabelings of a given partition, whereas a Walsh query set of the same size can attain the worst-case copy complexity. One open problem is to identify combinatorial or geometric parameters that characterize the copy complexity of a given query set. For block query sets, another is to strengthen the reply length lower bound to $B_*-O(r)$ while preserving the threshold for query set size.

\paragraph{Finite budgets and coverage.}
When $D_*$ is bounded, the leading terms for memory and reply length are $O(d)$ and $O(r)$, respectively, both within the corresponding additive errors. \reftextblue{Appendix~\ref{sec:finite}} gives the exact trade-off for a single copy. For an arbitrary number of copies, the optimal resource costs and the rate at which coverage decays when budgets fall below the thresholds remain open problems.

\phantomsection
\addcontentsline{toc}{section}{Acknowledgements}
\section*{Acknowledgements}
Xiaoxing Liu acknowledges financial support from the Major Program of the National Social Science Fund of China (Grant No.~24\&ZD117).

\phantomsection
\addcontentsline{toc}{section}{Author Contributions}
\section*{Author Contributions}
Zhiyi Wang formulated the research question, led the theoretical analysis, and drafted the manuscript.
Xiaorui Xue contributed to the analysis, checked the derivations, and helped revise the manuscript.
Xiaoxing Liu supervised the study, contributed to the interpretation of the results, and revised the manuscript.

\paragraph{Use of artificial intelligence.}
The authors used ChatGPT (OpenAI) to help organize the argument, identify potential errors and inconsistencies, refine the English prose, check references, and prepare the \LaTeX{} layout. The authors take full responsibility for the content of the manuscript.
\phantomsection

\par\medskip
\phantomsection

\clearpage

\appendix

\normalsize
\counterwithin{table}{section}
\renewcommand{\theHtable}{appendix.\thesection.\arabic{table}}
\setlength{\abovedisplayskip}{5pt plus 2pt minus 1pt}
\setlength{\belowdisplayskip}{5pt plus 2pt minus 1pt}

\section{Auxiliary lemmas and error analysis for the upper bounds}\label{app:estimates}

This appendix gives the technical proofs for the protocols in \reftextblue{Section~\ref{sec:channel}}. We first bound the total variation error of sample amplification. For the finite-rank transform, we then bound the rank, the moments of the count offset, and the overlap under simultaneous shifts, and verify completeness of the associated quantum instrument. We use these results to analyze the expected infidelity and the error in the histogram distribution for the protocol with both resources and for the protocol that jointly measures multiple queries. Unless otherwise stated, we use the parameter choices and distributional conventions of the main text.

\subsection{Single-step sample amplification and cumulative error}\label{app:repair}

Consider one step of sample amplification in \reftextblue{Section~\ref{sec:baseline}}~\cite[Lemma~3.4]{feld}. Draw $j\ge1$ independent observations from a discrete distribution $P$ with support size $k\le r$. Select one observation uniformly at random, duplicate it, and uniformly shuffle the resulting $j+1$ observations. Write $Q_{j+1}$ for the distribution of the amplified ordered sample and $P_{j+1}=P^{\otimes(j+1)}$ for the ideal product distribution.

After shuffling, the two positions occupied by the duplicated observation form a uniformly random unordered pair. Thus the likelihood ratio under $P_{j+1}$ is
\[
 \frac{dQ_{j+1}}{dP_{j+1}}(Y)=\binom{j+1}{2}^{-1}
 \sum_{u<v}\frac{\mathbf1_{\{Y_u=Y_v\}}}{P(Y_u)}.
\]
Each summand has mean $1$ and second moment $k$. If two pairs of positions share exactly one position, conditioning on the observation at that position makes the two summands independent, each with conditional mean $1$. Summands for disjoint pairs are independent, so the variance of the likelihood ratio is $(k-1)/\binom{j+1}{2}$. The Cauchy--Schwarz inequality gives
\[
 \TV(Q_{j+1},P_{j+1})\le\tfrac12\sqrt{(k-1)/\tbinom{j+1}{2}}
 \le\sqrt{\frac{r-1}{2j(j+1)}}.
\]
Each amplification kernel is nonexpansive in total variation distance. Summing the one-step bounds for $j=n,\ldots,N-1$ by the triangle inequality and then taking counts gives \reftextblue{Eq.~\eqref{eq:amplify}}.

\subsection{Finite-rank transform and quantum compression}\label{app:kernel}

We use the window width $K=2k+1$, bandwidth $M_{\rm w}$, normalized sine window $w$, and nonnegative even function $h$ from \reftextblue{Section~\ref{sec:transform}}. The local transform matrix is
\[
 A(j,l)=\frac{w(j)w(l)h(l-j)}{Z},
 \qquad \|A\|_{\rm F}=1.
\]
We bound the rank of the local matrix, the fourth moment of the count offset, and the overlap under a simultaneous shift. We extend all window functions by zero outside their support.

\paragraph{Matrix rank and kernel decay.}
When $K\le M_{\rm w}$, we have $h(n)=\mathbf1_{\{n=0\}}$, so $A$ is diagonal with rank at most $K$. When $K>M_{\rm w}$,
\[
 h(n)=
 \left|
 \frac1{M_{\rm w}}
 \sum_{a=0}^{M_{\rm w}-1}
 e^{\pi\mathrm i an/K}
 \right|^4.
\]
Expanding the fourth power of the modulus in a Fourier series gives frequencies in the integer interval
\[
 \{-2(M_{\rm w}-1),\ldots,2(M_{\rm w}-1)\}.
\]
For each frequency $a$, the corresponding matrix component factors as
\[
 w(j)w(l)e^{\pi\mathrm i a(l-j)/K}
 =
 \bigl(w(j)e^{-\pi\mathrm i aj/K}\bigr)
 \bigl(w(l)e^{\pi\mathrm i al/K}\bigr),
\]
so its rank is at most $1$. Combining this with the support size of the window gives
\[
 \operatorname{rank}(A)
 \le\min\{K,4M_{\rm w}-3\}.
\]

Let
\[
 s_{\rm ker}=\max\{1,K/M_{\rm w}\}.
\]
When $K>M_{\rm w}$, the finite geometric sum formula gives, for $0<|n|<K$,
\[
 h(n)=
 \left|
 \frac{\sin(\pi M_{\rm w}n/(2K))}
 {M_{\rm w}\sin(\pi n/(2K))}
 \right|^4.
\]
Using $|\sin x|\le\min\{1,|x|\}$ and the lower bound $|\sin x|\ge2|x|/\pi$ for $|x|\le\pi/2$, we obtain
\[
 h(n)
 \le
 \min\left\{
 1,\left(\frac{K}{M_{\rm w}|n|}\right)^4
 \right\}
 \le C(1+|n|/s_{\rm ker})^{-4}.
\]
For $|n|\le s_{\rm ker}/4$, the angles in both numerator and denominator lie in the range of the linear sine bounds above. Hence there is an absolute constant $c>0$ such that $h(n)\ge c$. At $n=0$, the claim follows directly from $h(0)=1$. The same upper and lower bounds hold in the diagonal case $K\le M_{\rm w}$.

The kernel decay implies
\[
 \sum_{|n|<K}h(n)^2\le Cs_{\rm ker},
 \qquad
 \sum_{|n|<K}n^4h(n)^2
 \le Cs_{\rm ker}^5\mathbf1_{\{K>M_{\rm w}\}}.
\]

\paragraph{Normalization constant and fourth moment of the count offset.}
By $\|A\|_{\rm F}=1$,
\[
 Z^2=
 \sum_{|n|<K}h(n)^2
 \sum_jw(j)^2w(j+n)^2.
\]
The sine window satisfies $\|w\|_\infty\le CK^{-1/2}$ and $\sum_jw(j)^2=1$. Thus, for any integer $n$,
\[
 \sum_jw(j)^2w(j+n)^2
 \le\|w\|_\infty^2
 \le\frac CK.
\]
Combining this with the bound on the sum of squares of the kernel gives
\[
 Z^2\le\frac{C}{K}\sum_{|n|<K}h(n)^2
 \le C'\frac{s_{\rm ker}}{K}.
\]

For integer pairs $(j,n)$ with $|j|\le K/8$ and $|n|\le s_{\rm ker}/8$, the bound $s_{\rm ker}\le K$ implies $|j+n|\le K/4$. In this range, $w(j)$ and $w(j+n)$ are both at least $c/\sqrt K$, and $h(n)\ge c$. There are $\Omega(Ks_{\rm ker})$ such pairs, so
\[
 Z^2
 \ge
 \sum_{\substack{|j|\le K/8\\|n|\le s_{\rm ker}/8}}
 h(n)^2w(j)^2w(j+n)^2
 \ge c'\frac{s_{\rm ker}}K.
\]
Together these bounds give
\begin{equation}\label{eq:kernel-normalization}
 Z^2\asymp\frac{s_{\rm ker}}K.
\end{equation}

Under the joint probability mass function $\Pr(j,l)=A(j,l)^2$, let $n=l-j$. The estimates for the normalization constant and the weighted sum of squares give
\begin{align*}
 \E(l-j)^4
 &=
 \frac1{Z^2}
 \sum_{|n|<K}
 n^4h(n)^2
 \sum_jw(j)^2w(j+n)^2\\
 &\le
 \frac{C}{Z^2K}
 s_{\rm ker}^5\mathbf1_{\{K>M_{\rm w}\}}\\
 &\le
 C's_{\rm ker}^4\mathbf1_{\{K>M_{\rm w}\}}\\
 &=
 C'\left(\frac{K}{M_{\rm w}}\right)^4
 \mathbf1_{\{K>M_{\rm w}\}}.
\end{align*}
This proves \reftextblue{Eq.~\eqref{eq:four}}. Moreover, $A(-j,-l)=A(j,l)$, so the distributions of $j,l$ and of $l-j$ are all symmetric about zero.

\paragraph{Overlap loss under a simultaneous shift.}
Shifting both matrix indices together preserves their difference $l-j$. It therefore suffices to bound the change in the product of the sine windows under a unit shift. The sine difference formula and the endpoint values of the window give
\[
 \|w\|_\infty\le CK^{-1/2},
 \qquad
 \sup_j|w(j+1)-w(j)|
 \le CK^{-3/2}.
\]
The difference bound also holds at the boundary of the support after extension by zero. Hence
\begin{align*}
 &|w(j)w(l)-w(j+1)w(l+1)|\\
 &\qquad\le
 |w(j)-w(j+1)|\,|w(l)|
 +|w(j+1)|\,|w(l)-w(l+1)|\\
 &\qquad\le CK^{-2}.
\end{align*}
For each fixed difference $n=l-j$, at most $O(K)$ index pairs contribute, and the contribution vanishes for $|n|\ge K$. Since the matrix has unit Frobenius norm,
\begin{align*}
 1-\sum_{j,l}A(j,l)A(j+1,l+1)
 &=
 \frac12\sum_{j,l}
 \bigl(A(j,l)-A(j+1,l+1)\bigr)^2\\
 &=
 \frac1{2Z^2}\sum_{j,l}h(l-j)^2
 \bigl(w(j)w(l)-w(j+1)w(l+1)\bigr)^2\\
 &\le
 \frac{C}{Z^2K^3}
 \sum_{|n|<K}h(n)^2\\
 &\le
 \frac{Cs_{\rm ker}}{Z^2K^3}
 \le\frac{C'}{K^2}.
\end{align*}
The last step uses \reftextblue{Eq.~\eqref{eq:kernel-normalization}}. This proves \reftextblue{Eq.~\eqref{eq:smooth}}. For $K=1$, the local matrix has just one nonzero entry, the count offset is zero, and the overlap loss under a simultaneous shift is $1$, so the same conclusions hold.

\paragraph{Completeness of the quantum instrument and dimension of its image.}
Consider the Kraus operators $K_{\mathbf t,\phi}$ in \reftextblue{Eq.~\eqref{eq:instrument}}. For any two feasible occupation vectors $x,x'$, Fourier orthogonality gives
\[
 \int_{\mathbb T^d}
 e^{\mathrm i(x-x')\cdot\phi}\,d\phi
 =
 \mathbf1_{\{x=x'\}},
\]
where $d\phi$ denotes normalized Haar measure. Integration over $\phi$ thus eliminates all cross terms between distinct occupation vectors. For fixed $x$, summing over the shift vector $\mathbf t$ and output index $y$ gives
\begin{align*}
 \sum_{\mathbf t,y}
 \prod_{i=1}^d
 A_i(x_i-t_i,y_i-t_i)^2
 &=
 \prod_{i=1}^d
 \sum_{j,l}A_i(j,l)^2\\
 &=\prod_{i=1}^d\|A_i\|_{\rm F}^2
 =1.
\end{align*}
Here we used the fact that for fixed $x$ the map $(\mathbf t,y)\mapsto(x-\mathbf t,y-\mathbf t)$ is a bijection on the integer lattice. This also holds for occupation vectors with zero coordinates. Hence
\[
 \sum_{\mathbf t}
 \int_{\mathbb T^d}
 K_{\mathbf t,\phi}^\dagger
 K_{\mathbf t,\phi}\,d\phi
 =I.
\]

For fixed pilot counts $X$, signal batch size $J$, and shift vector $\mathbf t$, the corresponding Kraus operator satisfies
\[
 \operatorname{rank}(K_{\mathbf t,\phi})
 \le
 \min\left\{
 \prod_{i=1}^d\operatorname{rank}(A_i),
 \binom{J+d-1}{d-1},
 \frac{\prod_{i=1}^dK_i}{\max_iK_i}
 \right\}.
\]
The first bound comes from the tensor product of the shifted row spaces of the local matrices, and the second from the dimension of the symmetric input subspace. For the third bound, choose $i_*\in\arg\max_iK_i$. Each nonzero input column must satisfy $|x_i-t_i|\le k_i$, leaving at most $K_i$ possible values for each $i\ne i_*$. Once these coordinates are fixed, the identity
\[
 x_{i_*}=J-\sum_{i\ne i_*}x_i
\]
uniquely determines the remaining coordinate. Thus there are at most $\prod_{i\ne i_*}K_i$ nonzero input columns. Multiplying each input column by a unit phase factor preserves the image, so the rank bound holds uniformly over all phase readings.

\subsection{Phase moment decomposition and expected infidelity}\label{sec:phases}

\paragraph{Coupling the finite-supply and uncapped experiments.}
Couple the uncapped experiment of \reftextblue{Section~\ref{sec:upper-analysis}} to the actual protocol by using the same batch sizes and corresponding measurement outcomes. When the total number of copies required is at most $N$, the product structure of the source gives both experiments the same joint output distribution before the reply length check. The sum of the batch sizes has distribution $\Poi(N-s_0)$, so Chebyshev's inequality gives
\[
 \Pr\{\Poi(N-s_0)>N\}
 \le\frac{N}{s_0^2}.
\]
Infidelity and total variation distance are both bounded by $1$, so the finite supply of copies adds at most $N/s_0^2$ to either error. Index overflow leaves the pure-state estimate unchanged. We first compute the expected infidelity in the uncapped experiment.

\paragraph{Phase moments at fixed signal batch size.}
Fix the pilot counts $X$ and signal batch size $J$. Write $v_i=\sqrt{p_i}e^{\mathrm i\beta_i}$, choosing the phase arbitrarily when $p_i=0$. By \reftextblue{Eq.~\eqref{eq:instrument}} and the definition of the group count pointers, the joint amplitude for measurement outcome $(\mathbf t,z,\phi,\psi)$ is
\[
 \mathcal A(\mathbf t,z,\phi,\psi)
 =
 \sum_{x,y}
 \sqrt{P_{J,p}(x)}
 e^{\mathrm i x\cdot(\beta-\phi)-\mathrm i y\cdot\psi}
 W_z(y)
 \prod_{l=1}^d
 A_l(x_l-t_l,y_l-t_l).
\]
Here we extend $P_{J,p}$ by zero outside the set of nonnegative occupation vectors with total occupation $J$ and set
\[
 W_z(y)=
 \prod_{s=1}^r
 w'_s\bigl(z_s-(Gy)_s\bigr).
\]

For $h=e_i-e_j$ with $i\ne j$, consider the phase moment
\[
 m_{ij}(X,J)
 =
 \E\!\left[
 e^{\mathrm i h\cdot(\phi+\psi-\beta)}
 \mid X,J
 \right].
\]
Multiply the squared modulus of the joint amplitude by the corresponding Fourier character and integrate over both phase readings. By the identities
\begin{align*}
 \int_{\mathbb T^d}
 e^{-\mathrm i(x-x'-h)\cdot\phi}\,d\phi
 &=\mathbf1_{\{x-x'=h\}},\\
 \int_{\mathbb T^d}
 e^{-\mathrm i(y-y'-h)\cdot\psi}\,d\psi
 &=\mathbf1_{\{y-y'=h\}},
\end{align*}
only amplitude pairs satisfying $x-x'=y-y'=h$ contribute, and the factors involving the true input phases cancel.

Summing over the pointer reading $z$ gives
\[
 \sum_zW_z(y)W_z(y-h)
 =
 \prod_{s=1}^r b'_s((Gh)_s),
 \qquad
 b'_s(v)=\sum_nw'_s(n)w'_s(n+v).
\]
If $g(i)=g(j)$, then $Gh=0$ and the product equals $1$. Otherwise, exactly two group count pointers undergo unit shifts.

For fixed feasible $x,x-h$, sum over the shift vector and the output index using the bijection $(\mathbf t,y)\mapsto(x-\mathbf t,y-\mathbf t)$. Since the two local indices shift simultaneously, the contributions from coordinates $i,j$ are, respectively,
\[
 a_i=\sum_{n,l}A_i(n,l)A_i(n+1,l+1),
 \qquad
 a_j=\sum_{n,l}A_j(n,l)A_j(n+1,l+1),
\]
and each remaining coordinate contributes $1$ by normalization. Thus
\[
 m_{ij}(X,J)
 =
 T_J(h)a_i a_j\prod_{s=1}^r b'_s((Gh)_s),
\]
where
\[
 T_J(h)=
 \sum_x\sqrt{P_{J,p}(x)P_{J,p}(x-h)}.
\]
The extension by zero to infeasible occupation vectors ensures that this decomposition also holds at the boundary of the occupation domain.

\paragraph{Finite Fourier measurements.}
Both phase measurements can use $K_i+1$ equally spaced nodes in coordinate $i$. For a fixed shift, all contributing differences of occupation numbers and auxiliary indices satisfy
\[
 |x_i-x_i'|\le K_i-1,
 \qquad
 |y_i-y_i'|\le K_i-1.
\]
In the first phase moment, the absolute value of the corresponding frequency increases by at most one. For any integer $n$ with $|n|\le K_i$, discrete Fourier orthogonality gives
\[
 \frac1{K_i+1}
 \sum_{a=0}^{K_i}
 e^{2\pi\mathrm i an/(K_i+1)}
 =
 \mathbf1_{\{n=0\}}.
\]
Thus replacing continuous phase integration by this finite grid preserves completeness of the quantum instrument, the marginal count distribution, and the first phase moments needed to compute the expected fidelity.

\paragraph{Poisson averaging and overlap of occupation distributions.}
In the uncapped experiment, $J\sim\Poi(c)$. Denote the Poisson probability mass function by
\[
 \pi_\lambda(n)=
 e^{-\lambda}\frac{\lambda^n}{n!},
 \qquad n\in\mathbb Z_{\ge0}.
\]
For any vector $x$ with total occupation $J$, we have
\[
 \Pr(J=\textstyle\sum_i x_i)P_{J,p}(x)
 =
 \prod_{i=1}^d\pi_{cp_i}(x_i).
\]
Since the coordinates of $h=e_i-e_j$ sum to zero, $x$ and $x-h$ have the same total occupation. We can therefore apply the preceding factorization to both probabilities in the geometric mean defining $T_J(h)$. Let
\[
 R(\lambda)=
 \sum_{n\ge0}
 \sqrt{\pi_\lambda(n)\pi_\lambda(n+1)}.
\]
After averaging over $J$, the Poisson masses sum to $1$ in each coordinate except $i,j$, giving
\begin{equation}\label{eq:phase}
 \E[m_{ij}(X,J)\mid X]
 =
 R(cp_i)R(cp_j)a_ia_j
 \prod_{s=1}^r b'_s((Gh)_s).
\end{equation}

For $Z\sim\Poi(\lambda)$ with $\lambda>0$, the ratio of consecutive Poisson probabilities gives
\[
 R(\lambda)=\E\sqrt{Z/\lambda}.
\]
Using $\E Z=\lambda$ and $\operatorname{Var}(Z)=\lambda$, we obtain
\begin{align*}
 1-R(\lambda)
 &=
 \frac12\E\left(1-\sqrt{Z/\lambda}\right)^2\\
 &\le
 \frac12\E(1-Z/\lambda)^2\\
 &=\frac1{2\lambda}.
\end{align*}
For $\lambda=0$, the definition gives $R(0)=0$ directly. Coordinates of zero probability carry zero weight in the sums below.

\paragraph{Decomposition of the phase error.}
Introduce an auxiliary state with the true magnitudes and the estimated phases by setting
\[
 \widetilde u_i
 =
 \sqrt{p_i}\,e^{\mathrm i(\phi_i+\psi_i)}.
\]
Conditional on $X$, its expected infidelity is
\[
 \E[1-|\langle\widetilde u,v\rangle|^2\mid X]
 =
 \sum_{i\ne j}p_ip_j
 \bigl(1-\E[m_{ij}(X,J)\mid X]\bigr).
\]
All overlap factors in \reftextblue{Eq.~\eqref{eq:phase}} lie in $[0,1]$. For any $a_1,\ldots,a_n\in[0,1]$, we have
\[
 1-\prod_{l=1}^na_l
 \le\sum_{l=1}^n(1-a_l).
\]
We can therefore bound the phase losses from the finite signal batch, the low-rank transform, and the group count pointers separately.

For the overlap of the signal batch occupation distributions, the Poisson shift bound gives
\begin{align*}
 \sum_{i\ne j}p_ip_j
 \bigl(1-R(cp_i)R(cp_j)\bigr)
 &\le2\sum_ip_i(1-R(cp_i))\\
 &\le\frac dc.
\end{align*}
For the low-rank transform, \reftextblue{Eq.~\eqref{eq:smooth}} gives
\begin{align*}
 \sum_{i\ne j}p_ip_j(1-a_ia_j)
 &\le2\sum_ip_i(1-a_i)\\
 &\le C\sum_i\frac{p_i}{K_i^2}.
\end{align*}

For the group count pointers, the sine window recurrence and the boundary conditions on its support give
\[
 b'_s(\pm1)
 =
 \cos\!\left(\frac{\pi}{2b_s+2}\right),
 \qquad
 1-b'_s(\pm1)
 \le\frac{\pi^2}{8(1+b_s)^2}.
\]
Let $P_s=(Gp)_s$. For each group $s$, the total weight of ordered coordinate transitions that change the group count is
\[
 \sum_{\substack{i,j\\g(i)=s,\ g(j)\ne s}}p_ip_j
 +
 \sum_{\substack{i,j\\g(i)\ne s,\ g(j)=s}}p_ip_j
 =
 2P_s(1-P_s).
\]
Hence
\begin{align*}
 &\sum_{i\ne j}p_ip_j
 \left[
 1-\prod_{s=1}^r
 b'_s\bigl((G(e_i-e_j))_s\bigr)
 \right]\\
 &\qquad\le
 \frac{\pi^2}{4}
 \sum_{s=1}^r\frac{P_s(1-P_s)}{(1+b_s)^2}\\
 &\qquad\le
 \frac{\pi^2}{4}
 \sum_{s=1}^r\frac{P_s}{(1+b_s)^2}.
\end{align*}
Combining these three terms and averaging over the pilot counts gives
\begin{equation}\label{eq:aux-phase-loss}
 \E[1-|\langle\widetilde u,v\rangle|^2]
 \le
 \frac dc
 +C\E\sum_{i=1}^d\frac{p_i}{K_i^2}
 +C\E\sum_{s=1}^r\frac{P_s}{(1+b_s)^2}.
\end{equation}

\paragraph{Expectation bounds for adaptive measurement widths.}
The pilot counts satisfy $X_i\sim\Poi(ap_i)$ and $X'_s\sim\Poi(aP_s)$. For $Z\sim\Poi(\lambda)$, summing the Poisson probability mass function directly gives
\[
 \E\frac1{1+Z}
 =
 \frac{1-e^{-\lambda}}{\lambda},
 \qquad \lambda>0.
\]
At $\lambda=0$, the left-hand side equals $1$, and the right-hand side is defined by continuity.

By the definition of the window width in \reftextblue{Section~\ref{sec:protocol}},
\[
 K_i=
 2\left\lfloor
 A_1\sqrt{\min\{1/\eps,D_0X_i/\sqrt r\}}
 \right\rfloor+1.
\]
When $X_i=0$, we have $K_i=1$. When $X_i>0$, using $2\lfloor x\rfloor+1\ge x$ for all $x\ge0$ gives
\[
 \frac1{K_i^2}
 \le
 \frac1{A_1^2}
 \left(
 \eps+\frac{\sqrt r}{D_0X_i}
 \right).
\]
Bounding the contributions of zero and positive counts separately gives
\begin{align*}
 \E\frac{p_i}{K_i^2}
 &\le p_ie^{-ap_i}
 +\frac{\eps p_i}{A_1^2}
 +\frac{p_i\sqrt r}{A_1^2D_0}
 \E\left[\frac{\mathbf1_{\{X_i>0\}}}{X_i}\right]\\
 &\le p_ie^{-ap_i}
 +\frac{\eps p_i}{A_1^2}
 +\frac{2p_i\sqrt r}{A_1^2D_0}
 \E\frac1{1+X_i},
\end{align*}
where we define $\mathbf1_{\{X_i>0\}}/X_i$ to be zero at $X_i=0$. Using $p_ie^{-ap_i}\le1/a$ and $p_i\E[(1+X_i)^{-1}]\le1/a$ and summing over all coordinates gives
\[
 \E\sum_{i=1}^d\frac{p_i}{K_i^2}
 \le
 C\left(
 \frac{\eps}{A_1^2}
 +\frac da
 +\frac{d\sqrt r}{A_1^2D_0a}
 \right).
\]

For the group count pointers, $b_s=\lfloor\sqrt{X'_s/\sqrt r}\rfloor$, so
\[
 (1+b_s)^2
 \ge\max\{1,X'_s/\sqrt r\}
 \ge\frac{1+X'_s}{2\sqrt r}.
\]
Hence
\[
 \E\sum_{s=1}^r\frac{P_s}{(1+b_s)^2}
 \le
 2\sqrt r\sum_{s=1}^r
 P_s\E\frac1{1+X'_s}
 \le\frac{2r^{3/2}}a.
\]
These bounds hold uniformly over all input probability vectors, including cases with zero-probability coordinates and empty groups.

\paragraph{Combining magnitude and phase errors.}
Set $y=\sqrt{X/a}$, with the square root taken coordinatewise. When the entries of $X$ have a nonzero sum, $\sqrt{\widehat p}=y/\|y\|$. The reverse triangle inequality gives
\begin{align*}
 \|\sqrt{\widehat p}-\sqrt p\|
 &\le
 \left\|\frac{y}{\|y\|}-y\right\|
 +\|y-\sqrt p\|\\
 &=
 |1-\|y\||+\|y-\sqrt p\|\\
 &\le2\|y-\sqrt p\|.
\end{align*}
When the pilot batch is empty, $y=0$, and the inequality holds for any fixed probability vector chosen as $\widehat p$. For $p_i>0$,
\[
 \E\left(\sqrt{X_i/a}-\sqrt{p_i}\right)^2
 \le
 \frac{\E(X_i/a-p_i)^2}{p_i}
 =\frac1a.
\]
When $p_i=0$, the corresponding coordinate has zero error. Hence
\[
 \E\|\sqrt{\widehat p}-\sqrt p\|^2
 \le
 4\E\|\sqrt{X/a}-\sqrt p\|^2
 \le\frac{4d}a.
\]

For unit vectors $u,v$, the trace distance between the corresponding pure states satisfies
\[
 D_{\rm tr}(u,v)
 =
 \sqrt{1-|\langle u,v\rangle|^2}
 \le\|u-v\|.
\]
Since the estimated state $u$ and the auxiliary state $\widetilde u$ have the same phases,
\[
 \|u-\widetilde u\|
 =
 \|\sqrt{\widehat p}-\sqrt p\|.
\]
Applying the triangle inequality for the trace distance between pure states and then using $(x+y)^2\le2x^2+2y^2$ gives
\begin{align*}
 1-|\langle u,v\rangle|^2
 &\le
 2\bigl(1-|\langle\widetilde u,v\rangle|^2\bigr)
 +2\|u-\widetilde u\|^2\\
 &=
 2\bigl(1-|\langle\widetilde u,v\rangle|^2\bigr)
 +2\|\sqrt{\widehat p}-\sqrt p\|^2.
\end{align*}
Combine the magnitude estimate with \reftextblue{Eq.~\eqref{eq:aux-phase-loss}} and the expectation bounds for the adaptive measurement widths. Since $D_0\ge D_*=d\sqrt r/(N\eps)$ and $a=N/\ell$,
\[
 \frac{d\sqrt r}{D_0a}
 \le\ell\eps.
\]
Finally, accounting for the error due to the finite supply of copies gives
\[
 e(v,g)
 \le
 C\left[
 \frac dc+
 \frac{d+r^{3/2}}a+
 \frac{(1+\ell)\eps}{A_1^2}
 \right]
 +\frac{N}{s_0^2}.
\]
This proves \reftextblue{Eq.~\eqref{eq:upper-infidelity}}.

\subsection{Hellinger distance under symmetric perturbations of a Poisson distribution}\label{app:dither}

\begin{proof}[Proof of \reftextblue{Lemma~\ref{lem:dither}}]
Let $Z\sim\Poi(\lambda)$ with $\lambda>0$, and write $P$ for its law. The integer-valued noise $\Xi$ is independent of $Z$ and symmetric about zero. Conditional on $|\Xi|=j$, the original and perturbed counts have the same distribution for $j=0$, while for $j>0$ the noise takes the values $\pm j$ with equal probability. Fix $j>0$.

Write $P_s=\mathcal L(Z+s)$. Shifting both distributions by $j$ reduces the comparison to $P_j$ and $Q=(P+P_{2j})/2$. For integers $s\ge0$, the likelihood ratio is $R_s(n)=dP_s/dP(n)=(n)_s/\lambda^s$, where $(n)_s$ denotes the falling factorial, taken to be zero for $s>n$. Expand $(n)_s(n)_t$ according to the number $i$ of common elements in the two ordered selections. Using $\E(Z)_u=\lambda^u$ then gives
\begin{equation}\label{eq:poisson-shift-moment}
 \E_P[R_sR_t]=\sum_{i=0}^{\min(s,t)}\binom si\binom ti i!\lambda^{-i}.
\end{equation}
Since $Q\ge P/2$, rationalizing the difference of square roots gives
\begin{align*}
 H^2(P_j,Q)&\le \E_P\left[\left((1+R_{2j})/2-R_j\right)^2\right]\\
 &=\sum_{i=2}^{2j}\left[\tfrac12\binom{2j}{i}-\binom ji\right]^2i!\lambda^{-i}
 \le \sum_{i\ge2}\frac{(4j^2/\lambda)^i}{i!}.
\end{align*}
The coefficients for $i=0,1$ vanish, and we take $\binom ji=0$ for $i>j$. If $j^2\le\lambda$, the right-hand side is $O(j^4/\lambda^2)$. If $j^2>\lambda$, we use $H^2\le1$ directly. Averaging over $|\Xi|$ and using convexity of the squared Hellinger distance in its second argument proves the claim.

\end{proof}

\subsection{Count perturbations and the probability of index overflow}\label{app:hist}

We verify the fourth moment bound in \reftextblue{Eq.~\eqref{eq:pointer-fourth}} for the combined count perturbation and bound the overflow probability of the quantization indices in \reftextblue{Section~\ref{sec:delivery}}. We first analyze the marginal histogram distribution in the uncapped experiment.

\paragraph{Marginal count distribution and conditional independence.}
To obtain the marginal histogram distribution, we integrate over the second phase reading $\psi$, eliminating the cross terms with $y\ne y'$. Since neither the quantization rule nor the group count pointers use the first phase reading $\phi$, integrating over $\phi$ eliminates the cross terms with $x\ne x'$. By the joint amplitude formula in \reftextblue{Appendix~\ref{sec:phases}}, given the signal batch size $J$, we can first draw the occupation vector $x$ from $P_{J,p}$ and then generate the corresponding shifts and output indices.

Specifically, conditional on $X,x$,
\[
 \Pr\!\left\{
 (x_i-t_i,y_i-t_i)=(j_i,l_i),\
 i\in[d]\mid X,x
 \right\}
 =
 \prod_{i=1}^dA_i(j_i,l_i)^2.
\]
Thus the index pairs are independent across coordinates, and their conditional distribution is independent of $x$. Set
\[
 \xi_i=y_i-x_i=l_i-j_i.
\]
By the central symmetry of the local matrices, conditional on $X$ each $\xi_i$ is symmetric about zero and independent of the signal occupation vector $x$ and the buffer counts $Z'$. The variables $x,y$ are summation indices in the marginal count distribution.

Denote the pointer readout error and the randomized rounding error in group $j$, respectively, by
\[
 \xi_j^{\rm ptr}=z_j-(Gy)_j,
 \qquad
 \xi_j^{\rm rnd}=\widehat z_j-z_j.
\]
Conditional on $X$, the pointer readout errors are independent across groups, with probability mass function $(w'_j)^2$ in each group. Under the randomized rounding rule of \reftextblue{Section~\ref{sec:delivery}}, for any fixed integer input, the rounding error takes each integer value in $[-b_j,b_j]$ exactly once as the offset $o_j$ ranges over $0,\ldots,L_j-1$. Thus, after averaging over the independent rounding seeds, the rounding errors are uniformly distributed over the integers in their respective intervals and are independent of the variables before rounding.

Combining the three errors gives
\begin{equation}\label{eq:noise-decomposition}
 \widehat z=Gx+\Xi,\qquad
 \Xi_j=
 \sum_{i:g(i)=j}\xi_i+
 \xi_j^{\rm ptr}+
 \xi_j^{\rm rnd}.
\end{equation}
Conditional on the pilot counts $X$ and after averaging over the rounding seeds, the error terms above are mutually independent with mean zero. The combined perturbations $\Xi_j$ are also independent across groups. The representation by independent uniform rounding errors holds after averaging over the seeds. Conditioning further on the full classical record $T$ fixes the rounding offsets.

\paragraph{Fourth moment of the combined count perturbation.}
Assume $A_1\ge1$. The parameter choices in \reftextblue{Section~\ref{sec:protocol}} give
\[
 k_i=
 \left\lfloor
 A_1\sqrt{\min\{1/\eps,D_0X_i/\sqrt r\}}
 \right\rfloor,
 \qquad
 K_i=2k_i+1,\qquad
 M_{\rm w}=2\lceil A_1\sqrt{D_0}\rceil.
\]
When $X_i<\sqrt r$,
\[
 k_i\le\lceil A_1\sqrt{D_0}\rceil-1,
\]
so $K_i\le M_{\rm w}$, the local matrix is diagonal, and the count offset $\xi_i$ vanishes identically. When $K_i>M_{\rm w}$, we necessarily have $X_i\ge\sqrt r$ and
\[
 \frac{K_i}{M_{\rm w}}
 \le
 \frac{2A_1\sqrt{D_0X_i/\sqrt r}+1}
 {2A_1\sqrt{D_0}}
 \le C\sqrt{\frac{X_i}{\sqrt r}}.
\]
The last constant can be chosen independently of $A_1$ and $D_0$. By \reftextblue{Eq.~\eqref{eq:four}},
\[
 \E[\xi_i^4\mid X]
 \le
 C\frac{X_i^2}{r}
 \mathbf1_{\{X_i\ge\sqrt r\}}.
\]
Both the pointer readout error and the randomized rounding error are supported on $[-b_j,b_j]$, so
\[
 \E[(\xi_j^{\rm ptr})^4\mid X]\le b_j^4,
 \qquad
 \E[(\xi_j^{\rm rnd})^4\mid X]\le b_j^4.
\]

For any independent mean-zero random variables $Y_1,\ldots,Y_n$, expanding the fourth power and using independence gives
\begin{align*}
 \E\left(\sum_{i=1}^nY_i\right)^4
 &=
 \sum_{i=1}^n\E Y_i^4
 +6\sum_{i<j}\E Y_i^2\E Y_j^2\\
 &\le
 3\left(\sum_{i=1}^n\sqrt{\E Y_i^4}\right)^2.
\end{align*}
The last step uses $\E Y_i^2\le\sqrt{\E Y_i^4}$. Applying this estimate to the conditionally independent variables in \reftextblue{Eq.~\eqref{eq:noise-decomposition}} and writing $X'_j=(GX)_j$ gives
\begin{align*}
 \E[\Xi_j^4\mid X]
 &\le
 C\left(
 \sum_{i:g(i)=j}
 \frac{X_i}{\sqrt r}
 +2b_j^2
 \right)^2\\
 &\le
 C'\left(\frac{X'_j}{\sqrt r}\right)^2\\
 &=
 C'\frac{(X'_j)^2}{r},
\end{align*}
where we used $b_j^2\le X'_j/\sqrt r$.

When $X'_j<\sqrt r$, every coordinate in the group satisfies $X_i<\sqrt r$ and $b_j=0$. Thus the count errors from the local transform, pointer readout, and randomized rounding all vanish. Combining the cases gives
\[
 \E[\Xi_j^4\mid X]
 \le
 C\frac{(X'_j)^2}{r}
 \mathbf1_{\{X'_j\ge\sqrt r\}}.
\]
This proves \reftextblue{Eq.~\eqref{eq:pointer-fourth}}. The constants can be chosen independently of $A_1$, consistent with the order in which the protocol parameters are chosen in the main text.

\paragraph{Combining the errors in the histogram distribution.}
Let $P=Gp$. Conditional on the pilot counts $X$ and after averaging over the signal batch size $J$, the reference counts $GZ'+Gx$ have independent components. Component $j$ has a Poisson distribution with mean $\lambda_j=(b_0+c)P_j$. By the conditional independence above, the combined perturbation $\Xi_j$ is independent of the corresponding reference count.

For $P_j>0$, let $\eta_j(X)$ denote the squared Hellinger distance between the conditional distributions before and after perturbation. Applying \reftextblue{Lemma~\ref{lem:dither}} and \reftextblue{Eq.~\eqref{eq:pointer-fourth}} and using the second factorial moment of $X'_j\sim\Poi(aP_j)$ gives
\[
 \E_X\eta_j(X)
 \le
 \frac{2C\E_X[X'_j(X'_j-1)]}{r\lambda_j^2}
 =
 \frac{2Ca^2}{r(b_0+c)^2}.
\]
If $P_j=0$, the reference and pilot counts are both zero almost surely, so $\eta_j(X)=0$.

By the product distribution bound in \reftextblue{Section~\ref{sec:upper-analysis}}, the total variation error due to the group count perturbations is at most
\[
 \sqrt{2\sum_j\E_X\eta_j(X)}
 =
 O\!\left(\frac a{b_0+c}\right).
\]
Adding $GX$ to the reference counts and averaging over $X$ yields independent group counts with laws $\Poi((N-s_0)P_j)$. Denote the reference total by $S$, so $S\sim\Poi(N-s_0)$. Chebyshev's inequality gives $\Pr(|S-(N-s_0)|>s_0)\le N/s_0^2$. On the complementary event, conditional on $S$, the reference counts have distribution $\Mult(S,P)$ and $N-2s_0\le S\le N$. Combining this with the sample amplification error in \reftextblue{Eq.~\eqref{eq:amplify}} shows that the law $\mathcal L_0$ in the uncapped experiment after adjusting the total satisfies
\[
 \TV(\mathcal L_0,\Mult(N,P))
 \le
 O\!\left(\frac a{b_0+c}\right)
 +\frac{N}{s_0^2}
 +O\!\left(\frac{s_0\sqrt r}{N}\right).
\]

\paragraph{Second moment of the quantization index and overflow probability.}
Under the encoding rule of \reftextblue{Section~\ref{sec:delivery}}, the quantization index depends on the count increment $z_j-(G\mathbf t)_j$. Under the marginal count distribution in the uncapped experiment, this increment can be written as
\[
 z_j-(G\mathbf t)_j
 =
 \sum_{i:g(i)=j}(y_i-t_i)
 +\xi_j^{\rm ptr}.
\]
Conditional on $X$, the terms are independent with mean zero. Since $|y_i-t_i|\le k_i$ and $|\xi_j^{\rm ptr}|\le b_j$,
\begin{align*}
 \E\!\left[
 |z_j-(G\mathbf t)_j|^2\mid X
 \right]
 &\le
 \sum_{i:g(i)=j}k_i^2+b_j^2\\
 &\le
 A_1^2D_0\sum_{i:g(i)=j}\frac{X_i}{\sqrt r}
 +\frac{X'_j}{\sqrt r}\\
 &\le
 CA_1^2D_0\frac{X'_j}{\sqrt r}.
\end{align*}
Let $L_j=2b_j+1$. The definition of the quantization index and $0\le o_j<L_j$ give
\[
 |k'_j|
 \le
 2+\frac{|z_j-(G\mathbf t)_j|}{L_j},
 \qquad
 L_j^2\ge\max\{1,X'_j/\sqrt r\}.
\]
Hence
\begin{align*}
 \E[(k'_j)^2\mid X]
 &\le
 8+\frac{2}{L_j^2}
 \E\!\left[
 |z_j-(G\mathbf t)_j|^2\mid X
 \right]\\
 &\le C(1+A_1^2D_0).
\end{align*}
This bound is independent of $X$. Averaging over the pilot counts and applying the Cauchy--Schwarz inequality gives
\[
 \E\sum_{j=1}^r|k'_j|
 \le
 \sum_{j=1}^r\sqrt{\E[(k'_j)^2]}
 \le Cr(1+A_1\sqrt{D_0}).
\]
Using $L_{\rm cap}=\lceil A_2r\sqrt{D_0}\rceil$, $D_0\ge1$, and Markov's inequality, we obtain
\begin{align*}
 \Pr_{\rm uncapped}\!\left\{
 \sum_{j=1}^r|k'_j|>L_{\rm cap}
 \right\}
 &\le
 \frac{Cr(1+A_1\sqrt{D_0})}
 {A_2r\sqrt{D_0}}\\
 &\le
 \frac{C(1+A_1)}{A_2}.
\end{align*}

Under the coupling in \reftextblue{Appendix~\ref{sec:phases}}, the two experiments can produce identical histograms whenever the supply of copies is sufficient and the quantization indices in the uncapped experiment do not overflow. Adding the probabilities of a supply shortfall and index overflow to the error bound for the uncapped experiment gives
\[
 t(v,g)
 \le
 O\!\left(\frac a{b_0+c}\right)
 +\frac{2N}{s_0^2}
 +O\!\left(\frac{s_0\sqrt r}{N}\right)
 +\frac{C(1+A_1)}{A_2}.
\]
This proves the upper bound on the total variation error of the histogram in \reftextblue{Section~\ref{sec:upper-analysis}}.

\subsection{Error bounds for the joint measurement of multiple queries}\label{app:simul}

Fix the pilot counts $X$ and the signal batch size $J$. After integration over the phase reading, the demodulated moment for the transition $u=e_i-e_j$ is
\[
 T_J(u)\prod_{\ell=1}^m\prod_{s=1}^r
 \cos\!\left(\frac{\pi}{2(1+b_{\ell s})}\right)^{|(G_\ell u)_s|}.
\]
We take each factor with zero exponent to be $1$. The formula follows from the inner product of the sine window with its unit shift, with each group whose count is unchanged contributing $1$. Let $P_{\ell s}=(G_\ell p)_s$. With weights $p_ip_j$, the total weight of ordered transitions that change the count of group $(\ell,s)$ is $2P_{\ell s}(1-P_{\ell s})$. By $1-\cos t\le t^2/2$, the total loss from all pointers is at most
\[
 \frac{\pi^2}4\sum_{\ell,s}\frac{P_{\ell s}}{(1+b_{\ell s})^2}.
\]
In the uncapped experiment, $X_{\ell s}\sim\Poi(aP_{\ell s})$. The bounds $(1+b_{\ell s})^2\ge(1+X_{\ell s})/(2\sqrt r)$ and $P_{\ell s}\E[(1+X_{\ell s})^{-1}]\le1/a$ imply that the expectation of the preceding expression is at most $\pi^2mr^{3/2}/(2a)$. This estimate allows dependence between the pilot counts for different queries. By \reftextblue{Appendix~\ref{sec:phases}}, the signal batch and the magnitude estimate contribute at most $d/c$ and $4d/a$, respectively. Combining the contributions by the triangle inequality for the trace distance between pure states and accounting for the probability of a supply shortfall gives
\[
 e(v,g_\ell)\le 2d/c+8d/a+\pi^2mr^{3/2}/a+N/s_0^2.
\]

Fix the selected query $g_\ell$. After integration over the phase, the squared modulus of each unselected pointer amplitude sums to $1$ over its readings. Thus, conditional on $X$, the selected group pointer readings are independent $\Poi(cP_{\ell s})$ counts plus independent symmetric noise. The conditional fourth moment of the noise is at most $X_{\ell s}^2\mathbf1_{\{X_{\ell s}\ge\sqrt r\}}/r$. The perturbation vanishes for zero-probability groups. For each remaining group, \reftextblue{Lemma~\ref{lem:dither}} and the bound $X_{\ell s}^2\mathbf1_{\{X_{\ell s}\ge\sqrt r\}}\le2X_{\ell s}(X_{\ell s}-1)$ give an expected squared Hellinger distance of at most $Ca^2/(rc^2)$. Summing over groups and using the total count adjustment and the coupling for the finite supply of copies from \reftextblue{Appendix~\ref{app:hist}} yields
\[
 t(v,g_\ell)\le C'a/c+2N/s_0^2+O(s_0\sqrt r/N).
\]
The bound holds separately for each of the $m$ queries, so it requires no union bound.

\section{Auxiliary proofs for the lower bounds on copy complexity and resource costs}\label{app:basic}

We prove the count test lemma and the block phase lemma from \reftextblue{Section~\ref{sec:framework}} and the comparison inequality for the square-root measurement from \reftextblue{Section~\ref{sec:memory}}. We use the occupation representation, probability distributions, and measurement notation of the main text. All integrals over tori are with respect to normalized Haar measure.

\subsection{The Dirichlet posterior and the count test}\label{app:test}

\begin{proof}[Proof of \reftextblue{Lemma~\ref{lem:test}}]
\emph{Posterior distribution and conditional moments.}
In the notation of \reftextblue{Section~\ref{sec:testprep}}, let
\[
 L=N+d,\qquad
 b=\frac{AL}{\sqrt r},\qquad
 P=Gp,\qquad
 \mu_C=\frac{G(C+\mathbf1)}L,\qquad
 a_H=\frac{H+G\mathbf1}L.
\]
In the diagonal experiment, the posterior distribution of the input probability vector given the occupation vector $C$ is $\operatorname{Dir}(C+\mathbf1)$. By the aggregation property of the Dirichlet distribution, conditional on $C,G$, the components of $P$ corresponding to nonempty groups have a Dirichlet distribution with parameter vector $L\mu_C$, and the remaining components vanish identically. Thus
\[
 \E[P\mid C,G]=\mu_C,\qquad
 \operatorname{Cov}(P\mid C,G)
 =
 \frac{\operatorname{diag}(\mu_C)-\mu_C\mu_C^\top}{L+1}.
\]

Write $k_j=|g^{-1}(j)|$. Under the original Haar distribution of the input, conditional on $G$, the components of $P$ corresponding to nonempty groups have a Dirichlet distribution with parameter vector $(k_j)_j$. Its second moment formula gives
\[
 \E_p[P_j^2\mid G]
 =
 \frac{k_j(k_j+1)}{d(d+1)}.
\]
By the contractivity of conditional expectation in $L^2$ and the second moment assumption on the group sizes,
\begin{equation}\label{eq:posterior-second}
 \begin{aligned}
 \E_{C,G}\|\mu_C\|^2
 &\le\E_{p,G}\|P\|^2\\
 &=
 \frac{d+\E_G\sum_{j=1}^r k_j^2}{d(d+1)}\\
 &\le
 \frac{d+C_0'd^2/r}{d(d+1)}
 =O(1/r).
 \end{aligned}
\end{equation}

Fix $C,G$, write $\mu=\mu_C$, and define
\[
 Y=P-\mu,\qquad
 Z=\|Y\|^2,\qquad
 S=\operatorname{diag}(\mu)-\mu\mu^\top.
\]
Let $J$ be an auxiliary random variable with $\Pr(J=j)=\mu_j$, and set $W=e_J-\mu$. Then
\[
 \E W=0,\qquad
 \E[WW^\top]=S.
\]
The Dirichlet covariance formula gives
\[
 \E[Z\mid C,G]
 =
 \frac{\tr S}{L+1}
 =
 \frac{1-\|\mu\|^2}{L+1}.
\]

To compute the conditional second moment of $Z$, we consider the fourth moments of the centered vector $Y$. Write $(x)^{\overline n}=x(x+1)\cdots(x+n-1)$ for the rising factorial, with $(x)^{\overline0}=1$. For any nonnegative integer vector $(n_j)_j$, the Dirichlet moment formula gives
\[
 \E\!\left[\prod_jP_j^{n_j}\,\middle|\,C,G\right]
 =
 \frac{\prod_j(L\mu_j)^{\overline{n_j}}}
 {L^{\overline{\sum_jn_j}}}.
\]
We may omit the zero components corresponding to empty groups. Using the representation
\[
 Y=\sum_jP_j(e_j-\mu),
\]
we expand the rising factorials in the moment formula in terms of the cycle decompositions of permutations. For any $i_1,\ldots,i_4\in[r]$, we obtain
\[
 \E\!\left[
 \prod_{t=1}^4Y_{i_t}
 \,\middle|\,C,G
 \right]
 =
 \frac1{L^{\overline4}}
 \sum_{\pi\in\mathfrak S_4}
 L^{|\mathcal C(\pi)|}
 \prod_{D\in\mathcal C(\pi)}
 \E\!\left[\prod_{t\in D}W_{i_t}\right],
\]
where $\mathcal C(\pi)$ denotes the set of cycles of the permutation $\pi$. This expansion follows from the identity $(x)^{\overline n}=\sum_{\pi\in\mathfrak S_n}x^{|\mathcal C(\pi)|}$. Factors in the same cycle share a label, and we sum independently over the labels of distinct cycles.

Since $\E W=0$, all terms corresponding to permutations with fixed points vanish. The remaining permutations consist of three products of two disjoint transpositions and six four-cycles. These contribute products of covariances and fourth moments of $W$, respectively. Thus
\begin{align*}
 &\E[Y_iY_jY_kY_l\mid C,G]\\
 &\quad=
 \frac{
 L(S_{ij}S_{kl}+S_{ik}S_{jl}+S_{il}S_{jk})
 +6\E[W_iW_jW_kW_l]
 }
 {(L+1)(L+2)(L+3)}.
\end{align*}
Setting $j=i$ and $l=k$ and summing over $i,k$ gives
\begin{equation}\label{eq:posterior-fourth}
 \E[Z^2\mid C,G]
 =
 \frac{
 L\bigl[(\tr S)^2+2\tr(S^2)\bigr]
 +6\E\|W\|^4
 }
 {(L+1)(L+2)(L+3)}.
\end{equation}

\emph{Conditional variance of the posterior squared error.}
Since $0\preceq S\preceq\operatorname{diag}(\mu)$,
\[
 \tr(S^2)
 \le\tr\bigl(\operatorname{diag}(\mu)^2\bigr)
 =\|\mu\|^2.
\]
Also,
\[
 \|W\|^2
 =
 \|e_J-\mu\|^2
 =
 1-2\mu_J+\|\mu\|^2
 \le2,
\]
so $\E\|W\|^4\le4$. Combining
\[
 \frac{L}{(L+1)(L+2)(L+3)}
 \le\frac1{(L+1)^2},
\]
with \reftextblue{Eq.~\eqref{eq:posterior-fourth}} gives
\begin{align*}
 \operatorname{Var}(Z\mid C,G)
 &=
 \E[Z^2\mid C,G]
 -\frac{(\tr S)^2}{(L+1)^2}\\
 &\le
 \frac{2\tr(S^2)}{L^2}
 +\frac{6\E\|W\|^4}{L^3}\\
 &\le
 \frac{2\|\mu\|^2}{L^2}
 +\frac{24}{L^3}.
\end{align*}
Averaging over $C,G$ and applying \reftextblue{Eq.~\eqref{eq:posterior-second}} yields
\begin{equation}\label{eq:posterior-variance}
 \E_{C,G}\operatorname{Var}(Z\mid C,G)
 =
 O\!\left(
 \frac1{rL^2}+\frac1{L^3}
 \right).
\end{equation}

\emph{Failure probability under the target distribution.}
In the target experiment, we may first draw $C\sim\Mult(N,p)$ and then set $H=GC$. Then $H$ has the target distribution $\Mult(N,Gp)$, and $a_H=\mu_C$. The squared distance in the count test is therefore exactly $Z$. Since
\[
 \E[Z\mid C,G]
 =
 \frac{1-\|\mu_C\|^2}{L+1}
 \le\frac1{L+1},
\]
failure of the test implies
\[
 Z-\E[Z\mid C,G]>\frac{b}{2L^2}.
\]
Applying Chebyshev's inequality conditionally, averaging over $C,G$, and using \reftextblue{Eq.~\eqref{eq:posterior-variance}} gives
\begin{align*}
 \Pr_{\rm tar}(V^c)
 &\le
 \frac{4L^4}{b^2}
 \E_{C,G}\operatorname{Var}(Z\mid C,G)\\
 &=
 O\!\left(\frac{L^2/r+L}{b^2}\right)\\
 &=O(A^{-2}),
\end{align*}
where the last step uses $b=AL/\sqrt r$ and $L\ge d\ge r$.

\emph{Count discrepancy in the diagonal experiment.}
In the diagonal experiment, conditional on $C,G$, the histogram $H$ reported by the protocol is independent of $P$. Conditioning further on $H$ therefore leaves the conditional distribution of $P$ and the preceding conditional moments unchanged. Define
\[
 t_0=\|GC-H\|^2,\qquad
 d_H=\mu_C-a_H=\frac{GC-H}{L}.
\]
Then $\|d_H\|^2=t_0/L^2$. We expand the count test statistic as
\begin{align*}
 L^2\left(\|P-a_H\|^2-\frac1{L+1}\right)
 &=
 L^2\left(\|P-\mu_C\|^2-\frac1{L+1}\right)\\
 &\quad+
 L^2\|d_H\|^2
 +2L^2\langle P-\mu_C,d_H\rangle\\
 &=t_0-R_1+R_2+R_3,
\end{align*}
where
\[
 R_1=\frac{L^2\|\mu_C\|^2}{L+1},
 \qquad
 R_2=L^2\bigl(Z-\E[Z\mid C,G]\bigr),
 \qquad
 R_3=2L^2\langle P-\mu_C,d_H\rangle.
\]

For the first term, \reftextblue{Eq.~\eqref{eq:posterior-second}} and Markov's inequality give
\[
 \Pr_{\rm diag}(R_1>b/8)
 \le
 \frac{8L^2}{b(L+1)}
 \E\|\mu_C\|^2
 =
 O\!\left(\frac{L}{br}\right)
 =
 O\!\left(\frac1{A\sqrt r}\right).
\]
For the second term, \reftextblue{Eq.~\eqref{eq:posterior-variance}} and Chebyshev's inequality give
\begin{align*}
 \Pr_{\rm diag}(|R_2|>b/8)
 &\le
 \frac{64L^4}{b^2}
 \E_{C,G}\operatorname{Var}(Z\mid C,G)\\
 &=O(A^{-2}).
\end{align*}

\emph{Bound on the cross term.}
Conditional on $C,G,H$, the mean of $R_3$ is zero. By the covariance formula for the Dirichlet posterior,
\begin{align*}
 \operatorname{Var}(R_3\mid C,G,H)
 &=
 \frac{4L^4}{L+1}d_H^\top S d_H\\
 &\le
 \frac{4L^4}{L+1}
 \|S\|_{\rm op}\|d_H\|^2\\
 &\le4L\|\mu_C\|_\infty t_0\\
 &\le4L\|\mu_C\|t_0,
\end{align*}
where we used $S\preceq\operatorname{diag}(\mu_C)$. When $t_0>b$, a further application of Chebyshev's inequality gives
\[
 \Pr_{\rm diag}
 \left(
 |R_3|>\frac{t_0}{8}
 \,\middle|\,C,G,H
 \right)
 \le
 \frac{256L\|\mu_C\|}{t_0}
 \le
 \frac{256L\|\mu_C\|}{b}.
\]
By the Cauchy--Schwarz inequality and \reftextblue{Eq.~\eqref{eq:posterior-second}},
\[
 \E\|\mu_C\|
 \le\sqrt{\E\|\mu_C\|^2}
 =O(r^{-1/2}).
\]
Hence
\[
 \Pr_{\rm diag}
 \left(t_0>b,\ |R_3|>t_0/8\right)
 \le
 \frac{256L}{b}\E\|\mu_C\|
 =
 O\!\left(\frac{L}{b\sqrt r}\right)
 =
 O(A^{-1}).
\]

Outside these three exceptional events, if $t_0>b$, then
\begin{align*}
 L^2\left(\|P-a_H\|^2-\frac1{L+1}\right)
 &\ge
 t_0-\frac b8-\frac b8-\frac{t_0}8\\
 &=\frac78t_0-\frac b4\\
 &>\frac58b>\frac b2.
\end{align*}
Thus the count test necessarily fails. A union bound over the three exceptional events gives
\[
 \Pr_{\rm diag}
 \bigl(V,\|GC-H\|^2>b\bigr)
 =
 O(A^{-1}).
\]
This estimate and the bound on the failure probability under the target distribution prove both assertions of the lemma.
\end{proof}

\subsection{Volume of the block phase region and frequency concentration}\label{app:phase}

\begin{proof}[Proof of \reftextblue{Lemma~\ref{lem:phase}}]
Fix the query $G$ and the corresponding disjoint coordinate blocks $I_1,\ldots,I_m$, where $k_j=|I_j|\ge cd/m$. We first bound the volume of the region of block phase rotations compatible with high fidelity. We then bound the integral of the squared modulus of the restricted amplitude using the number of frequencies at each fixed total occupation number.

\emph{Block phase rotations and the high-fidelity condition.}
To each coordinate block $I_j$ apply an independent uniform phase rotation $\lambda_j\in\mathbb T$, leaving the remaining coordinates unchanged. Denote the rotated input by $v^{(\lambda)}$, where
\[
 v_i^{(\lambda)}
 =
 \begin{cases}
 e^{\mathrm i\lambda_j}v_i,
 &i\in I_j,\\
 v_i,
 &i\notin\bigcup_{j=1}^m I_j.
 \end{cases}
\]
Unitary invariance of Haar measure allows us to introduce independent uniform rotations in the integral defining $R_{U\cap E}(S\mid G)$. Write $\lambda=(\lambda_1,\ldots,\lambda_m)$ for the rotation vector.

Fix the input $v$ before rotation and the refined measurement outcome. Write
\[
 P'_j=\|v_{I_j}\|^2
 =\sum_{i\in I_j}p_i.
\]
If the rotated input satisfies the high-fidelity condition $U$, then
\[
 \inf_{\beta\in\mathbb T}
 \|v^{(\lambda)}-e^{\mathrm i\beta}u\|^2
 =
 2-2|\langle u,v^{(\lambda)}\rangle|
 \le2\delta.
\]
Restricting the squared distance to the selected coordinate blocks gives the necessary condition
\[
 \inf_{\beta\in\mathbb T}
 \sum_{j=1}^m
 \|e^{\mathrm i\lambda_j}v_{I_j}
 -e^{\mathrm i\beta}u_{I_j}\|^2
 \le2\delta.
\]
Let $\mathcal A\subseteq\mathbb T^m$ be the set of rotation vectors satisfying this condition. A change in $\beta$ offsets a common rotation of all selected blocks. Hence $\mathcal A$ satisfies
\[
 \lambda\in\mathcal A
 \quad\Longleftrightarrow\quad
 \lambda+\alpha\mathbf1\in\mathcal A,
 \qquad \alpha\in\mathbb T.
\]
This necessary condition remains invariant under common rotations even when the selected blocks cover only a subset of the coordinates.

\emph{Discretization of the common phase.}
On $\mathbb T$, choose a uniform grid of mesh at most $\sqrt\delta$, denoted by $\mathcal N_\delta$, such that
\[
 |\mathcal N_\delta|\le C\delta^{-1/2}.
\]
For any $\lambda\in\mathcal A$, choose a common phase $\beta$ satisfying the distance condition above, and let $\beta_0\in\mathcal N_\delta$ be the grid point closest to $\beta$. Since the blocks are disjoint and $\|u\|=1$,
\begin{align*}
 \sum_{j=1}^m
 \|e^{\mathrm i\beta}u_{I_j}
 -e^{\mathrm i\beta_0}u_{I_j}\|^2
 &=
 |e^{\mathrm i\beta}-e^{\mathrm i\beta_0}|^2
 \sum_{j=1}^m\|u_{I_j}\|^2\\
 &\le\delta.
\end{align*}
By the triangle inequality,
\[
 \left(
 \sum_{j=1}^m
 \|e^{\mathrm i\lambda_j}v_{I_j}
 -e^{\mathrm i\beta_0}u_{I_j}\|^2
 \right)^{1/2}
 \le(\sqrt2+1)\sqrt\delta.
\]
Thus $\mathcal A$ lies in the union of at most $C\delta^{-1/2}$ rotation regions, each with a fixed common phase and a squared distance bound of $C\delta$.

\emph{Volume of the phase ellipsoid.}
Fix a grid point $\beta_0$. Each coordinate block is nonempty, so $P'_j>0$ almost everywhere with respect to Haar measure. Orthogonally project the target vector $e^{\mathrm i\beta_0}u_{I_j}$ onto the complex line spanned by $v_{I_j}$, and write the projection as $c_jv_{I_j}$. Set $e^{\mathrm i\alpha_j}=\operatorname{phase}(c_j)$, choosing an arbitrary unit phase when $c_j=0$.

Orthogonal projection is nonexpansive and fixes $e^{\mathrm i\lambda_j}v_{I_j}$. By the triangle and reverse triangle inequalities,
\begin{align*}
 \sqrt{P'_j}
 |e^{\mathrm i\lambda_j}-e^{\mathrm i\alpha_j}|
 &\le
 \sqrt{P'_j}
 \left(
 |e^{\mathrm i\lambda_j}-c_j|
 +\bigl|1-|c_j|\bigr|
 \right)\\
 &\le
 2\sqrt{P'_j}|e^{\mathrm i\lambda_j}-c_j|\\
 &\le
 2\|e^{\mathrm i\lambda_j}v_{I_j}
 -e^{\mathrm i\beta_0}u_{I_j}\|.
\end{align*}
Squaring and summing over the blocks gives
\[
 \sum_{j=1}^m
 P'_j|e^{\mathrm i\lambda_j}
 -e^{\mathrm i\alpha_j}|^2
 \le C\delta.
\]
Let $t_j\in[-\pi,\pi]$ be a representative of $\lambda_j-\alpha_j$ modulo $2\pi$ of minimum absolute value. Since
\[
 |e^{\mathrm i\lambda_j}-e^{\mathrm i\alpha_j}|
 \ge\frac2\pi|t_j|,
\]
every feasible angle vector satisfies
\[
 \sum_{j=1}^mP'_jt_j^2\le C'\delta.
\]
The corresponding rotation region therefore lies in a weighted Euclidean ellipsoid. Let $B_2^m$ be the Euclidean unit ball in $\mathbb R^m$. A linear change of variables bounds the normalized volume of the region by
\[
 \frac{\operatorname{vol}(B_2^m)}{(2\pi)^m}
 (C'\delta)^{m/2}
 \prod_{j=1}^m(P'_j)^{-1/2}.
\]
The volume formula for the Euclidean unit ball and Stirling's estimate give
\[
 \operatorname{vol}(B_2^m)
 =
 \frac{\pi^{m/2}}{\Gamma(m/2+1)}
 \le
 \left(\frac C{\sqrt m}\right)^m.
\]
Finally, a union bound over the common phase grid gives
\begin{equation}\label{eq:block-phase-volume}
 |\mathcal A|
 \le
 \frac C{\sqrt\delta}
 \left(C\sqrt{\frac\delta m}\right)^m
 \prod_{j=1}^m(P'_j)^{-1/2}.
\end{equation}
This volume bound depends only on the probability masses of the input blocks and is independent of the original phases and the estimate.

\emph{Frequency decomposition at fixed total occupation number.}
We use the notation for restricted amplitudes from \reftextblue{Section~\ref{sec:listsplit}}. Fix the input probability vector, the original phases, and the refined measurement outcome. For each occupation vector $x$, define
\[
 n_j(x)=\sum_{i\in I_j}x_i,\qquad
 n(x)=(n_1(x),\ldots,n_m(x)).
\]
Combining amplitudes with the same block occupation vector, write
\[
 a_n=
 \sum_{\substack{x\in S\\n(x)=n}}
 \overline z_x
 \sqrt{P_{N,p}(x)}
 e^{\mathrm i x\cdot\theta}.
\]
After the block phase rotations, the amplitude restricted to the list is
\[
 F_S(\lambda)
 =
 \sum_na_ne^{\mathrm i n\cdot\lambda}.
\]
Occupation-number components with the same block frequency remain in coherent superposition.

Let $\sigma(n)=\sum_{j=1}^m n_j$ be the total occupation number of the selected blocks. By the invariance of $\mathcal A$ under common rotations,
\begin{align*}
 \int_{\mathcal A}|F_S(\lambda)|^2\,d\lambda
 &=
 \int_{\mathcal A}\int_{\mathbb T}
 \left|
 \sum_na_ne^{\mathrm i n\cdot\lambda}
 e^{\mathrm i\sigma(n)\alpha}
 \right|^2d\alpha\,d\lambda\\
 &=
 \int_{\mathcal A}
 \sum_s
 \left|
 \sum_{\sigma(n)=s}
 a_ne^{\mathrm i n\cdot\lambda}
 \right|^2d\lambda.
\end{align*}
The last step uses Fourier orthogonality in the common rotation variable,
\[
 \int_{\mathbb T}
 e^{\mathrm i(\sigma(n)-\sigma(n'))\alpha}\,d\alpha
 =
 \mathbf1_{\{\sigma(n)=\sigma(n')\}}.
\]
Thus the cross terms between frequencies with different total occupation numbers vanish.

For each refined outcome in $E$ and each fixed total occupation number $s$, the hypothesis of the lemma allows at most $H_0$ distinct block frequencies. Applying the Cauchy--Schwarz inequality to each frequency set separately gives
\begin{align*}
 \int_{\mathcal A}|F_S(\lambda)|^2\,d\lambda
 &\le
 \int_{\mathcal A}
 H_0\sum_s\sum_{\sigma(n)=s}|a_n|^2\,d\lambda\\
 &=|\mathcal A|H_0\sum_n|a_n|^2.
\end{align*}
The bound depends only on the number of frequencies at each fixed total occupation number, with no additional factor for the number of possible totals.

\emph{Averaging over the original phases and completeness of the measurement.}
The right-hand side of \reftextblue{Eq.~\eqref{eq:block-phase-volume}} is independent of the original phases $\theta$. We can therefore substitute this volume bound before integrating over $\theta$. By orthogonality of the original occupation frequencies,
\[
 \int_{\mathbb T^d}|a_n|^2\,d\theta
 =
 \sum_{\substack{x\in S\\n(x)=n}}
 |z_x|^2P_{N,p}(x).
\]
Summing over all block frequencies yields
\[
 \int_{\mathbb T^d}\sum_n|a_n|^2\,d\theta
 =
 \sum_{x\in S}|z_x|^2P_{N,p}(x).
\]
All terms are nonnegative, so dropping the event $E$ and the list restriction $x\in S$ gives an upper bound. By completeness of the joint POVM, for each fixed input probability vector $p$,
\begin{align*}
 \int\mathbf1_E
 \sum_{x\in S}|z_x|^2P_{N,p}(x)\,d\omega
 &\le
 \sum_{x\in\mathcal X_N}
 P_{N,p}(x)\int|z_x|^2\,d\omega\\
 &=
 \sum_{x\in\mathcal X_N}P_{N,p}(x)\\
 &=1.
\end{align*}
Combining these estimates and using the inclusion of the high-fidelity rotation region in $\mathcal A$ gives
\begin{equation}\label{eq:block-integrated}
 R_{U\cap E}(S\mid G)
 \le
 H_0\frac C{\sqrt\delta}
 \left(C\sqrt{\frac\delta m}\right)^m
 \E_p\prod_{j=1}^m(P'_j)^{-1/2}.
\end{equation}

\emph{Negative half moments of the block probability masses.}
Since the coordinate blocks are disjoint, the block probability masses $(P'_1,\ldots,P'_m)$ and the total mass of the uncovered coordinates jointly have a Dirichlet distribution with parameters
\[
 k_1,\ldots,k_m,\quad
 d-\sum_{j=1}^m k_j
\]
with the last component omitted when the selected blocks cover all coordinates. Since $k_j\ge1$ for every block, the required negative half moments exist. The Dirichlet integral formula gives
\[
 \E_p\prod_{j=1}^m(P'_j)^{-1/2}
 =
 \frac{\Gamma(d)}{\Gamma(d-m/2)}
 \prod_{j=1}^m
 \frac{\Gamma(k_j-1/2)}{\Gamma(k_j)}.
\]
By Stirling's estimate for ratios of gamma functions and $m\le d$,
\[
 \frac{\Gamma(d)}{\Gamma(d-m/2)}
 \le C^m d^{m/2},
 \qquad
 \frac{\Gamma(k_j-1/2)}{\Gamma(k_j)}
 \le Ck_j^{-1/2}.
\]
The block size condition $k_j\ge cd/m$ then yields
\begin{align*}
 \E_p\prod_{j=1}^m(P'_j)^{-1/2}
 &\le
 C^m d^{m/2}\prod_{j=1}^mk_j^{-1/2}\\
 &\le
 C^m d^{m/2}
 \left(\frac{m}{cd}\right)^{m/2}\\
 &\le(C_c\sqrt m)^m.
\end{align*}
Substituting this bound into \reftextblue{Eq.~\eqref{eq:block-integrated}} gives
\begin{align*}
 R_{U\cap E}(S\mid G)
 &\le
 H_0\frac C{\sqrt\delta}
 \left(C\sqrt{\frac\delta m}\right)^m
 (C_c\sqrt m)^m\\
 &\le
 H_0C_c'^m\delta^{(m-1)/2}.
\end{align*}
The factor $m^{-m/2}$ from the volume of the angular ellipsoid cancels the factor $m^{m/2}$ from the negative half moments of the block masses. Discretizing the common phase contributes $\delta^{-1/2}$, leaving the exponent $(m-1)/2$. The constants depend only on the parameter $c$ in the lower bound on block size. The bound holds for arbitrary relative rates of growth of the dimension and decay of the error tolerance.
\end{proof}

\subsection{A query-independent comparison bound for the square-root measurement}\label{app:pg}

\begin{proof}[Proof of \reftextblue{Eq.~\eqref{eq:pg}}]
\emph{Continuous classical records and conditional memory states.}
Let $\mathcal I(B)$ be the completely positive map for the event that the preprocessing record lies in the measurable set $B$. If the dimension of the quantum register varies with the record, partition the record space into countably many measurable strata according to the qubit count specified in $T$. Within each stratum, embed the smaller output spaces isometrically into a common finite-dimensional space. We construct the conditional instrument density separately on each stratum.

Define the scalar control measure
\[
 \nu_T(B)=\tr\bigl[\mathcal I(B)^*(I)\bigr].
\]
Both the input space and the output space of the stratum are finite-dimensional. The Choi matrices of the maps $\mathcal I(B)$ therefore form a positive semidefinite matrix-valued measure that is absolutely continuous with respect to $\nu_T$. The Radon--Nikodym theorem gives a Choi matrix density that is positive semidefinite almost everywhere, hence a density $\mathcal I_t$ of completely positive maps satisfying
\[
 \mathcal I(B)(X)
 =
 \int_B\mathcal I_t(X)\,d\nu_T(t).
\]
For an input occupation state $|x\rangle$ and a record $t$, the normalized conditional memory state is given, whenever the denominator is positive, by
\[
 \rho_{t,x}
 =
 \frac{\mathcal I_t(|x\rangle\langle x|)}
 {\tr\mathcal I_t(|x\rangle\langle x|)}.
\]
On branches of zero conditional probability, choose any normalized quantum state in the corresponding output space. This reduces the analysis of continuous records and branch-dependent finite memory dimensions to finite-dimensional operator estimates at a fixed record.

\emph{The square-root measurement and a feature representation of the Gaussian kernel.}
Fix a preprocessing record $t$ and write $\rho_x=\rho_{t,x}$. In the notation of \reftextblue{Section~\ref{sec:memory}}, choose subprobability weights $\nu\le\pi_t$ that depend only on the record, and let
\[
 \Sigma_x=\nu(x)\rho_x,
 \qquad
 \Sigma=\sum_x\Sigma_x.
\]
If $\Sigma=0$, both sides of \reftextblue{Eq.~\eqref{eq:pg}} vanish. Suppose henceforth that $\Sigma\ne0$. Let $\Pi_\Sigma$ be the support projection of $\Sigma$, and restrict all negative powers to this support. Since
\[
 0\preceq\Sigma_x\preceq\Sigma,
\]
we have $\Pi_\Sigma\Sigma_x\Pi_\Sigma=\Sigma_x$. The corresponding square-root measurement has effects
\[
 E_y=\Sigma^{-1/2}\Sigma_y\Sigma^{-1/2},
 \qquad
 \sum_yE_y=\Pi_\Sigma.
\]
This measurement is fixed before disclosure. Fix any actual query $G$. The measurement $\{M_H^G\}_H$ that generates the reported histogram may depend arbitrarily on $G$.

For $\sigma>0$, consider the Gaussian kernel
\[
 k_\sigma(v,w)=
 \exp\!\left(-\frac{\|v-w\|^2}{\sigma}\right).
\]
Let $\mathsf P_\sigma$ be the centered Gaussian distribution with covariance matrix $2I_r/\sigma$. In the Hilbert space $L^2(\mathbb R^r,\mathsf P_\sigma)$, define the feature map
\[
 \Phi(v)(\omega)=e^{\mathrm i\omega\cdot v}.
\]
The characteristic function of the Gaussian distribution gives
\begin{align*}
 \langle\Phi(v),\Phi(w)\rangle
 &=
 \E_{\omega\sim\mathsf P_\sigma}
 e^{\mathrm i\omega\cdot(w-v)}\\
 &=
 \exp\!\left(
 -\frac12(w-v)^\top
 \frac{2I_r}{\sigma}(w-v)
 \right)\\
 &=k_\sigma(v,w).
\end{align*}
In particular, $\|\Phi(v)\|_2=1$ and $0<k_\sigma(v,w)\le1$.

\emph{An inner product representation of the actual score.}
Let $\mathcal K$ denote the quantum register space for the fixed record and $\operatorname{HS}(\mathcal K)$ the space of Hilbert--Schmidt operators on it, with inner product
\[
 \langle X,Y\rangle_{\rm HS}
 =\tr(X^\dagger Y).
\]
In the tensor product space
\[
 L^2(\mathbb R^r,\mathsf P_\sigma)
 \otimes\operatorname{HS}(\mathcal K)
\]
define two auxiliary vectors
\begin{align*}
 \mathsf A_G
 &=
 \sum_H
 \Phi(H)\otimes
 \Sigma^{1/4}M_H^G\Sigma^{1/4},\\
 \mathsf B_G
 &=
 \sum_x
 \Phi(Gx)\otimes
 \Sigma^{-1/4}\Sigma_x\Sigma^{-1/4}.
\end{align*}
Since $\Sigma^{1/4}\Sigma^{-1/4}=\Pi_\Sigma$, cyclicity of the trace and the identity $\Pi_\Sigma\Sigma_x\Pi_\Sigma=\Sigma_x$ give
\begin{align*}
 \langle\mathsf A_G,\mathsf B_G\rangle
 &=
 \sum_{H,x}k_\sigma(H,Gx)
 \tr\!\left(
 \Sigma^{1/4}M_H^G\Sigma^{1/4}
 \Sigma^{-1/4}\Sigma_x\Sigma^{-1/4}
 \right)\\
 &=
 \sum_{H,x}k_\sigma(H,Gx)
 \tr(M_H^G\Pi_\Sigma\Sigma_x\Pi_\Sigma)\\
 &=
 \sum_{H,x}k_\sigma(Gx,H)
 \tr(\Sigma_xM_H^G)\\
 &=Z_G.
\end{align*}
Thus the weighted Gaussian kernel score of the actual measurement equals the inner product of the two auxiliary vectors.

\emph{Norm bounds for the auxiliary vectors.}
First, let
\[
 A_H=\Sigma^{1/4}M_H^G\Sigma^{1/4}.
\]
Since $A_H\succeq0$, for any $H,H'$,
\[
 \tr(A_HA_{H'})
 =
 \tr(A_H^{1/2}A_{H'}A_H^{1/2})
 \ge0.
\]
Using $k_\sigma(H,H')\le1$ and completeness of the measurement that produces the histogram, $\sum_HM_H^G=I$, we obtain
\begin{align*}
 \|\mathsf A_G\|^2
 &=
 \sum_{H,H'}
 k_\sigma(H,H')\tr(A_HA_{H'})\\
 &\le
 \sum_{H,H'}\tr(A_HA_{H'})\\
 &=
 \tr\!\left[
 \left(\sum_HA_H\right)^2
 \right]\\
 &=
 \tr\!\left[
 \left(
 \Sigma^{1/4}
 \left(\sum_HM_H^G\right)
 \Sigma^{1/4}
 \right)^2
 \right]\\
 &=\tr\Sigma.
\end{align*}

Next, let
\[
 B_x=\Sigma^{-1/4}\Sigma_x\Sigma^{-1/4}.
\]
By cyclicity of the trace,
\begin{align*}
 \|\mathsf B_G\|^2
 &=
 \sum_{x,y}k_\sigma(Gx,Gy)\tr(B_xB_y)\\
 &=
 \sum_{x,y}k_\sigma(Gx,Gy)
 \tr\!\left(
 \Sigma^{-1/4}\Sigma_x\Sigma^{-1/2}
 \Sigma_y\Sigma^{-1/4}
 \right)\\
 &=
 \sum_{x,y}k_\sigma(Gx,Gy)
 \tr\!\left(
 \Sigma_x\Sigma^{-1/2}
 \Sigma_y\Sigma^{-1/2}
 \right)\\
 &=
 \sum_{x,y}k_\sigma(Gx,Gy)
 \tr(\Sigma_xE_y).
\end{align*}
Finally, the Cauchy--Schwarz inequality for the inner product of the two auxiliary vectors gives
\begin{align*}
 Z_G^2
 &=
 |\langle\mathsf A_G,\mathsf B_G\rangle|^2\\
 &\le
 \|\mathsf A_G\|^2\|\mathsf B_G\|^2\\
 &\le
 (\tr\Sigma)
 \sum_{x,y}
 k_\sigma(Gx,Gy)\tr(\Sigma_xE_y).
\end{align*}
This proves \reftextblue{Eq.~\eqref{eq:pg}}.

For exact identification, we can replace the Gaussian kernel by the equality kernel $k(v,w)=\mathbf1_{\{v=w\}}$ and take $\Phi(v)$ to be the corresponding standard basis vector in the label space. The inner product representation and norm bounds remain valid. In both cases the weights $\tr(\Sigma_xE_y)$ depend only on the preprocessing record, the conditional memory states, and the subprobability measure, and are therefore independent of the actual query.
\end{proof}

\section{Auxiliary proofs for the theorem on query set size}\label{app:joint}

We complete the proof of \reftextblue{Theorem~\ref{th:threshold}}. For necessity, we verify completeness of the coherent storage protocol and prove that the corrected measurement outcomes have the same joint distribution as in the single-query protocol. For sufficiency, we construct a protocol-independent block query set and prove both the lower-tail bound on the norm needed for the quantum memory lower bound and the second moment bound needed for the classical reply lower bound.

\subsection{Completeness and distributional equivalence of the coherent storage protocol}\label{app:coherent}

In the setting of \reftextblue{Section~\ref{sec:select}}, fix the query subset $S$, the pilot counts $X$, and the signal batch size $J$. Assume that sufficiently many copies are available. Write $s=|S|$, let $F$ be the vertical concatenation of the grouping matrices of the queries in $S$, and define the set of feasible occupation vectors
\[
 \mathcal X_J=\left\{x\in\mathbb Z_{\ge0}^d:\sum_i x_i=J\right\},
 \qquad
 \mathcal Y_J=\{Fx:x\in\mathcal X_J\}.
\]
We use the discrete Fourier measurement of \reftextblue{Section~\ref{sec:all}}. Let
\[
 L=J+2,\qquad
 \mathbb T_L=\left\{\frac{2\pi j}{L}:j=0,\ldots,L-1\right\},
\]
where we add angles modulo $2\pi$ and equip each finite phase space with normalized counting measure.

\paragraph{Completeness of the coherent storage operation.}
For $\phi\in\mathbb T_L^d$, define the Kraus operator density with respect to normalized counting measure by
\[
 V_\phi|x\rangle=e^{-ix\cdot\phi}|Fx\rangle,
 \qquad x\in\mathcal X_J.
\]
Since $0\le x_i,x_i'\le J<L$, orthogonality of the discrete characters gives
\begin{align*}
 \left\langle x'\left|\E_\phi V_\phi^\dagger V_\phi\right|x\right\rangle
 &=\mathbf1_{\{Fx=Fx'\}}\E_\phi e^{i(x'-x)\cdot\phi}\\
 &=\mathbf1_{\{Fx=Fx'\}}\prod_{i=1}^d
 \mathbf1_{\{x_i\equiv x_i'\pmod L\}}\\
 &=\mathbf1_{\{x=x'\}}.
\end{align*}
Hence $\E_\phi V_\phi^\dagger V_\phi=I_{\mathcal H_J}$. The operation defines a valid quantum instrument even when distinct occupation vectors yield the same tuple of counts. The laboratory includes $\phi$ in the classical record $T$ and retains only the quantum register spanned by $\{|y\rangle:y\in\mathcal Y_J\}$.

\paragraph{Distributional equivalence to the single-query measurement.}
Suppose the actual query is $g\in S$, with grouping matrix $G$. On the components of the count tuple corresponding to $g$, apply the sine-window pointer measurement of \reftextblue{Section~\ref{sec:all}}. Denote the pointer reading by $z$ and the corresponding amplitude by
\[
 W_{g,z}(Gx)=\prod_{j=1}^r w_{g,j}\bigl(z_j-(Gx)_j\bigr).
\]
By normalization of the sine windows, for each $x$ we have $\sum_z|W_{g,z}(Gx)|^2=1$. Next, apply a Fourier measurement to the entire count tuple. Its amplitude on a basis vector $|y\rangle$ is $e^{-iy\cdot\psi}$, where $\psi\in\mathbb T_L^{sr}$. Each component of $y$ belongs to $\{0,\ldots,J\}$, so orthogonality of the discrete characters again ensures completeness.

For any normalized input $\sum_{x\in\mathcal X_J}c_x|x\rangle$, the joint measurement amplitude with respect to the reference measures above is
\begin{align*}
 \mathcal A(z,\phi,\psi)
 &=\sum_{x\in\mathcal X_J}c_xW_{g,z}(Gx)
 e^{-ix\cdot\phi}e^{-i(Fx)\cdot\psi}\\
 &=\sum_{x\in\mathcal X_J}c_xW_{g,z}(Gx)
 e^{-ix\cdot(\phi+F^\top\psi)}.
\end{align*}
Define the corrected phase by $\chi=\phi+F^\top\psi$. Since $F$ is an integer matrix, for each fixed $\psi$ the map $\phi\mapsto\chi$ is a bijection of $\mathbb T_L^d$ that preserves the uniform measure. Integrating out $\psi$ therefore gives
\begin{equation}\label{eq:coherent-equivalence}
 \E_\psi\left|\mathcal A(z,\chi-F^\top\psi,\psi)\right|^2
 =\left|\sum_{x\in\mathcal X_J}
 c_xW_{g,z}(Gx)e^{-ix\cdot\chi}\right|^2.
\end{equation}
The right-hand side is exactly the joint density of $(z,\chi)$ obtained by applying the single-query pointer measurement and the Fourier measurement directly to the signal batch. The identity holds for arbitrary input coefficients and thus extends to mixed inputs. The same proof applies to continuous Fourier measurements upon replacing the finite phase spaces by tori with normalized Haar measure.

The storage operation restricts the Fourier encoding of linear outputs~\cite[procedure ENCODING, Prop.~2]{net} to the feasible occupation vectors. As in the phase correction used in measurement-based uncomputation~\cite[Thm.~2, Eqs.~(10)--(11)]{uncompute}, classical processing combines the two phase readings. \reftextblue{Supplementary Section~\SIref{app:selectcheck}{S3}} further examines the effect of phase correction on the joint distribution.

On a hit, the protocol uses the same magnitude estimation, truncation of negative counts, and adjustment of the total as the single-query protocol. By \reftextblue{Eq.~\eqref{eq:coherent-equivalence}}, the joint distribution of the final estimate and histogram is therefore unchanged. On a miss, applying the same result to a designated substitute query in $S$ gives the required upper bound on expected infidelity. The two implementations use the same fallback when the supply of copies is insufficient, so these conclusions continue to hold after averaging over the random batch sizes.

\subsection{Construction of the block query set and uniform bounds}\label{sec:listjoint}

\begin{proof}[Proof of \reftextblue{Lemma~\ref{lem:blocklist}}]
We use the parameters from \reftextblue{Section~\ref{sec:threshold}}, denoted by $h,a,B,p_0,m$. For a local map $f:[p_0]\to[a]$, denote its grouping matrix by $F_f$ and define the centered grouping matrix
\[
 A_f=\left(I_a-\frac{\mathbf1\mathbf1^\top}{a}\right)F_f.
\]
We first show that there is a list of $m$ distinct local maps $f_1,\ldots,f_m$ such that
\begin{equation}\label{eq:one}
 \sup_{\substack{v\in\mathbb R^{p_0}\\\|v\|=1}}
 \frac1m\sum_{\ell=1}^m
 \bigl(\|A_{f_\ell}v\|-1\bigr)^2
 \le Ca^{-1/2}.
\end{equation}
This estimate bounds both the lower-tail probability for the norm of a fixed vector and the mean squared norm for all vectors. We first establish concentration for a single random map and then use a net on the sphere to obtain a uniform bound over all unit vectors.

\paragraph{Moment bounds for a fixed vector.}
Draw $m$ independent local maps, each with independent uniform coordinate labels in $[a]$. Consider a single random map $f$. Fix a real unit vector $v$, set $Z=\|A_fv\|$, and write $I_{ij}=\mathbf1_{\{f(i)=f(j)\}}$. Expanding the squared norm gives
\[
 Z^2=1-\frac1a+
 2\sum_{i<j}v_iv_j\left(I_{ij}-\frac1a\right).
\]
For any three distinct coordinates $i,j,k$, we have
\[
 \Pr(I_{ij}=I_{ik}=1)=\frac1{a^2}
 =\Pr(I_{ij}=1)\Pr(I_{ik}=1).
\]
Independence of the labels implies independence of the collision events for disjoint pairs of coordinates. Thus the collision indicators for distinct unordered pairs are pairwise independent, and
\begin{align*}
 \E Z^2&=1-\frac1a,\\
 \operatorname{Var}(Z^2)
 &=\frac4a\left(1-\frac1a\right)
 \sum_{i<j}v_i^2v_j^2
 \le\frac2a.
\end{align*}
Let $Y=(Z-1)^2$. Since $Z\ge0$, we have $Y\le(Z^2-1)^2$, so
\begin{equation}\label{eq:local-second}
 \E Y\le\operatorname{Var}(Z^2)+(\E Z^2-1)^2
 \le\frac2a+\frac1{a^2}.
\end{equation}

\paragraph{Concentration of the empirical mean.}
Changing only the label of coordinate $i$ changes $A_fv$ by at most $\sqrt2|v_i|$ in norm, so $Z$ satisfies the same bounded differences condition. Revealing the coordinate labels successively and applying Hoeffding's lemma~\cite{bd} to the corresponding Doob martingale increments gives
\[
 \E e^{u(Z-\E Z)}
 \le\exp\left(\frac{u^2}{8}\sum_i2v_i^2\right)
 =e^{u^2/4}.
\]
Since $\E Z\le\sqrt{\E Z^2}\le1$, for any $t>0$ we have
\[
 \Pr(Z>1+t)\le e^{-t^2}.
\]
Moreover, since $Z\ge0$, for $t>1$ we have $\Pr(Y>t)=\Pr(Z>1+\sqrt t)\le e^{-t}$. Thus for each fixed $0<c<1$ we obtain an exponential moment bound independent of $a,p_0,v$,
\[
 \E e^{cY}
 =1+c\int_0^\infty e^{ct}\Pr(Y>t)\,dt
 \le C_c.
\]

Let $W=Y-\E Y$. The exponential moment bound and \reftextblue{Eq.~\eqref{eq:local-second}} give absolute constants $c_0,C_0>0$ such that $\E[W^2e^{c_0|W|}]\le C_0$. Using
\[
 e^{uW}\le1+uW+\frac{u^2W^2}{2}e^{|uW|},
\]
we obtain, for $|u|\le c_0$,
\[
 \E e^{uW}\le1+\frac{C_0u^2}{2}\le e^{C_0u^2/2}.
\]
Write $Y_\ell=(\|A_{f_\ell}v\|-1)^2$. Independence of the maps gives, for $0<u\le c_0$,
\[
 \Pr\left\{\frac1m\sum_{\ell=1}^mY_\ell>\E Y+a^{-1/2}\right\}
 \le\exp\left(-mua^{-1/2}+\frac{C_0mu^2}{2}\right).
\]
Taking $u$ to be a sufficiently small positive constant multiple of $a^{-1/2}$ gives
\begin{equation}\label{eq:local-concentration}
 \Pr\left\{\frac1m\sum_{\ell=1}^mY_\ell>\E Y+a^{-1/2}\right\}
 \le e^{-c_1m/a}
\end{equation}
where $c_1>0$ is an absolute constant.

\paragraph{Extension from the net to all unit vectors.}
On the unit sphere in $\mathbb R^{p_0}$, choose a maximal $1/a$-separated set $\mathcal N$. By maximality, $\mathcal N$ is a $1/a$-net. Comparing the total volume of the disjoint open balls of radius $1/(2a)$ centered at the net points with the volume of the Euclidean ball of radius $1+1/(2a)$ gives
\[
 |\mathcal N|\le(1+2a)^{p_0}.
\]
Since $p_0\sim ha$, $m\sim ha^3$, and $a\to\infty$,
\[
 \log|\mathcal N|=O(ha\log a)=o(m/a).
\]
Combining \reftextblue{Eqs.~\eqref{eq:local-second}} and \reftextblue{\eqref{eq:local-concentration}} with a union bound shows that, with probability tending to $1$, all net points $u\in\mathcal N$ simultaneously satisfy
\[
 R(u):=\left[\frac1m\sum_{\ell=1}^m
 \bigl(\|A_{f_\ell}u\|-1\bigr)^2\right]^{1/2}
 \le Ca^{-1/4}.
\]

Define the linear operator
\[
 \mathcal A v=\frac1{\sqrt m}
 \bigl(A_{f_1}v,\ldots,A_{f_m}v\bigr).
\]
By the reverse triangle inequality, each net point $u$ satisfies
\[
 \big|\|\mathcal A u\|-1\big|\le R(u).
\]
For any unit vector $v$, choose a net point $u$ such that $\|v-u\|\le1/a$. Then
\[
 \|\mathcal A v\|
 \le\|\mathcal A u\|+\|\mathcal A\|\|v-u\|
 \le1+Ca^{-1/4}+\frac{\|\mathcal A\|}{a}.
\]
Taking the supremum over $v$ gives
\begin{equation}\label{eq:local-operator}
 \|\mathcal A\|\le\frac{1+Ca^{-1/4}}{1-1/a}=O(1).
\end{equation}
Applying the reverse triangle inequality again yields
\begin{align*}
 |R(v)-R(u)|
 &\le\left[\frac1m\sum_{\ell=1}^m
 \bigl(\|A_{f_\ell}v\|-\|A_{f_\ell}u\|\bigr)^2\right]^{1/2}\\
 &\le\|\mathcal A(v-u)\|
 \le\frac{\|\mathcal A\|}{a}.
\end{align*}
Hence $\sup_{\|v\|=1}R(v)=O(a^{-1/4})$. Squaring gives \reftextblue{Eq.~\eqref{eq:one}}.

\paragraph{Group sizes and distinctness of the queries.}
On a full block of length $p_0$, the size of the preimage of each local label has a binomial distribution with mean $p_0/a\sim h$. By the multiplicative Chernoff bound, the probability that this size falls outside $[h/2,2h]$ is at most $e^{-c_2h}$. Since $a\le h^{1/4}$,
\[
 ma=O(ha^4)=O(h^2).
\]
A union bound over all $m$ maps and $a$ local labels shows that, with probability tending to $1$, all preimage sizes on full blocks lie in $[h/2,2h]$. Each short block has one fewer coordinate than a full block. Thus, in sufficiently large dimensions, the preimage size of each assigned label lies in $[h/3,3h]$. All blocks share the same local map, so this estimate already covers all $B$ blocks.

Two independent uniform local maps agree on a full block up to a permutation of the labels with probability at most $a!\,a^{-p_0}$. The probability of a repetition in the list is therefore at most
\[
 \binom m2a!\,a^{-p_0}
 \le\exp\bigl(2\log m+a\log a-p_0\log a\bigr)
 =o(1),
\]
where the last step uses $p_0\sim ha$, $m\sim ha^3$, and $a\to\infty$. There is at least one full block, so distinct local maps yield distinct global queries.

Thus, with probability tending to $1$, the random list satisfies \reftextblue{Eq.~\eqref{eq:one}} and the group size condition, and the queries are distinct. For each sufficiently large choice of dimensions, fix a list with these properties. The list depends only on $d,r,\Lambda$, independently of the protocol, coverage, and test parameters.

\paragraph{Extension from local maps to global queries.}
Draw $f$ uniformly from the fixed list, and let $G$ be the corresponding global grouping matrix. For any real vector $z\in\mathbb R^d$, let $z_L$ denote its restriction to block $L$, padded with a trailing zero to length $p_0$ for a short block. By homogeneity of \reftextblue{Eq.~\eqref{eq:one}},
\[
 \E_f\bigl(\|A_fz_L\|-\|z_L\|\bigr)^2
 \le Ca^{-1/2}\|z_L\|^2.
\]
The output label sets of the blocks are disjoint. Applying the reverse triangle inequality to the vectors of block norms gives
\begin{align*}
 \E_f\left(\sqrt{\sum_L\|A_fz_L\|^2}-\|z\|\right)^2
 &\le\sum_L\E_f\bigl(\|A_fz_L\|-\|z_L\|\bigr)^2\\
 &\le Ca^{-1/2}\|z\|^2.
\end{align*}
The centered matrix projects the output of the local grouping matrix onto the orthogonal complement of the constant vector, so
\[
 \|Gz\|^2
 =\sum_L\|F_fz_L\|^2
 =\sum_L\left(\|A_fz_L\|^2+
 \frac{|\mathbf1^\top z_L|^2}{a}\right)
 \ge\sum_L\|A_fz_L\|^2.
\]
For any $z\ne0$, the event $\|Gz\|<\|z\|/2$ implies that the norm of the centered output differs from $\|z\|$ by at least $\|z\|/2$. Markov's inequality gives
\[
 \sup_{z\in\mathbb R^d\setminus\{0\}}
 \Pr_g\{\|Gz\|<\|z\|/2\}
 \le4Ca^{-1/2},
\]
which proves \reftextblue{Eq.~\eqref{eq:oneball}}.

If the components of a complex vector $\widetilde w$ sum to zero within each block, then $F_f\widetilde w_L=A_f\widetilde w_L$. Applying \reftextblue{Eq.~\eqref{eq:local-operator}} separately to the real and imaginary parts yields
\begin{align*}
 \E_g\|G\widetilde w\|^2
 &=\sum_L\E_f\|A_f\widetilde w_L\|^2\\
 &=\sum_L\left(
 \|\mathcal A\operatorname{Re}\widetilde w_L\|^2+
 \|\mathcal A\operatorname{Im}\widetilde w_L\|^2\right)\\
 &\le C\|\widetilde w\|^2,
\end{align*}
which proves \reftextblue{Eq.~\eqref{eq:oneupper}}.

The lower-tail bound is uniform over vectors, although the queries that substantially contract a vector may depend on the vector. Both estimates follow by summing squared norms over blocks. A single local map shared by all blocks therefore gives both properties without requiring independence across blocks.
\end{proof}

\subsection{Quantum memory lower bound for the block query set}\label{app:shortalloc}

Under the asymptotic assumptions of \reftextblue{Section~\ref{sec:threshold}}, suppose that $\eps\to0$ and $\rho\ge\zeta$ for a fixed $\zeta>0$. By \reftextblue{Lemma~\ref{lem:blocklist}}, each query has maximum group size at most $3h$, so
\[
 \sum_j k_j^2\le\max_j k_j\sum_jk_j\le3hd=\frac{3d^2}{r}.
\]
Thus both the count test of \reftextblue{Section~\ref{sec:framework}} and the common copy lower bound of \reftextblue{Section~\ref{sec:copies}} apply. In particular,
\[
 N\ge c_{\tau,\zeta}\frac{d+r^{3/2}}{\eps},
 \qquad N+d\sim N,\qquad
 \frac br=\frac{A(N+d)}{r^{3/2}}\ge\frac{c_{\tau,\zeta}}{\eps}.
\]

\paragraph{A uniform probability bound for low memory use.}
For any nonnegative integer $q_0$, write $E(q_0)=\{q(T)\le q_0\}$. In the posterior list construction of \reftextblue{Section~\ref{sec:memory}}, take $C_1,s_{\rm mem}>0$ and use $h_{\rm mem}=C_1b$ as the squared distance threshold. Let $V_{h_{\rm mem}}$ denote the number of integer vectors with zero coordinate sum and squared norm at most $h_{\rm mem}$, and define
\[
 S_t^{\rm mem}
 =\left\{x:\pi_t(x)\ge
 \frac{2^{-q_0-s_{\rm mem}}}{V_{h_{\rm mem}}}\right\}.
\]
On $E(q_0)$, the allocated register has dimension at most $2^{q_0}$. By posterior truncation and the dimension bound for the comparison measurement, the total weight of pairs of occupation vectors satisfying $\|x-y\|^2\le C_1b$ is at most $2^{-s_{\rm mem}}$.

For pairs of occupation vectors satisfying $\|x-y\|^2>C_1b$, set $z=x-y$. By \reftextblue{Eq.~\eqref{eq:oneball}},
\begin{align*}
 \E_g\exp\left(-\frac{\|Gz\|^2}{b}\right)
 &\le\Pr_g\{\|Gz\|<\|z\|/2\}
 +\exp\left(-\frac{\|z\|^2}{4b}\right)\\
 &\le Ca^{-1/2}+e^{-C_1/4}.
\end{align*}
The weights of the comparison measurement are fixed before disclosure and sum to at most $1$. Substituting the estimates for nearby and distant pairs into \reftextblue{Eq.~\eqref{eq:pg}} and applying Jensen's inequality gives
\begin{equation}\label{eq:block-memory-diagonal}
 \Pr_{\rm diag}\bigl(E(q_0),C\notin S_T^{\rm mem},
 \|GC-H\|^2\le b\bigr)
 \le e\sqrt{2^{-s_{\rm mem}}+Ca^{-1/2}+e^{-C_1/4}}.
\end{equation}

The bound on the coherent contribution from the list uses only the list size and the block frequency estimate and holds without independence of the labels. By \reftextblue{Lemma~\ref{lem:phase}} and the list size estimate in \reftextblue{Section~\ref{sec:memory}},
\[
 R_{U\cap E(q_0)}(S_T^{\rm mem})
 \le2^{q_0-Q_*+O_{A,K,C_1}(d)+s_{\rm mem}}.
\]
Combining \reftextblue{Eqs.~\eqref{eq:split}}, \reftextblue{\eqref{eq:diag}}, and \reftextblue{\eqref{eq:block-memory-diagonal}} gives the uniform probability bound
\begin{equation}\label{eq:block-memory-event}
 \begin{aligned}
 \Pr(U,V,E(q_0))
 &\le2^{q_0-Q_*+O_{A,K,C_1}(d)+s_{\rm mem}+1}\\
 &\quad+2e\sqrt{2^{-s_{\rm mem}}+Ca^{-1/2}+e^{-C_1/4}}
 +O(A^{-1}).
 \end{aligned}
\end{equation}
The constants are independent of the memory threshold $q_0$ and the protocol.

\paragraph{Relative memory threshold.}
Suppose that $D_*\to\infty$, fix $0<\gamma<1$, and set $q_0=\lfloor(1-\gamma)Q_*\rfloor$. Since
\[
 E_q=\{q(T)<(1-\gamma)Q_*\}\subseteq E(q_0),
\]
we can apply \reftextblue{Eq.~\eqref{eq:block-memory-event}} directly. As $\eps\to0$ and $D_*\to\infty$,
\[
 \frac{Q_*}{d}
 =\frac{d-1}{2d}\log_2\min\{D_*,1/\eps\}
 \longrightarrow\infty.
\]
For fixed $A,K,C_1,s_{\rm mem}$, the coherent contribution from the list is at most $2^{-\gamma Q_*+O(d)+s_{\rm mem}}$, which tends to zero as the dimension grows. Since $a\to\infty$, we also have
\[
 \limsup\Pr(U,V,E_q)
 \le2e\sqrt{2^{-s_{\rm mem}}+e^{-C_1/4}}+O(A^{-1}).
\]
By increasing $A,C_1,s_{\rm mem}$ successively, we can reduce the contribution of the low-memory event to the joint acceptance probability below any prescribed positive tolerance.

\paragraph{Peak memory and the copy lower bound for the restricted models.}
Consider any feasible number of copies $N$. By $\rho\ge\zeta$ and \reftextblue{Eq.~\eqref{eq:good}}, we can choose $K,A$ sufficiently large to give $\Pr(\mathcal D,U,V)$ a fixed positive lower bound. Then choose $C_1,s_{\rm mem}$ sufficiently large that the sum of all terms except the coherent contribution in \reftextblue{Eq.~\eqref{eq:block-memory-event}} is strictly below this lower bound.

Take a sufficiently large constant $C_2$. If $Q_*\le C_2d$, then $q\ge Q_*-C_2d$ holds trivially. Otherwise, suppose the peak memory cost satisfies $q\le Q_*-C_2d$ and take $q_0=\lfloor Q_*-C_2d\rfloor$. Then $\Pr(E(q_0))=1$, and the coherent contribution is at most
\[
 2^{-C_2d+O_{A,K,C_1}(d)+s_{\rm mem}+1}=o(1),
\]
contradicting the positive lower bound on $\Pr(\mathcal D,U,V)$. Thus, for the block query set,
\begin{equation}\label{eq:block-memory-peak}
 q\ge Q_*-O_{\tau,\zeta}(d).
\end{equation}

In the model without quantum memory, conditional on the full classical record, we can incorporate the reply distribution into the histogram decoding kernel. In the model without a classical reply, the receiver likewise generates the histogram from the classical record and the query alone. Thus, in both models, the comparison argument can use a register of dimension $1$ to generate the histogram while allowing the pure-state estimate in the actual joint measurement to depend on the query. Substituting this dimension bound into the preceding proof gives
\[
 Q_*=O_{\tau,\zeta}(d),
 \qquad
 \min\{D_*,1/\eps\}=O_{\tau,\zeta}(1).
\]
Since $\eps\to0$, we must have $D_*=O_{\tau,\zeta}(1)$, and hence
\[
 N=\Omega_{\tau,\zeta}\left(\frac{d\sqrt r}{\eps}\right).
\]
This proves the copy lower bound for the restricted models on the same block query set.

\subsection{Classical reply lower bound for the block query set}\label{app:shortreply}

Suppose that $D_*\to\infty$, fix $0<\gamma<1$, and let
\[
 E_b=\{\ell(M)<(1-\gamma)B_*\},
 \qquad
 \mathcal J=\{M:\ell(M)<(1-\gamma)B_*\}.
\]
Counting all binary strings of the admissible lengths gives $|\mathcal J|\le2^{1+(1-\gamma)B_*}$. To apply \reftextblue{Lemma~\ref{lem:virtual}}, we show that for every virtual query we may take
\begin{equation}\label{eq:block-fourier-target}
 Z_{g'}\le C^rD_*^{-(1-\gamma/2)r/2}.
\end{equation}
Since $B_*=(r-1)\log_2D_*/2$, this estimate offsets the factor from summing over all short codewords. The key is to retain at least $(1-\gamma/2)r$ independent phase directions from the relative phase constraints within the blocks.

\paragraph{Centering within blocks and truncation error.}
In \reftextblue{Lemma~\ref{lem:virtual}}, set $\kappa=0$ to retain all virtual queries. Fix $0<\eta,\xi<1$ and $\lambda>0$ such that $2\lambda<\eta\xi$. Let $c>0$ be the constant in the coordinate selection threshold. Take
\[
 0<\nu<\min\{\gamma/100,1/128\},
 \qquad I=\{i:p_i\ge c/d\}.
\]
The beta marginals of the Dirichlet distribution and Markov's inequality give
\[
 \Pr_p\{|I^c|>\nu d\}\le c/\nu=:\delta_0.
\]
Fix $p$ satisfying $|I^c|\le\nu d$, the actual query, and the refined measurement outcome. Let $\varphi$ be any function supported on $U$ with unit $L^2$ norm. Fix $\varphi$ before drawing the virtual query.

We use the phase factors from \reftextblue{Eq.~\eqref{eq:phaseenergy}}, denoted by $w_i$. For each $\theta\in U$, there is a common phase $\beta$ such that
\[
 \sum_{i\in I}|w_i-e^{i\beta}|^2\le\frac{8Kd\eps}{c}.
\]
To meet the zero-sum condition within each block in \reftextblue{Eq.~\eqref{eq:oneupper}}, we center the vector separately on each coordinate block. Write
\[
 v_L=\frac1{|I\cap L|}\sum_{i\in I\cap L}w_i,
 \qquad
 \widetilde w_i=\mathbf1_I(i)(w_i-v_L),
 \quad i\in L,
\]
where, if $I\cap L=\varnothing$, we set $v_L=0$. The block mean minimizes the squared error within each block, so
\begin{align}
 \|\widetilde w\|^2
 &=\sum_L\min_{z\in\mathbb C}
 \sum_{i\in I\cap L}|w_i-z|^2 \nonumber\\
 &\le\sum_{i\in I}|w_i-e^{i\beta}|^2
 \le\frac{8Kd\eps}{c}.\label{eq:block-phase-energy}
\end{align}

Draw an independent virtual query $g'$ with grouping matrix $G'$. For each $g'$, restrict $\varphi$ to the set of phases satisfying $\|G'\widetilde w\|^2\le C_2d\eps$, and denote the resulting function by $\varphi_{g'}$. By Markov's inequality, \reftextblue{Eqs.~\eqref{eq:oneupper}}, and \reftextblue{\eqref{eq:block-phase-energy}},
\begin{align*}
 \E_{g'}\|\varphi-\varphi_{g'}\|_2^2
 &=\int |\varphi(\theta)|^2
 \Pr_{g'}\{\|G'\widetilde w\|^2>C_2d\eps\}\,d\theta\\
 &\le\frac1{C_2d\eps}
 \int |\varphi(\theta)|^2\E_{g'}\|G'\widetilde w\|^2\,d\theta\\
 &\le\frac{8CK}{cC_2}.
\end{align*}
Choosing $C_2$ sufficiently large ensures $\E_{g'}\|\varphi-\varphi_{g'}\|_2^2\le\lambda^2$. This bound holds uniformly over all admissible dual functions.

\paragraph{Effective labels and independent phase directions.}
Fix a virtual query $g'$. For each assigned label $j$, write
\[
 n_j=|I\cap(g')^{-1}(j)|.
\]
Call an assigned label effective if $n_j\ge h/6$. By \reftextblue{Lemma~\ref{lem:blocklist}}, each assigned label has at least $h/3$ coordinates. Hence each ineffective label has at least $h/6$ coordinates in $I^c$. The total number of ineffective labels is therefore at most
\[
 \frac{6|I^c|}{h}\le6\nu r.
\]
Discard blocks with fewer than $a/2$ effective labels. Each discarded block contains more than $a/2$ ineffective labels, so these blocks together contain at most $12\nu r$ labels. Each remaining block satisfies
\[
 |I\cap L|\ge\frac a2\frac h6=\frac{ah}{12}.
\]

For each phase point in the support of $\varphi_{g'}$, also discard blocks with $|v_L|<3/4$. By Jensen's inequality, each such block satisfies
\[
 \sum_{i\in I\cap L}|w_i-e^{i\beta}|^2
 \ge |I\cap L||v_L-e^{i\beta}|^2
 \ge\frac{ah}{192}.
\]
Together with \reftextblue{Eq.~\eqref{eq:phaseenergy}}, this bounds the number of blocks discarded in this step by
\[
 \frac{192}{ah}\frac{8Kd\eps}{c}
 =O_{K,c}(B\eps),
\]
accounting for at most $O_{K,c}(r\eps)$ labels. Partition the support of $\varphi_{g'}$ measurably according to the final set of retained blocks. This gives at most $2^B$ disjoint cells.

Fix a nonzero cell, and let $t_0$ be the number of retained blocks and $s$ the total number of effective labels in them. In each retained block, choose one effective group as the phase reference and apply independent phase shifts to the other effective groups. Each shift acts on all coordinates in the corresponding group, including those outside $I$. The phases of the reference groups and all other unselected groups remain unchanged.

There are fewer than $a$ unassigned labels. After excluding ineffective labels, labels in discarded blocks, and the reference group in each retained block, the number of independent phase directions $s'=s-t_0$ satisfies
\begin{align}
 s'
 &\ge r-a-6\nu r-12\nu r-O_{K,c}(r\eps)-B \nonumber\\
 &=r-a-18\nu r-O_{K,c}(r\eps)-B \nonumber\\
 &\ge(1-\gamma/2)r.\label{eq:block-directions}
\end{align}
The last step uses $\nu<\gamma/100$, $a/r\to0$, $B/r\to0$, and $\eps\to0$. This lower bound holds uniformly over all nonzero cells and all virtual queries.

\paragraph{Relative phase constraints within blocks.}
All sums below run over the effective labels in the blocks retained in the current cell. Write $L(j)$ for the block containing label $j$ and $\alpha_j$ for the shift angle of its group, with $\alpha_j=0$ for every reference group. Suppose that the phase points before and after the shift both belong to the current cell. Denote their respective block means by $v_L,v'_L$ and set
\[
 a_j=(G'\widetilde w)_j,\qquad
 a'_j=(G'\widetilde w')_j.
\]
Before the shift, the phase factors of the retained coordinates in the group sum to $n_jv_{L(j)}+a_j$. The shift multiplies this sum by $e^{i\alpha_j}$, so
\[
 n_jv'_{L(j)}+a'_j
 =e^{i\alpha_j}\bigl(n_jv_{L(j)}+a_j\bigr).
\]
Since both phase points satisfy the truncation condition,
\begin{align*}
 \sum_jn_j^2|v'_{L(j)}-e^{i\alpha_j}v_{L(j)}|^2
 &=\sum_j|e^{i\alpha_j}a_j-a'_j|^2\\
 &\le2\sum_j|a_j|^2+2\sum_j|a'_j|^2\\
 &\le4C_2d\eps.
\end{align*}
For each retained block, set $\beta_L=\arg v'_L-\arg v_L$. The identity
\[
 |z-z'|^2
 =(|z|-|z'|)^2+
 |z||z'|\,|\operatorname{phase}(z)-\operatorname{phase}(z')|^2
\]
together with $|v_L|,|v'_L|\ge3/4$ and $n_j\ge h/6$ gives
\begin{equation}\label{eq:block-relative-phase}
 \inf_{(\beta_L)}
 \sum_j|e^{i\alpha_j}-e^{i\beta_{L(j)}}|^2
 \le C_3\frac{d\eps}{h^2}
 =C_3\frac{r\eps}{h}.
\end{equation}
This condition constrains only the relative phases of effective groups within the same block. Each block may have its own common phase.

\paragraph{Volume of the region defined by the relative phase constraints.}
Write $\Delta=\sqrt{\eps/h}$. Consider the set of angles defined by \reftextblue{Eq.~\eqref{eq:block-relative-phase}} on the full $s$-dimensional torus. This set is invariant under common shifts within each block. If all $s$ angles are independent and uniform, then subtracting the reference angle in each block leaves $s'=s-t_0$ independent uniform relative angles. Thus, after fixing each reference angle at zero, the normalized measure of the relative angles satisfying the necessary condition equals the normalized measure of the original set on the $s$-dimensional torus.

For the common phase $\beta_L$ of each block, choose a uniform grid of mesh at most $\Delta$. The $t_0$ centers together admit at most $(C/\Delta)^{t_0}$ choices. For an angle vector satisfying \reftextblue{Eq.~\eqref{eq:block-relative-phase}}, choose the nearest grid points $\widehat\beta_L$. Then
\begin{align*}
 \sum_j|e^{i\alpha_j}-e^{i\widehat\beta_{L(j)}}|^2
 &\le2\sum_j|e^{i\alpha_j}-e^{i\beta_{L(j)}}|^2
 +2s\Delta^2\\
 &\le Cr\Delta^2.
\end{align*}
Let $\operatorname{dist}_{\mathbb T}$ denote the shortest angular distance on the circle. Since
\[
 |e^{iu}-e^{iv}|
 \ge\frac2\pi\operatorname{dist}_{\mathbb T}(u,v)
\]
the angles associated with any fixed choice of grid centers satisfy
\[
 \sum_j\operatorname{dist}_{\mathbb T}
 (\alpha_j,\widehat\beta_{L(j)})^2\le Cr\Delta^2.
\]
Taking the shortest angular difference in each coordinate in $[-\pi,\pi)$ places this set inside a Euclidean ball of radius $C\sqrt r\,\Delta$ in $s$ dimensions. By the volume formula for a Euclidean ball, the normalized measure of this set is at most
\[
 \frac{\pi^{s/2}(C\sqrt r\,\Delta)^s}
 {(2\pi)^s\Gamma(s/2+1)}
 \le\left(C\sqrt{\frac rs}\,\Delta\right)^s.
\]
Using \reftextblue{Eq.~\eqref{eq:block-directions}}, which gives $s\ge s'\ge(1-\gamma/2)r$, and summing over all choices of grid centers bounds the normalized measure of the admissible shifts by
\begin{equation}\label{eq:block-volume}
 \left(\frac C\Delta\right)^{t_0}
 \left(C\sqrt{\frac rs}\,\Delta\right)^s
 \le C^r\Delta^{s-t_0}
 =C^r\left(\frac{\eps}{h}\right)^{s'/2}.
\end{equation}
Here $C$ may depend on the fixed test and truncation parameters and is independent of the number $a$ of local labels, the number $B$ of blocks, and the dimensions.

\paragraph{Fourier mass of the projected frequencies.}
Let $\mathfrak D$ index the partition of the support, and write the truncated function as
\[
 \varphi_{g'}=\sum_{D\in\mathfrak D}\varphi_D,
 \qquad
 |\mathfrak D|\le2^B,
 \qquad
 \sum_{D\in\mathfrak D}\|\varphi_D\|_2^2
 =\|\varphi_{g'}\|_2^2\le1.
\]
For each nonzero cell $D$, let $P_D$ consist of the rows of $G'$ corresponding to the independent shift directions for that cell, and let $s'_D$ denote the number of these rows. Apply the autocorrelation and Fourier inversion argument to the normalized function $\varphi_D/\|\varphi_D\|_2$ as in \reftextblue{Section~\ref{sec:fouriergeometry}}. Overlap of the support with its translate requires \reftextblue{Eq.~\eqref{eq:block-relative-phase}}, so \reftextblue{Eq.~\eqref{eq:block-volume}} gives
\[
 \sup_{y\in\mathbb Z^{s'_D}}
 \sum_{P_Dx=y}|\widehat \varphi_D(x)|^2
 \le C^r\left(\frac{\eps}{h}\right)^{s'_D/2}
 \|\varphi_D\|_2^2.
\]

Fix any histogram $H$ and write $\mathcal B_H=\{x\in\mathbb Z^d:\|G'x-H\|^2\le b\}$. Since $P_D$ consists of a subset of the rows of $G'$, the image of $\mathcal B_H$ under $P_D$ lies in a ball of radius $\sqrt b$ in $s'_D$ dimensions. By the unit cube volume bound and $s'_D\asymp r$, the number of lattice points in this ball is at most
\[
 \left[C\left(1+\sqrt{\frac b{s'_D}}\right)\right]^{s'_D}
 \le\left[C\left(1+\sqrt{\frac br}\right)\right]^{s'_D}.
\]
The common copy lower bound gives $b/r\ge c_{\tau,\zeta}/\eps$. Multiplying the mass bound for a projected atom by the number of projected lattice points yields
\begin{align*}
 \sum_{x\in\mathcal B_H}|\widehat \varphi_D(x)|^2
 &\le C^r
 \left[\sqrt{\frac{\eps}{h}}
 \left(1+\sqrt{\frac br}\right)\right]^{s'_D}
 \|\varphi_D\|_2^2\\
 &\le C^r\left(\frac{\eps b}{hr}\right)^{s'_D/2}
 \|\varphi_D\|_2^2\\
 &\le C^rD_*^{-s'_D/2}\|\varphi_D\|_2^2.
\end{align*}
The last step uses
\[
 \frac{\eps b}{hr}
 =\frac{A(N+d)\eps}{d\sqrt r}
 =\frac{A(1+d/N)}{D_*},
 \qquad N+d\sim N.
\]

The cells have disjoint supports in phase space, although the supports of their Fourier coefficients may overlap. Applying the Cauchy--Schwarz inequality to the Fourier coefficients across cells and using \reftextblue{Eq.~\eqref{eq:block-directions}} gives
\begin{align*}
 \sum_{x\in\mathcal B_H}|\widehat \varphi_{g'}(x)|^2
 &\le|\mathfrak D|\sum_{D\in\mathfrak D}
 \sum_{x\in\mathcal B_H}|\widehat \varphi_D(x)|^2\\
 &\le2^BC^rD_*^{-(1-\gamma/2)r/2}
 \sum_{D\in\mathfrak D}\|\varphi_D\|_2^2\\
 &\le2^BC^rD_*^{-(1-\gamma/2)r/2}.
\end{align*}
Since $B=o(r)$, we can absorb the partition factor $2^B$ into $C^r$. Taking the supremum over $H$ gives \reftextblue{Eq.~\eqref{eq:block-fourier-target}}. The estimate allows different projection directions for different cells and holds uniformly over all virtual queries.

\paragraph{Probability bound for short replies.}
By the bound on the number of codewords and \reftextblue{Eq.~\eqref{eq:block-fourier-target}},
\begin{align*}
 \log_2(|\mathcal J|Z_{g'})
 &\le1+(1-\gamma)B_*+O(r)
 -\frac{(1-\gamma/2)r}{2}\log_2D_*\\
 &=O(r)+\frac{(1-\gamma)(r-1)}2\log_2D_*
 -\frac{(1-\gamma/2)r}{2}\log_2D_*\\
 &=O(r)-\left(\frac{\gamma r}{4}
 +\frac{1-\gamma}{2}\right)\log_2D_*.
\end{align*}
The implicit constant in $O(r)$ is independent of $a,h,D_*$. For fixed $\gamma>0$ and $D_*\to\infty$, the right-hand side tends to negative infinity, so
\[
 \sup_{g'}|\mathcal J|Z_{g'}=o(1).
\]

This construction retains all virtual queries. The mean squared truncation error is at most $\lambda^2$, and the probability of an exceptional input probability vector is at most $\delta_0=c/\nu$. Thus, taking $\kappa=0$ and $2\lambda<\eta\xi$, we obtain from \reftextblue{Lemma~\ref{lem:virtual}}
\begin{equation}\label{eq:block-reply-event}
 \Pr(U,V,E_b)
 \le2(\xi+c/\nu)+2\eta+O(A^{-1}).
\end{equation}

For any fixed $\gamma>0$, first choose $\nu$ satisfying the preceding constraints. Given any positive error tolerance, take $A$ sufficiently large and $\xi,\eta,c/\nu$ sufficiently small. Then choose $\lambda$ satisfying $2\lambda<\eta\xi$ and a sufficiently large truncation constant $C_2$. With these parameters fixed, letting the dimension tend to infinity bounds the contribution of short replies to the joint acceptance probability by the prescribed tolerance. Together with \reftextblue{Eq.~\eqref{eq:block-memory-event}}, this gives the two probability estimates needed to prove sufficiency in \reftextblue{Theorem~\ref{th:threshold}}.

\section{Extensions of the threshold theorem and achievable expected resource costs}\label{app:extensions}

We extend the threshold for query set size in \reftextblue{Theorem~\ref{th:threshold}} to a broader range of dimensions and accuracies. By coherently compressing the group counts for selected queries, we show that $d/r$ determines the critical query set size under suitable conditions on the number of copies and the accuracy. We then construct randomized protocols that asymptotically attain both the lower bounds on expected resource costs in \reftextblue{Corollary~\ref{cor:pay}} and the probability coefficient in \reftextblue{Eq.~\eqref{eq:bothpay}}.

\subsection{The threshold for query set size in general dimensions and accuracy regimes}\label{app:extension}

\begin{proposition}[Threshold for query set size under general parameter conditions]\label{prop:broader}
Suppose that $h=d/r\to\infty$, $r\to\infty$, $\eps\to0$, and $D_*\to\infty$. Assume further that
\begin{equation}\label{eq:broader-conditions}
 \frac{N\eps}{d+r^{3/2}}\longrightarrow\infty,
 \qquad
 \log D_*=O\left(\log\min\{D_*,1/\eps\}\right).
\end{equation}
Fix $0<\tau<1$ and a sequence $(\Lambda_n)$ of positive integers. Along the given parameter sequence, there exists a sequence of public query sets $(\mathcal M_n)$ with $|\mathcal M_n|\le\Lambda_n$ such that uniform sampling from each set ensures \reftextblue{Eq.~\eqref{eq:bothpay}} for every protocol sequence specified in \reftextblue{Section~\ref{sec:jointresult}} if and only if
\[
 \frac{\Lambda_n}{h}\longrightarrow\infty.
\]
\end{proposition}

Since $D_*=d\sqrt r/(N\eps)$ and
\[
 \frac{d\sqrt r}{d+r^{3/2}}
 =\frac{h\sqrt r}{h+\sqrt r}
 \asymp\min\{h,\sqrt r\},
\]
the first condition in \reftextblue{Eq.~\eqref{eq:broader-conditions}} is equivalent to $D_*=o(\min\{h,\sqrt r\})$. Together with $D_*\to\infty$, this places the number of copies asymptotically above the minimum for the protocol with both resources and below the scale required by copy splitting. The second condition ensures that $\log D_*$ has the same order as the factor $\log\min\{D_*,1/\eps\}$ in the leading term for quantum memory. We use this condition to control the relative memory cost of the selective storage protocol in the construction that follows. This condition holds automatically when $D_*\le1/\eps$.

\begin{proof}
We suppress the index of the parameter sequence.

\paragraph{Sufficiency.}
Suppose that $\Lambda/h\to\infty$. By \reftextblue{Lemma~\ref{lem:blocklist}}, there is a public query set of size at most $\Lambda$ satisfying the group size condition, the lower-tail bound \reftextblue{\eqref{eq:oneball}} for the norm, and the second moment bound \reftextblue{\eqref{eq:oneupper}} within blocks. The construction depends only on $d,r,\Lambda$.

Since $D_*\to\infty$ and $\eps\to0$, we have $Q_*/d\to\infty$ and $B_*/r\to\infty$. For any fixed $0<\gamma<1$, let
\[
 E_q=\{q(T)<(1-\gamma)Q_*\},
 \qquad
 E_b=\{\ell(M)<(1-\gamma)B_*\}.
\]
The bounds in \reftextblue{Appendices~\ref{app:shortalloc}} and \reftextblue{\ref{app:shortreply}} control $\Pr(U,V,E_q)$ and $\Pr(U,V,E_b)$, respectively. Substitute both bounds into \reftextblue{Eq.~\eqref{eq:jointunion}} and apply \reftextblue{Eq.~\eqref{eq:good}}. Taking the dimension limit with the auxiliary parameters fixed and then sending the corresponding error tolerances to zero gives \reftextblue{Eq.~\eqref{eq:bothpay}}.

\paragraph{Necessity and selective storage.}
Suppose that $\Lambda/h$ does not tend to infinity. For any sequence of query sets satisfying the size bound, there is a fixed constant $C\ge1$ and a subsequence along which the number of queries $m=|\mathcal M|$ satisfies $m\le Ch$. We construct a uniform protocol for which \reftextblue{Eq.~\eqref{eq:bothpay}} fails on this subsequence at $\gamma=1/2$.

Let $M_0=\min\{D_*,1/\eps\}$. By \reftextblue{Eq.~\eqref{eq:broader-conditions}}, there is a fixed constant $0<c_0\le1$ such that, in sufficiently large dimensions,
\[
 \log_2M_0\ge c_0\log_2D_*.
\]
Fix $0<\beta<\min\{1,c_0/4\}$ and let
\[
 s=\min\{m,\lfloor\beta h\rfloor\}.
\]
In the selective storage branch, draw $S$ uniformly from the subsets of $\mathcal M$ of size $s$, and stack the grouping matrices of the selected queries vertically to form $F\in\{0,1\}^{sr\times d}$.

We apply a finite-rank transform separately to each row of the stacked matrix $F$. This improves the per-row memory bound for direct storage of the count tuple $Fx$ from $O(\log(1+N/r))$ to $\tfrac12\log_2D_*+O(1)$ qubits.

\paragraph{Coherent compression of group counts.}
Use the independent Poisson batch sizes of \reftextblue{Section~\ref{sec:protocol}}. The pilot, buffer, and signal batches have respective mean sizes
\[
 a_p=\frac N\ell,\qquad
 b_0=N-s_0-a_p-c_p,\qquad
 c_p=\frac N3,\qquad
 s_0=\left\lceil A_0\sqrt{N/\eps}\right\rceil.
\]
Here $\ell,A_0$ are sufficiently large fixed constants. By \reftextblue{Eq.~\eqref{eq:broader-conditions}}, we have $s_0=o(N)$, so $b_0>0$ in sufficiently large dimensions. If the supply of copies is insufficient, use the fallback of \reftextblue{Section~\ref{sec:protocol}}, which requires no quantum memory. Otherwise, denote the fine-grained pilot and buffer counts by $X,Z'$, respectively, and the signal batch size by $J$.

Fix the pilot counts $X$ and let $X'_j=(FX)_j$. For each row $j\in[sr]$, take
\[
 k_j=\left\lfloor A_1\sqrt{\frac{D_*X'_j}{\sqrt r}}\right\rfloor,
 \qquad
 K_j=2k_j+1,
 \qquad
 M_{\rm w}=2\left\lceil A_1\sqrt{D_*}\right\rceil,
\]
where $A_1>0$ is a fixed constant. With $K_j$ as the window width and $M_{\rm w}$ as the bandwidth parameter, construct the normalized matrix of \reftextblue{Section~\ref{sec:transform}}, denoted by $A_j$.

We use continuous phase measurements with normalized Haar measure on each torus. Write
\[
 \mathcal X_J=\left\{x\in\mathbb Z_{\ge0}^d:\sum_i x_i=J\right\}.
\]
For $\mathbf t\in\mathbb Z^{sr}$ and $\phi\in[0,2\pi)^d$, define the Kraus operator density
\begin{equation}\label{eq:broader-instrument}
 V_{\mathbf t,\phi}|x\rangle
 =e^{-ix\cdot\phi}
 \sum_{y\in\mathbb Z^{sr}}
 \prod_{j=1}^{sr}
 A_j\bigl((Fx)_j-t_j,y_j-t_j\bigr)|y\rangle,
 \qquad x\in\mathcal X_J.
\end{equation}
Integration over $\phi$ eliminates the cross terms between distinct occupation-number components. For fixed $x$, the map
\[
 (\mathbf t,y)\longmapsto(Fx-\mathbf t,y-\mathbf t)
\]
is a bijection of $\mathbb Z^{sr}\times\mathbb Z^{sr}$ for every rank of $F$. Thus
\begin{align*}
 \left\langle x'\left|
 \sum_{\mathbf t}\int
 V_{\mathbf t,\phi}^\dagger V_{\mathbf t,\phi}\,d\phi
 \right|x\right\rangle
 &=\mathbf1_{\{x=x'\}}
 \sum_{\mathbf t,y}\prod_{j=1}^{sr}
 A_j\bigl((Fx)_j-t_j,y_j-t_j\bigr)^2\\
 &=\mathbf1_{\{x=x'\}}\prod_{j=1}^{sr}\|A_j\|_{\rm F}^2\\
 &=\mathbf1_{\{x=x'\}},
\end{align*}
so \reftextblue{Eq.~\eqref{eq:broader-instrument}} defines a valid quantum instrument.

Include $S,\mathbf t,\phi$, the batch sizes, and the pilot and buffer counts in $T$. For fixed $\mathbf t$, the output space lies in the tensor product of the translated row spaces of the matrices $A_j$. By the rank bound of \reftextblue{Section~\ref{sec:transform}}, the quantum memory cost after isometric compression satisfies
\begin{align}
 q_S
 &\le\left\lceil
 \sum_{j=1}^{sr}\log_2\operatorname{rank}(A_j)
 \right\rceil \nonumber\\
 &\le\left\lceil sr\log_2(4M_{\rm w}-3)\right\rceil \nonumber\\
 &\le\frac{sr}{2}\log_2D_*+O_{A_1}(sr).
 \label{eq:broader-storage}
\end{align}
The bound holds uniformly over all pilot counts, signal batch sizes, and selected query subsets.

If the actual query satisfies $g\in S$, let $G$ denote its grouping matrix. The laboratory decompresses the quantum register and applies the sine-window pointer measurement only to the $r$ components corresponding to $G$. The pointer half-width for component $j$ among these is
\[
 b_j=\left\lfloor\sqrt{\frac{X'_j}{\sqrt r}}\right\rfloor.
\]
A Fourier measurement on the entire $y$ register then gives a phase reading $\psi\in[0,2\pi)^{sr}$. Let
\[
 \widehat\theta=\phi+F^\top\psi,
 \qquad
 \widehat p_i=\frac{X_i}{\sum_lX_l},
 \qquad
 u_i=\sqrt{\widehat p_i}\,e^{i\widehat\theta_i},
\]
where we use a fixed probability vector if $\sum_lX_l=0$. If $g\notin S$, apply the same estimation procedure to a designated query in $S$ and output a fixed valid histogram.

\paragraph{Phase estimation error.}
First consider the uncapped experiment with independent Poisson batch sizes. Fix the signal batch size $J$ and pilot counts $X$, and for $i\ne l$ write $\Delta_{il}=e_i-e_l$. Since
\[
 e^{i\langle\Delta_{il},\widehat\theta\rangle}
 =e^{i\langle\Delta_{il},\phi\rangle}
 e^{i\langle F\Delta_{il},\psi\rangle},
\]
the two phase integrations in the first phase moment retain precisely those pairs of amplitudes for which
\[
 x-x'=\Delta_{il},
 \qquad
 y-y'=F\Delta_{il}
\]
hold simultaneously.

For row $j$, define the overlap under simultaneous shifts by
\[
 R_j(t)=\sum_{\alpha,\beta'\in\mathbb Z}
 A_j(\alpha,\beta')A_j(\alpha+t,\beta'+t).
\]
By normalization, nonnegativity, and \reftextblue{Eq.~\eqref{eq:smooth}},
\[
 R_j(0)=1,\qquad
 0\le R_j(1)=R_j(-1)\le1,\qquad
 1-R_j(\pm1)\le\frac C{K_j^2}.
\]
Each entry of $F$ is $0$ or $1$, so each component of $F\Delta_{il}$ lies in $\{-1,0,1\}$. Using the integer bijection following \reftextblue{Eq.~\eqref{eq:broader-instrument}}, the sum over $\mathbf t,y$ factors the contribution of the local transforms into a product of overlaps under simultaneous shifts, one for each row.

Specifically, write
\[
 T_J(\Delta)=
 \sum_{\substack{x,x'\in\mathcal X_J\\x-x'=\Delta}}
 \sqrt{P_{J,p}(x)P_{J,p}(x')},
\]
and let $R_{\rm ptr}(G\Delta)$ denote the pointer overlap for the selected query, given by the product of the group sine-window overlaps under the respective count shifts. After cancellation of the true phase factor, the first phase moment satisfies
\begin{equation}\label{eq:broader-phase-moment}
 \E\left[
 e^{i\langle\Delta_{il},\widehat\theta-\theta\rangle}
 \,\middle|\, X,J\right]
 =
 T_J(\Delta_{il})R_{\rm ptr}(G\Delta_{il})
 \prod_{j=1}^{sr}R_j\bigl((F\Delta_{il})_j\bigr).
\end{equation}
The expectation is over the subsequent quantum measurement outcomes. All overlap factors lie in $[0,1]$, so the additional loss from local compression is at most
\[
 1-\prod_{j=1}^{sr}R_j\bigl((F\Delta_{il})_j\bigr)
 \le C\sum_{j=1}^{sr}
 \frac{\mathbf1_{\{(F\Delta_{il})_j\ne0\}}}{K_j^2}.
\]

Let $I_j$ denote the set of coordinates corresponding to row $j$, with probability mass $P_j=\sum_{i\in I_j}p_i$. The total weight of ordered coordinate pairs that change the count in this row is
\begin{align*}
 \sum_{i,l}p_ip_l\mathbf1_{\{(F\Delta_{il})_j\ne0\}}
 &=\sum_{\substack{i\in I_j\\l\notin I_j}}p_ip_l
 +\sum_{\substack{i\notin I_j\\l\in I_j}}p_ip_l\\
 &=2P_j(1-P_j).
\end{align*}
Thus, by the phase moment estimate in \reftextblue{Appendix~\ref{sec:phases}}, the additional loss from all local transforms is bounded by $C\sum_jP_j\E K_j^{-2}$. The estimate sums over rows and allows dependence among their pilot counts.

In the uncapped experiment, each row has marginal distribution $X'_j\sim\Poi(a_pP_j)$. When $X'_j>0$,
\[
 K_j\ge A_1\sqrt{\frac{D_*X'_j}{\sqrt r}}.
\]
Separating the cases $X'_j=0$ and $X'_j>0$ and using $1/x\le2/(1+x)$ for positive integers $x$ gives
\begin{align*}
 P_j\E K_j^{-2}
 &\le P_je^{-a_pP_j}
 +\frac{P_j\sqrt r}{A_1^2D_*}
 \E\left[\frac{\mathbf1_{\{X'_j>0\}}}{X'_j}\right]\\
 &\le P_je^{-a_pP_j}
 +\frac{2P_j\sqrt r}{A_1^2D_*}
 \E\frac1{1+X'_j}\\
 &\le P_je^{-a_pP_j}
 +\frac{2\sqrt r}{A_1^2D_*a_p}.
\end{align*}
The last step uses the Poisson identity $\E[(1+X'_j)^{-1}]=(1-e^{-a_pP_j})/(a_pP_j)$. When $P_j=0$, the left-hand side vanishes and the bound still holds. Since $P_je^{-a_pP_j}\le1/(ea_p)$,
\begin{equation}\label{eq:broader-compression-loss}
 \sum_{j=1}^{sr}P_j\E K_j^{-2}
 \le\frac{sr}{ea_p}
 +\frac{2sr^{3/2}}{A_1^2D_*a_p}.
\end{equation}
As $sr\le d$ and $a_p=N/\ell$,
\[
 \frac{sr}{a_p}\le\frac{\ell d}{N}=o(\eps),
 \qquad
 \frac{sr^{3/2}}{D_*a_p}
 =\frac{sr}{d}\ell\eps
 \le\ell\eps.
\]
Thus the total phase loss from local compression is at most $o(\eps)+O(\ell\eps/A_1^2)$.

We use the estimates in \reftextblue{Appendix~\ref{sec:phases}} for magnitude estimation, the signal occupation vector, and the pointer overlap of the selected query. Including the probability of an insufficient supply of copies gives
\begin{align}
 e(v,g)
 &\le C\left[
 \frac dN+\frac{d+r^{3/2}}{a_p}
 +\frac{sr}{a_p}
 +\frac{sr^{3/2}}{A_1^2D_*a_p}
 \right]+\frac N{s_0^2}\nonumber\\
 &\le o(\eps)+O\left(\frac{\ell\eps}{A_1^2}\right)
 +\frac{\eps}{A_0^2}.
 \label{eq:broader-infidelity}
\end{align}
This bound holds uniformly over all inputs, selected subsets, and queries used for estimation. It therefore applies to the substitute query on a miss.

\paragraph{Error in the histogram distribution.}
Fix a query $g\in S$. In the uncapped experiment, integrate out both phase readings. To apply \reftextblue{Eq.~\eqref{eq:broader-instrument}} and the integer bijection, condition on $X,x$ and write
\[
 \alpha_j=(Fx)_j-t_j,\qquad
 \beta_j'=y_j-t_j.
\]
The local indices then have joint conditional distribution
\[
 \Pr\{(\alpha_j,\beta_j')=(u_j,v_j),\ 1\le j\le sr
 \mid X,x\}
 =\prod_{j=1}^{sr}A_j(u_j,v_j)^2.
\]
The right-hand side depends on the pilot counts only through $X$. Thus, conditional on $X$, the compression perturbations $\Delta_j=y_j-(Fx)_j=\beta_j'-\alpha_j$ are independent across rows and independent of the signal occupation vector $x$ and the buffer counts $Z'$. By central symmetry of the local matrices, each $\Delta_j$ has a distribution symmetric about zero.

Relabel the $r$ components of the actual query so that $X'_j=(GX)_j$. When $K_j>M_{\rm w}$, the definitions of the window width and bandwidth give
\[
 X'_j\ge\sqrt r,\qquad
 \frac{K_j}{M_{\rm w}}
 \le C\sqrt{\frac{X'_j}{\sqrt r}}.
\]
Thus \reftextblue{Eq.~\eqref{eq:four}} gives
\[
 \E[\Delta_j^4\mid X]
 \le C\left(\frac{K_j}{M_{\rm w}}\right)^4
 \mathbf1_{\{K_j>M_{\rm w}\}}
 \le C\frac{(X'_j)^2}{r}
 \mathbf1_{\{X'_j\ge\sqrt r\}}.
\]
Write $\omega_j$ for the additional perturbation from the sine-window pointer. Conditional on $X$, its distribution is symmetric about zero and supported on $[-b_j,b_j]$, so
\[
 \E[\omega_j^4\mid X]
 \le b_j^4
 \le\frac{(X'_j)^2}{r}\mathbf1_{\{X'_j\ge\sqrt r\}}.
\]
Combining the two perturbations as $\Xi_j=\Delta_j+\omega_j$, we can write the pointer reading as $z=Gx+\Xi$. Since $(u+v)^4\le8(u^4+v^4)$,
\begin{equation}\label{eq:broader-fourth}
 \E[\Xi_j^4\mid X]
 \le C\frac{(X'_j)^2}{r}
 \mathbf1_{\{X'_j\ge\sqrt r\}}.
\end{equation}
Conditional on $X$, the perturbations of the groups in the selected query are mutually independent, symmetric about zero, and independent of $x,Z'$. Pilot counts for different queries may be correlated. Within a single query the groups consist of disjoint coordinate sets, so the $(Gx+GZ')_j$ remain independent Poisson variables in the uncapped experiment.

To exclude the joint cost event, it suffices to keep quantum memory below the specified threshold in the selective storage branch. The reply length may be unrestricted. The laboratory therefore generates the final histogram directly and sends its full index, dispensing with randomized rounding and index truncation. It sets the negative components of $z+GZ'$ to zero, adds the pilot counts $GX$, and follows the rule of \reftextblue{Section~\ref{sec:baseline}} to adjust the total to $N$.

By \reftextblue{Eq.~\eqref{eq:broader-fourth}}, these perturbations satisfy the fourth moment conditions of \reftextblue{Lemma~\ref{lem:dither}} and \reftextblue{Appendix~\ref{app:hist}}. Applying the estimates for Poisson smoothing, adjustment of the total, and coupling to the experiment with a finite supply of copies gives
\begin{equation}\label{eq:broader-tv}
 t(v,g)
 \le O\left(\frac{a_p}{N-s_0-a_p}\right)
 +\frac{2N}{s_0^2}
 +O\left(\frac{s_0\sqrt r}{N}\right).
\end{equation}
For fixed $\ell,A_0$, \reftextblue{Eq.~\eqref{eq:broader-conditions}} yields
\[
 \frac{a_p}{N-s_0-a_p}
 =\frac1{\ell-1}+o(1),
 \qquad
 \frac N{s_0^2}\le\frac{\eps}{A_0^2}=o(1),
\]
and
\[
 \frac{s_0\sqrt r}{N}
 \le A_0\sqrt{\frac r{N\eps}}+\frac{\sqrt r}{N}
 =o(1).
\]
Thus, for any fixed auxiliary tolerance $\tau'>0$, first take $\ell$ sufficiently large and then take $A_1,A_0$ sufficiently large. By \reftextblue{Eqs.~\eqref{eq:broader-infidelity}} and \reftextblue{\eqref{eq:broader-tv}}, in sufficiently large dimensions the two errors on a hit are at most $\eps$ and $\tau'$, respectively. The expected infidelity bound also holds on a miss.

\paragraph{Memory cost and the mixture protocol.}
By \reftextblue{Eq.~\eqref{eq:broader-storage}}, $s\le\beta h$, and $\log_2M_0\ge c_0\log_2D_*$,
\begin{align*}
 \frac{q_S}{Q_*}
 &\le\frac{sr}{d-1}
 \frac{\log_2D_*}{\log_2M_0}
 +O_{A_1}\left(\frac{sr}{d\log_2M_0}\right)\\
 &\le\frac{\beta}{c_0}+o(1)<\frac12.
\end{align*}
Thus in sufficiently large dimensions every run of the selective storage branch satisfies $q(T)<Q_*/2$.

Let
\[
 \delta=\min\left\{1,\frac{\beta}{2C}\right\},
 \qquad
 \alpha=\tau+\frac12\tau(1-\tau)\delta,
 \qquad
 \tau'=\frac{\tau\delta}{4}.
\]
Since $m\le Ch$, in sufficiently large dimensions the hit probability for every query in the selective storage branch satisfies $s/m\ge\delta$. With probability $\alpha$ the laboratory runs the selective storage protocol above, and with probability $1-\alpha$ it runs the uniform protocol with both resources at tolerance $\tau'$. By \reftextblue{Eq.~\eqref{eq:broader-conditions}}, the available number of copies eventually suffices for both protocols.

For each fixed $(v,g)$, both branches meet the expected infidelity requirement. The selective storage branch uses the trivial upper bound $1$ on total variation distance only on a miss. By convexity of total variation distance,
\begin{align*}
 t(v,g)
 &\le\tau'+\alpha(1-s/m)\\
 &\le\tau'+\alpha(1-\delta)\\
 &=\tau-\tau\delta
 \left[\frac34-\frac{(1-\tau)(1-\delta)}2\right]\\
 &\le\tau-\frac{\tau\delta}{4}.
\end{align*}
Thus the mixture protocol gives a uniform guarantee, with $\rho=1$. Moreover, $\Pr\{q(T)<Q_*/2\}\ge\alpha>\tau$, so
\[
 \Pr\left\{\mathcal D,\ q(T)\ge\frac{Q_*}{2},\
 \ell(M)\ge\frac{B_*}{2}\right\}
 \le1-\alpha
 =1-\tau-\frac12\tau(1-\tau)\delta.
\]
The right-hand side lies a fixed positive distance below $1-\tau$, so \reftextblue{Eq.~\eqref{eq:bothpay}} fails along this subsequence for $\gamma=1/2$. Using the uniform protocol with both resources at the remaining indices gives a sequence of uniform protocols that violates the joint probability guarantee. This proves necessity.
\end{proof}

\subsection{Achievability of the expected resource costs and the joint probability bound}\label{app:means}

\reftextblue{Corollary~\ref{cor:pay}} gives lower bounds on the normalized expected costs of quantum memory and the classical reply. Drawing on the randomization method for variable-length coding with errors~\cite[Thm.~4]{kpv}, we show that a single protocol attains both bounds when the ratio of the number of copies to the required scale tends to infinity.

\begin{proposition}[Achievability of the expected resource costs and the joint probability bound]\label{prop:mean-attainability}
In addition to the assumptions of \reftextblue{Corollary~\ref{cor:pay}}, suppose that
\[
 \frac{N\eps}{d+r^{3/2}}\longrightarrow\infty.
\]
Define the normalized resource costs by
\[
 X_Q=\frac{q(T)}{Q_*},
 \qquad
 X_B=\frac{\ell(M)}{B_*}.
\]
Then there exists a sequence of uniform protocols such that, simultaneously for $X\in\{X_Q,X_B\}$,
\begin{equation}\label{eq:uniform-mean-attain}
 \sup_{v,g}\E[X\mid v,g]=1-\tau+o(1).
\end{equation}
For any fixed $0<\zeta<1$, there exists a sequence of protocols with $\rho\ge\zeta$ and $\rho=\zeta+o(1)$ such that, simultaneously for $X\in\{X_Q,X_B\}$,
\begin{equation}\label{eq:coverage-mean-attain}
 \E X=\zeta(1-\tau)+o(1),
 \qquad
 \E[X\mid\mathcal D]=1-\tau+o(1).
\end{equation}
For both sequences of protocols and every fixed $0<\gamma<1$,
\begin{equation}\label{eq:joint-attain}
 \Pr\{\mathcal D,\ X_Q\ge1-\gamma,\ X_B\ge1-\gamma\}
 =\rho(1-\tau)+o(1).
\end{equation}
\end{proposition}

\begin{proof}
Fix an auxiliary tolerance $\tau'$ satisfying $0<2\tau'<\tau$. In each construction below, the shared record $T$ includes the branch choice, the preliminary test result, and whether the supply of copies is sufficient. For direct estimation or an insufficient supply, the receiver generates the histogram from the shared record and the laboratory sends the empty codeword. When the uniform protocol with both resources runs with a sufficient supply of copies, the laboratory sends a flag bit indicating index overflow and appends a fixed-length index only in the absence of overflow. Conditional on $T,G$, this code is prefix-free.

\paragraph{Worst-case expected cost under a uniform guarantee.}
Using shared randomness, select with probability
\[
 \alpha_0=1-\tau+\tau'
\]
the uniform protocol with both resources at tolerance $\tau'$. With the remaining probability, the laboratory immediately performs covariant pure-state estimation on all $N$ copies and the receiver returns a fixed valid histogram. This second branch uses neither quantum memory nor a reply and has expected infidelity
\[
 e_{\rm imm}(v,g)=\frac{d-1}{N+d}=o(\eps).
\]
By the assumption on the number of copies, the uniform protocol with both resources also meets the expected infidelity requirement in sufficiently large dimensions. Thus for each $(v,g)$, the mixture protocol satisfies $e(v,g)\le\eps$. By convexity of total variation distance,
\[
 t(v,g)
 \le\alpha_0\tau'+1-\alpha_0
 =\tau-(\tau-\tau')\tau'
 \le\tau.
\]
Hence the protocol gives a uniform guarantee.

Only the branch that runs the uniform protocol with both resources incurs either cost. By the achievability part of \reftextblue{Theorem~\ref{th:main}},
\begin{align*}
 \sup_{v,g}\E[q(T)\mid v,g]
 &\le\alpha_0\bigl(Q_*+O_{\tau'}(d)\bigr),\\
 \sup_{v,g}\E[\ell(M)\mid v,g]
 &\le\alpha_0\bigl(B_*+O_{\tau'}(r)\bigr).
\end{align*}
Since $Q_*/d\to\infty$ and $B_*/r\to\infty$, for any fixed $\tau'$ and $X\in\{X_Q,X_B\}$,
\begin{equation}\label{eq:uniform-mean-upper}
 \sup_{v,g}\E[X\mid v,g]
 \le1-\tau+\tau'+o_{\tau'}(1).
\end{equation}
Conversely, by $\rho=1$ and \reftextblue{Corollary~\ref{cor:pay}},
\[
 \sup_{v,g}\E[X\mid v,g]\ge\E X\ge1-\tau-o(1).
\]
Letting the auxiliary tolerance tend to zero sufficiently slowly gives \reftextblue{Eq.~\eqref{eq:uniform-mean-attain}}. We specify this choice at the end of the proof.

\paragraph{Input selection by a preliminary test.}
Suppose now that $0<\zeta<1$. We reserve a small fraction of the copies for a preliminary test so that the costly branch runs primarily on a set of inputs of Haar measure $\zeta$.

Let
\[
 m=\lfloor\sqrt{dN}\rfloor,\qquad
 t_d=1-\zeta^{1/(d-1)},\qquad
 \Delta_d=\frac1d\left(\frac dm\right)^{1/4}.
\]
Our assumption on the number of copies gives $m/d\to\infty$ and $m/N\to0$. Measure the $m$ copies in the preliminary batch in the fixed basis, denote the fine-grained counts by $X^{\rm pre}$, and set $\widehat p_1=X^{\rm pre}_1/m$. Define the target set of inputs and the event that the preliminary test triggers by
\[
 \mathcal V_d=\{v:p_1\ge t_d\},
 \qquad
 A_{\rm pre}=\{\widehat p_1\ge t_d-\Delta_d\}.
\]
For a Haar-distributed input, $p_1\sim\operatorname{Beta}(1,d-1)$, so
\[
 \Pr_v(\mathcal V_d)=(1-t_d)^{d-1}=\zeta,
 \qquad
 dt_d\longrightarrow-\ln\zeta.
\]

Conditional on $p_1=t_d$, we have $X^{\rm pre}_1\sim\operatorname{Bin}(m,t_d)$. Chebyshev's inequality gives
\[
 \Pr(A_{\rm pre}^c\mid p_1=t_d)
 \le\frac{t_d(1-t_d)}{m\Delta_d^2}
 =O_\zeta\left(\sqrt{\frac dm}\right)=o(1).
\]
The binomial distribution is stochastically increasing in its success probability, so this error bound holds uniformly over the target set,
\begin{equation}\label{eq:pretest-uniform}
 \sup_{v\in\mathcal V_d}\Pr(A_{\rm pre}^c\mid v)
 =O_\zeta\left(\sqrt{\frac dm}\right)=o(1).
\end{equation}

We next compute the overall trigger probability for a Haar-distributed input. The conditional variance formula and the moment formula for the beta distribution give
\begin{align*}
 \E\left[d^2(\widehat p_1-p_1)^2\right]
 &=\frac{d^2}{m}\E[p_1(1-p_1)]\\
 &=\frac{d(d-1)}{m(d+1)}
 \le\frac dm=o(1).
\end{align*}
Thus $d(\widehat p_1-p_1)$ converges to zero in probability. For every fixed $x\ge0$,
\[
 \Pr(dp_1\ge x)
 =\left(1-\frac xd\right)^{d-1}
 \longrightarrow e^{-x}.
\]
It follows that $d\widehat p_1$ converges in distribution to an exponential random variable of mean $1$. Since $d(t_d-\Delta_d)\to-\ln\zeta$ and the limiting distribution is continuous,
\begin{equation}\label{eq:pretest-trigger}
 \Pr(A_{\rm pre})=\zeta+o(1).
\end{equation}

\paragraph{The joint task after the preliminary test.}
Let $N'=N-m$. If the preliminary test triggers, the laboratory chooses with conditional probability
\[
 \alpha_1=1-\tau+2\tau'
\]
to run the uniform protocol with both resources on the remaining $N'$ copies at tolerance $\tau'$. If the test does not trigger or the laboratory does not select that protocol, it performs covariant pure-state estimation directly on the remaining copies and the receiver generates a fixed histogram with total count $N'$. Both branches add the group counts $GX^{\rm pre}$ from the preliminary batch to the final histogram.

Since $m=o(N)$,
\[
 \frac{N'\eps}{d+r^{3/2}}\longrightarrow\infty.
\]
Conditional on the input and the preliminary test result, the remaining copies are still in the state $v^{\otimes N'}$. In sufficiently large dimensions both branches have expected infidelity at most $\eps$, so the mixture protocol meets the estimation requirement for all inputs and queries.

The preliminary test result influences the choice of protocol and contributes some of the counts to the final histogram. To account for this dependence, denote the output for the remaining batch by $H^{\rm rem}$, and draw $H_0^{\rm rem}\sim\Mult(N',Gp)$ independently of the preliminary counts. Then
\[
 H=GX^{\rm pre}+H^{\rm rem},
 \qquad
 GX^{\rm pre}+H_0^{\rm rem}\sim\Mult(N,Gp).
\]
Conditioning on the preliminary test result and using contractivity of total variation distance under deterministic maps and convexity under mixing gives
\begin{equation}\label{eq:pretest-conditional-tv}
 t(v,g)\le
 \E_{X^{\rm pre}\mid v}
 \TV\left(
 \mathcal L(H^{\rm rem}\mid X^{\rm pre},v,g),
 \Mult(N',Gp)\right).
\end{equation}
For $v\in\mathcal V_d$, write $\delta_v=\Pr(A_{\rm pre}^c\mid v)$. When the test triggers and the uniform protocol runs, the total variation error for the remaining batch is at most $\tau'$. In all other cases we use the trivial bound $1$. By \reftextblue{Eq.~\eqref{eq:pretest-conditional-tv}},
\begin{align*}
 t(v,g)
 &\le(1-\delta_v)
 \bigl[\alpha_1\tau'+1-\alpha_1\bigr]+\delta_v\\
 &\le\tau'+1-\alpha_1+\delta_v\\
 &=\tau-\tau'+\delta_v.
\end{align*}
In view of \reftextblue{Eq.~\eqref{eq:pretest-uniform}}, for every fixed $\tau'>0$ we have $\sup_{v\in\mathcal V_d}\delta_v\le\tau'$ in sufficiently large dimensions. Thus every pair consisting of an input $v\in\mathcal V_d$ and a query $g$ qualifies, and hence
\begin{equation}\label{eq:pretest-coverage}
 \rho\ge\Pr_v(\mathcal V_d)=\zeta.
\end{equation}

\paragraph{Unconditional expected cost under a coverage guarantee.}
Let $D_*',Q_*',B_*'$ denote the three resource scales obtained by substituting $N'$ for the number of copies in \reftextblue{Eq.~\eqref{eq:rates}}. Since $N'/N\to1$,
\[
 D_*'=D_*\frac N{N'}=(1+o(1))D_*.
\]
In sufficiently large dimensions $D_*>1$, so
\begin{align*}
 0\le Q_*'-Q_*
 &\le\frac{d-1}{2}\log_2\frac N{N'}=o(d),\\
 0\le B_*'-B_*
 &=\frac{r-1}{2}\log_2\frac N{N'}=o(r).
\end{align*}
Thus the preliminary batch affects both leading resource terms only by lower-order quantities.

Let $R$ be the event that the uniform protocol with both resources runs. By \reftextblue{Eq.~\eqref{eq:pretest-trigger}},
\[
 \Pr(R)=\alpha_1\Pr(A_{\rm pre})
 =(\zeta+o(1))(1-\tau+2\tau').
\]
The preliminary test produces only a classical record shared at no cost, and direct estimation uses neither quantum memory nor a reply. By the uniform upper bound in \reftextblue{Theorem~\ref{th:main}},
\begin{align*}
 \E q(T)
 &\le\Pr(R)\bigl(Q_*'+O_{\tau'}(d)\bigr),\\
 \E\ell(M)
 &\le\Pr(R)\bigl(B_*'+O_{\tau'}(r)\bigr).
\end{align*}
Since $Q_*/d\to\infty$ and $B_*/r\to\infty$, this gives, simultaneously for $X\in\{X_Q,X_B\}$,
\begin{equation}\label{eq:pretest-mean-upper}
 \E X\le\zeta(1-\tau+2\tau')+o_{\tau'}(1).
\end{equation}
Conversely, \reftextblue{Corollary~\ref{cor:pay}} and \reftextblue{Eq.~\eqref{eq:pretest-coverage}} give
\[
 \E X\ge\rho(1-\tau)-o(1)
 \ge\zeta(1-\tau)-o(1).
\]

\paragraph{Choice of the auxiliary tolerance.}
The preceding estimates take the dimension limit for fixed $\tau'$. Since the constants in the uniform protocol may depend on $\tau'$, we use a diagonal argument to construct a single sequence of protocols.

Choose any sequence satisfying $0<2\tau'_j<\tau$ and $\tau'_j\downarrow0$. Choose a strictly increasing sequence of indices $n_j$ such that, for each $j$ and all $n\ge n_j$, the dimensions and the number of copies meet the condition for tolerance $\tau'_j$ and both constructions meet their respective error guarantees. Require also that the remainders in \reftextblue{Eqs.~\eqref{eq:uniform-mean-upper}}, \reftextblue{\eqref{eq:pretest-trigger}}, and \reftextblue{\eqref{eq:pretest-mean-upper}} each have absolute value at most $1/j$. For the construction with a preliminary test, require in addition that
\[
 \sup_{v\in\mathcal V_d}
 \Pr(A_{\rm pre}^c\mid v)\le\tau'_j.
\]
The uniform estimates for fixed auxiliary tolerance ensure the existence of such indices $n_j$.

For $n_j\le n<n_{j+1}$, use the protocol with auxiliary tolerance $\tau'_j$. The resulting sequence of protocols retains the required error guarantees as the auxiliary tolerance tends to zero. For the uniform protocol, \reftextblue{Eq.~\eqref{eq:uniform-mean-upper}} and \reftextblue{Corollary~\ref{cor:pay}} together give
\[
 \sup_{v,g}\E[X\mid v,g]=1-\tau+o(1),
 \qquad X\in\{X_Q,X_B\}.
\]
For the protocol with a preliminary test, \reftextblue{Eq.~\eqref{eq:pretest-mean-upper}} and the corresponding lower bound on the unconditional expectation give
\begin{equation}\label{eq:pretest-mean-limit}
 \E X=\zeta(1-\tau)+o(1),
 \qquad X\in\{X_Q,X_B\}.
\end{equation}

\paragraph{Optimality of the coefficient in the joint probability bound.}
Fix $0<\gamma<1$ and write
\[
 \mathcal J_\gamma
 =\mathcal D\cap
 \{X_Q\ge1-\gamma\}\cap
 \{X_B\ge1-\gamma\}.
\]
For both constructions, let $R$ denote the event that the uniform protocol with both resources runs. Both costs vanish in the direct estimation branch, so $\mathcal J_\gamma\subseteq R$ in sufficiently large dimensions. Together with \reftextblue{Corollary~\ref{cor:pay}}, this gives
\begin{equation}\label{eq:joint-attain-sandwich}
 \rho(1-\tau)-o(1)
 \le\Pr(\mathcal J_\gamma)
 \le\Pr(R).
\end{equation}

For the uniform protocol, $\rho=1$ and $\Pr(R)=1-\tau+o(1)$, so
\[
 \Pr(\mathcal J_\gamma)=1-\tau+o(1).
\]
For the protocol with a preliminary test, \reftextblue{Eq.~\eqref{eq:pretest-trigger}} and the diagonal choice of auxiliary tolerance give
\[
 \Pr(R)=\zeta(1-\tau)+o(1).
\]
Substituting this into \reftextblue{Eq.~\eqref{eq:joint-attain-sandwich}} and using $\rho\ge\zeta$ yields
\[
 \zeta(1-\tau)-o(1)
 \le\rho(1-\tau)-o(1)
 \le\Pr(\mathcal J_\gamma)
 \le\zeta(1-\tau)+o(1).
\]
Since $1-\tau>0$, it follows that
\[
 \rho=\zeta+o(1),
 \qquad
 \Pr(\mathcal J_\gamma)=\rho(1-\tau)+o(1).
\]
This proves \reftextblue{Eq.~\eqref{eq:joint-attain}}.

Finally, for the protocol with a preliminary test, $X\ge0$, $\rho=\zeta+o(1)$, and \reftextblue{Eq.~\eqref{eq:pretest-mean-limit}} give
\[
 \E[X\mid\mathcal D]
 =\frac{\E[X\mathbf1_{\mathcal D}]}{\rho}
 \le\frac{\E X}{\rho}
 =1-\tau+o(1).
\]
Combining this with the conditional expectation lower bound of \reftextblue{Corollary~\ref{cor:pay}} proves \reftextblue{Eq.~\eqref{eq:coverage-mean-attain}}. Thus a single protocol simultaneously attains the two lower bounds on expected resource costs and the leading coefficient in the joint probability bound.
\end{proof}

\section{Query distributions and constructions of finite query sets}\label{app:queries}

We compare copy complexity and resource guarantees across query distributions, construct an explicit four-wise independent query set, and analyze the limitations of bounding cancellation probabilities separately for each pair of occupation vectors. Finally, we give an alternative proof of the copy lower bound for the restricted models using a lower-tail bound for the norm under random grouping and posterior lists in the diagonal experiment.

\subsection{Complexity and resource guarantees across query distributions}\label{app:comparison}

To compare query distributions and query set constructions, we define three scales for the number of copies
\[
 F_0=\frac{d+r^{3/2}}{\eps},\qquad
 S_0=\frac{d\sqrt r}{\eps},\qquad
 W_0(\Lambda)=\frac{d+\sqrt r\,\min\{d,\Lambda r\}}{\eps}.
\]
Here $F_0$ is the common scale for early disclosure and the model with both resources, $S_0$ is the scale for copy splitting, and $W_0(\Lambda)$ is the worst-case scale for the restricted models when the public query set has size at most $\Lambda$. When $\Lambda r\ge d$, we have $W_0(\Lambda)\asymp S_0$. The dependence of the ratio $S_0/F_0$ on the dimensions is given in \reftextblue{Section~\ref{sec:menuresult}}.

\reftextblue{Table~\ref{tab:laws}} summarizes the complexity results for the different query distributions and finite query sets. In every row the copy upper bounds hold uniformly over all inputs and queries, and the lower bounds require only that coverage be bounded below by a positive constant.

\begin{table}[H]
\caption{Copy complexity and resource guarantees for different query distributions and finite query sets. The copy complexity is $\Theta(F_0)$ for both early disclosure and the model with both resources. The column for the restricted models gives the asymptotic order of the number of copies for every $a\in\mathcal R$.}\label{tab:laws}
\centering
\small
\renewcommand{\arraystretch}{1.20}
\setlength{\tabcolsep}{4pt}
\begin{tabularx}{\linewidth}{@{}>{\raggedright\arraybackslash}Xcccc@{}}
\toprule
\textbf{Query distribution or construction}
& \shortstack{\textbf{Restricted}\\\textbf{models}}
& \shortstack{\textbf{Memory}\\\textbf{lower bound}}
& \shortstack{\textbf{Reply}\\\textbf{lower bound}}
& \shortstack{\textbf{Joint probability}\\\textbf{bound}}\\
\midrule
Uniform, four-wise independent labels
& $S_0$ & Additive & Additive & Yes\\
Uniform, pairwise independent labels
& $S_0$ & --- & Additive & ---\\
\midrule
Explicit cubic polynomial query set
& $S_0$ & Additive & Additive & Yes\\
Explicit Walsh query set
& $W_0(\Lambda)$ & --- & --- & ---\\
\midrule
Random short list
& $W_0(\Lambda)$ & --- & --- & ---\\
Random block query set
& $S_0$ & Additive & Relative & Yes\\
\bottomrule
\end{tabularx}
\par\smallskip
\begin{minipage}{\linewidth}
\footnotesize
An additive lower bound is $Q_*-O_{\tau,\zeta}(d)$ for quantum memory or $B_*-O_{\tau,\zeta}(r)$ for the classical reply length. A relative bound means that when $D_*\to\infty$, for each fixed $0<\gamma<1$ the peak reply length is at least $(1-\gamma)B_*$. The joint probability bound refers to \reftextblue{Eq.~\eqref{eq:bothpay}} and requires $D_*\to\infty$ in every case. A dash marks a guarantee not established here under the general assumptions of that row. Four-wise independence implies pairwise independence, and a product query has four-wise independent labels. The cubic polynomial construction uses $d=2^{3s}$ and $r=2^{2s}$. The random block query set additionally requires $d/r\to\infty$ and $\Lambda/(d/r)\to\infty$.
\end{minipage}
\end{table}

For uniform, four-wise independent labels, \reftextblue{Theorem~\ref{th:main}} and \reftextblue{Corollary~\ref{cor:pay}} give the peak bounds and the joint probability bound, respectively. Uniform, pairwise independent labels suffice for the common copy lower bound and the reply length lower bound. The cubic polynomial construction below realizes four-wise independence with a finite public query set.

The explicit Walsh query set in \reftextblue{Section~\ref{sec:walsh}} and the random short list in \reftextblue{Appendix~\ref{app:vc}} both attain the worst-case copy complexity in \reftextblue{Theorem~\ref{th:menus}}. The former depends only on $d,r,\Lambda$, whereas the latter may also depend on the fixed error tolerances and coverage requirement. The random block query set in \reftextblue{Section~\ref{sec:threshold}} satisfies both the lower-tail bound on the norm needed for the quantum memory lower bound and the second moment bound needed for the classical reply lower bound. The corresponding resource guarantees appear in \reftextblue{Appendices~\ref{app:shortalloc}} and \reftextblue{\ref{app:shortreply}}, respectively.

\subsection{An explicit four-wise independent query set}\label{sec:menu}

\begin{corollary}[An explicit four-wise independent query set]\label{cor:menu}
Let $s\to\infty$ and set $d=2^{3s}$ and $r=2^{2s}$. There is an explicit query set $\mathcal M$ of exactly $d^3r$ distinct labeled maps. Under the uniform distribution on this set, the labels are uniform and four-wise independent. Exact uniform sampling requires only $3\log_2d+\log_2r$ independent fair bits.

Fix $0<\tau<1$ and $0<\zeta\le1$, and let $\eps\to0$. Both for coverage at least $\zeta$ and for the uniform guarantee, we have
\begin{align*}
 N_{\rm early}(\mathcal M)
 &=\Theta_{\tau,\zeta}(d/\eps),\\
 N_{\rm both}(\mathcal M)
 &=\Theta_{\tau,\zeta}(d/\eps),\\
 N_a(\mathcal M)
 &=\Theta_{\tau,\zeta}(d^{4/3}/\eps),
 \qquad a\in\mathcal R.
\end{align*}
In addition, the peak bounds of \reftextblue{Theorem~\ref{th:main}} and the joint probability bound of \reftextblue{Corollary~\ref{cor:pay}} apply to this query distribution under their respective assumptions.
\end{corollary}

\begin{proof}
\textbf{Four-wise independence.}
Index the input coordinates by the finite field $\mathbb F_d$. Fix a basis over $\mathbb F_2$ to identify $\mathbb F_d$ with the vector space $\mathbb F_2^{3s}$, and fix a binary linear surjection
\[
 \pi:\mathbb F_2^{3s}\longrightarrow\mathbb F_2^{2s}.
\]
Identify the label set with $\mathbb F_2^{2s}$. Following the polynomial construction of random variables with limited independence~\cite[Construction~3.32 and Proposition~3.33]{vadhan}, draw $a,b,c,e$ independently and uniformly from $\mathbb F_d$ and define
\[
 P_{a,b,c,e}(x)=a+bx+cx^2+ex^3,
 \qquad
 g_{a,b,c,e}(x)=\pi(P_{a,b,c,e}(x)).
\]

For any four distinct coordinates $x_1,x_2,x_3,x_4\in\mathbb F_d$, the linear map from the coefficient vector to the vector of polynomial values has a Vandermonde matrix with determinant
\[
 \prod_{1\le i<j\le4}(x_j-x_i)\ne0.
\]
Thus $P_{a,b,c,e}(x_1),\ldots,P_{a,b,c,e}(x_4)$ are independent and uniform on $\mathbb F_d$. Each fiber of the linear surjection $\pi$ has $d/r$ elements, so the four projected labels remain independent and uniform. The construction requires only a linear surjection over $\mathbb F_2$ and works whether or not the label space is a subfield of $\mathbb F_d$.

\paragraph{Query set size and uniform sampling.}
Consider the binary linear operator from polynomial coefficients to labeled query maps,
\[
 \mathcal L:\mathbb F_d^4\longrightarrow
 (\mathbb F_2^{2s})^d,
 \qquad
 \mathcal L(a,b,c,e)
 =\bigl(\pi(P_{a,b,c,e}(x))\bigr)_{x\in\mathbb F_d}.
\]
If $(a,b,c,e)\in\ker\mathcal L$, every value of $P_{a,b,c,e}$ lies in $\ker\pi$. A nonconstant polynomial of degree at most three takes each field value at most three times, so its image has size at least $d/3$. Since $r>3$,
\[
 |\ker\pi|=\frac dr<\frac d3.
\]
Thus the coefficients in $\ker\mathcal L$ correspond precisely to constant polynomials with values in $\ker\pi$, so
\[
 \ker\mathcal L
 =\{(a,0,0,0):a\in\ker\pi\}.
\]
It follows that
\begin{equation}\label{eq:polynomial-menu-size}
 |\mathcal M|
 =|\operatorname{Im}\mathcal L|
 =\frac{d^4}{|\ker\mathcal L|}
 =\frac{d^4}{d/r}
 =d^3r.
\end{equation}
Each attainable query map has a coset of $\ker\mathcal L$ as its preimage. All these cosets contain the same number of coefficient vectors, so four independent uniform field coefficients induce the uniform distribution on $\mathcal M$. We distinguish queries as labeled maps, counting a relabeling as a distinct query whenever it changes the map.

Sampling four field coefficients directly takes $4\log_2d$ independent fair bits. The constant term affects the query only through $\pi(a)$, so we may instead draw $a'\in\mathbb F_2^{2s}$ and $b,c,e\in\mathbb F_d$ independently and uniformly and set
\[
 g(x)=a'+\pi(bx+cx^2+ex^3).
\]
By the characterization of the kernel above, distinct tuples $(a',b,c,e)$ give distinct query maps. Thus exact uniform sampling uses only
\[
 3\log_2d+\log_2r=\log_2|\mathcal M|
\]
independent fair bits. Any exact uniform sampler using a fixed number of independent fair bits must have at least $|\mathcal M|$ possible seeds, so this bit count is optimal for fixed-length sampling.

Four-wise independence makes \reftextblue{Theorem~\ref{th:main}} and \reftextblue{Corollary~\ref{cor:pay}} applicable under their respective assumptions. By \reftextblue{Section~\ref{sec:peakrates}}, the restricted models require $D_*=O_{\tau,\zeta}(1)$. Combining this with the common lower bound in \reftextblue{Section~\ref{sec:copies}} and the upper bounds in \reftextblue{Section~\ref{sec:channel}} and substituting $r^{3/2}=d$ and $d\sqrt r=d^{4/3}$ proves the claim.

\end{proof}

For $d=8$ and $r=4$, the construction yields exactly $2048$ distinct labeled query maps. We verify the size of this set and four-wise independence by enumeration in \reftextblue{Supplementary Section~\SIref{app:numgroups}{S5}}.

\paragraph{Constant queries and the cancellation probability for differences of occupation vectors.}
Setting $b=c=e=0$ and varying $\pi(a)$ gives all $r$ constant queries. By \reftextblue{Eq.~\eqref{eq:polynomial-menu-size}},
\[
 \Pr_g\{g\text{ is constant}\}
 =\frac{r}{d^3r}=d^{-3}.
\]
For any vector $z$ satisfying $\sum_i z_i=0$, every constant query gives $Gz=0$, and hence
\begin{equation}\label{eq:constant-cancellation}
 \Pr_g\{Gz=0\}\ge d^{-3}.
\end{equation}

Now set $N=\lceil Cd/\eps\rceil$ for a fixed constant $C>0$. Let $L_0=\lceil\eps^{-1/2}\rceil$ and construct the integer vector
\[
 z_i=
 \begin{cases}
 L_0,&1\le i\le d/2,\\
 -L_0,&d/2<i\le d.
 \end{cases}
\]
Let $z_+,z_-$ denote the positive and negative parts of $z$, respectively. Then
\[
 \|z_+\|_1=\|z_-\|_1
 =\frac d2\lceil\eps^{-1/2}\rceil
 =O(d/\sqrt\eps)=o(N).
\]
Thus in sufficiently large dimensions we can choose a nonnegative integer vector $w$ with $\sum_iw_i=N-\|z_+\|_1$. Set $x=z_++w$ and $x'=z_-+w$. Then $x,x'$ are feasible occupation vectors with total count $N$, and $x-x'=z$.

By the definition of the count test radius,
\[
 \|x-x'\|^2=dL_0^2\asymp\frac d\eps,
 \qquad
 b=\frac{A(N+d)}{\sqrt r}
 \asymp_{A,C}\frac d{\eps\sqrt r}.
\]
Hence
\[
 \frac{\|x-x'\|^2}{b}
 \asymp_{A,C}\sqrt r\longrightarrow\infty.
\]
Although the squared distance between these occupation vectors greatly exceeds the squared radius of the count test, \reftextblue{Eq.~\eqref{eq:constant-cancellation}} gives
\[
 \Pr_g\{Gx=Gx'\}\ge d^{-3}.
\]

For these parameters, $D_*\asymp d^{1/3}$, so
\[
 B_*=\frac{r-1}{2}\log_2D_*
 =\frac{r-1}{6}\log_2d+O(r).
\]
It follows that
\[
 2^{-B_*+O(r)}
 =d^{-\Theta(r)}
 =o(d^{-3}).
\]
\reftextblue{Section~\ref{sec:virtual}} reduces the lower bound on reply length to a Fourier mass estimate on the high-fidelity phase set. \reftextblue{Section~\ref{sec:pair}} obtains the required exponential decay rate from pairwise independence of the labels.

\subsection{Proof of the copy lower bound by random grouping}\label{app:vc}

In \reftextblue{Sections~\ref{sec:walshbound}} through \reftextblue{\ref{sec:walshgeometry}} we proved the worst-case copy lower bound for the restricted models with an explicit Walsh query set by bounding the Fourier mass on the high-fidelity phase set. Here we give an alternative proof. We construct a query set of size at most $\Lambda$ that preserves a constant fraction of the squared norm of each fixed nonzero vector with high probability. Combining posterior lists in the diagonal experiment with \reftextblue{Lemma~\ref{lem:phase}} gives the same copy complexity lower bound. This construction may depend on the fixed error tolerances and coverage requirement.

Block Hadamard designs and random hashing also arise in distribution estimation and dimensionality reduction~\cite{had,hash}. Our queries use unsigned grouping maps. We apply the uniform norm estimate of \reftextblue{Appendix~\ref{sec:listjoint}} with a fixed number of local labels to construct a finite family of maps with a uniform lower-tail bound for the norm.

\paragraph{A uniform bound on the probability of contraction for local maps.}
Fix a sufficiently small constant $\eta>0$. We show that there are positive integers $a_0,C_1,L_{\min}$ depending only on $\eta$ such that, for every integer $L\ge L_{\min}$, we can choose $m=C_1L$ distinct maps
\[
 f:[p_0]\longrightarrow[a_0],
 \qquad p_0=a_0L,
\]
such that a uniform draw $f$ from this family satisfies
\begin{equation}\label{eq:short-local-contraction}
 \sup_{v\in\mathbb R^{p_0}\setminus\{0\}}
 \Pr_f\left\{\|F_fv\|^2<\frac12\|v\|^2\right\}
 \le\eta,
\end{equation}
where $F_f$ is the grouping matrix of $f$.

Fix a sufficiently large integer $a_0\ge4$ and define the centered grouping matrix
\[
 A_f=\left(I_{a_0}-\frac{\mathbf1\mathbf1^\top}{a_0}\right)F_f.
\]
Draw $m$ independent maps $f_1,\ldots,f_m$, each with independent uniform coordinate labels in $[a_0]$. For a fixed real unit vector $v$, let
\[
 Y_\ell(v)=\bigl(\|A_{f_\ell}v\|-1\bigr)^2.
\]
The proofs in \reftextblue{Appendix~\ref{sec:listjoint}} of \reftextblue{Eqs.~\eqref{eq:local-second}} and \reftextblue{\eqref{eq:local-concentration}} also apply for fixed $a_0$, so
\[
 \E Y_\ell(v)\le\frac2{a_0}+\frac1{a_0^2},
\]
and there exists an absolute constant $c>0$ such that
\[
 \Pr\left\{
 \frac1m\sum_{\ell=1}^mY_\ell(v)
 >\frac2{a_0}+\frac1{a_0^2}+a_0^{-1/2}
 \right\}
 \le e^{-cm/a_0}.
\]

On the unit sphere in $\mathbb R^{p_0}$, take a $1/a_0$-net $\mathcal N$ with $|\mathcal N|\le(1+2a_0)^{p_0}$. By a union bound, the probability that some net point violates the empirical mean bound above is at most
\[
 \exp\left(
 a_0L\log(1+2a_0)-\frac{cC_1L}{a_0}
 \right).
\]
For fixed $a_0$ and a sufficiently large integer $C_1$, this probability decays exponentially in $L$. Applying the argument of \reftextblue{Appendix~\ref{sec:listjoint}} to extend the bound from the net to all unit vectors gives, with probability tending to $1$,
\begin{equation}\label{eq:short-local-mean}
 \sup_{\|v\|=1}
 \frac1m\sum_{\ell=1}^m
 \bigl(\|A_{f_\ell}v\|-1\bigr)^2
 \le Ca_0^{-1/2},
\end{equation}
where $C$ is an absolute constant independent of $a_0,L$.

Since centering is an orthogonal projection, for every unit vector $v$ we have
\[
 \|F_fv\|^2<\frac12
 \quad\Longrightarrow\quad
 \|A_fv\|<\frac1{\sqrt2}
 \quad\Longrightarrow\quad
 \bigl(\|A_fv\|-1\bigr)^2
 \ge\left(1-\frac1{\sqrt2}\right)^2.
\]
Thus for a map drawn uniformly from a list satisfying \reftextblue{Eq.~\eqref{eq:short-local-mean}}, Markov's inequality and homogeneity give
\[
 \sup_{v\ne0}
 \Pr_f\left\{\|F_fv\|^2<\frac12\|v\|^2\right\}
 \le\frac{Ca_0^{-1/2}}{(1-1/\sqrt2)^2}.
\]
Choose $a_0$ in advance sufficiently large that the right-hand side is at most $\eta$. Moreover, the probability of a repeated map in the random list is at most
\[
 \binom m2a_0^{-p_0}
 =O_\eta\left(L^2a_0^{-a_0L}\right)
 =o(1).
\]
Thus there exists a fixed integer $L_{\min}$ such that for each $L\ge L_{\min}$ we can choose $C_1L$ distinct maps satisfying \reftextblue{Eq.~\eqref{eq:short-local-contraction}}. The maps that substantially contract a vector may depend on that vector.

\paragraph{Block construction with a shared local map.}
Given $d,r,\Lambda$, let
\[
 R=a_0\left\lfloor\frac r{a_0}\right\rfloor,
 \qquad
 L=\min\left\{
 \left\lfloor\frac dR\right\rfloor,
 \left\lfloor\frac{\Lambda}{C_1}\right\rfloor
 \right\}.
\]
Since $a_0$ is fixed and $r\to\infty$, we have $R\ge r/2$ in sufficiently large dimensions. If $L<L_{\min}$, then either $d=O_\eta(r)$ or $\Lambda=O_\eta(1)$, so
\[
 \min\{d,\Lambda r\}=O_\eta(r),
 \qquad
 W_0(\Lambda)\asymp_\eta F_0.
\]
In this case a single balanced partition and the common copy lower bound of \reftextblue{Section~\ref{sec:copies}} give the desired result.

Henceforth suppose that $L\ge L_{\min}$ and let
\[
 n=RL,\qquad m=C_1L.
\]
By the definitions of the parameters,
\begin{equation}\label{eq:short-effective-dimension}
 n\asymp_\eta\min\{d,\Lambda r\},
 \qquad
 m\le\Lambda.
\end{equation}
Partition the $d$ input coordinates as evenly as possible into $n$ nonempty cells, each containing $\lfloor d/n\rfloor$ or $\lceil d/n\rceil$ coordinates. Let $P\in\{0,1\}^{n\times d}$ be the grouping matrix that sums the coordinates in each cell. Partition the cells into $B=R/a_0$ blocks of exactly $a_0L$ cells each.

Apply the same local map $f:[a_0L]\to[a_0]$ in every block, using disjoint output label sets for distinct blocks. Denote the resulting grouping matrix by $\widetilde F_f$, padding the remaining $r-R$ output components with zeros. The global query has grouping matrix
\[
 G_f=\widetilde F_fP.
\]
Since each cell is nonempty, distinct local maps yield distinct global queries. The preimage of each output label has size at most
\[
 a_0L\left\lceil\frac dn\right\rceil
 \le\frac{2a_0Ld}{n}
 =\frac{2a_0d}{R}
 \le\frac{4a_0d}{r}.
\]
Thus every query satisfies
\[
 \sum_jk_j^2\le\frac{4a_0d^2}{r},
\]
so the count test and common copy lower bound of \reftextblue{Section~\ref{sec:framework}} apply.

Fix a nonzero vector $z\in\mathbb R^n$ and denote its restrictions to the blocks by $z_1,\ldots,z_B$. For the blocks that undergo substantial contraction, define the sum of their squared norms before applying the map by
\[
 W_f(z)=\sum_{\iota=1}^B
 \|z_\iota\|^2
 \mathbf1_{\{\|F_fz_\iota\|^2<\|z_\iota\|^2/2\}}.
\]
By \reftextblue{Eq.~\eqref{eq:short-local-contraction}} and linearity of expectation,
\[
 \E_fW_f(z)\le\eta\sum_{\iota=1}^B\|z_\iota\|^2
 =\eta\|z\|^2.
\]
The blocks have disjoint output label sets, so
\[
 \|\widetilde F_fz\|^2
 =\sum_{\iota=1}^B\|F_fz_\iota\|^2
 \ge\frac12\bigl(\|z\|^2-W_f(z)\bigr).
\]
Markov's inequality gives
\begin{equation}\label{eq:short-global-contraction}
 \Pr_f\left\{\|\widetilde F_fz\|^2<\frac14\|z\|^2\right\}
 \le\Pr_f\left\{W_f(z)>\frac12\|z\|^2\right\}
 \le2\eta.
\end{equation}
The bound holds uniformly over all nonzero vectors when all blocks use the same map. Since the lower-tail bound applies to the vector after aggregation into cells, coordinate differences within the same cell may cancel.

\paragraph{Posterior lists of cell counts.}
Consider any restricted model $a\in\mathcal R$. By the reduction in \reftextblue{Section~\ref{sec:virtual}}, in the diagonal experiment a single probability kernel $K_{t,f}$ generates the marginal histogram distribution conditional on the preprocessing record $T=t$ and the actual map $f$. This reduction allows the pure-state estimate in the original joint measurement to depend on the actual query.

Let $C$ be the occupation vector in the diagonal experiment and $Y=PC$ the vector of cell counts. Given $T=t$, denote the posterior probability mass function of $Y$ by $\pi_t$. The query is drawn independently after preprocessing, so $(Y,T)$ and $f$ are independent. Let
\[
 V_b=
 \left|\left\{
 z\in\mathbb Z^n:
 \sum_{i=1}^nz_i=0,\ \|z\|^2\le20b
 \right\}\right|.
\]
Drop one component, which the other coordinates determine uniquely, and center a unit cube at each resulting lattice point. The volume estimate for a Euclidean ball gives
\begin{equation}\label{eq:short-lattice}
 V_b\le\left[C\left(1+\sqrt{\frac bn}\right)\right]^{n-1}.
\end{equation}

Fix $0<\lambda<1$. Before disclosure, define the posterior list and the measure outside it by
\[
 \mathcal L_t
 =\left\{y:\pi_t(y)\ge\frac{\lambda}{V_b}\right\},
 \qquad
 \nu_t(y)=\pi_t(y)\mathbf1_{\{y\notin\mathcal L_t\}}.
\]
Then $|\mathcal L_t|\le V_b/\lambda$ and $\nu_t$ is a subprobability measure of total mass at most $1$. For fixed $t,f$, write the probability of a hit outside the list as
\[
 w(t,f)=
 \int\sum_y\nu_t(y)
 \mathbf1_{\{\|\widetilde F_fy-H\|^2\le b\}}
 \,dK_{t,f}(H).
\]
Applying Jensen's inequality with respect to the decoding kernel and then the triangle inequality gives
\begin{align*}
 w(t,f)^2
 &\le\int\left(
 \sum_y\nu_t(y)
 \mathbf1_{\{\|\widetilde F_fy-H\|^2\le b\}}
 \right)^2dK_{t,f}(H)\\
 &\le\sum_{y,y'}\nu_t(y)\nu_t(y')
 \mathbf1_{\{\|\widetilde F_f(y-y')\|^2\le4b\}}.
\end{align*}
The second inequality follows because any two projected vectors in the count ball centered at $H$ with radius $\sqrt b$ are at most $2\sqrt b$ apart.

For nearby pairs satisfying $\|y-y'\|^2\le20b$, the bound on the posterior probabilities outside the list gives
\begin{align*}
 \sum_y\nu_t(y)
 \sum_{\|y-y'\|^2\le20b}\nu_t(y')
 &\le\sum_y\nu_t(y)V_b\frac{\lambda}{V_b}\\
 &\le\lambda.
\end{align*}
For distant pairs satisfying $\|y-y'\|^2>20b$, if the squared distance between their projections is at most $4b$, then
\[
 \|\widetilde F_f(y-y')\|^2
 \le4b<\frac14\|y-y'\|^2.
\]
The posterior weights are fixed before disclosure, so \reftextblue{Eq.~\eqref{eq:short-global-contraction}} bounds the mean contribution of distant pairs by
\[
 2\eta\left(\sum_y\nu_t(y)\right)^2\le2\eta.
\]
Combining the contributions of both classes of pairs and applying Jensen's inequality again yields
\[
 \E_fw(t,f)\le\sqrt{\E_fw(t,f)^2}
 \le\sqrt{\lambda+2\eta}.
\]
The bound holds uniformly over all records $t$.

Lift the list of cell counts to the list of fine-grained occupation vectors
\[
 S_t=\left\{
 x\in\mathbb Z_{\ge0}^d:
 \sum_i x_i=N,\ Px\in\mathcal L_t
 \right\}.
\]
Since $C\notin S_t$ is equivalent to $Y\notin\mathcal L_t$ and $G_fC=\widetilde F_fY$, averaging over the preprocessing record gives
\begin{equation}\label{eq:short-posterior}
 \Pr_{\rm diag}\{C\notin S_T,\ \|G_fC-H\|^2\le b\}
 \le\sqrt{\lambda+2\eta}.
\end{equation}

\paragraph{Coherent contribution from the list and the copy lower bound.}
For the actual joint measurement, use the $n$ cells as the coordinate blocks in \reftextblue{Lemma~\ref{lem:phase}}. The cells cover all input coordinates, so the total occupation number across the blocks is fixed at $N$. Each cell contains at least $\lfloor d/n\rfloor\ge d/(2n)$ coordinates, and the number of distinct cell count vectors represented in $S_t$ is bounded by $|\mathcal L_t|\le V_b/\lambda$. By \reftextblue{Lemma~\ref{lem:phase}} and \reftextblue{Eq.~\eqref{eq:short-lattice}},
\begin{align*}
 R_U(S_T)
 &\le\frac{V_b}{\lambda}C^n(K\eps)^{(n-1)/2}\\
 &\le\frac{C^n}{\lambda}
 \left[
 \sqrt{K\eps}\left(1+\sqrt{\frac bn}\right)
 \right]^{n-1}.
\end{align*}
Combining \reftextblue{Eqs.~\eqref{eq:split}}, \reftextblue{\eqref{eq:diag}}, and \reftextblue{\eqref{eq:short-posterior}} yields
\begin{equation}\label{eq:short-joint-upper}
 \begin{aligned}
 \Pr(U,V)
 &\le\frac{2C^n}{\lambda}
 \left[
 \sqrt{K\eps}\left(1+\sqrt{\frac bn}\right)
 \right]^{n-1}\\
 &\quad+2\sqrt{\lambda+2\eta}+O_{a_0}(A^{-1}).
 \end{aligned}
\end{equation}
If the protocol satisfies $\rho\ge\zeta$, then \reftextblue{Eq.~\eqref{eq:good}} gives the lower bound
\begin{equation}\label{eq:short-joint-lower}
 \Pr(U,V)\ge\Pr(\mathcal D,U,V)
 \ge\zeta(1-\tau-1/K)-O_{a_0}(A^{-2}).
\end{equation}

First choose $K$ sufficiently large that $1/K<(1-\tau)/4$. Next choose $\lambda,\eta>0$ sufficiently small that
\[
 2\sqrt{\lambda+2\eta}<\frac{\zeta(1-\tau)}8.
\]
Fix the parameters $a_0,C_1,L_{\min}$ of the local family accordingly. Finally, choose $A$ sufficiently large that the count test errors in \reftextblue{Eqs.~\eqref{eq:short-joint-upper}} and \reftextblue{\eqref{eq:short-joint-lower}} sum to less than $\zeta(1-\tau)/8$. With these choices, the coherent contribution from the list must be bounded below by a positive constant.

By the pure-state estimation lower bound of \reftextblue{Section~\ref{sec:copies}}, we have $N=\Omega_{\tau,\zeta}(d/\eps)$, so $N+d\sim N$. Substituting $b=A(N+d)/\sqrt r$ gives
\[
 \sqrt{K\eps}\left(1+\sqrt{\frac bn}\right)
 \le C_{A,K}\left(
 \sqrt\eps+\sqrt{\frac{N\eps}{n\sqrt r}}
 \right).
\]
If $N\eps/(n\sqrt r)$ is below a sufficiently small positive constant, then since $\eps\to0$ and $n\to\infty$, the coherent contribution in \reftextblue{Eq.~\eqref{eq:short-joint-upper}} decays exponentially in $n$, contradicting \reftextblue{Eq.~\eqref{eq:short-joint-lower}}. Hence
\[
 N=\Omega_{\tau,\zeta}\left(\frac{n\sqrt r}{\eps}\right).
\]
Combining \reftextblue{Eq.~\eqref{eq:short-effective-dimension}} with the pure-state estimation lower bound yields
\[
 N=\Omega_{\tau,\zeta}\left(
 \frac{d+\sqrt r\,\min\{d,\Lambda r\}}{\eps}
 \right).
\]
Thus a random short list of size at most $\Lambda$ also attains the worst-case copy complexity for the restricted models in \reftextblue{Theorem~\ref{th:menus}}.

This proof uses a lower-tail bound for the norm of each fixed difference vector to bound the probability of a hit outside the posterior list. In the explicit Walsh construction, the detection probability for some nonzero difference vectors can be as small as the reciprocal of the number of queries, precluding the uniform contraction bound used here. By bounding the Fourier mass on the high-fidelity phase set, \reftextblue{Section~\ref{sec:walshbound}} obtains the same copy lower bound under this weaker pairwise detection property with a query set independent of $\tau,\zeta$.

\section{The joint task, measurement simulation, and source compression}\label{sec:reductions}

We compare the joint task with simulation of a prescribed measurement family and reconstruction of the source block. With unrestricted reply length, the minimum quantum memory dimension for the joint task equals the minimum simulation dimension over all joint measurement families that satisfy the error constraints. At high precision, two general measurement simulation schemes both require a memory dimension close to that of the full symmetric subspace. Approximate reconstruction of the entire source block suffices for the joint task. In a regime where a classical record alone suffices for the joint task, however, the optimal average overlap for classical source reconstruction decays exponentially with dimension.

\subsection{Equivalence of histograms and ordered samples}\label{app:ordered}

Fix an input $v$ and a query $g$, set $P=Gp$, and denote the space of histograms by
\[
 \mathcal H_{N,r}
 =\left\{h\in\mathbb Z_{\ge0}^r:\sum_{j=1}^rh_j=N\right\}.
\]
Let $K$ be the stochastic kernel that expands a histogram into a sequence of labels and uniformly shuffles the sequence, and let $C$ be the counting map. The product distribution is uniform within each count class, so $K\Mult(N,P)=P^{\otimes N}$. Since $CK$ is the identity kernel, contractivity of total variation distance under $K$ and $C$ gives
\begin{equation}\label{eq:ordered-equivalence}
 \TV\bigl(K\mathcal L(H\mid v,g),P^{\otimes N}\bigr)
 =\TV\bigl(\mathcal L(H\mid v,g),\Mult(N,P)\bigr).
\end{equation}

Conversely, taking counts of any ordered output yields a histogram whose total variation error is at most that of the ordered sample. The receiver performs either conversion locally, preserving the marginal distribution of the pure-state estimate and the resource costs of each run. Thus, for the same error tolerances and coverage requirement, simulating a histogram and generating a full batch of ordered samples have the same achievable resource region.

\subsection{Joint measurement simulation and minimum memory dimension}\label{app:simulate}

Write the input space and its dimension as
\[
 \mathcal H_N=\sym^N(\mathbb C^d),
 \qquad
 D_N=\dim\mathcal H_N=\binom{N+d-1}{d-1},
\]
and let $\rho_v=(vv^\dagger)^{\otimes N}$. For each query $g$, let $A_g(du,h)$ denote the joint POVM that outputs a pure-state estimate $u$ and a histogram $h$. Fix the number of copies, the query distribution, and the error requirements. Let $\mathcal A$ be the set of all joint measurement families $A=(A_g)_g$ that meet the prescribed coverage requirement or uniform guarantee.

For a given measurement family $A$, consider the exact simulation problem of~\cite[Eq.~(1)]{memIoannou} and~\cite[Def.~3, Eq.~(6)]{sek}. Before disclosure, the encoder applies a quantum instrument to the input to produce a classical record and a quantum register. After disclosure, the simulator uses the record, the register, and the actual query to reproduce the joint output distribution of $A_g$. Let $s(A)$ denote the minimum peak quantum memory dimension required to simulate $A$ exactly. Exact simulation must hold for all input states on $\mathcal H_N$, whereas the error constraints defining $\mathcal A$ are evaluated on the input family $\{\rho_v\}_v$.

\begin{proposition}[Characterization of the joint task by measurement simulation]\label{prop:simulation}
Fix the number of copies, the query distribution, and the error requirements, and assume that the joint task is feasible. With unrestricted classical reply length after disclosure, the minimum peak quantum memory dimension for the joint task satisfies
\begin{equation}\label{eq:simulation-opt}
 R_{\rm opt}=\min_{A\in\mathcal A}s(A).
\end{equation}
Moreover, a classical reply of at most $\lceil\log_2J_H\rceil$ bits suffices to attain this dimension, where
\[
 J_H=|\mathcal H_{N,r}|=\binom{N+r-1}{r-1}.
\]
\end{proposition}

\begin{proof}
Consider any feasible protocol that uses a quantum register of dimension at most $R$. All queries share the same quantum instrument before disclosure. Using the operator density representation of \reftextblue{Appendix~\ref{app:pg}}, let $\mathcal E_t$ be the density of this instrument with respect to a reference measure $\mu$, taking values in the completely positive maps. Embedding smaller registers isometrically into $\mathbb C^R$ as needed, we obtain
\[
 \int\mathcal E_t^*(I_R)\,d\mu(t)=I_{\mathcal H_N}.
\]
Given the classical record $t$ and the query $g$, the laboratory performs a joint POVM $L_{tg}(du,m)$ that produces the estimate $u$ and the reply codeword $m$. The receiver samples the histogram from the probability kernel $K_{tg}(h\mid m)$. Define
\[
 B_{tg}(du,h)=\sum_mL_{tg}(du,m)K_{tg}(h\mid m).
\]
Normalization of the decoding kernel and completeness of the laboratory measurement give
\[
 \sum_h\int B_{tg}(du,h)
 =\sum_m\int L_{tg}(du,m)=I_R.
\]
Thus $B_{tg}$ is the joint POVM obtained by incorporating the receiver's classical sampling into the laboratory measurement. The measurement family induced by the original protocol on the input space satisfies
\begin{equation}\label{eq:factor}
 A_g(du,h)
 =\int\mathcal E_t^*\left(
 \sum_mL_{tg}(du,m)K_{tg}(h\mid m)
 \right)d\mu(t).
\end{equation}
This operator identity holds on all of $\mathcal H_N$. The induced measurement family belongs to $\mathcal A$ because the original protocol meets the prescribed error requirements. The same preprocessing instrument followed by the measurement $B_{tg}$ simulates $A$ exactly, so
\[
 R\ge s(A)\ge\min_{A'\in\mathcal A}s(A').
\]

Conversely, fix any $A\in\mathcal A$. The laboratory simulates $A$ exactly using a register of dimension $s(A)$. After disclosure, it obtains $(u,h)$, retains the estimate $u$, and sends the index of histogram $h$ in $\lceil\log_2J_H\rceil$ bits. The protocol preserves the joint output distribution of $A$ and hence meets both original error requirements.

Storing the entire symmetric subspace suffices to simulate any $A\in\mathcal A$, so $s(A)$ takes values in $\{1,\ldots,D_N\}$. The minimum exists because $\mathcal A$ is nonempty. The two constructions together prove \reftextblue{Eq.~\eqref{eq:simulation-opt}}.
\end{proof}

\paragraph{Factorization constraints under a finite reply budget.}
With a bound on reply length, each complete codeword in \reftextblue{Eq.~\eqref{eq:factor}} must fit the budget, and the decoding kernel depends only on the shared record, the actual query, and the codeword. \reftextblue{Theorem~\ref{th:finite}} gives the optimal budgets for a single copy.

\begin{lemma}[Reduction to finite outcome sets preserving both losses]\label{lem:finite-outcomes}
Fix a finite query set, a peak quantum memory dimension $R$, and a finite reply budget. For every protocol satisfying these resource constraints, there is a protocol with finite sets of preprocessing records and estimation outcomes that preserves the histogram distribution and expected infidelity for every input--query pair without increasing either peak resource cost. With unrestricted reply length, one can first use the histogram index encoding of \reftextblue{Proposition~\ref{prop:simulation}} and then apply this reduction.
\end{lemma}

\begin{proof}
Denote the query set by $\mathcal M$. For the joint measurement family $A$ induced by the protocol, define the operators
\begin{equation}\label{eq:finite-moments}
 C_{g,h}=\int A_g(du,h),
 \qquad
 W_g=\sum_h\int A_g(du,h)\otimes uu^\dagger.
\end{equation}
These operators determine the marginal histogram distribution and the expected fidelity of the pure-state estimate, respectively, through
\begin{align*}
 \Pr(H=h\mid v,g)
 &=\tr(C_{g,h}\rho_v),\\
 \E\bigl[|\langle u,v\rangle|^2\mid v,g\bigr]
 &=\tr\bigl[W_g(\rho_v\otimes vv^\dagger)\bigr].
\end{align*}
Thus preserving all $C_{g,h}$ and $W_g$ suffices to preserve both losses for every input--query pair.

\paragraph{Reduction to finitely many estimates.}
Fix a record $t$, a query $g$, and a codeword $m$, and set
\[
 B_{tgm}=\int L_{tg}(du,m)\otimes uu^\dagger.
\]
If $\tr B_{tgm}=0$, the operator vanishes and we may omit the corresponding outcome. Otherwise, use the trace measure of the POVM as the reference measure and normalize each effect density by its trace. Then $B_{tgm}/\tr B_{tgm}$ lies in the convex hull of the set of product states
\[
 \mathcal K=
 \left\{\sigma\otimes uu^\dagger:
 \sigma\succeq0,\ \tr\sigma=1,\ \|u\|=1\right\}.
\]
The set $\mathcal K$ is compact, and its convex hull is compact in the finite-dimensional real vector space. By Carath\'eodory's theorem, there are at most $(Rd)^2+1$ positive semidefinite operators $E_{tgmj}$ with corresponding unit vectors $u_{tgmj}$ such that
\[
 B_{tgm}
 =\sum_jE_{tgmj}\otimes u_{tgmj}u_{tgmj}^\dagger.
\]
Taking the partial trace over the second tensor factor gives
\[
 \sum_jE_{tgmj}
 =\tr_2 B_{tgm}
 =\int L_{tg}(du,m).
\]
Thus the finite decomposition preserves both the total effect and the fidelity moment for each codeword. Retaining the original decoding kernel preserves the contribution of this record to every operator in \reftextblue{Eq.~\eqref{eq:finite-moments}}.

\paragraph{Reduction to finitely many classical records.}
Take as the reference measure $\mu$ the distribution of preprocessing records for the input $I_{\mathcal H_N}/D_N$. By the definition of the map density,
\[
 \tr\mathcal E_t(I_{\mathcal H_N})=D_N
\]
for $\mu$-almost every $t$. Defining the Choi matrix with the unnormalized maximally entangled vector gives
\[
 J(\mathcal E_t)\succeq0,\qquad
 \tr J(\mathcal E_t)=D_N.
\]
Thus the Choi matrices of the normalized completely positive map densities belong to a finite-dimensional compact set.

For each record $t$, define its contributions to the histogram effects and the fidelity moments by
\begin{align*}
 C_{g,h}^{(t)}
 &=\mathcal E_t^*\left(
 \sum_m K_{tg}(h\mid m)\int L_{tg}(du,m)
 \right),\\
 W_g^{(t)}
 &=\bigl(\mathcal E_t^*\otimes\mathrm{id}_d\bigr)
 \left(\sum_mB_{tgm}\right).
\end{align*}
Combine these operators and the operator in the completeness condition into a tuple in a finite-dimensional real vector space,
\[
 \mathcal T_t=
 \left(
 \mathcal E_t^*(I_R),
 (C_{g,h}^{(t)})_{g,h},
 (W_g^{(t)})_g
 \right).
\]
By \reftextblue{Eq.~\eqref{eq:factor}},
\begin{equation}\label{eq:finite-tuple}
 \int\mathcal T_t\,d\mu(t)
 =\left(
 I_{\mathcal H_N},
 (C_{g,h})_{g,h},
 (W_g)_g
 \right).
\end{equation}

The finite query set and finite reply budget allow only finitely many codewords. Pad the families of estimation effects in all branches with zero operators to a common length. The Choi matrices of the completely positive maps, the measurement effects, the estimate vectors, and the decoding probabilities then satisfy closed and bounded constraints in finite-dimensional spaces. We can account for codeword lengths and the associated coding constraints by considering each of the finitely many admissible codebooks separately. The map from these parameters to the tuple of statistics is continuous, so the set of all realizable tuples is compact.

The finite decomposition above places the tuple of statistics for each original record in this compact set. Averaging the original measurable tuples suffices, so the argument requires no measurable choice of finite decompositions across the continuum of records. Since the convex hull of the compact set is compact, \reftextblue{Eq.~\eqref{eq:finite-tuple}} and a second application of Carath\'eodory's theorem express the average tuple as a finite convex combination of realizable tuples.

More precisely, let $m_{\mathcal M}=|\mathcal M|$. The Hermitian operator space containing the completeness operator and each $C_{g,h}$ has real dimension $D_N^2$, and the space containing each $W_g$ has real dimension $D_N^2d^2$. Thus the number of records required is at most
\[
 1+D_N^2\bigl[1+m_{\mathcal M}(J_H+d^2)\bigr].
\]
Absorb the weights of the finite convex combination into the corresponding completely positive maps. The first component of the average tuple ensures that these maps satisfy the completeness condition for a quantum instrument. The remaining components preserve all $C_{g,h}$ and $W_g$. Each retained branch meets the original peak resource budgets, so the resulting finite protocol has the required properties.
\end{proof}

The reduction preserves both losses and hence the set of qualifying pairs. It can change the full distribution of the estimate, its joint distribution with the histogram, and the distribution of resource costs across runs. We therefore prove the joint probability bounds and the lower bounds on average costs in \reftextblue{Section~\ref{sec:pay}} directly for the original protocols.

\paragraph{Relation to other measurement models.}
Simulability of a prescribed measurement family is closely related to measurement compatibility~\cite{memIoannou,sek,kim}. A fixed-basis measurement followed by classical postprocessing realizes the histogram measurement family, so simulating this family alone requires a minimum quantum memory dimension of $1$. The joint task also requires pure-state estimation on the same batch of copies. We therefore optimize the simulation dimension over all joint measurement families that meet the error requirements, subject also to the factorization constraints of \reftextblue{Eq.~\eqref{eq:factor}} when the reply length is bounded.

The delayed-program model~\cite{ji} and quantum state discrimination with post-measurement information~\cite{memBallester} also involve delayed disclosure of task information. We allow joint preprocessing of all copies. We determine the memory cost from the dimension of the quantum register retained from the end of preprocessing until the query is revealed. This memory constraint differs from persistent quantum memory in sequential processing of individual copies~\cite{memFano} and advance storage of black-box measurements~\cite{retrieve}. Compression for prescribed observables~\cite{compression} fixes in advance the measurement statistics to be preserved, while locally gentle measurements~\cite{gentle} constrain the residual state conditional on a given measurement outcome. We directly constrain the expected infidelity of the estimate and the marginal histogram distribution, allowing arbitrary correlations between the two outputs.

\subsection{Resource costs of two general measurement simulation schemes}\label{app:direct}

We consider two general simulation schemes based on projection onto coordinate subspaces and on depolarization. Both apply a prescribed channel to the input before performing the given joint measurement. These memory lower bounds are specific to the two constructions and place no restrictions on instruments designed for the joint task.

\paragraph{Projection onto coordinate subspaces.}
Write $D=D_N$. In the occupation-number basis, let $P_S$ be the orthogonal projector associated with a coordinate subset $S\subseteq[D]$ of size $R$. Consider the simulation scheme that restricts a given POVM to each $R$-dimensional coordinate subspace while retaining the original outcome labels~\cite[Eqs.~(3)--(4)]{memIoannou}. Taking the normalized weighted sum over subspace branches is equivalent to preceding the original measurement by the channel
\[
 \mathcal C_R(X)
 =\binom{D-1}{R-1}^{-1}
 \sum_{\substack{S\subseteq[D]\\|S|=R}}
 P_SXP_S.
\]
Each diagonal matrix unit occurs in $\binom{D-1}{R-1}$ coordinate subspaces. For $R\ge2$, each off-diagonal matrix unit occurs in $\binom{D-2}{R-2}$ coordinate subspaces and thus retains a factor of
\[
 \frac{\binom{D-2}{R-2}}{\binom{D-1}{R-1}}
 =\frac{R-1}{D-1}.
\]
For $R=1$, all off-diagonal terms vanish. Hence
\begin{equation}\label{eq:coordinate-channel}
 \mathcal C_R=\alpha\,\mathrm{id}+(1-\alpha)\Delta,
 \qquad
 \alpha=\frac{R-1}{D-1},
\end{equation}
where $\Delta$ is the completely dephasing channel in the occupation-number basis.

For input $\rho_v$, the dephased state is
\[
 \Delta(\rho_v)
 =\sum_xP_{N,p}(x)|x\rangle\langle x|.
\]
Conditional on $p,g$, both this state and all subsequent measurement outcomes are independent of the true phases $\theta$. For any unit vector $u$ returned by the protocol, averaging over independent uniform phases gives
\[
 \E_\theta|\langle u,v\rangle|^2
 =\sum_i|u_i|^2p_i
 \le\max_i p_i.
\]
The Haar-averaged fidelity of the dephased component thus satisfies
\begin{equation}\label{eq:dephasing-fidelity}
 \overline F_\Delta
 \le\E_p\max_i p_i
 \le\sqrt{\E_p\sum_i p_i^2}
 =\sqrt{\frac2{d+1}},
\end{equation}
where the last step uses the second moment formula for the uniform Dirichlet distribution.

Let $\mathcal D$ be the set of qualifying pairs for the simulation protocol, with coverage $\rho\ge\zeta$. By nonnegativity of fidelity, we may bound the integral of the dephased contribution over $\mathcal D$ by its integral over the entire population. Bounding the fidelity of the identity component by $1$, we obtain from \reftextblue{Eq.~\eqref{eq:coordinate-channel}}
\[
 \rho(1-\eps)
 \le\alpha\rho+(1-\alpha)\sqrt{\frac2{d+1}}.
\]
Thus for sufficiently large dimension,
\[
 1-\alpha
 \le\frac{\rho\eps}{\rho-\sqrt{2/(d+1)}}
 \le2\eps.
\]
Substituting $\alpha=(R-1)/(D-1)$ gives
\begin{equation}\label{eq:coordinate-memory}
 R\ge D-2\eps(D-1)
 \ge(1-O_\zeta(\eps))D_N.
\end{equation}
Hence, at fixed positive coverage and as $\eps\to0$, the ratio of the register dimension required by this projection scheme to the dimension of the full symmetric subspace tends to $1$.

\paragraph{Simulation by depolarization.}
Consider the depolarizing channel on the $D$-dimensional input space,
\[
 \mathcal P_\alpha(X)
 =\alpha X+(1-\alpha)\tr(X)\frac{I_D}{D},
 \qquad 0\le\alpha\le1.
\]
The measurement outcomes for the maximally mixed component are independent of the input $v$. Since the Haar-averaged single-copy state is $I_d/d$, the average estimation fidelity of this component is $1/d$. Applying the same integral bound over the set of qualifying pairs gives
\[
 \rho(1-\eps)
 \le\alpha\rho+\frac{1-\alpha}{d}.
\]
It follows that
\begin{equation}\label{eq:depolarizing-visibility}
 1-\alpha
 \le\frac{\rho\eps}{\rho-1/d}
 =O_\zeta(\eps).
\end{equation}

We now implement the depolarizing channel by projecting onto a random $R$-dimensional subspace. The resulting visibility agrees with the corresponding sufficient condition in~\cite[Cor.~2]{sek}. Let $P$ be a rank-$R$ orthogonal projector drawn from the unitarily invariant measure, and define
\[
 \mathcal T_R(X)=\frac DR\E_P[PXP].
\]
The map preserves trace because $\E_PP=(R/D)I_D$. The encoder records the projector $P$ and compresses the projected state isometrically into an $R$-dimensional register. After disclosure, the laboratory uses the classical record to recover the state in the corresponding subspace and performs the prescribed measurement.

Unitary covariance implies that $\mathcal T_R$ is a depolarizing channel. To calculate its visibility, let $\operatorname{Tr}_{\rm sup}$ denote the trace of a linear map on the $D^2$-dimensional matrix space. The superoperator trace of $X\mapsto PXP$ is $(\tr P)^2=R^2$, so
\[
 \operatorname{Tr}_{\rm sup}(\mathcal T_R)
 =\frac DR R^2=DR.
\]
The channel $\mathcal P_\alpha$ has eigenvalue $1$ on the span of the identity and eigenvalue $\alpha$ on the subspace of traceless operators. Thus
\[
 \operatorname{Tr}_{\rm sup}(\mathcal P_\alpha)
 =1+\alpha(D^2-1).
\]
Comparing these expressions gives
\begin{equation}\label{eq:depolarizing-channel}
 \mathcal T_R=\mathcal P_{\alpha_R},
 \qquad
 \alpha_R=\frac{RD-1}{D^2-1}.
\end{equation}
Mixing this channel with the completely depolarizing channel realizes any $0\le\alpha\le\alpha_R$.

If this construction achieves a visibility $\alpha$ that meets the task requirements, \reftextblue{Eqs.~\eqref{eq:depolarizing-visibility}} and \reftextblue{\eqref{eq:depolarizing-channel}} yield
\[
 R\ge\frac{\alpha(D^2-1)+1}{D}
 =\alpha D+\frac{1-\alpha}{D}
 \ge(1-O_\zeta(\eps))D_N.
\]
This random subspace projection scheme therefore also requires a quantum memory dimension close to that of the full symmetric subspace.

\paragraph{Comparison with the optimal costs of the joint task.}
Take $d=r^2$, $\eps=1/r$, and $N=\lceil Cr^3\rceil$ for a sufficiently large fixed constant $C$. Stirling's formula gives
\begin{align*}
 \log_2D_N
 &=\log_2\binom{N+d-1}{d-1}\\
 &=(d-1)\log_2\frac{N}{d-1}+O(d)\\
 &=d\log_2r+O(d),\\
 \log_2J_H
 &=\log_2\binom{N+r-1}{r-1}\\
 &=(r-1)\log_2\frac{N}{r-1}+O(r)\\
 &=2r\log_2r+O(r).
\end{align*}
The costs of storing the entire symmetric subspace and sending the full histogram index are
\begin{equation}\label{eq:direct-costs}
 q_{\rm direct}=d\log_2r+O(d),
 \qquad
 b_{\rm direct}=2r\log_2r+O(r).
\end{equation}
By \reftextblue{Eq.~\eqref{eq:coordinate-memory}} and the memory bound for depolarizing simulation, both general simulation schemes have the same leading coefficient in the quantum memory cost as direct storage of the symmetric subspace whenever they meet the error requirements of the joint task.

In this regime, $D_*\sim\sqrt r/C$ and $D_*<1/\eps$ for sufficiently large $r$. Hence
\begin{align*}
 Q_*&=\frac{d-1}{2}\log_2D_*
 =\frac d4\log_2r+O(d),\\
 B_*&=\frac{r-1}{2}\log_2D_*
 =\frac r4\log_2r+O(r).
\end{align*}
For uniform, four-wise independent labels, \reftextblue{Theorem~\ref{th:main}} gives the optimal peak costs
\begin{equation}\label{eq:optimal-costs}
 q_{\rm opt}=\frac d4\log_2r+O_{\tau,\zeta}(d),
 \qquad
 b_{\rm opt}=\frac r4\log_2r+O_{\tau,\zeta}(r).
\end{equation}
A single protocol attains both upper bounds uniformly over all inputs and queries. A comparison of \reftextblue{Eqs.~\eqref{eq:direct-costs}} with \reftextblue{\eqref{eq:optimal-costs}} shows that the leading costs of storing the symmetric subspace directly and sending the full histogram index are four and eight times their respective optima.

\subsection{The joint task and source block reconstruction}\label{app:reconstruct}

\paragraph{Sufficiency of source block reconstruction.}
Write the trace distance between quantum states as
\[
 D_{\rm tr}(\rho,\sigma)=\frac12\|\rho-\sigma\|_1.
\]
Suppose that after disclosure the laboratory can recover a quantum state $\widehat\rho_{v,g}$ satisfying
\[
 D_{\rm tr}(\widehat\rho_{v,g},\rho_v)\le\eta.
\]
Apply the joint measurement $A_g$ from the early disclosure model to the reconstructed state. If the support of the reconstructed state extends beyond $\mathcal H_N$, extend $A_g$ arbitrarily to a complete measurement on the orthogonal complement. By contractivity of trace distance under quantum measurements, the joint output distributions induced by the reconstructed state and the original input satisfy
\[
 \TV\bigl(
 \mathcal L_{\widehat\rho_{v,g}}(u,H),
 \mathcal L_{\rho_v}(u,H)
 \bigr)\le\eta.
\]
Taking the histogram marginal and using the fact that the loss $1-|\langle u,v\rangle|^2$ takes values in $[0,1]$ gives
\begin{equation}\label{eq:reconstruction-reduction}
 e_{\rm rec}(v,g)\le e_{\rm ideal}(v,g)+\eta,
 \qquad
 t_{\rm rec}(v,g)\le t_{\rm ideal}(v,g)+\eta.
\end{equation}
Thus source block reconstruction suffices for the joint task if the two losses of the original joint measurement are at most $\eps-\eta$ and $\tau-\eta$, respectively, and the reply budget accommodates the histogram index.

\begin{proposition}[Separation between the joint task and classical source reconstruction]\label{prop:classical-reconstruction}
Suppose that $d\ge r\to\infty$, $\eps\to0$, and
\[
 N\ge C_\tau\frac{d\sqrt r}{\eps},
\]
where $C_\tau$ is a sufficiently large constant. Then a uniform protocol performs the joint task with neither quantum memory nor a classical reply. Among all protocols that reconstruct the source block from a classical record alone, the optimal Haar-averaged overlap is
\begin{equation}\label{eq:classical-reconstruction-opt}
 \sup_{\rm classical}
 \E_{v,g}\tr(\rho_v\widehat\rho_{v,g})
 =\frac{D_N}{D_{2N}}
 =2^{-d+1+o(d)}.
\end{equation}
In particular, for every fixed $0\le\eta<1$, the fraction of input--query pairs for which the reconstruction has trace distance at most $\eta$ from the original state decays exponentially with dimension.
\end{proposition}

\begin{proof}
Under the stated condition on the number of copies, the copy-splitting protocol in \reftextblue{Section~\ref{sec:baseline}} achieves $e(v,g)\le\eps$ and $t(v,g)\le\tau$ for all inputs and queries using only a classical preprocessing record. We now determine the optimal average overlap for classical source reconstruction and bound the fraction of input--query pairs that meet the reconstruction criterion.

\paragraph{Upper bound on average overlap for classical reconstruction.}
Any protocol that reconstructs the source block from a classical record alone admits a measure-and-prepare representation. A preprocessing POVM $E(dt)$ produces the record $t$, and the decoder uses $t$ and the independently drawn query $g$ to prepare the state $\sigma_{t,g}$. The average reconstructed state is
\[
 \widehat\rho_{v,g}
 =\int\tr(E(dt)\rho_v)\sigma_{t,g}.
\]
Allowing the decoder to depend on the query can only enlarge the set of feasible protocols.

Fix $g$, and let $\Pi_{2N}$ be the projector onto the fully symmetric subspace of $(\mathbb C^d)^{\otimes 2N}$. By the Haar moment formula,
\[
 \int\rho_v^{\otimes2}\,dv
 =\frac{\Pi_{2N}}{D_{2N}}.
\]
The average overlap for classical reconstruction therefore satisfies~\cite[Eq.~(29)]{benchmark}
\begin{align*}
 \int\tr(\rho_v\widehat\rho_{v,g})\,dv
 &=\int dv\int
 \tr(E(dt)\rho_v)\tr(\sigma_{t,g}\rho_v)\\
 &=\int\tr\left[
 (E(dt)\otimes\sigma_{t,g})
 \int\rho_v^{\otimes2}\,dv
 \right]\\
 &=\frac1{D_{2N}}
 \int\tr\bigl[(E(dt)\otimes\sigma_{t,g})\Pi_{2N}\bigr]\\
 &\le\frac1{D_{2N}}
 \int\tr E(dt)\tr\sigma_{t,g}\\
 &=\frac{D_N}{D_{2N}}.
\end{align*}
The inequality uses $\Pi_{2N}\preceq I$, and the last step uses $\tr\sigma_{t,g}=1$ and $\int E(dt)=I_{\mathcal H_N}$. The bound holds for each fixed query and hence also after averaging over the independent query.

\paragraph{Attaining the optimal average overlap.}
Consider the covariant measurement
\[
 E(du)=D_N(uu^\dagger)^{\otimes N}\,du,
\]
where $du$ is normalized Haar measure. Upon observing $u$, prepare the source block $\sigma_u=(uu^\dagger)^{\otimes N}$. For every fixed input $v$, the reconstruction overlap is
\begin{align*}
 \tr(\rho_v\widehat\rho_v)
 &=D_N\int|\langle u,v\rangle|^{4N}\,du\\
 &=\frac{D_N}{D_{2N}}.
\end{align*}
Thus the same classical reconstruction protocol attains the upper bound on average overlap for every individual input.

\paragraph{Exponential decay and reconstruction coverage.}
The dimension formula for the symmetric subspace gives
\[
 \frac{D_N}{D_{2N}}
 =\prod_{j=1}^{d-1}\frac{N+j}{2N+j}.
\]
Taking logarithms to base $2$ yields
\begin{align*}
 \log_2\frac{D_N}{D_{2N}}
 &=-(d-1)+
 \sum_{j=1}^{d-1}\log_2\frac{1+j/N}{1+j/(2N)}\\
 &=-(d-1)+O(d^2/N).
\end{align*}
Since $N\ge C_\tau d\sqrt r/\eps$ implies $N/d\to\infty$, we have $d^2/N=o(d)$ and hence
\[
 \frac{D_N}{D_{2N}}=2^{-d+1+o(d)}.
\]

For any fixed $0\le\eta<1$, define the set of pairs that meet the reconstruction criterion by
\[
 \mathcal D_{\rm rec}(\eta)
 =\{(v,g):D_{\rm tr}(\widehat\rho_{v,g},\rho_v)\le\eta\}.
\]
For each $(v,g)\in\mathcal D_{\rm rec}(\eta)$, apply the binary projective measurement $\{\rho_v,I-\rho_v\}$. Contractivity of trace distance gives
\[
 1-\tr(\rho_v\widehat\rho_{v,g})
 \le D_{\rm tr}(\widehat\rho_{v,g},\rho_v)
 \le\eta.
\]
Averaging over inputs and queries and applying the upper bound in \reftextblue{Eq.~\eqref{eq:classical-reconstruction-opt}} yields
\begin{equation}\label{eq:classical-reconstruction-coverage}
 \Pr_{v,g}\{\mathcal D_{\rm rec}(\eta)\}
 \le\frac{D_N}{(1-\eta)D_{2N}}
 =2^{-d+1+o(d)}.
\end{equation}
Thus, in this regime, a classical record alone suffices for the joint task on every input and query, whereas for any classical source reconstruction protocol the fraction of input--query pairs meeting a fixed trace distance requirement decays exponentially with dimension.
\end{proof}

\paragraph{Scope of existing source compression results.}
Compression for quantum population coding~\cite[Thm.~1]{yang} and blind source compression~\cite{kuro} address asymptotically faithful reconstruction of the entire source block. In compression for quantum population coding, the total memory cost includes both classical and quantum memory. Our model allows the parties to share a classical preprocessing record at no cost.

Applying asymptotic compression results for fixed-dimensional parametric families here also requires controlling the errors associated with increasing dimension, the pure-state boundary, and varying target precision. For example, in the regime $d=r^2$, $N=\lceil Cr^3\rceil$, and $\eps=1/r$ of \reftextblue{Appendix~\ref{app:direct}}, using \reftextblue{Eq.~\eqref{eq:reconstruction-reduction}} to guarantee the required estimation accuracy for the joint task calls for a reconstruction error of at most $O(1/r)$ and a corresponding margin in the error budget of the original measurement. The error bound in~\cite[Thm.~1]{yang} includes a term of order $O(N^{-\delta/2})$. For these parameters, $N^{-\delta/2}\asymp r^{-3\delta/2}$, where $0<\delta<2/9$.

Similarly, deriving our global resource bounds from quantum local asymptotic normality~\cite[Thm.~4.3]{kahn} or the asymptotic equivalence of local pure-state models~\cite[Thm.~4.1]{pureLAN} would require bounds on localization and model approximation errors that hold uniformly in the dimension. \reftextblue{Proposition~\ref{prop:classical-reconstruction}} establishes a quantitative separation between the joint task and full source reconstruction directly for our input family and error criteria.

\section{Optimal memory and communication for a single copy}\label{sec:finite}

We determine the exact resource requirements of the joint task for $N=1$. A single group label, corresponding to the unique nonzero count, determines the histogram, and the target label distribution is $Gp$. We impose both error constraints uniformly over all unit vectors $v\in\mathbb C^d$ and all queries $g:[d]\to[r]$, allowing empty groups.

For $d=2r$ and exact simulation of the label distribution, we first determine the optimal worst-case fidelity for a given quantum memory dimension and number of classical reply codewords. We then allow a total variation error of up to $0.01$ for $d=4$ and $r=2$. We show that attaining a worst-case expected fidelity of $1/3$ still requires a quantum memory of dimension at least three and a classical reply of at least one bit.

\subsection{Single-copy measurements and phase averaging}\label{app:single-phase}

We identify the single-copy histogram with its group label and continue to denote the receiver's output by $H$. For a protocol $\Pi$, define the worst-case expected fidelity by
\[
 F_{\min}(\Pi)
 =\inf_{\substack{\|v\|=1\\g:[d]\to[r]}}
 \E_\Pi\bigl[|\langle u,v\rangle|^2\mid v,g\bigr].
\]
To bound the fidelity from above, we consider two input ensembles. The first consists of uniformly random basis vectors. The second consists of states whose coordinates have equal modulus and independent, uniformly distributed phases. Both have mean state $I_d/d$ and hence induce the same average distribution of measurement outcomes for any fixed query.

\begin{lemma}[Phase averaging and spectral bounds for equal-modulus inputs]\label{lem:single-phase}
Let $v_i=e^{i\theta_i}/\sqrt d$, where $\theta_1,\ldots,\theta_d$ are independent and uniform on $[0,2\pi)$. For any unit vectors $z,u\in\mathbb C^d$, define
\[
 B_z=zz^\dagger-\operatorname{diag}(|z_1|^2,\ldots,|z_d|^2).
\]
Then
\begin{equation}\label{eq:single-phase-average}
 d^2\E_\theta\bigl[
 |\langle z,v\rangle|^2|\langle u,v\rangle|^2
 \bigr]
 =1+u^\dagger B_zu.
\end{equation}
Refine the joint POVM into rank-one effects and weight each outcome by the trace of its effect divided by $d$. For the input ensemble above and any independently drawn query, the average fidelity satisfies
\begin{equation}\label{eq:single-spectral}
 dF_{\rm avg}
 =1+\E[u^\dagger B_zu]
 \le1+\E\lambda_{\max}(B_z).
\end{equation}
Moreover, for every vector $z$ supported on at most $m$ coordinates, regardless of normalization,
\begin{equation}\label{eq:single-support-spectrum}
 \lambda_{\max}(B_z)
 \le\left(1-\frac1m\right)\|z\|^2.
\end{equation}
\end{lemma}

\begin{proof}
Independence and uniformity of the coordinate phases give
\[
 \E_\theta e^{i(\theta_i-\theta_j+\theta_k-\theta_l)}
 =
 \mathbf1_{\{i=j,\ k=l\}}
 +\mathbf1_{\{i=l,\ j=k\}}
 -\mathbf1_{\{i=j=k=l\}}.
\]
In the expansion of the product of the two squared overlaps, the two pairings contribute $\|z\|^2\|u\|^2$ and $|\langle z,u\rangle|^2$, respectively. The last term removes the double-counted diagonal contribution. Thus
\begin{align*}
 d^2\E_\theta\bigl[
 |\langle z,v\rangle|^2|\langle u,v\rangle|^2
 \bigr]
 &=1+|\langle z,u\rangle|^2
 -\sum_i|z_i|^2|u_i|^2\\
 &=1+u^\dagger B_zu,
\end{align*}
which proves \reftextblue{Eq.~\eqref{eq:single-phase-average}}.

Fix a query $g$ and write the rank-one effect density of the joint measurement as
\[
 E_{g,\omega}
 =c_{g,\omega}z_{g,\omega}z_{g,\omega}^\dagger,
 \qquad \|z_{g,\omega}\|=1.
\]
Completeness gives $\int c_{g,\omega}\,d\omega=d$. The equal-modulus random-phase ensemble has mean state $I_d/d$, so the marginal density of the refined outcomes is $c_{g,\omega}/d$. Applying \reftextblue{Eq.~\eqref{eq:single-phase-average}} to each outcome and averaging over outcomes and queries gives \reftextblue{Eq.~\eqref{eq:single-spectral}}.

Finally, suppose that $z$ is supported on at most $m$ coordinates. For every unit vector $w$, the Cauchy--Schwarz inequality gives
\[
 |\langle w,z\rangle|^2
 \le m\sum_i|w_i|^2|z_i|^2.
\]
Hence
\begin{align*}
 w^\dagger B_zw
 &=|\langle w,z\rangle|^2-\sum_i|w_i|^2|z_i|^2\\
 &\le\left(1-\frac1m\right)|\langle w,z\rangle|^2\\
 &\le\left(1-\frac1m\right)\|z\|^2.
\end{align*}
Taking the supremum over $w$ proves \reftextblue{Eq.~\eqref{eq:single-support-spectrum}}.
\end{proof}

We also use a relation between the two input ensembles involving posterior probabilities. Let $I$ be the index of a uniformly random basis vector, and write
\[
 \pi_t(i)=\Pr(I=i\mid T=t).
\]
Since the query is independent of preprocessing, the posterior given both the record and the query remains $\pi_t$. If the refined outcome $\omega$ includes the record $T$, Bayes' rule for the uniform basis ensemble gives
\[
 \Pr(I=i\mid\omega,g)=|z_{\omega,i}|^2.
\]
The tower property of conditional expectation then gives
\begin{equation}\label{eq:single-posterior}
 \E[|z_{\omega,i}|^2\mid T,g]=\pi_T(i).
\end{equation}
Since the two ensembles have the same mean state, the traces of the effects determine the same outcome distribution in both experiments. We can therefore use the posterior constraints from basis vector discrimination in the spectral bound of \reftextblue{Eq.~\eqref{eq:single-spectral}}.

\subsection{Optimal fidelity under exact simulation of the label distribution}\label{app:one}

Let $d=2r$ and $r\ge2$. The positive integers $R,B$ bound the peak quantum memory dimension and the number of reply codewords available for a given classical record and query, respectively. Here $B$ counts codewords. We measure the actual reply length separately in bits. Let $\mathfrak P(R,B)$ be the set of protocols that meet these resource budgets and simulate the label distribution exactly for all inputs and queries. Define
\[
 F^*(R,B)
 =\sup_{\Pi\in\mathfrak P(R,B)}F_{\min}(\Pi).
\]

\begin{theorem}[Optimal fidelity under exact simulation of the label distribution]\label{th:single-exact}
Let $N=1$, $d=2r$, and $r\ge2$. For positive integers $R,B$, set
\[
 a=
 \begin{cases}
 \min\{R,d\},&B\ge r,\\
 \min\{R,d,B\},&B<r.
 \end{cases}
\]
The optimal worst-case expected fidelity under exact simulation of the label distribution is
\begin{equation}\label{eq:single-opt}
 F^*(R,B)
 =\frac1d\left(
 1+\min\left\{\frac{a-1}{2(d-1)},\frac13\right\}
 \right).
\end{equation}
Projection onto a random coordinate subspace followed by a within-group measurement after disclosure attains this optimum.
\end{theorem}

\begin{proof}
\textbf{Dimension and codeword constraints on the posterior support.}
Fix any protocol $\Pi\in\mathfrak P(R,B)$. Choose a basis vector $|I\rangle$ uniformly at random as the input. Given the preprocessing record $T=t$, write
\[
 S_t=\{i:\pi_t(i)>0\},
\]
and let $\rho_{i,t}$ denote the conditional memory state for input $|i\rangle$.

For a basis vector input, the target group label is $g(i)$ with certainty. Exact simulation requires the protocol to output this label with conditional probability $1$ given the record. Since the sets of basis indices and queries are finite, we can exclude a common null set so that this property holds simultaneously for all $i\in S_t$ and all queries.

For any distinct $i,l\in S_t$, there is a query $g$ with $g(i)\ne g(l)$. The corresponding subsequent measurement perfectly distinguishes $\rho_{i,t}$ and $\rho_{l,t}$, so their supports are orthogonal~\cite[Eqs.~(6)--(7), Lemma~5.1]{memBallester}. The register dimension is at most $R$, yielding
\[
 |S_t|\le\min\{R,d\}.
\]

If $B<r$ and $|S_t|\ge B+1$, choose a query that assigns $B+1$ coordinates of $S_t$ to distinct groups. Given $t,g$, the receiver must decode any codeword of positive probability under input $|i\rangle$ as $g(i)$ with probability $1$. Thus inputs with different target labels must have disjoint codeword supports, requiring at least $B+1$ codewords and violating the budget. Combining the two constraints gives, almost everywhere,
\begin{equation}\label{eq:single-posterior-support}
 |S_T|\le a.
\end{equation}

\paragraph{Fidelity bound from a random matching.}
Choose a perfect matching uniformly at random on the $d$ coordinates. Form a group from each pair and assign distinct labels to the groups. This random query is independent of the input and the preprocessing record.

Fix a query and a refined measurement outcome. Let $H$ be the reported group label and $\mathcal C_H=g^{-1}(H)$ the corresponding pair of coordinates. By exact simulation, the basis vector indexed by any $i\notin\mathcal C_H$ yields this report with probability zero. For a positive semidefinite effect $E$, $\langle i|E|i\rangle=0$ implies $E|i\rangle=0$. Likewise, coordinates outside the posterior support for record $T$ have zero probability of yielding the refined outcome. Thus the unit vector $z$ associated with the rank-one effect satisfies
\[
 \operatorname{supp}(z)\subseteq\mathcal C_H\cap S_T.
\]
If the intersection consists of a single coordinate, then $B_z=0$. If it contains two coordinates, \reftextblue{Eq.~\eqref{eq:single-support-spectrum}} gives $\lambda_{\max}(B_z)\le1/2$.

For the uniform basis ensemble, the reported pair necessarily contains the true index $I$. Conditional on $T=t$ and $I=i$, the partner of $i$ is uniform among the other $d-1$ coordinates. Hence by \reftextblue{Eq.~\eqref{eq:single-posterior-support}},
\[
 \Pr\{|\mathcal C_H\cap S_T|=2\mid T=t,I=i\}
 =\frac{|S_t|-1}{d-1}
 \le\frac{a-1}{d-1}.
\]
The uniform basis ensemble and the equal-modulus random-phase ensemble induce the same average outcome distribution, so this probability bound also holds for the trace weights in \reftextblue{Lemma~\ref{lem:single-phase}}. Thus
\[
 \E\lambda_{\max}(B_z)\le\frac{a-1}{2(d-1)}.
\]
Combining this with \reftextblue{Eq.~\eqref{eq:single-spectral}} gives
\begin{equation}\label{eq:single-matching-bound}
 F_{\min}(\Pi)
 \le\frac1d\left(1+\frac{a-1}{2(d-1)}\right).
\end{equation}

\paragraph{Fidelity bound from Haar averaging within groups.}
Fix any perfect matching and the corresponding query. Take the input
\[
 |v\rangle=\frac1{\sqrt r}\bigoplus_{j=1}^r|\psi_j\rangle,
\]
where the $\psi_j\in\mathbb C^2$ are independent Haar-distributed unit vectors. Each group has probability mass $1/r$.

For a refined outcome reporting group $j$, exact simulation implies that the corresponding effect is supported on that group. Let $E$ be its nonzero restriction to the associated two-dimensional subspace. The posterior mean state of the input direction within the group is
\[
 \overline\rho_j
 =\frac{\displaystyle
 \int|\psi\rangle\langle\psi|
 \langle\psi|E|\psi\rangle\,d\psi}
 {\displaystyle\int\langle\psi|E|\psi\rangle\,d\psi}.
\]
The second Haar moment formula in dimension two gives
\[
 \int|\psi\rangle\langle\psi|
 \langle\psi|E|\psi\rangle\,d\psi
 =\frac{\tr(E)I_2+E}{6},
 \qquad
 \int\langle\psi|E|\psi\rangle\,d\psi
 =\frac{\tr E}{2}.
\]
Hence
\[
 \overline\rho_j=\frac{I_2+E/\tr E}{3},
 \qquad
 \lambda_{\max}(\overline\rho_j)\le\frac23.
\]
The directions in all other groups remain independent and Haar distributed, each with mean state $I_2/2$. The global phases of the groups are independent and uniform, so all matrix elements between distinct groups vanish in the posterior mean state. With weight $1/r$ for each group, the posterior mean of the full input state satisfies
\[
 \lambda_{\max}\bigl(\E[vv^\dagger\mid\omega,g]\bigr)
 \le\frac{2}{3r}.
\]
This largest eigenvalue bounds the conditional expected fidelity of any unit vector estimate from above. Averaging over outcomes gives
\begin{equation}\label{eq:single-haar-bound}
 F_{\min}(\Pi)\le\frac{2}{3r}=\frac4{3d}.
\end{equation}
Combining \reftextblue{Eqs.~\eqref{eq:single-matching-bound}} and \reftextblue{\eqref{eq:single-haar-bound}} proves the upper bound in \reftextblue{Eq.~\eqref{eq:single-opt}}.

\paragraph{Random subspace projection protocol.}
We now construct a protocol that attains the upper bound. For each coordinate subset $S\subseteq[d]$ of size $a$, let $P_S$ be the corresponding coordinate projector. We use the random subspace projection instrument~\cite{memIoannou} with Kraus operators
\[
 V_S=\binom{d-1}{a-1}^{-1/2}P_S.
\]
Each coordinate belongs to exactly $\binom{d-1}{a-1}$ such subsets, so
\[
 \sum_{|S|=a}V_S^\dagger V_S=I_d.
\]
The laboratory includes $S$ in the shared record and compresses the projected state isometrically into an $a$-dimensional register. This respects the quantum memory budget because $a\le R$.

After disclosure, the laboratory performs the projective measurement associated with the nonempty intersections of the groups with $S$. Write
\[
 P_{g,j}=\sum_{i:g(i)=j}|i\rangle\langle i|.
\]
The total effect for reporting group $j$ is
\begin{align*}
 \sum_{|S|=a}V_S^\dagger P_{g,j}V_S
 &=\binom{d-1}{a-1}^{-1}
 \sum_{|S|=a}P_SP_{g,j}P_S\\
 &=P_{g,j}.
\end{align*}
Thus $\Pr(H=j\mid v,g)=(Gp)_j$ for all inputs and queries. Given $S,g$, the number of nonempty intersections is at most $\min\{a,r\}\le B$, so the laboratory can send the observed group label within the codeword budget.

\paragraph{Within-group estimation and contribution to fidelity.}
Fix a nonempty group $\mathcal C$ of size $m$ and probability mass $P=\sum_{i\in\mathcal C}p_i$. Let $J$ be its intersection with $S$, with $|J|=k>0$. In the corresponding subspace, take the equal-modulus random-phase vector
\[
 w=\frac1{\sqrt k}\sum_{i\in J}e^{i\phi_i}|i\rangle,
\]
where the $\phi_i$ are independent and uniform on $[0,2\pi)$. Perform the POVM with density $kww^\dagger$ relative to normalized Haar measure on the phases and return the estimate $w$. Phase orthogonality gives
\[
 \int kww^\dagger\,d\phi=P_J,
\]
so the measurement is complete on the intersection subspace.

Let $v_J=P_Jv$. Up to the common normalization factor for the projections, the contribution of this intersection to the expected fidelity is
\begin{equation}\label{eq:single-intersection-moment}
 k\int|\langle w,v_J\rangle|^4\,d\phi
 =\frac1k\left(
 \sum_{i\in J}p_i^2+
 2\sum_{\substack{i,l\in J\\i\ne l}}p_ip_l
 \right),
\end{equation}
where the second term sums over ordered pairs of coordinates. The identity follows directly from the fourth moment expansion for the phases in the proof of \reftextblue{Lemma~\ref{lem:single-phase}}.

For any fixed coordinate $i\in\mathcal C$, choose $S$ uniformly among all subsets of size $a$ containing $i$. Let $L'$ count the additional coordinates selected from the same group, so $k=1+L'$. Define
\[
 c_m=\E\frac1{1+L'}.
\]
The normalization factor $\binom{d-1}{a-1}^{-1}$ from the Kraus operators gives the uniform weights in the average over subsets. Conditional on $L'$, the probability of selecting another specified coordinate $l\ne i$ in the group is $L'/(m-1)$. Thus for $m>1$, summing the contributions in \reftextblue{Eq.~\eqref{eq:single-intersection-moment}} over all subsets gives the group's contribution to fidelity,
\[
 c_m\sum_{i\in\mathcal C}p_i^2
 +\frac{2(1-c_m)}{m-1}
 \sum_{\substack{i,l\in\mathcal C\\i\ne l}}p_ip_l.
\]
The coefficient of the cross terms follows from
\[
 \E\left[\frac1{1+L'}\frac{L'}{m-1}\right]
 =\frac{1-c_m}{m-1}.
\]

A measurement in the coordinate basis of the intersection, with the observed basis vector as the estimate, gives a group contribution of $\sum_{i\in\mathcal C}p_i^2$, corresponding to $c_m=1$. Set
\[
 c'_m=\max\left\{c_m,\frac2{m+1}\right\},
 \qquad
 \lambda_m=
 \begin{cases}
 \dfrac{c'_m-c_m}{1-c_m},&c_m<1,\\[6pt]
 0,&c_m=1.
 \end{cases}
\]
Perform the coordinate basis measurement with probability $\lambda_m$ and the equal-modulus random-phase measurement with the remaining probability. Both measurements take place after the group label has been determined, so this mixture preserves the label distribution.

Let $F_{\mathcal C}$ denote the group's contribution to fidelity under this mixture. For $m>1$,
\begin{align*}
 F_{\mathcal C}
 &=c'_m\sum_{i\in\mathcal C}p_i^2
 +\frac{2(1-c'_m)}{m-1}
 \sum_{\substack{i,l\in\mathcal C\\i\ne l}}p_ip_l\\
 &=\frac{2(1-c'_m)}{m-1}P^2
 +\frac{(m+1)c'_m-2}{m-1}
 \sum_{i\in\mathcal C}p_i^2.
\end{align*}
Since $c'_m\ge2/(m+1)$, the coefficient of the second term is nonnegative. Using $\sum_{i\in\mathcal C}p_i^2\ge P^2/m$ gives
\begin{equation}\label{eq:single-group-contribution}
 F_{\mathcal C}\ge\frac{2-c'_m}{m}P^2.
\end{equation}
For $m=1$, we have $c'_1=1$ and $F_{\mathcal C}=P^2$, so the bound still holds.

\paragraph{Moment bounds for subset sampling.}
Let
\[
 t=\frac{a-1}{d-1},
 \qquad
 x=\min\{t,2/3\}.
\]
For $m>1$, conditional on inclusion of the specified coordinate, $L'$ has the hypergeometric distribution obtained by drawing $a-1$ coordinates without replacement from the remaining $d-1$. Hence
\begin{align*}
 \E L'&=(m-1)t,\\
 \E[L'(L'-1)]
 &=(m-1)(m-2)
 \frac{(a-1)(a-2)}{(d-1)(d-2)}\\
 &\le(m-1)(m-2)t^2.
\end{align*}
If $\E L'>0$, the Cauchy--Schwarz inequality gives
\[
 (\E L')^2
 =\left(
 \E\left[
 \sqrt{\frac{L'}{1+L'}}
 \sqrt{L'(1+L')}
 \right]\right)^2
 \le
 \E\frac{L'}{1+L'}\,
 \E[L'(1+L')].
\]
Combining this with $\E[L'(1+L')]=2\E L'+\E[L'(L'-1)]$ yields
\begin{equation}\label{eq:single-hypergeometric}
 1-c_m
 =\E\frac{L'}{1+L'}
 \ge\frac{(\E L')^2}{\E[L'(1+L')]}
 \ge\frac{(m-1)t}{2+(m-2)t}.
\end{equation}
If $\E L'=0$, then $t=0$ and $c_m=1$, and the final inequality still holds.

\paragraph{Worst-case fidelity.}
Suppose the actual query has $r'\le r$ nonempty groups with respective sizes and probability masses $m_j,P_j$. By \reftextblue{Eq.~\eqref{eq:single-group-contribution}} and the weighted Cauchy--Schwarz inequality,
\begin{equation}\label{eq:single-weighted}
 \E[|\langle u,v\rangle|^2\mid v,g]
 \ge\sum_{j=1}^{r'}\frac{2-c'_{m_j}}{m_j}P_j^2
 \ge\left(\sum_{j=1}^{r'}\frac{m_j}{2-c'_{m_j}}\right)^{-1}.
\end{equation}
To bound the denominator on the right, we first show that for every $m\ge1$,
\begin{equation}\label{eq:single-affine}
 \frac{m}{2-c'_m}
 \le1+(m-1)\frac{2-x}{2+x}.
\end{equation}

For $m=1$, both sides equal $1$. For $m>1$ and $c'_m=2/(m+1)$, the bound $x\le2/3$ gives
\[
 \frac{m}{2-c'_m}
 =\frac{m+1}{2}
 \le1+(m-1)\frac{2-x}{2+x}.
\]
For $m>1$ and $c'_m=c_m$, the right-hand side of \reftextblue{Eq.~\eqref{eq:single-hypergeometric}} is increasing in $t$, so
\[
 2-c'_m
 \ge1+\frac{(m-1)x}{2+(m-2)x}.
\]
Using the identity
\begin{align*}
 &\left(1+\frac{(m-1)(2-x)}{2+x}\right)
 \left(1+\frac{(m-1)x}{2+(m-2)x}\right)-m\\
 &\qquad=
 \frac{(m-1)(m-2)x(2-3x)}
 {(2+x)(2+(m-2)x)}
 \ge0,
\end{align*}
we obtain \reftextblue{Eq.~\eqref{eq:single-affine}}.

Since $\sum_jm_j=d$, $r'\le r$, and $d=2r$, summing over all nonempty groups gives
\begin{align*}
 \sum_{j=1}^{r'}\frac{m_j}{2-c'_{m_j}}
 &\le r'+(d-r')\frac{2-x}{2+x}\\
 &\le r+(d-r)\frac{2-x}{2+x}\\
 &=\frac d2\left(1+\frac{2-x}{2+x}\right)\\
 &=\frac d{1+x/2}.
\end{align*}
Substitution into \reftextblue{Eq.~\eqref{eq:single-weighted}} yields
\[
 \E[|\langle u,v\rangle|^2\mid v,g]
 \ge\frac{1+x/2}{d}
 =\frac1d\left(
 1+\min\left\{\frac{a-1}{2(d-1)},\frac13\right\}\right).
\]
This bound holds uniformly over all inputs and queries and matches the upper bound from \reftextblue{Eqs.~\eqref{eq:single-matching-bound}} and \reftextblue{\eqref{eq:single-haar-bound}}, proving \reftextblue{Eq.~\eqref{eq:single-opt}}.
\end{proof}

\paragraph{Saturation threshold for optimal fidelity.}
By \reftextblue{Eq.~\eqref{eq:single-opt}}, the maximum worst-case fidelity under exact simulation of the label distribution is $4/(3d)$. This value is attained if and only if
\[
 \frac{a-1}{2(d-1)}\ge\frac13,
\qquad\text{or equivalently}\qquad
 a\ge\left\lceil\frac{2d+1}{3}\right\rceil.
\]
Since $d=2r$ and $\lceil(2d+1)/3\rceil>r$, this condition is equivalent to
\begin{equation}\label{eq:single-saturation}
 R\ge\left\lceil\frac{2d+1}{3}\right\rceil,
 \qquad B\ge r.
\end{equation}
Thus the optimal fidelity saturates at a memory dimension of approximately $2d/3$, and the reply must have enough codewords to distinguish all $r$ groups. If $R=1$ or $B=1$, then $a=1$ and the optimal worst-case fidelity is $1/d$.

In particular, for $d=4$, $r=2$, and $B\ge2$,
\[
 F^*(1,B)=\frac14,\qquad
 F^*(2,B)=\frac7{24},\qquad
 F^*(R,B)=\frac13\quad(R\ge3).
\]
For $B=1$, we have $F^*(R,1)=1/4$ for every memory dimension. The next subsection shows that allowing a small error in the label distribution leaves the minimum memory dimension and reply length required to attain $1/3$ unchanged.

The assumption $r\ge2$ ensures that for every pair of distinct coordinates there is a query that separates them. Extending the model to $r=1$ makes the output label deterministic and reduces the task to ordinary single-copy pure-state estimation. For $d=2$, its optimal worst-case fidelity is $2/3$~\cite{opt}.

\subsection{Minimum resources under approximate simulation of the label distribution}\label{app:positive}

Under exact simulation, distinct basis vectors in the posterior support correspond to pairwise orthogonal memory states. When a positive error tolerance is allowed, this orthogonality no longer follows directly from the simulation requirement. We use a square-root measurement to bound the total posterior mass outside the two most probable coordinates and then average over the phases of equal-modulus inputs to bound the worst-case fidelity.

\begin{theorem}[Minimum memory and communication under approximate simulation]\label{th:finite}
Let $N=1$, $d=4$, and $r=2$. Require that for all unit vectors $v\in\mathbb C^4$ and all queries $g:[4]\to[2]$,
\[
 \E[|\langle u,v\rangle|^2\mid v,g]\ge\frac13,
 \qquad
 \TV\bigl(\mathcal L(H\mid v,g),Gp\bigr)\le\frac1{100}.
\]
Then the minimum peak quantum memory dimension is $3$ and the minimum classical reply length is $1$ bit. Each lower bound holds even when the other resource is unrestricted. A single protocol attains both minima, so the optimal integer budgets are two qubits and one classical bit.
\end{theorem}

\begin{proof}
\textbf{Achievability.}
Taking $R=3$ and $B=2$ in \reftextblue{Theorem~\ref{th:single-exact}} yields $F^*(3,2)=1/3$ with zero total variation error in the label distribution. Specifically, for each three-element subset $S\subset[4]$, use the Kraus operator $P_S/\sqrt3$, record $S$, and retain the three-dimensional projected state. After disclosure, perform the measurement associated with the intersections of $S$ with the groups and send the group label in one bit.

For groups of sizes $m=1,2,3,4$, the respective values of the coefficient $c_m$ in the proof of \reftextblue{Theorem~\ref{th:single-exact}} are
\[
 1,\qquad\frac23,\qquad\frac49,\qquad\frac13.
\]
Thus for $m=3$ or $m=4$, use the coordinate basis measurement with probability $1/10$ and the equal-modulus random-phase measurement otherwise. For $m=1$ or $m=2$, the random-phase measurement alone suffices. In every case $c'_m=2/(m+1)$, so a group of probability mass $P$ contributes exactly $2P^2/(m+1)$ to fidelity. See also \reftextblue{Supplementary Section~\SIref{app:singlecheck}{S6}} for the group effects and fidelity identities of this protocol.

\paragraph{From group discrimination to coordinate discrimination.}
Allow unrestricted classical reply length and suppose there is a feasible protocol with a quantum register of dimension at most two. Let $\tau_0=1/100$. Choose the input basis vector $|I\rangle$ uniformly at random and independently draw one of the three perfect matchings of $[4]$ uniformly, using a fixed assignment of group labels for each matching. For a basis vector input, the target group label is $g(I)$ with certainty, so the distributional error bound gives
\begin{equation}\label{eq:single-group-success}
 \Pr\{H=g(I)\}\ge1-\tau_0.
\end{equation}

Given the preprocessing record $T=t$, let $\pi_t(i)$ denote the posterior probability of the basis index and $\rho_{i,t}$ the conditional memory state. Define
\[
 \Sigma_{i,t}=\pi_t(i)\rho_{i,t},
 \qquad
 \Sigma_t=\sum_i\Sigma_{i,t}.
\]
On the support of $\Sigma_t$, construct the square-root measurement
\[
 E_{i,t}=\Sigma_t^{-1/2}\Sigma_{i,t}\Sigma_t^{-1/2}.
\]
This measurement depends only on the record $t$ and can be specified before disclosure. For any matching query $g$, summing effects within a group gives
\[
 \sum_{i:g(i)=j}E_{i,t}
 =\Sigma_t^{-1/2}
 \left(\sum_{i:g(i)=j}\Sigma_{i,t}\right)
 \Sigma_t^{-1/2}.
\]
Thus grouping the outcomes of the fine-grained square-root measurement according to $g$ yields exactly the square-root measurement of the grouped ensemble.

Let $\widehat I$ denote the outcome of the fine-grained square-root measurement, and set
\[
 p_{\rm succ}(t,g)=\Pr\{H=g(I)\mid T=t,g\}.
\]
Substituting the equality kernel into \reftextblue{Eq.~\eqref{eq:pg}} gives
\[
 \Pr\{g(\widehat I)=g(I)\mid T=t,g\}
 \ge p_{\rm succ}(t,g)^2.
\]
Averaging over records and matching queries and applying Jensen's inequality and \reftextblue{Eq.~\eqref{eq:single-group-success}} gives
\[
 \Pr\{g(\widehat I)=g(I)\}
 \ge\bigl(\E_{T,g}p_{\rm succ}(T,g)\bigr)^2
 \ge(1-\tau_0)^2.
\]
The fine-grained square-root measurement is independent of the actual matching, and exactly two of the three matchings separate any two distinct coordinates. Hence
\[
 \Pr\{g(\widehat I)\ne g(I)\}
 =\frac23\Pr\{\widehat I\ne I\}.
\]
This bounds the average error in discriminating the individual coordinate labels by
\begin{equation}\label{eq:single-pgm-error}
 \Pr\{\widehat I\ne I\}
 \le\frac32\bigl[1-(1-\tau_0)^2\bigr]
 =:t_*=0.02985.
\end{equation}

\paragraph{Concentration of the posterior.}
Let $A_t$ consist of the two coordinates with the largest posterior probabilities, breaking ties by a fixed rule. For any POVM $(M_i)_{i=1}^4$ on a register of dimension at most two, set $a_i=\tr(\rho_{i,t}M_i)$. Since $0\preceq M_i\preceq I$ and $\rho_{i,t}$ is a density operator,
\[
 0\le a_i\le1,
 \qquad
 \sum_i a_i\le\sum_i\tr M_i\le2.
\]
Under these constraints, the two largest posterior probabilities determine the maximum of $\sum_i\pi_t(i)a_i$. Thus
\[
 \sum_i\pi_t(i)\tr(\rho_{i,t}M_i)
 \le\sum_{i\in A_t}\pi_t(i)=\pi_t(A_t).
\]
Applying this bound to the fine-grained square-root measurement and using \reftextblue{Eq.~\eqref{eq:single-pgm-error}} gives
\begin{equation}\label{eq:single-posterior-tail}
 \E_T\pi_T(A_T^c)\le t_*.
\end{equation}
Thus with two-dimensional memory and a high success probability for group discrimination, the posterior given the classical record assigns at most $t_*$ mass on average to coordinates outside the two most probable ones.

\paragraph{Fidelity bound for equal-modulus inputs.}
For the same protocol, take $v_i=e^{i\theta_i}/2$ with independent uniform phases, retaining the same distribution over matchings. Refine the actual joint POVM into rank-one effects, and let $z$ denote the unit vector associated with each effect. In what follows, expectations use the outcome distribution that weights each effect by its trace divided by $4$.

Let $\mathcal C_H=g^{-1}(H)$ be the pair of coordinates corresponding to the reported label, and define
\[
 e_0=\sum_{i\notin\mathcal C_H}|z_i|^2,
 \qquad
 p_{\rm tail}=\sum_{i\notin A_T}|z_i|^2.
\]
For the uniform basis ensemble, the posterior probabilities of the true coordinate given the refined outcome and query are $|z_i|^2$. Thus $e_0$ is the corresponding conditional probability of a group error. Since the two input ensembles have the same mean state, \reftextblue{Eq.~\eqref{eq:single-group-success}} gives
\begin{equation}\label{eq:single-group-leakage}
 \E e_0\le\tau_0.
\end{equation}
Also, by \reftextblue{Eq.~\eqref{eq:single-posterior}},
\begin{equation}\label{eq:single-tail-conditional}
 \E[p_{\rm tail}\mid T,g]=\pi_T(A_T^c).
\end{equation}

Let $F_{\rm avg}$ denote the average fidelity under these equal-modulus random-phase inputs and random matchings. By \reftextblue{Lemma~\ref{lem:single-phase}},
\begin{equation}\label{eq:single-approx-spectrum}
 4F_{\min}(\Pi)
 \le4F_{\rm avg}
 \le1+\E\lambda_{\max}(B_z).
\end{equation}
We bound the spectral contributions separately according to whether the two most probable posterior coordinates belong to the same group or to distinct groups.

\paragraph{Spectral bound by partitioning according to the reported group.}
We first establish a spectral upper bound for every refined outcome. Partition $B_z$ according to $\mathcal C_H$ and its complement, giving two diagonal blocks of dimension two. By \reftextblue{Eq.~\eqref{eq:single-support-spectrum}}, the largest eigenvalues of the two diagonal blocks are at most $(1-e_0)/2$ and $e_0/2$, respectively. The off-diagonal block has operator norm $\sqrt{e_0(1-e_0)}$. Taking the norms of the two blocks of an arbitrary unit vector and applying the Rayleigh--Ritz variational principle gives
\begin{align}
 \lambda_{\max}(B_z)
 &\le\lambda_{\max}
 \begin{pmatrix}
 (1-e_0)/2&\sqrt{e_0(1-e_0)}\\
 \sqrt{e_0(1-e_0)}&e_0/2
 \end{pmatrix}\nonumber\\
 &=\frac{1+\sqrt{1+12e_0(1-e_0)}}4\nonumber\\
 &\le\frac12+\frac32e_0.
 \label{eq:single-pair-spectrum}
\end{align}
The last step uses $\sqrt{1+x}\le1+x/2$ and $e_0(1-e_0)\le e_0$.

\paragraph{Spectral bound when the two most probable coordinates are separated.}
Let $E_{\rm sep}$ be the event that the actual matching places the two coordinates in $A_T$ in different groups. Independence of the matching and the record gives, for every $T=t$,
\begin{equation}\label{eq:single-separation}
 \Pr(E_{\rm sep}\mid T=t)=\frac23.
\end{equation}
Hence $\Pr(E_{\rm sep})=2/3$, and conditioning on $E_{\rm sep}$ preserves the marginal distribution of $T$.

On $E_{\rm sep}$, the intersection $\mathcal C_H\cap A_T$ contains exactly one coordinate, denoted by $i$. Set
\[
 s=1-|z_i|^2.
\]
Since all remaining coordinates belong to $\mathcal C_H^c\cup A_T^c$,
\begin{equation}\label{eq:single-s-leakage}
 s\le e_0+p_{\rm tail}.
\end{equation}
Partition $B_z$ into blocks corresponding to coordinate $i$ and the other three coordinates. The first diagonal block vanishes. By \reftextblue{Eq.~\eqref{eq:single-support-spectrum}}, the second diagonal block has largest eigenvalue at most $2s/3$. The off-diagonal block has operator norm $\sqrt{s(1-s)}$. Thus
\begin{align}
 \lambda_{\max}(B_z)
 &\le\lambda_{\max}
 \begin{pmatrix}
 0&\sqrt{s(1-s)}\\
 \sqrt{s(1-s)}&2s/3
 \end{pmatrix}\nonumber\\
 &=\frac s3+\sqrt{s-\frac89s^2}
 =:h(s).
 \label{eq:single-singleton-spectrum}
\end{align}

By \reftextblue{Eqs.~\eqref{eq:single-group-leakage}} and \reftextblue{\eqref{eq:single-separation}},
\[
 \E[e_0\mid E_{\rm sep}]
 \le\frac{\E e_0}{\Pr(E_{\rm sep})}
 \le\frac32\tau_0=0.015.
\]
Since the pair $T,g$ determines $E_{\rm sep}$, we obtain from \reftextblue{Eqs.~\eqref{eq:single-tail-conditional}}, \reftextblue{\eqref{eq:single-separation}}, and \reftextblue{\eqref{eq:single-posterior-tail}}
\begin{align*}
 \E[p_{\rm tail}\mid E_{\rm sep}]
 &=\E\bigl[\pi_T(A_T^c)\mid E_{\rm sep}\bigr]\\
 &=\E_T\pi_T(A_T^c)\\
 &\le t_*.
\end{align*}
Substitution into \reftextblue{Eq.~\eqref{eq:single-s-leakage}} gives
\begin{equation}\label{eq:single-small-mass}
 \E[s\mid E_{\rm sep}]
 \le t_*+\frac32\tau_0
 =0.04485=:s_*.
\end{equation}

\paragraph{Lower bound on the memory dimension.}
The function $s\mapsto s-8s^2/9$ is nonnegative and concave on $[0,1]$, and the square root is increasing and concave. Hence the function $h$ in \reftextblue{Eq.~\eqref{eq:single-singleton-spectrum}} is concave on $[0,1]$. Moreover, $h$ is increasing on $[0,s_*]$. By Jensen's inequality and \reftextblue{Eq.~\eqref{eq:single-small-mass}},
\[
 \E[\lambda_{\max}(B_z)\mid E_{\rm sep}]
 \le h\bigl(\E[s\mid E_{\rm sep}]\bigr)
 \le h(s_*).
\]
Since
\[
 s_*-\frac89s_*^2<0.208^2,
 \qquad
 \frac{s_*}{3}=0.01495,
\]
we obtain
\begin{equation}\label{eq:single-separated-bound}
 \E[\lambda_{\max}(B_z)\mid E_{\rm sep}]
 <0.223.
\end{equation}

On the complementary event $E_{\rm sep}^c$, we use \reftextblue{Eq.~\eqref{eq:single-pair-spectrum}} and $\E e_0\le\tau_0$ to obtain
\begin{align*}
 \E\bigl[\lambda_{\max}(B_z)\mathbf1_{E_{\rm sep}^c}\bigr]
 &\le\frac12\Pr(E_{\rm sep}^c)
 +\frac32\E[e_0\mathbf1_{E_{\rm sep}^c}]\\
 &\le\frac16+\frac32\tau_0.
\end{align*}
Combining this with \reftextblue{Eq.~\eqref{eq:single-separated-bound}} bounds the total spectral contribution of both types of matching,
\begin{align*}
 \E\lambda_{\max}(B_z)
 &=\E\bigl[\lambda_{\max}(B_z)\mathbf1_{E_{\rm sep}^c}\bigr]
 +\Pr(E_{\rm sep})
 \E[\lambda_{\max}(B_z)\mid E_{\rm sep}]\\
 &<\frac16+0.015+\frac23\cdot0.223\\
 &=\frac{991}{3000}
 <\frac13.
\end{align*}
Substitution into \reftextblue{Eq.~\eqref{eq:single-approx-spectrum}} gives
\[
 F_{\min}(\Pi)
 <\frac14\left(1+\frac{991}{3000}\right)
 =\frac{3991}{12000}
 <\frac13.
\]
This contradicts the required worst-case expected fidelity, so a quantum memory dimension of at least $3$ is necessary for any reply length.

\reserveblock{.53\textheight}
\paragraph{Lower bound on the reply length.}
Finally, allow a quantum register of arbitrary dimension and suppose there is a feasible protocol with no classical reply. The receiver then generates the group label from the preprocessing record $T$ and the actual query $g$ alone. Its decoding kernel is independent of the laboratory's measurement outcome after disclosure.

Fix any query $g_0$. Before the end of preprocessing, the laboratory performs the estimation measurement for $g_0$ on the quantum register produced by the original protocol, adds the estimate $u$ to the classical record, and discards all remaining quantum systems. After disclosure of the actual query $g$, the laboratory outputs the recorded estimate. The receiver ignores the extra field and generates the group label using the original decoding kernel.

By the uniform guarantee of the original protocol, the expected fidelity for the fixed query $g_0$ is at least $1/3$ for every input $v$. Performing the estimation measurement early preserves the marginal distribution of the original record $T$ and hence the receiver's label distribution for each actual query. The new protocol therefore meets both error requirements without quantum memory, contradicting the memory dimension bound above.

This reduction uses the uniform estimation guarantee over all inputs and queries and the fact that the joint task constrains only the individual losses of the two outputs. Thus every feasible protocol requires a classical reply of at least one bit. Together with the achievable protocol, this establishes a minimum memory dimension of $3$ and a minimum reply length of $1$ bit, both attained simultaneously.
\end{proof}

\clearpage
\fi 


\ifshowsupp

\clearpage
\normalsize
\setlength{\parskip}{0pt plus .25pt}
\setlength{\parindent}{1.4em}
\setlength{\abovedisplayskip}{5pt plus 2pt minus 1pt}
\setlength{\belowdisplayskip}{5pt plus 2pt minus 1pt}

\ifshowpaper
  \counterwithout{table}{section}
\fi

\setcounter{section}{0}
\setcounter{equation}{0}
\setcounter{theorem}{0}
\setcounter{table}{0}

\renewcommand{\thesection}{S\arabic{section}}
\renewcommand{\theHsection}{supp.\arabic{section}}
\renewcommand{\theequation}{S\arabic{equation}}
\renewcommand{\theHequation}{supp.\arabic{equation}}
\renewcommand{\thetheorem}{S\arabic{theorem}}
\renewcommand{\theHtheorem}{supp.\arabic{theorem}}
\renewcommand{\thetable}{S\arabic{table}}
\renewcommand{\theHtable}{supp.\arabic{table}}
\renewcommand{\thepage}{S\arabic{page}}
\setcounter{page}{1}

\pdfbookmark[0]{Supplementary material}{supp.material}

\begin{center}
{\fontsize{21}{24}\selectfont\printtitle\par}
\vspace{5pt}
{\large\bfseries Supplementary material\\[2pt]\normalsize\mdseries Numerical checks of finite-dimensional protocols\par}
\end{center}

\noindent
This supplement examines finite-dimensional implementations of the quantum protocols in the main paper and their numerical properties. Sections~S1--S3 test quantum register compression and readout, simultaneous measurement of multiple candidate groupings, and phase correction in selective storage, respectively. Section~S4 compares protocol performance with finitely many copies and examines the choice of window function under a fixed memory budget. Sections~S5 and S6 verify the combinatorial properties of the four-wise independent query set and the operator identities of the single-copy protocol, respectively. The main paper proves the asymptotic complexity results analytically. The numerical results here test specific implementations and illustrate their behavior at finite parameter values.

\paragraph{Notation and computational conventions.}
Section, theorem, and equation numbers without the prefix S refer to the main paper. For queries with two groups, a binary string lists the group labels of the input coordinates in order. For example, $g=001$ places the first two coordinates in one group and the third in the other. Unless otherwise stated, we measure phases in radians and use normalized Haar measure for Fourier integrals.

Let $\mathcal L_1$ and $\mathcal L_2$ denote the probability distributions induced by two implementations for the same statistical quantity. We distinguish two total variation distances,
\[
 \Delta_{\rm impl}=\TV(\mathcal L_1,\mathcal L_2),
 \qquad
 \Delta_{\rm task}
 =\TV\bigl(\mathcal L(H\mid v,g),\Mult(N,Gp)\bigr).
\]
The \emph{total variation distance between implementations} compares computations for the same input under identical conditions. The \emph{task total variation distance} measures the discrepancy between the final histogram distribution and the target multinomial distribution. For statistics conditional on fixed pilot counts, batch sizes, or shifts, we specify the conditioning explicitly.

For a nonzero matrix $B$ with singular values in nonincreasing order, we take
\[
 r_{\rm num}(B)
 =\#\{j:\sigma_j(B)>10^{-12}\sigma_1(B)\}
\]
as its numerical rank. When an analytical rank formula is available, the numerical singular value decomposition serves to verify the implementation. See \reftextblue{Section~\ref{app:simulationerror}} for the Monte Carlo sampling methods and confidence bounds.

\section{Finite-dimensional quantum compression and readout}\label{app:num}

The memory bound in the main paper uses the product of the ranks of the local transforms. For a fixed signal batch size, the constraint on the sum of the occupation numbers can further reduce the rank of the full transform. We derive an exact rank formula for a family of three-dimensional inputs, compare the measurement statistics of direct readout and readout after compression to the image, and test the conditional fidelity for small signal batches with different input supports.

\subsection{Exact rank for a fixed signal batch size}\label{app:numrank}

We use the local finite-rank transform from \reftextblue{Appendix~\MSref{app:kernel}{A.2}} of the main paper. Let $K=2k+1$ and let $w(j)$ be the normalized sine window supported on $|j|\le k$. Define
\[
 A(j,l)=\frac{w(j)w(l)h(l-j)}{Z},
\]
where $Z>0$ ensures $\|A\|_{\rm F}=1$ and the kernel is
\[
 h(n)=
 \begin{cases}
 \mathbf1_{\{n=0\}},&K\le M_{\rm w},\\[4pt]
 \displaystyle
 \left|\frac1{M_{\rm w}}
 \sum_{a=0}^{M_{\rm w}-1}e^{\pi ian/K}\right|^4,
 &K>M_{\rm w}.
 \end{cases}
\]

Fix the pilot counts $X$, signal batch size $J$, and shift $\mathbf t$. Denote the set of feasible occupation vectors by
\[
 \mathcal X_{\mathbf t}
 =\left\{x\in\mathbb Z_{\ge0}^d:
 \sum_i x_i=J,\quad |x_i-t_i|\le k_i\right\}.
\]
Index the rows by $\ell=y-\mathbf t$ in the support of the product window and the columns by $x\in\mathcal X_{\mathbf t}$. Up to the column phases introduced by the first phase measurement, the coherent transform in the main paper has matrix
\begin{equation}\label{eq:supp-transform}
 B_{\mathbf t}(\ell,x)
 =\prod_{i=1}^dA_i(x_i-t_i,\ell_i).
\end{equation}
The column phases correspond to right multiplication by a diagonal unitary, which preserves the rank and image of the matrix.

\begin{proposition}[Exact rank for a fixed sum of occupation numbers]\label{prop:fixed-rank}
Suppose that $d=3$, $K_1=K_2=K>M_{\rm w}$, $K\ge4M_{\rm w}-3$, and $K_3=1$. For every shift $\mathbf t$ with $\mathcal X_{\mathbf t}\ne\varnothing$,
\begin{equation}\label{eq:supp-exact-rank}
 \operatorname{rank}B_{\mathbf t}
 =\min\{|\mathcal X_{\mathbf t}|,8M_{\rm w}-7\}.
\end{equation}
\end{proposition}

\begin{proof}
Write $j_i=x_i-t_i$. Since $K_3=1$, every feasible occupation vector satisfies $x_3=t_3$, so
\[
 j_1+j_2=J-t_1-t_2-t_3=:c_{\mathbf t}.
\]
Thus, for a fixed signal batch size and shift, a single integer $j_1$ uniquely determines each physical column.

Set $L=2(M_{\rm w}-1)$ and $\omega=e^{\pi i/K}$. Expanding the fourth power in the local kernel gives
\[
 h(n)=\sum_{a=-L}^{L}c_a\omega^{an},
 \qquad c_a>0.
\]
Every integer $a\in[-L,L]$ can be written as a sum of two integers from $\{0,\ldots,M_{\rm w}-1\}$ minus another such sum, so all these Fourier coefficients are strictly positive.

The sine windows and normalization factors are positive on the support of the product window. Invertible diagonal scaling of the rows and columns in \reftextblue{Eq.~\eqref{eq:supp-transform}} leaves a matrix with entries
\begin{align*}
 \widetilde B_{\mathbf t}(\ell,j_1)
 &=h(\ell_1-j_1)h(\ell_2-j_2)\\
 &=\sum_{a,b=-L}^{L}
 c_ac_b\,
 \omega^{a\ell_1+b\ell_2-bc_{\mathbf t}}
 \omega^{(b-a)j_1}.
\end{align*}
Define
\[
 F_q(\ell_1,\ell_2)=
 \sum_{\substack{-L\le a,b\le L\\b-a=q}}
 c_ac_b\,
 \omega^{a\ell_1+b\ell_2-bc_{\mathbf t}},
 \qquad -2L\le q\le2L.
\]
Then
\[
 \widetilde B_{\mathbf t}(\ell,j_1)
 =\sum_{q=-2L}^{2L}F_q(\ell_1,\ell_2)\omega^{qj_1}.
\]

Since $K\ge2L+1$, the $K$ consecutive integer nodes on each coordinate axis give a Vandermonde-type matrix of full column rank. Thus the two-variable functions
\[
 \left\{
 \omega^{a\ell_1+b\ell_2}:
 -L\le a,b\le L
 \right\}
\]
are linearly independent. The sets of coefficient indices for distinct $q$ are nonempty and pairwise disjoint, so the functions $F_q$ are also linearly independent.

Write this expansion as a matrix product $\widetilde B_{\mathbf t}=FV$, where
\[
 F(\ell,q)=F_q(\ell_1,\ell_2),
 \qquad
 V(q,j_1)=\omega^{qj_1}.
\]
The matrix $F$ has full column rank. The row exponents of $V$ range over $-2L,\ldots,2L$, a set of $4L+1=8M_{\rm w}-7$ consecutive integers. Distinct physical columns correspond to distinct nodes $\omega^{j_1}$, so the Vandermonde rank formula gives
\[
 \operatorname{rank}V
 =\min\{|\mathcal X_{\mathbf t}|,4L+1\}.
\]
Invertible diagonal scaling preserves rank. Hence
\[
 \operatorname{rank}B_{\mathbf t}
 =\operatorname{rank}\widetilde B_{\mathbf t}
 =\operatorname{rank}V,
\]
which proves the claim.
\end{proof}

\subsection{Compression to a nine-dimensional image and readout}\label{app:instance}

\paragraph{Parameters and memory dimension.}
Take
\[
 d=3,\qquad r=2,\qquad N=288,\qquad
 J=16,\qquad \eps=1/64,\qquad A_1=1,
\]
with pilot and buffer counts, respectively, given by
\[
 X=(91,91,1),\qquad Z'=(44,43,2).
\]
The parameter choices in \reftextblue{Section~\MSref{sec:protocol}{IV.3}} of the main paper give
\[
 D_*=\frac{2\sqrt2}{3},\qquad
 D_0=1,\qquad M_{\rm w}=2,\qquad
 (K_1,K_2,K_3)=(17,17,1).
\]
The first two local transforms each have rank $5$, and the third has rank $1$. The tensor product of their row spaces therefore has dimension $25$.

Fixing $X,J$ and maximizing over all feasible shifts gives
\[
 \prod_i\operatorname{rank}(A_i)=25,\qquad
 \max_{\mathbf t}|\mathcal X_{\mathbf t}|=17,\qquad
 \max_{\mathbf t}\operatorname{rank}B_{\mathbf t}=9.
\]
Both maxima occur at $\mathbf t=(8,8,0)$. For this shift, $B_{\mathbf t}$ has $289$ rows and $17$ physical columns indexed by
\[
 x=(m,16-m,0),\qquad 0\le m\le16.
\]
By \reftextblue{Proposition~\ref{prop:fixed-rank}},
\[
 \operatorname{rank}B_{\mathbf t}
 =\min\{17,8M_{\rm w}-7\}=9.
\]
Thus for fixed $X,J$, further compression to the actual image reduces peak memory from five qubits to four. With a diagonal kernel, distinct input occupation vectors yield distinct standard basis vectors. The rank then equals the number of feasible input occupation vectors, giving a peak dimension of $17$.

Take the input probability vector $p=(0.49,0.49,0.02)$. Integrating over the first phase readout gives the conditional probability of the specified shift branch,
\[
 \Pr\{\mathbf t=(8,8,0)\mid X,J\}
 =\sum_{x\in\mathcal X_{\mathbf t}}
 P_{J,p}(x)\|B_{\mathbf t}(:,x)\|^2
 \simeq0.0094702462.
\]
This branch has positive probability and therefore contributes to the peak memory cost for fixed $X,J$. The peak memory cost of the full protocol also requires maximization over the pilot counts and signal batch size.

\paragraph{Direct and compressed readout.}\label{app:readout}
Fix $\mathbf t=(8,8,0)$ and compute the singular value decomposition of $B_{\mathbf t}$ for the nondiagonal kernel. The singular values immediately above and below the numerical rank threshold $10^{-12}\sigma_1$ are
\[
 \sigma_9=8.74\times10^{-8},
 \qquad
 \sigma_{10}=4.20\times10^{-17}.
\]
Let $Q_{\rm im}$ be the matrix of the first nine orthonormal left singular vectors. The relative projection residual is
\[
 \frac{\|B_{\mathbf t}
 -Q_{\rm im}Q_{\rm im}^\dagger B_{\mathbf t}\|_{\rm F}}
 {\|B_{\mathbf t}\|_{\rm F}}
 =1.01\times10^{-15}.
\]
The numerical rank agrees with the exact rank in \reftextblue{Eq.~\eqref{eq:supp-exact-rank}}.

Take the input phases $\theta=(0.71,-0.13,1.84)$. Direct readout retains the full auxiliary space and computes the outcomes of the second Fourier measurement. Compressed readout first encodes the state in the nine-dimensional image using $Q_{\rm im}^\dagger$, then decodes it using $Q_{\rm im}$ and computes the required shift overlaps. Both implementations use the same input, grouping, and measurement parameters.

Since $x_1+x_2$ is fixed, the first phase readout $\phi$ affects the measurement statistics only through the phase difference between the first two coordinates. The first occupation number ranges over $0,\ldots,16$, so the maximum frequency difference in products of amplitudes is $16$. The first moment of the relative phase requires frequencies of absolute value at most $17$. Thus $18$ equally spaced nodes suffice for exact Fourier summation.

\reftextblue{Table~\ref{tab:compressed}} reports the conditional fidelity after integration over the first phase readout and the numerical differences between implementations. We obtain all conditional statistics by integrating the joint measurement density and dividing by the conditional probability of the specified shift.

\begin{table}[H]
\centering
\small
\caption{Conditional readout for $X=(91,91,1)$, $J=16$, and $\mathbf t=(8,8,0)$. The last two columns compare direct readout with readout after compression to nine dimensions. They report the total variation distance between pointer distributions and the absolute difference between first moments of the relative phase, respectively.}\label{tab:compressed}
\begin{tabular*}{\linewidth}{@{\extracolsep{\fill}}lrrr@{}}
\toprule
Query $g$ & Conditional fidelity & Pointer TV distance & Phase moment difference\\
\midrule
$001$ & $0.942460$ & $1.39\times10^{-16}$ & $2.26\times10^{-16}$\\
$010$ & $0.928739$ & $1.54\times10^{-16}$ & $3.54\times10^{-16}$\\
\bottomrule
\end{tabular*}
\end{table}

In addition to integrating over the first phase readout, we evaluated each query at the two fixed readouts
\[
 \phi=(0,0,0),
 \qquad
 \phi=(0.27,1.11,-0.5),
\]
normalizing by the corresponding branch density. Across the two integrated and four fixed-phase results, the maximum total variation distance between pointer distributions was $8.20\times10^{-15}$, and the maximum absolute difference in phase moments was $1.16\times10^{-14}$. Both maxima occurred at the second phase point, for queries $010$ and $001$, respectively.

\paragraph{Conditional fidelity and phase loss.}
Both implementations preserve the same phase statistics. Since $K_3=1$, the third auxiliary coordinate is fixed at $t_3$. The phase of the third coordinate of the final estimate is uniform, and both cross terms involving this coordinate vanish upon phase averaging. Write
\[
 m_{12}
 =\E\left[
 e^{i[(\widehat\theta_1-\theta_1)
 -(\widehat\theta_2-\theta_2)]}
 \,\middle|\,X,J,\mathbf t,g
 \right].
\]
The pilot counts give $\widehat p=(91,91,1)/183$, so
\[
 \sum_i p_i\widehat p_i=\frac{89.20}{183},
 \qquad
 2\sqrt{p_1p_2\widehat p_1\widehat p_2}
 =\frac{89.18}{183}.
\]
Thus the conditional fidelity for both queries satisfies
\begin{equation}\label{eq:supp-conditional-fidelity}
 F=\frac{89.20+89.18\operatorname{Re}m_{12}}{183}
 \le\frac{2973}{3050}<\frac{63}{64}.
\end{equation}
When the query separates the first two coordinates, the pointer overlap factor $\cos^2(\pi/18)$ further attenuates the corresponding cross term.

In this example, $D_*<1$. Conditional on the pilot counts, signal batch size, and shift, compression to nine dimensions preserves the pointer distribution and phase moments of direct readout.

\subsection{Conditional fidelity for small signal batches}\label{app:numsmall}

We examine conditional measurement statistics for fixed pilot counts, buffer counts, and signal batch size. To test the numerical rank, phase estimation, and histogram readout for different input supports, we use an input in the interior of the probability simplex and a boundary input with a zero-probability coordinate.

\paragraph{Inputs and measurement parameters.}
Take $d=3$, $r=2$, $J=2$, $\eps=0.1$, and $A_1=1$, with input phases $(0.71,-0.13,1.84)$. For $N=30$ and $N=45$, the protocol in the main paper gives, respectively,
\[
 (D_0,M_{\rm w})=(\sqrt2,4),
 \qquad
 (D_0,M_{\rm w})=(1,2).
\]
Both experiments use the same input probabilities and conditioning counts,
\[
\begin{array}{ll}
\text{Interior input}&
 (p,X,Z')=((0.52,0.28,0.20),(13,2,2),(2,1,1)),\\[2pt]
\text{Boundary input}&
 (p,X,Z')=((0.62,0,0.38),(13,0,2),(2,0,1)).
\end{array}
\]
The interior and boundary inputs have window widths $(7,3,3)$ and $(7,1,3)$ and use phase grids with $128$ and $64$ nodes, respectively. The symmetric subspace of the signal batch has dimension
\[
 \dim\sym^2(\mathbb C^3)=\binom42=6.
\]
We enumerate all six occupation vectors and their admissible shifts. For each nonempty shift branch, we use a relative singular value threshold of $10^{-12}$ to select the left singular vectors for compression to the image.

\begin{table}[H]
\centering
\small
\caption{Numbers of feasible shifts for different input supports at $J=2$. A nonempty shift satisfies $\mathcal X_{\mathbf t}\ne\varnothing$. A positive-probability shift also requires the branch to have positive probability under the given input.}\label{tab:supp-translations}
\begin{tabular*}{\linewidth}{@{\extracolsep{\fill}}lcrrr@{}}
\toprule
Input & Window widths & Nonempty & With a negative entry & Positive probability\\
\midrule
Interior & $(7,3,3)$ & $174$ & $110$ & $174$\\
Boundary & $(7,1,3)$ & $90$ & $47$ & $39$\\
\bottomrule
\end{tabular*}
\end{table}

For the boundary input, $p_2=0$ forces $x_2=0$ for every occupation vector of positive probability. Since $K_2=1$, the corresponding shift must satisfy $t_2=x_2=0$. Thus some geometrically nonempty shift branches have zero probability, as shown in \reftextblue{Table~\ref{tab:supp-translations}}.

\paragraph{Two computational methods.}
The direct amplitude calculation enumerates signal occupation vectors, shifts, and pointer readouts, computes the joint amplitudes of the two Fourier measurements, and averages over randomized rounding offsets. After decoding, it clips negative counts to zero and adjusts the total to $N$ by subsampling without replacement or by a beta-binomial urn scheme, depending on the current total. The largest observed $\ell_1$ norm of the encoded index in these examples was $3$, below the prescribed limit of $8$.

The second implementation uses the phase moment decomposition and the convolution formula for count perturbations from the main paper. It computes the signal occupation overlap $T_J$, the simultaneous-shift overlaps of the local matrices, and the perturbation distributions determined by the sums of squared entries along each diagonal. For the phase moments, conditional fidelity, pointer probabilities, and final histogram probabilities, the maximum entrywise absolute differences between the two implementations were all at most $2\times10^{-15}$.

\paragraph{Numerical results.}
For a two-group query $g=(a,b,c)$, denote the conditional fidelity by
\[
 F_{abc}
 =\E\bigl[|\langle u,v\rangle|^2\mid X,Z',J,g=(a,b,c)\bigr].
\]
\reftextblue{Table~\ref{tab:fixedsignal}} reports the conditional fidelities averaged over all shifts and subsequent measurement outcomes. The peak rank is the maximum over feasible shifts at fixed $X,J$.

\begin{table}[H]
\centering
\small
\caption{Conditional fidelity and compression dimension for fixed pilot and buffer counts and $J=2$. The local rank product is the product of the ranks of the coordinate transforms. The peak rank is the maximum rank of the full transform over feasible shifts.}\label{tab:fixedsignal}
\setlength{\tabcolsep}{4pt}
\begin{tabular*}{\linewidth}{@{\extracolsep{\fill}}rrlrrrrr@{}}
\toprule
$N$ & $M_{\rm w}$ & Input & Peak rank & Local rank product & $F_{001}$ & $F_{010}$ & $F_{000}$\\
\midrule
$30$ & $4$ & Interior & $6$ & $63$ & $0.579272$ & $0.571947$ & $0.603199$\\
$30$ & $4$ & Boundary & $3$ & $21$ & $0.676590$ & $0.723608$ & $0.723608$\\
$45$ & $2$ & Interior & $6$ & $45$ & $0.568040$ & $0.561350$ & $0.589691$\\
$45$ & $2$ & Boundary & $3$ & $15$ & $0.668908$ & $0.711849$ & $0.711849$\\
\bottomrule
\end{tabular*}
\end{table}

For every shift in these examples, the numerical rank of the full transform equals the number of feasible physical columns. For the interior input, increasing $N$ from $30$ to $45$ reduces the local rank product from $63$ to $45$, while the peak rank remains equal to the dimension $6$ of the symmetric signal subspace. At $N=45$, the local rank for the widest window attains the bandwidth bound $4M_{\rm w}-3=5$.

All conditional fidelities fall below $1-\eps=0.9$. These calculations fix the signal batch size and the specific counts in the pilot and buffer batches. The overall error bounds in the main paper also average over random batch sizes, batch counts, and the availability of copies.

\section{Simultaneous measurement of multiple candidate groupings}\label{app:simcheck}

We test two properties of simultaneous measurement of multiple candidate groupings. The marginal pointer distribution for each query agrees with that obtained by measuring the query alone. The pointers for all candidate queries jointly determine the phase overlap between neighboring occupation-number components.

\paragraph{Marginal pointer distributions.}
Let $\mathcal M=\{g_1,\ldots,g_m\}$ be the candidate query set. Given an occupation vector $x$, denote the pointer amplitude for query $l$ by $W_{l,z_l}(x)$. Since all pointers are diagonal in the occupation-number basis, their joint readouts satisfy
\[
 \Pr(Z_1=z_1,\ldots,Z_m=z_m\mid x)
 =\prod_{l=1}^m|W_{l,z_l}(x)|^2.
\]
For any fixed query $g_l$, normalization of the other pointers gives
\[
 \Pr(Z_l=z_l\mid x)
 =|W_{l,z_l}(x)|^2
 \prod_{l'\ne l}\sum_{z_{l'}}|W_{l',z_{l'}}(x)|^2
 =|W_{l,z_l}(x)|^2.
\]
Thus after averaging over occupation vectors, this pointer has the same marginal distribution as in the corresponding single-query measurement.

\paragraph{Computational parameters and phase transfer moments.}
Take $d=4$, $r=2$, and $J=3$, with input probabilities and phases
\[
 p=(0.46,0.25,0.18,0.11),
 \qquad
 \theta=(0.15,-0.48,0.90,1.15).
\]
The first experiment uses $X=(2,1,1,0)$ and the query set $\{0011,0101,0110\}$. The second uses $X=(3,2,2,2)$ and adds the constant query $0000$.

We compute all $\binom63=20$ amplitudes in the symmetric occupation-number basis recursively by adding one copy at a time. Fixing the phase of the last coordinate, we apply a $5^3$-point discrete Fourier transform to the weighted amplitudes for each joint pointer readout and sum the probabilities. Since $J=3$, the frequencies needed for the first phase moments have absolute value at most $4$, so this grid suffices for exact Fourier summation.

The single-query reference distribution is the convolution of the binomial distribution with the perturbation distribution given by the squared sine window. For all $12$ ordered coordinate transfers $e_i-e_j$, we compute the analytical phase moments by multiplying the signal occupation overlap by the shift overlaps of the individual pointers.

\begin{table}[H]
\centering
\small
\caption{Simultaneous measurement for fixed pilot counts $X$ and signal batch size $J=3$. The total variation distance between implementations is computed before adjusting the total count and maximized over the candidate queries. The moment error is the maximum absolute difference between the numerical and analytical phase moments.}\label{tab:simultaneous}
\setlength{\tabcolsep}{3.5pt}
\begin{tabular*}{\linewidth}{@{\extracolsep{\fill}}lcrcrr@{}}
\toprule
Pilot counts $X$ & Queries & Joint readouts & Attenuation & Max.\ TV distance & Max.\ moment error\\
\midrule
$(2,1,1,0)$ & $3$ & $1{,}584$ & $0$
& $4.87\times10^{-16}$ & $6.07\times10^{-16}$\\
$(3,2,2,2)$ & $4$ & $43{,}960$ & $1/4$
& $3.03\times10^{-15}$ & $8.90\times10^{-17}$\\
\bottomrule
\end{tabular*}
\end{table}

In the first experiment, the two pointer half-widths are $(1,0)$ for each of the first two queries. Each pair of distinct coordinates is separated by at least one of these two queries. A pointer of zero half-width has zero overlap with its unit shift, so all nontrivial phase transfer moments vanish.

In the second experiment, both pointer half-widths equal $1$ for all three nonconstant queries. Exactly two of these queries separate each pair of distinct coordinates, giving four unit-shift factors. The resulting phase attenuation factor is
\[
 \cos^4(\pi/4)=\frac14.
\]
The constant query preserves the relative phase overlap for every pair of coordinates. The numerical results in \reftextblue{Table~\ref{tab:simultaneous}} agree with the marginal distribution identity and phase moment decomposition above.

\section{Selective storage and phase correction}\label{app:selectcheck}

We test the coherent storage and single-query simulation of \reftextblue{Appendix~\MSref{app:coherent}{C.1}} in the main paper. For a fixed subset $S$ of queries, let $F$ be the vertical concatenation of their grouping matrices. Let $\phi$ and $\psi$ denote the phase readouts at the storage and readout stages, respectively. The corrected phase is
\[
 \chi=\phi+F^\top\psi\pmod{2\pi}.
\]
We compare the measurement statistics with and without this correction.

\paragraph{Experimental parameters.}
Take $d=4$, $r=2$, and $J=3$. From the candidate query set
\[
 \mathcal M=\{0011,0101,0110\}
\]
choose two queries uniformly at random to form the stored subset $S$. Fix the input phases at
\[
 \theta=(0.15,-0.48,0.90,1.15),
\]
and use the two sets of input probabilities and pilot counts
\[
 \begin{aligned}
 p^{(1)}&=(0.46,0.25,0.18,0.11),
 &X^{(1)}&=(3,2,2,2),\\
 p^{(2)}&=(0.50,0.30,0.20,0),
 &X^{(2)}&=(3,2,2,0).
 \end{aligned}
\]
Both sets of pilot counts give the same pointer half-widths for all three queries, so the computations can use the same pointer matrices. For the boundary input, the fourth coordinate has probability zero, and the corresponding pilot count is also zero.

For each stored subset of size two, the $20$ physical occupation vectors give $16$ distinct count tuples. The ten nonzero amplitudes of the boundary input correspond to ten distinct count tuples.

\paragraph{Corrected joint distribution.}
When the actual query belongs to $S$, the reference experiment performs the single-query measurement for that query. Otherwise, it measures the first query in a predetermined ordering of $S$. Each actual query has hit probability $2/3$.

Before adjusting the total count, we use $36\cdot5^3=4500$ bins to compute the joint distribution of the pointer readouts and corrected relative phases. The two inputs, three actual queries, and three stored subsets give $18$ conditional branches. For each branch, the total variation distance between the joint distributions of the coherent storage implementation and the single-query reference experiment was less than $3\times10^{-16}$.

\paragraph{Control without phase correction.}
We average over stored subsets and marginalize over pointer readouts. By convexity of total variation distance and its contractivity under marginalization, the distance between the corrected phase marginal and the reference phase distribution remains below $3\times10^{-16}$. With the same averaging and marginalization, using only the first phase readout without correction gives distances between $0.409$ and $0.453$.

\begin{table}[H]
\centering
\small
\caption{Effect of phase correction on readout with selective storage. For both implementations, we average over stored subsets before comparing the phase marginal with the single-query reference distribution. The bound after correction follows from the joint distribution errors in the individual branches.}\label{tab:supp-phase-correction}
\begin{tabular*}{\linewidth}{@{\extracolsep{\fill}}llr@{}}
\toprule
Implementation & Phase estimate & TV distance between implementations\\
\midrule
With phase correction & $\phi+F^\top\psi$ & $<3\times10^{-16}$\\
Without phase correction & $\phi$ & $0.409$--$0.453$\\
\bottomrule
\end{tabular*}
\end{table}

In these finite-dimensional examples, coherent storage of count tuples combined with classical processing of the two phase readouts recovers the measurement statistics of the single-query protocol. Omitting the correction substantially changes the marginal phase distribution.

\section{Protocol comparison and window selection with finitely many copies}\label{app:finitecomparison}

The complexity results in the main paper characterize asymptotic resource requirements as the dimension, precision, and query set size vary. Here we fix a finite number of copies and compare the expected fidelity and task total variation distance of several specific protocols. We also examine how the choice of window affects the retention of phase information when the memory dimension and histogram distribution are held fixed.

\subsection{Pointer protocols and copy splitting}\label{sec:control}

Take $d=r=2$ and $N=192$. In this case, classical aggregation of counts for the identity grouping suffices to answer every query, and copy splitting and the protocol with both resources have the same asymptotic copy complexity. We fix the identity query and, for the balanced input $p_1=p_2=1/2$, compare four pointer implementations with copy-splitting protocols that reserve different numbers of copies.

For the pointer implementations, we use Monte Carlo averaging over random batch sizes and measurement outcomes. The copy-splitting protocol reserves $m_{\rm split}$ copies for covariant pure-state estimation. We sum exactly over the counts from the remaining copies and the subsequent sample amplification process. Both types of protocol target a fidelity of $1-\eps=0.99$.

\begin{table}[H]
\centering
\small
\caption{Performance for the balanced input $p_1=1/2$ with $N=192$ copies. The pointer protocols use a classical reply of at most eight bits. Copy splitting requires neither quantum memory nor a reply. Monte Carlo estimates are rounded to six decimal places. See \reftextblue{Section~\ref{app:simulationerror}} for simultaneous confidence bounds on the task total variation distance.}\label{tab:split}
\setlength{\tabcolsep}{5pt}
\begin{tabular*}{\linewidth}{@{\extracolsep{\fill}}llrr@{}}
\toprule
Protocol and method & Parameter & Expected fidelity & Task TV distance\\
\midrule
Pointer (Monte Carlo) & $M_{\rm w}=8$ & $0.845597$ & $0.056706$\\
 & $M_{\rm w}=2$ & $0.843051$ & $0.072118$\\
 & $M_{\rm w}=1$ & $0.837656$ & $0.094312$\\
& Diagonal kernel & $0.845804$ & $0.055382$\\
\midrule
Copy splitting (exact sum) & $m_{\rm split}=8$ & $0.900000$ & $0.020215$\\
 & $m_{\rm split}=12$ & $0.928571$ & $0.030377$\\
 & $m_{\rm split}=17$ & $0.947368$ & $0.043129$\\
\bottomrule
\end{tabular*}
\end{table}

For the parameters in \reftextblue{Table~\ref{tab:split}}, reserving eight copies in the copy-splitting protocol yields higher expected fidelity than all four pointer implementations and a task total variation distance below all four empirical estimates. Reserving more copies further improves estimation accuracy and increases the distributional error from sample amplification. The highest fidelity in the table, $0.947368$, falls below the target of $0.99$.

We compare the four pointer implementations at the specified finite-dimensional parameter values, without globally optimizing the random batch allocation rule, measurement window widths, or bandwidths. The next subsection gives analytical upper bounds on fidelity and statistical confidence bounds on the task total variation distance.

\subsection{Sampling methods and error control}\label{app:simulationerror}

\paragraph{Random batch allocation and reply encoding.}
Set $\eps=0.01$. The numbers of copies in the pilot, buffer, and signal batches are independent Poisson random variables with respective means $32,80,64$. For the input $p=(p_1,1-p_1)$, take
\[
 p_1\in\{0,0.01,0.1,0.3,0.5,0.95,1\}.
\]
For each input, we tested four local transform kernels with $160{,}000$ trials per parameter combination and random seed $42$. The implementations for a given input shared the batch size samples and the random numbers used to generate window perturbations, pointer readouts, and random offsets. The simultaneous confidence bounds below cover all $7\times4=28$ parameter combinations.

Let $D_0=\max\{1,2\sqrt2/(N\eps)\}$. Given the pilot counts $X$, set the half-widths of the local windows and pointers, respectively, to
\[
 k_i=\left\lfloor
 2\sqrt{\min\{100,D_0X_i/\sqrt2\}}
 \right\rfloor,
 \qquad
 b_i=\left\lfloor\sqrt{X_i/\sqrt2}\right\rfloor.
\]
The four implementations use the finite-rank kernels with $M_{\rm w}=8,2,1$ and the diagonal kernel. We impose $\|k'\|_1\le8$ on the reply index $k'=(k'_1,k'_2)$. The number of two-dimensional integer vectors satisfying this constraint is
\[
 1+\sum_{j=1}^{8}4j=145.
\]
Including an overflow symbol gives $146$ possible outcomes, so an eight-bit fixed-length index suffices. On index overflow, the receiver outputs the fixed histogram $(N,0)$, and the laboratory retains its original estimate.

When the three batches together require more than $N$ copies, the laboratory measures all copies in the fixed basis and independently selects a uniformly random basis vector as its estimate. This fallback branch generates the target counts exactly and has conditional expected fidelity $1/2$.

\paragraph{Analytical upper bounds on fidelity.}
The total number of copies requested by the three batches has distribution $\Poi(176)$. The estimation fidelity is at most $1$ when enough copies are available, and its conditional expectation is $1/2$ otherwise. Thus all four pointer implementations satisfy
\begin{equation}\label{eq:supp-supply-fidelity}
 F\le1-\frac12\Pr\{\Poi(176)>192\}
 \simeq0.946016.
\end{equation}
This bound holds for all local kernels and bandwidths under the stated random batch allocation and fallback rule.

For the balanced input, the phase overlaps of the group pointers yield a tighter bound. Let $X,Y$ denote the two coordinate counts in the pilot batch and $W$ the total size of the buffer and signal batches. Then
\[
 X,Y\sim\Poi(16),\qquad W\sim\Poi(144),
\]
with all three variables independent. Define
\[
 c(x)=
 \cos\left(
 \frac{\pi}{2\lfloor\sqrt{x/\sqrt2}\rfloor+2}
 \right).
\]
This function gives the overlap of a sine window of half-width $\lfloor\sqrt{x/\sqrt2}\rfloor$ with its unit shift.

For the balanced input, fixing the estimated magnitudes and the phase errors gives the fidelity
\[
 |\langle u,v\rangle|^2
 =\frac12+
 \sqrt{\widehat p_1\widehat p_2}
 \cos\bigl((\widehat\theta_1-\theta_1)
 -(\widehat\theta_2-\theta_2)\bigr).
\]
We use $\sqrt{\widehat p_1\widehat p_2}\le1/2$ and bound the phase overlap factors for the signal occupation vectors and local transforms by $1$, retaining only the overlaps of the two group pointers. Including the fallback branch for insufficient copies gives
\begin{equation}\label{eq:supp-pointer-fidelity}
 F\le
 \frac12+\frac12
 \E\left[
 \mathbf1_{\{X+Y+W\le192\}}c(X)c(Y)
 \right]
 \simeq0.871760.
\end{equation}
We can evaluate this bound directly by summing Poisson probabilities over a finite range.

In the sampling experiment with $M_{\rm w}=8$, the largest observed product of local ranks was $483$. The definition of the window widths gives $k_i\le20$. For a fixed signal batch size $J$ and shift, the first occupation number $x_1$ uniquely determines $x_2=J-x_1$. Thus each shift branch has at most $41$ feasible input occupation vectors. Further compression to the actual image gives a deterministic upper bound of $\lceil\log_2 41\rceil=6$ qubits on quantum memory.

\paragraph{Exact calculation for copy splitting.}
Reserve $m_{\rm split}$ copies for covariant pure-state estimation and measure the remaining $n=N-m_{\rm split}$ copies in the fixed basis. The fidelity formula for covariant estimation of a pure state gives
\[
 F_{\rm split}
 =\frac{m_{\rm split}+1}{m_{\rm split}+2}.
\]
If the fixed-basis measurements yield $i$ occurrences of label $1$, the successive urn draws used for amplification in the main paper give the conditional probability of $h$ additional occurrences of label $1$ as
\begin{equation}\label{eq:supp-beta-binomial}
 \Pr(H_1-i=h\mid i)
 =
 \frac{
 \displaystyle\binom{i+h-1}{h}
 \binom{n-i+m_{\rm split}-h-1}{m_{\rm split}-h}
 }{
 \displaystyle\binom{N-1}{m_{\rm split}}
 },
 \qquad 0\le h\le m_{\rm split},
\end{equation}
with the convention $\binom{-1}{0}=1$. For $i=0$ or $i=n$, the distribution is deterministic, with all additional samples taking the second or first label, respectively.

For the balanced input, the initial count has distribution $\mathrm{Bin}(n,1/2)$. Summing over all $i,h$ in exact rational arithmetic and aggregating probabilities by the final count $i+h$ gives the copy-splitting results in \reftextblue{Table~\ref{tab:split}}. In particular, for $m_{\rm split}=8$,
\[
 F_{\rm split}=0.900000,
 \qquad
 \Delta_{\rm task}
 \simeq0.020214982.
\]
By \reftextblue{Eq.~\eqref{eq:supp-pointer-fidelity}}, this fidelity strictly exceeds the common analytical upper bound for the four pointer implementations.

\paragraph{Simultaneous confidence bounds on task total variation distance.}
For $n=184$ and $m_{\rm split}=8$, the sample amplification error bound in the main paper gives, for every binary input distribution under copy splitting,
\begin{equation}\label{eq:supp-split-tv}
 \Delta_{\rm task}
 \le\frac8{\sqrt2\cdot184}
 \simeq0.030744.
\end{equation}

We now estimate the task total variation distances for the pointer implementations. For parameter combination $j$, let $P_j,\widehat P_j,Q_j$ denote the true output distribution, empirical output distribution, and target distribution, respectively. Since the final histogram has total count $N=192$, the first group count determines it uniquely. Thus the outcome alphabet $\mathcal Y$ has size $193$.

For any fixed subset $A\subseteq\mathcal Y$, the one-sided Hoeffding inequality gives
\[
 \Pr\{\widehat P_j(A)-P_j(A)>t\}
 \le e^{-2n_{\rm MC}t^2},
 \qquad n_{\rm MC}=160{,}000.
\]
Using the variational representation of total variation distance,
\[
 \TV(\widehat P_j,P_j)
 =\sup_{A\subseteq\mathcal Y}
 \bigl(\widehat P_j(A)-P_j(A)\bigr),
\]
we take a union bound over all outcome subsets and all $28$ parameter combinations to obtain
\[
 \Pr\left\{
 \max_{1\le j\le28}\TV(\widehat P_j,P_j)>t
 \right\}
 \le28\cdot2^{193}e^{-2n_{\rm MC}t^2}.
\]
Thus a simultaneous error radius at confidence level $0.99$ is
\begin{equation}\label{eq:supp-tv-confidence}
 t_{0.99}
 =\sqrt{\frac{193\ln2+\ln2800}{320000}}
 \simeq0.021044.
\end{equation}
This union bound requires independent trials within each parameter combination and allows the implementations to share random numbers.

The triangle inequality for total variation distance gives
\[
 \left|
 \TV(\widehat P_j,Q_j)-\TV(P_j,Q_j)
 \right|
 \le\TV(\widehat P_j,P_j).
\]
Thus on the simultaneous confidence event, the true task total variation distance for each parameter combination is at least its empirical value minus $t_{0.99}$. For the balanced input, the smallest empirical distance among the four pointer implementations rounds to $0.055382$ at six decimal places. Accounting for rounding gives
\[
 \min_{\rm pointer}\Delta_{\rm task}
 \ge0.0553815-t_{0.99}
 >0.034337.
\]
This simultaneous lower confidence bound exceeds the upper bound for copy splitting over all inputs in \reftextblue{Eq.~\eqref{eq:supp-split-tv}}.

In summary, for the balanced input and the specified finite parameters, the protocol that reserves eight copies for estimation achieves strictly higher expected fidelity. Its task total variation distance is smaller than those of the four pointer implementations at a simultaneous confidence level of $99\%$.

\subsection{Window optimization under a fixed coordinate sum}\label{app:windowgrid}

We use a different grouped estimation protocol to compare phase retention under a product sine window and a window supported on a fixed coordinate sum. Both constructions use the same subsequent measurement and histogram generation rules. We first characterize the optimal average overlap under transfers between neighboring occupation vectors for a given support. We then compare the estimation fidelities of the two windows on a finite input grid.

\paragraph{Window functions and coherent storage.}
Let $m$ denote the number of subsystems reserved for subsequent estimation and $K$ the local window length. We consider three parameter settings,
\[
 (d,N,r,m,K)\in
 \{(3,3,2,1,3),\ (3,8,3,2,4),\ (4,6,3,2,3)\}.
\]
Define the normalized sine window supported on $\{0,\ldots,K-1\}$ by
\[
 w_K(j)=\sqrt{\frac2{K+1}}
 \sin\left(\frac{\pi(j+1)}{K+1}\right),
 \qquad 0\le j<K,
\]
and set it to zero outside its support. The corresponding product window is
\[
 f_{\rm prod}(j)=\prod_{i=1}^dw_K(j_i).
\]

The second window is supported on the set of vectors with fixed coordinate sum
\[
 \Omega=
 \left\{
 j\in\{0,\ldots,K-1\}^d:
 \sum_i j_i=\left\lfloor\frac{d(K-1)}2\right\rfloor
 \right\}.
\]
Construct an undirected graph on $\Omega$ by connecting distinct vertices at $\ell_1$ distance $2$. Let $A_\Omega$ be its adjacency matrix. Take a nonnegative unit eigenvector for its largest eigenvalue as the window $f_{\rm sum}$, and extend it by zero outside $\Omega$.

For any normalized real-valued window $f$, define the Kraus operators for the shift branches by
\[
 D_t|x\rangle=f(x-t)|x\rangle,
 \qquad t\in\mathbb Z^d,
\]
where $x$ is a feasible occupation vector with total $N$. Since
\[
 \sum_t|f(x-t)|^2=\sum_j|f(j)|^2=1,
\]
we have $\sum_tD_t^\dagger D_t=I$. The laboratory includes $t$ in the classical record and retains only the subspace spanned by occupation vectors with nonzero amplitudes. The peak quantum memory dimension of this implementation is therefore
\begin{equation}\label{eq:supp-window-dimension}
 R_f=\max_t
 \left|\left\{
 x\in\mathbb Z_{\ge0}^d:
 \sum_ix_i=N,\ f(x-t)\ne0
 \right\}\right|.
\end{equation}

\begin{lemma}[Average overlap under neighboring transfers on a fixed support]\label{lem:supp-window-spectrum}
Let $f$ be a real-valued unit-norm window supported on $\Omega$. Define the average overlap over ordered coordinate transfer directions by
\[
 \overline c_f
 =\frac1{d(d-1)}
 \sum_{i\ne l}\sum_j
 f(j)f(j+e_i-e_l).
\]
Then
\begin{equation}\label{eq:supp-window-rayleigh}
 \max_{\substack{\operatorname{supp}(f)\subseteq\Omega\\
 \|f\|_2=1}}\overline c_f
 =\frac{\lambda_{\max}(A_\Omega)}{d(d-1)}.
\end{equation}
A nonnegative window invariant under coordinate permutations attains the maximum. For such a window, the overlaps are identical in all ordered directions of transfer between neighbors.
\end{lemma}

\begin{proof}
The fixed coordinate sum ensures that two vertices have $\ell_1$ distance $2$ if and only if they differ by $e_i-e_l$ for some $i\ne l$. Extending $f$ by zero outside $\Omega$ gives
\[
 f^\top A_\Omega f
 =\sum_{i\ne l}\sum_jf(j)f(j+e_i-e_l).
\]
By the Rayleigh--Ritz variational principle,
\[
 \overline c_f
 =\frac{f^\top A_\Omega f}{d(d-1)}
 \le\frac{\lambda_{\max}(A_\Omega)}{d(d-1)}.
\]
A unit eigenvector for the largest eigenvalue of $A_\Omega$ attains equality.

Since $A_\Omega$ is real, symmetric, and entrywise nonnegative, we can choose a nonnegative eigenvector for its largest eigenvalue. Coordinate permutations preserve $\Omega$ and its adjacency relation. Averaging this eigenvector over all coordinate permutations yields a nonzero vector in the same eigenspace. Normalizing it gives an optimal window invariant under coordinate permutations. Any two ordered transfer directions are related by a coordinate permutation and hence have the same overlap.
\end{proof}

For a permutation-invariant window, write the common overlap under neighboring transfers as
\[
 c_f=\sum_jf(j)f(j+e_1-e_2).
\]
The product sine window separates across coordinates, and the overlap of a single sine window with its unit shift is $\cos(\pi/(K+1))$. Thus
\[
 c_{\rm prod}=\cos^2\left(\frac{\pi}{K+1}\right).
\]
By \reftextblue{Lemma~\ref{lem:supp-window-spectrum}}, the fixed-sum window satisfies
\[
 c_{\rm sum}=\frac{\lambda_{\max}(A_\Omega)}{d(d-1)}.
\]

\begin{table}[H]
\centering
\small
\caption{Peak quantum memory dimensions and overlaps under neighboring transfers for the two windows. We obtain the peak dimensions by enumeration using \reftextblue{Eq.~\eqref{eq:supp-window-dimension}} and the overlap of the fixed-sum window from the largest eigenvalue of the adjacency matrix.}\label{tab:supp-window-spectrum}
\setlength{\tabcolsep}{4pt}
\begin{tabular*}{\linewidth}{@{\extracolsep{\fill}}crrrrr@{}}
\toprule
$(d,N,r,m,K)$ & Product dimension & Fixed-sum dimension & Qubits & $c_{\rm prod}$ & $c_{\rm sum}$\\
\midrule
$(3,3,2,1,3)$ & $7$ & $7$ & $3$ & $0.500000$ & $0.607625$\\
$(3,8,3,2,4)$ & $12$ & $12$ & $4$ & $0.654508$ & $0.728714$\\
$(4,6,3,2,3)$ & $19$ & $19$ & $5$ & $0.500000$ & $0.574915$\\
\bottomrule
\end{tabular*}
\end{table}

For all three parameter settings, the two windows have identical peak quantum memory dimensions, and the fixed-sum window has strictly greater overlap under neighboring transfers than the product sine window.

\paragraph{Measurement after disclosure.}
After disclosure, the laboratory embeds the compressed register isometrically back into the original occupation-number space. It performs the group projective measurement on $N-m$ subsystems and amplifies the resulting counts to a total of $N$ using successive urn draws. For each nonempty group, the laboratory estimates the direction within the group by a covariant measurement on the subsystems assigned to it. If no subsystem is assigned to the group, the laboratory draws a direction uniformly in the corresponding subspace.

The laboratory projects each of the remaining $m$ subsystems onto the subspace spanned by these estimated directions and performs covariant pure-state estimation on the successfully projected subsystems. If all projections fail, it draws the estimate uniformly in that subspace. Both windows use identical subsequent measurements and classical count corrections. After decompression, the laboratory uses the same measurement for every shift record.

\paragraph{Phase covariance and fidelity.}
Summing over shift outcomes yields the channel induced by the window on the original occupation-number space,
\[
 \mathcal D_f(\rho)=\sum_tD_t\rho D_t^\dagger.
\]
Define the autocorrelation of the window by
\[
 \kappa_f(\Delta)=\sum_jf(j)f(j+\Delta).
\]
The matrix elements in the occupation-number basis then satisfy
\begin{equation}\label{eq:supp-window-channel}
 \langle x|\mathcal D_f(\rho)|x'\rangle
 =\kappa_f(x-x')\langle x|\rho|x'\rangle.
\end{equation}
By normalization, $\kappa_f(0)=1$, so the channel preserves all diagonal entries in the occupation-number basis. The output probabilities of the group count measurement and subsequent classical amplification depend only on these entries. Thus the two windows induce the same marginal histogram distribution.

We show that estimation fidelity depends only on autocorrelations along unit coordinate transfer directions. Fix a query $g$, denote the estimation POVM after decompression by $M_g(du)$, and set
\[
 U_\alpha=\operatorname{diag}
 (e^{i\alpha_1},\ldots,e^{i\alpha_d}),
 \qquad
 V_\alpha=U_\alpha^{\otimes N}\big|_{\mathcal H_N}.
\]
The group projectors commute with every $U_\alpha$. Under the input transformation $U_\alpha$, the covariant measurement within each group transforms its estimate to $U_\alpha u$, and the same unitary rotates the subspace spanned by the estimated directions. Subsequent projection, covariant estimation, and uniform sampling of a direction in the absence of observations all preserve this property. Thus the full estimation POVM satisfies the diagonal phase covariance relation
\[
 M_g(U_\alpha A)
 =V_\alpha M_g(A)V_\alpha^\dagger
\]
for every measurable set $A$ of estimates.

For each $i,l\in[d]$, define the moment operator for the estimated state projector by
\[
 T_{il}=\int u_i\overline{u_l}\,M_g(du).
\]
By covariance,
\[
 V_\alpha T_{il}V_\alpha^\dagger
 =e^{-i(\alpha_i-\alpha_l)}T_{il}.
\]
Since $V_\alpha|x\rangle=e^{ix\cdot\alpha}|x\rangle$, for any occupation-number basis vectors we have
\[
 e^{i(x-x')\cdot\alpha}\langle x|T_{il}|x'\rangle
 =e^{-i(\alpha_i-\alpha_l)}
 \langle x|T_{il}|x'\rangle.
\]
This identity holds for all $\alpha$, so $\langle x|T_{il}|x'\rangle\ne0$ implies
\[
 x-x'=e_l-e_i.
\]
In particular, $T_{ii}$ is diagonal in the occupation-number basis, and for $i\ne l$ the operator $T_{il}$ involves only matrix elements between neighboring occupation vectors.

Let $R=uu^\dagger$ denote the random estimated state projector in the absence of a window, and define
\[
 F_{\rm full}=\E\langle v,Rv\rangle,
 \qquad
 F_{\rm diag}=\E\sum_i p_iR_{ii}.
\]
For a permutation-invariant window, $\kappa_f(e_i-e_l)=c_f$ for all $i\ne l$. Combining \reftextblue{Eq.~\eqref{eq:supp-window-channel}} with the phase selection rule above gives the expected fidelity after applying the window,
\begin{equation}\label{eq:supp-window-fidelity}
 F_f
 =c_fF_{\rm full}+(1-c_f)F_{\rm diag}.
\end{equation}
The difference in fidelity between the two windows therefore satisfies
\begin{equation}\label{eq:supp-window-improvement}
 F_{\rm sum}-F_{\rm prod}
 =(c_{\rm sum}-c_{\rm prod})
 (F_{\rm full}-F_{\rm diag}).
\end{equation}
This identity separates the overlap under neighboring transfers from the fidelity gain due to the coherence exploited by the subsequent protocol. At a vertex of the simplex, the input has only one nonzero coordinate, so $F_{\rm full}=F_{\rm diag}$ and the two windows necessarily yield the same fidelity.

\paragraph{Comparison on a finite input grid.}
For each parameter setting, we choose five input probability vectors,
\[
 \begin{aligned}
 p^{(1)}_i&=1/d,\qquad i\in[d],\\
 p^{(2)}&=(1,0,\ldots,0),\\
 p^{(3)}&=(0.1,0.9,0,\ldots,0),\\
 p^{(4)}&=\left(0.85,\frac{0.15}{d-1},\ldots,
 \frac{0.15}{d-1}\right),\\
 p^{(5)}_i&=\frac{0.4^{i-1}}{\sum_{l=1}^d0.4^{l-1}},
 \qquad i\in[d].
 \end{aligned}
\]
For groups of dimension greater than $1$, we use Gauss--Jacobi quadrature of order $m+2$ to integrate the overlap of directions within the group. Enumerating all $r^d$ labeled maps for each parameter setting gives a total of
\[
 5(2^3+3^3+3^4)=580
\]
input--query combinations.

Maps that differ only by a permutation of the output labels represent the same unlabeled partition. Identifying such maps gives the number of distinct partitions as
\[
 \sum_{j=1}^r
 \left\{\begin{matrix}d\\j\end{matrix}\right\},
\]
where $\left\{\begin{smallmatrix}d\\j\end{smallmatrix}\right\}$ is a Stirling number of the second kind. The three parameter settings yield $4,5,14$ partitions, respectively, giving
\[
 5(4+5+14)=115
\]
distinct input--partition combinations.

\begin{table}[H]
\centering
\small
\caption{Changes in fidelity for the fixed-sum window relative to the product sine window. Maps that differ only by a label permutation count as one partition. Both implementations have the same peak memory dimension and histogram distribution.}\label{tab:supp-window-comparison}
\begin{tabular*}{\linewidth}{@{\extracolsep{\fill}}crrrrr@{}}
\toprule
$(d,N,r,m,K)$ & Partitions & Combinations & Higher & Unchanged & Lower\\
\midrule
$(3,3,2,1,3)$ & $4$ & $20$ & $16$ & $4$ & $0$\\
$(3,8,3,2,4)$ & $5$ & $25$ & $20$ & $5$ & $0$\\
$(4,6,3,2,3)$ & $14$ & $70$ & $56$ & $14$ & $0$\\
\midrule
Total & $23$ & $115$ & $92$ & $23$ & $0$\\
\bottomrule
\end{tabular*}
\end{table}

As shown in \reftextblue{Table~\ref{tab:supp-window-comparison}}, the fixed-sum window improves estimation fidelity in $92$ of the $115$ combinations and leaves it unchanged in the remaining $23$. The ties occur precisely for inputs at vertices of the simplex, in agreement with \reftextblue{Eq.~\eqref{eq:supp-window-improvement}}. The equally weighted mean fidelity gain over the $115$ combinations is
\[
\frac1{115}\sum_{\text{selected inputs and partitions}}
 (F_{\rm sum}-F_{\rm prod})
 \simeq0.009928.
\]

\reftextblue{Lemma~\ref{lem:supp-window-spectrum}} determines the optimal average overlap under neighboring transfers for the given support. \reftextblue{Eq.~\eqref{eq:supp-window-improvement}} relates the gain in overlap to the contribution of coherence in the subsequent estimation protocol.

\section{Enumeration of the four-wise independent query set}\label{app:numgroups}

We enumerate the cubic polynomial query set from \reftextblue{Appendix~\MSref{sec:menu}{E.2}} of the main paper at the smallest nontrivial dimension of the construction. We verify the exact number of query maps, uniform sampling, and four-wise independence.

Take $d=8$ and $r=4$, and represent the finite field $\mathbb F_8$ as
\[
 \mathbb F_8=\mathbb F_2[u]/(u^3+u+1).
\]
Every field element has a unique representation $a_0+a_1u+a_2u^2$ with $a_i\in\mathbb F_2$. Define the surjective binary linear map
\[
 \pi(a_0+a_1u+a_2u^2)=(a_0,a_1).
\]
For $a,b,c,e\in\mathbb F_8$, construct the query
\[
 g(x)=\pi(a+bx+cx^2+ex^3).
\]

Enumerating all $8^4=4096$ vectors of field coefficients yields $8^3\cdot4=2048$ distinct labeled maps, each occurring exactly twice. Using the projected constant term $a'\in\mathbb F_2^2$ directly and retaining the other three full field coefficients gives
\[
 g(x)=a'+\pi(bx+cx^2+ex^3),
\]
and the $4\cdot8^3=2048$ seeds are in one-to-one correspondence with the distinct query maps.

\begin{table}[H]
\centering
\small
\caption{Two methods for exact uniform sampling from the four-wise independent query set. Sampling full field coefficients produces duplicate maps. Sampling the projected constant term directly eliminates duplicates.}\label{tab:supp-fourwise}
\begin{tabular*}{\linewidth}{@{\extracolsep{\fill}}lrrrr@{}}
\toprule
Sampling parameters & Seeds & Distinct queries & Multiplicity & Random bits\\
\midrule
Four field coefficients & $4096$ & $2048$ & $2$ & $12$\\
Projected constant and three field coefficients & $2048$ & $2048$ & $1$ & $11$\\
\bottomrule
\end{tabular*}
\end{table}

We also enumerate the $\binom84=70$ increasing quadruples of coordinates and tabulate their joint labels. Every quadruple exhibits all $4^4=256$ label combinations. Each combination occurs exactly $16$ times in the enumeration of full field coefficients and exactly $8$ times in the enumeration of distinct query maps. Both sampling methods therefore yield uniform, four-wise independent labels, in agreement with the query set size and independence results in the main paper.

\section{Operator identities for the single-copy protocol}\label{app:singlecheck}

We test the protocol in the main paper for $N=1$, $d=4$, $r=2$, and a quantum register of dimension $3$. Computing the operator moments of the joint measurement directly verifies the group label distribution and fidelity formula simultaneously for all inputs, without sampling the input state space.

\paragraph{Finite phase sums.}
We enumerate all $2^4=16$ labeled query maps and their $30$ nonempty groups. For each three-element coordinate subset $S$, we use the Kraus operator $P_S/\sqrt3$ followed by the intersection measurement and within-group estimation of the main paper.

For the equal-modulus random-phase POVM, the phase factors are independent and uniformly distributed over the cube roots of unity. With $\omega=e^{2\pi i/3}$,
\[
 \frac13\sum_{j=0}^2\omega^{nj}
 =\mathbf1_{\{3\mid n\}}.
\]
The operator moments under consideration involve products of at most four phase factors, and the absolute value of the phase exponent for each coordinate is at most $2$. The discrete average therefore retains only terms with zero exponent, agreeing exactly with the continuous uniform phase average and introducing no additional quadrature error.

\paragraph{Group label effects and fidelity moments.}
Fix a nonempty group of size $m$ with coordinate projector $P$. Index all measurement outcomes reporting this group by $\omega'$, denote the corresponding input effects by $E_{\omega'}$, and write the estimated state projectors as
\[
 U_{\omega'}=u_{\omega'}u_{\omega'}^\dagger.
\]
The effects $E_{\omega'}$ incorporate the weights of the random subspace projections, within-group measurements, and mixture branches. Define
\[
 C=\sum_{\omega'}E_{\omega'},
 \qquad
 W=\sum_{\omega'}E_{\omega'}\otimes U_{\omega'}.
\]
The exact label distribution and group fidelity formula in the main paper correspond to the two operator identities
\begin{align}
 C&=P,\label{eq:supp-single-effect}\\
 W&=\frac{(P\otimes P)(I+\mathrm{Swap})}{m+1},
 \label{eq:supp-single-moment}
\end{align}
where $\mathrm{Swap}$ exchanges the two tensor factors.

Write $\|A\|_{\max}=\max_{i,j}|A_{ij}|$. Computing both operator moments for every query and nonempty group gives the maximum entrywise absolute error bounds
\[
 \|C-P\|_{\max}\le1.3\times10^{-15},
\]
and
\[
 \left\|
 W-\frac{(P\otimes P)(I+\mathrm{Swap})}{m+1}
 \right\|_{\max}
 \le1.3\times10^{-15}.
\]

By \reftextblue{Eq.~\eqref{eq:supp-single-effect}}, the probability of the group label for any unit input vector $v$ is
\[
 \Pr(H=j\mid v,g)=\langle v,Pv\rangle.
\]
Applying \reftextblue{Eq.~\eqref{eq:supp-single-moment}} to $v\otimes v$ and using $\mathrm{Swap}(v\otimes v)=v\otimes v$ gives the contribution of this group to the expected fidelity,
\begin{align*}
 \sum_{\omega'}
 \langle v,E_{\omega'}v\rangle
 \langle v,U_{\omega'}v\rangle
 &=\langle v\otimes v,W(v\otimes v)\rangle\\
 &=\frac{2\langle v,Pv\rangle^2}{m+1}.
\end{align*}
Let $m_j,P_j$ denote the group sizes and probability masses, respectively. Summing over nonempty groups and applying the Cauchy--Schwarz inequality gives
\[
 F(v,g)
 =\sum_{j:\,m_j>0}\frac{2P_j^2}{m_j+1}
 \ge\frac{2}{\sum_{j:\,m_j>0}(m_j+1)}
 \ge\frac2{4+2}
 =\frac13.
\]
Equality holds when the four coordinates form two groups of equal size, each with probability mass $1/2$. Thus this finite-dimensional implementation simulates the label distribution exactly and attains the worst-case expected fidelity $1/3$ stated in the main paper.

\fi 
\end{document}